\documentclass[11pt]{article}
\usepackage[margin=1in]{geometry}
\usepackage{amsmath}
\usepackage{amsthm}
\usepackage{amssymb}
\usepackage{color}
\usepackage{hyperref}
\usepackage{cleveref}
\usepackage[linesnumbered,ruled,vlined,boxed,algo2e]{algorithm2e}
\SetKwInput{Input}{Input}
\SetKwInput{Output}{Output}
\SetKwProg{Procedure}{procedure}{}{end procedure}
\SetKwProg{Members}{members}{}{Endmembers}
\usepackage{tikz}
\usepackage{capt-of}
\usetikzlibrary{shapes.geometric}
\hypersetup{colorlinks=true,citecolor=red,linkcolor=blue}
\usepackage{boldline}
\usepackage{comment}
\usepackage{longtable,booktabs,array}

\newcommand{\wt}{\widetilde}

\newcommand{\init}{\mathrm{init}}
\newcommand{\mathrmend}{\mathrm{end}}

\newcommand{\supp}{\mathrm{supp}}
\newcommand{\polylog}{\mathrm{polylog}}

\newcommand{\R}{\mathbb{R}}
\DeclareMathOperator*{\E}{{\mathbb{E}}}
\DeclareMathOperator*{\I}{{\mathbb{I}}}
\DeclareMathOperator*{\Var}{{\bf {Var}}}
\DeclareMathOperator*{\poly}{\mathrm{poly}}
\DeclareMathOperator*{\diag}{\mathrm{diag}}

\DeclareMathOperator*{\new}{\mathrm{new}}

\newtheorem{theorem}{Theorem}[section]
\newtheorem{lemma}[theorem]{Lemma}
\newtheorem{proposition}[theorem]{Proposition}
\newtheorem{definition}[theorem]{Definition}
\newtheorem{corollary}[theorem]{Corollary}

\newtheorem{fact}[theorem]{Fact}

\newcommand{\ov}{\overline}

\renewcommand{\d}{\mathrm{d}}
\newcommand{\dom}{\mathrm{dom}}

\global\long\def\norm#1{\|#1\|}%

\newcommand{\mvar}[1]{\mathbf{#1}}
\global\long\def\balloss{\beta_{\eta}}%
\global\long\def\epsad{\epsilon_{\mathrm{add}}}%
    
\global\long\def\ma{\mvar A}%
\global\long\def\mb{\mvar B}%
\global\long\def\mc{\mvar C}%

\global\long\def\md{\mvar D}%
\global\long\def\mf{\mvar F}%
\global\long\def\mg{\mvar G}%

\global\long\def\mh{\mvar H}%
\global\long\def\mP{\mvar P}%

\global\long\def\mI{\mvar I}%

\global\long\def\mL{\mvar L}%
\global\long\def\mP{\mvar P}%

\global\long\def\mm{\mvar M}%
 
\global\long\def\mn{\mvar N}%

\global\long\def\mr{\mvar R}%
\global\long\def\ms{\mvar S}%
\global\long\def\mU{\mvar U}%
\global\long\def\mv{\mvar V}%

\global\long\def\mx{\mvar X}%
\global\long\def\mw{\mvar W}%
\global\long\def\mz{\mvar Z}%

\global\long\def\mzero{\mvar 0}%

\global\long\def\onesVec{\vec{1}}%
\newcommand{\vzero}{\vec{0}}
\global\long\def\defeq{\stackrel{\mathrm{{\scriptscriptstyle def}}}{=}}%

\global\long\def\gbar{\overline{G}}% 

\global\long\def\mdiag{\mvar{diag}}%
\global\long\def\sc{\mathbf{SC}}%

\global\long\def\indicVec#1{\onesVec_{#1}}%
\DeclareMathAlphabet{\bbold}{U}{bbold}{m}{n}%
\global\long\def\allone{\bbold{1}}%
\global\long\def\allzero{\bbold{0}}%

{\makeatletter
	\gdef\xxxmark{%
		\expandafter\ifx\csname @mpargs\endcsname\relax % in minipage?
		\expandafter\ifx\csname @captype\endcsname\relax % in figure/caption?
		\marginpar{xxx}% not in a caption or minipage, can use marginpar
		\else
		xxx % notice trailing space
		\fi
		\else
		xxx % notice trailing space-
		\fi}
	\gdef\xxx{\@ifnextchar[\xxx@lab\xxx@nolab}
	\long\gdef\xxx@lab[#1]#2{{\bf \color{blue} [\xxxmark #2 ---{\sc #1}]}}
	\long\gdef\xxx@nolab#1{{\bf \color{blue} [\xxxmark #1]}}
}

\begin{document}

\title{Two-Sparse Finite-Sum Optimization}
\date{}
\author{Shunhua Jiang\thanks{ETH Z\"urich, \texttt{shujiang@ethz.ch}}\quad
Lawrence Li\thanks{University of Toronto, \texttt{lawrenceli@cs.toronto.edu}} \quad
Aaron Sidford\thanks{Stanford University, \texttt{\string{sidford,chenyiz\string}@stanford.edu}}\quad
Chenyi Zhang$^\ddagger$}

\maketitle

\begin{abstract}
We consider $2$-sparse, convex finite sum optimization problems, $\min_{y \in \mathbb{R}^d} \sum_{i \in [n]} f_i(y)$, where $f_i$ is convex and depends only on at most $2$ coordinates of $y$. Our main result is a randomized $\widetilde{O}((d \sqrt{n} + n) \log(\frac{1}{\delta}))$ time algorithm that solves this problem to $\delta$-accuracy given suitable access to the $f_i$. As an application, we obtain a randomized $\widetilde{O}((|V| \sqrt{|E|} + |E|) \log(\frac{W}{\delta}))$ time algorithm for $\delta$-approximate convex generalized flow, where $W$ is a problem complexity parameter. This improves upon the previous fastest $\widetilde{O}(|E|^2 \log(\frac{W}{\delta}))$ time algorithm. More broadly, our algorithm implies nearly linear time algorithms for a range of problems with dense graphical structure. To obtain these results we provide a robust interior point method which we implement using dynamic data structures leveraging the graphical structure of Schur complements of Hessians as well as a sparsification procedure for two-sparse matrices that we develop.
\end{abstract}

\pagenumbering{gobble}
\newpage
\pagenumbering{arabic}
\setcounter{page}{1}

\setcounter{tocdepth}{2}
{\small\tableofcontents}

% !TEX root = main.tex

\newpage

\section{Introduction}

In this paper we consider the fundamental \emph{(convex) finite-sum optimization problem}: 

\begin{equation}\label{eq:general_finite_sums}
\min_{y \in \R^{d}} F(y) \text{ where } F(y) \defeq \sum_{i \in [n]} f_i(y)
\text{ for convex }
f_i : 
{\R}^d \rightarrow \R\,.
\end{equation}
Such finite-sum optimization problems are also called \emph{decomposable convex optimization} \cite{sk10,bpc+11,djl+22} and have been referred to as \emph{empirical risk minimization (ERM)} \cite{v91}. They are pervasive in optimization theory, statistics, data science, theoretical computer science, etc.
By picking each $f_i$ to be $1/n$ of the loss incurred by the $i$-th sample of a dataset for model $y$ this problem encodes minimizing average loss for machine learning problems and encodes minimizing empirical risk when sampling in certain statistical problems, contributing to its naming and prevalence across  artificial intelligence, machine learning, and statistics \cite{htf09,sb14}. This problem is also connected to the more discrete problem of submodular function minimization, where each $f_i$ is the Lov\'asz extension of a submodular function and the sum is minimized over the unit cube~\cite{ehv19,Axiotis2021DecomposableSF}.

In this paper we consider the special case of \eqref{eq:general_finite_sums} that we call \emph{$r$-sparse finite-sum optimization}, where we assume that each $f_i$ is \emph{$r$-sparse} in that the value of $f_i(y)$ depends on only $r$ coordinates of $y$. For such problems, we assume that for each $i \in [n]$ there is an explicitly known set $S_i \subseteq [d]$ with $|S_i| \leq r$ where $f_i$ depends only on the coordinates in $S_i$. More generally, we also consider what we call \emph{rank-$r$ finite-sum optimization} which is the special case of \eqref{eq:general_finite_sums} with %
\begin{align}\label{eq:rank-k-problem-setup}
f_i(y) = g_i(\mr_i y) \text{ for all } i \in [n], \
y \in \R^{d}
\text{ where } \mr_i \in \R^{r_i \times d}\,,
g_i \colon \R^{r_i} \rightarrow \R \text{ is convex, and }
r_i \leq r\,.
\end{align}
Note that $r$-sparse finite-sum optimization is a special case of rank-$r$ finite sum optimization, where each $\mr_i = \mI_{S_i,:}$, with $\mI_{S_i,:}$ denoting the matrix that is the identity on the rows of $S_i$ and $0$ elsewhere. 

\emph{$2$-sparse finite-sum optimization} is perhaps one of the simplest, non-trivial problems of this type and yet it is surprisingly expressive and arises in a wide range of settings. One canonical example is the \emph{convex generalized flow} problem. In this problem, the goal is to find a flow $f$ on a graph $G = (V,E)$ that minimizes a convex objective $\sum_{e \in E} g_e(f_e)$, where the outgoing flow on each edge $e$ is given by a convex function $\psi^{\mathrm{out}}_e(f_e)$ and the incoming flow by a concave function $\psi^{\mathrm{in}}_e(f_e)$, and the excess at each vertex is required to be at least $d_i$:
\begin{equation}\label{eq:convex_generalized_flow_intro}
\min_{\ell \leq f \leq u} \sum_{e \in E} g_e(f_e) ~\text{s.t.} ~ \sum_{e = (j,i) \in E} \psi^{\mathrm{in}}_e(f_e) - \sum_{e = (i,j) \in E} \psi^{\mathrm{out}}_e(f_e) \geq d_i, ~~\forall i \in V.
\end{equation}
The dual formulation of this convex generalized flow problem can be expressed as a $2$-sparse finite-sum optimization problem. This connection further shows that $2$-sparse finite-sum optimization is closely connected to fundamental \emph{market equilibrium} problems in different settings, including the linear Fisher market problem, which asks for efficient allocation of divisible goods among buyers who have fixed budgets and linear utility functions \cite{truemper1978optimal,shigeno2006maximum,vegh2014concave} as well as Arrow-Debreu bargaining \cite{vegh2014concave}. In addition, $2$-sparse finite-sum optimization also arises in the widely used graphical models in machine learning \cite{koller2009probabilistic}. In particular, \emph{Maximum A Posteriori (MAP) inference} in pairwise Markov random fields (MRFs) can be formulated as a $2$-sparse finite-sum optimization problem. (See \Cref{sec:applications} for further details about these problems.)

The central goal of this paper is to develop new provably efficient algorithms for solving $2$-sparse finite-sum optimization to high-accuracy, meaning that the running time depends only polylogarithmically on the accuracy parameter $\delta$ and the condition number of the functions $f_i$. Currently, there is no known algorithm for $2$-sparse finite-sum optimization that outperforms the general algorithms for the rank-$O(1)$ case. Even for $O(1)$-sparse or rank-$O(1)$ finite-sum optimization, despite their prevalence and their well studied nature, there are relatively few algorithms that apply in such settings. One state-of-the-art runtime for rank-$O(1)$ finite-sum optimization is achieved by the \emph{randomized} algorithm of \cite{lsz19}, which runs in $N^{\omega+o(1)} \cdot \log(\frac{1}{\delta})$ time, where $N \defeq \sum_{i\in[n]} r_i$, and $\omega=9/4$ is the exponent of square matrix multiplication~\cite{openai26mm}. Very recently, \cite{liu2025adaptive} proposed a new randomized algorithm that improves upon \cite{lsz19} in the regime $N \gg d$, running in $\widetilde{O}(Nd+\poly(d)) \cdot \log(\frac{1}{\delta})$ time. Cutting-plane methods also yield high-accuracy algorithms for convex finite-sum optimization~\cite{lsw15,jlsw20,djl+22}.

Other results for convex finite-sum optimization either apply to problems with additional structure, obtain lower accuracy solutions, or depend polynomially on the condition number. In particular, there is a line of work on approximate algorithms based on stochastic gradient descent (SGD)-type methods, focusing on query or iteration complexity. For $L$-smooth, $\mu$-strongly convex objectives, SGD~\cite{zhang2004solving} requires $O(\kappa/\epsilon)$ iterations, where $\kappa=L/\mu$ is the condition number. Variance-reduction methods, including SAG, SDCA, SVRG, and SAGA~\cite{leroux2012sag,shalev2013sdca,johnson2013svrg,defazio2014saga}, improve this rate to $O((n+\kappa)\log(1/\epsilon))$. This rate is further improved by accelerated variants such as Katyusha~\cite{allen2017katyusha}. More recently, primal-dual extragradient methods have also been applied to finite-sum optimization, achieving improved rates in structured settings~\cite{Jin2022SharperRF}. These approaches depend polynomially in the condition number.

\paragraph{Our Results.} Throughout the paper, we assume direct barrier access to the functions $f_i$. Specifically, we assume that there exist self-concordant barriers for bounded epigraphs of $f_i$, and the gradients and Hessians of the barriers can be computed in $O(r)$ time. The precise access assumption is provided in Definition~\ref{def:direct_barrier_access}. Similar assumptions on access to self-concordant barriers and their derivatives appear in prior work on empirical risk minimization~\cite{lsz19,liu2025adaptive}. We say that an algorithm solves a finite-sum optimization problem to $\delta$ accuracy if the output $y \in \R^d$ satisfies $\sum_{i \in [n]} f_i(y) \leq \min_{y'\in \R^d} \sum_{i \in [n]} f_i(y') + \delta$. Our main result is a faster algorithm for 2-sparse finite-sum optimization, which achieves nearly-linear time in the large-scale regime where $n \geq d^2$.
\begin{theorem}[Main Result, 2-Sparse Finite-Sum Optimization]\label{thm:two_sparse_finite_sum}
Assume we have $(\nu_i,R,\Gamma)$-direct bounded-epigraph barrier access to each $g_i$ in \eqref{eq:rank-k-problem-setup} around $\mr_iy^\star$ (Definition~\ref{def:direct_barrier_access}) with $\nu_i=O(1)$. There exists a randomized algorithm that solves the $2$-sparse finite-sum optimization problem $\min_{y \in \R^d} \sum_{i \in [n]} f_i(y)$ to $\delta$ accuracy and runs in time \footnote{We use $\widetilde O$ to hide polylogarithmic factors in $n$, $d$, and $N$.
}
\[
\widetilde O\!\left(\left(d \sqrt{n} + n\right)\cdot \polylog\left(\frac{\Gamma R}{\delta}\right)\right).
\]
\end{theorem}
This result provides the first non-trivial algorithm for $2$-sparse finite-sum optimization that is faster than the general algorithms for rank-$O(1)$ finite-sum optimization. The algorithm is obtained by applying a general interior-point method (IPM) framework that we develop for rank-$O(1)$ finite-sum optimization, and implementing it in the $2$-sparse setting using Schur complement techniques and efficient data structures tailored to two-sparse matrices. These data structures build on the approach of \cite{jkls25} for generalized flows, which itself builds on a long line of work on IPM algorithms with specialized data structures for other flow problems \cite{ds08,m16,ls20,blss20,bln+20,bll+21,glp22,bgs22}. As a byproduct, our general IPM framework for rank-$O(1)$ finite-sum optimization leads to a \emph{deterministic} algorithm achieving the same runtime as the randomized algorithm of \cite{lsz19}. We remark that the IPM of \cite{liu2025adaptive} may also produce a similar deterministic algorithm with minor modifications.

\begin{theorem}[Rank-$O(1)$ Finite-Sum Optimization]\label{thm:general_ERM}
Assume we have $(\nu_i,R,\Gamma)$-direct bounded-epigraph barrier access to each $g_i$ in \eqref{eq:rank-k-problem-setup} around $\mr_iy^\star$ (Definition~\ref{def:direct_barrier_access}) with $r_i,\nu_i=O(1)$. There exists a deterministic algorithm that solves the rank-$r$ finite-sum optimization problem \eqref{eq:rank-k-problem-setup} to $\delta$ accuracy in time
\[
\widetilde O\!\left(\big(N^{\omega+o(1)} + N^{2.5-\alpha/2+o(1)} + N^{2+1/6+o(1)}\big)\cdot\log\left(\frac{\Gamma R}{\delta}\right)\right). 
\]
where $N \defeq \sum_{i \in [n]} r_i$, $\omega$ is the exponent of matrix multiplication, and $\alpha$ is the dual exponent of matrix multiplication, if we have $d\leq N$.
\end{theorem}

Applying \Cref{thm:two_sparse_finite_sum} to the convex generalized flow problem, we obtain the following approximate algorithm, which improves the $O(|E|^2)$ dependence in the running time of the previous fastest algorithm of \cite{vegh2014concave} to $O(|V|\sqrt{|E|} + |E|)$. Here we assume that the edge functions are differentiable, Lipschitz, and evaluable in $O(1)$ time, and that we have direct bounded-epigraph barrier access for the modified dual problem, as specified in \Cref{thm:convex_generalized_flow}.
\begin{theorem}[Convex Generalized Flow, Informal Version of \Cref{thm:convex_generalized_flow}]\label{thm:convex_generalized_flow_informal}
Given a convex generalized flow problem of \eqref{eq:convex_generalized_flow_intro} and an accuracy parameter $0 < \delta < 1$, there exists a randomized algorithm that in $\wt{O}((|V| \sqrt{|E|} + |E|)\cdot \log(\frac{W}{\delta}))$ time computes $f \in \R^E$ such that $f_e \in [\ell_e, u_e]$ for all $e \in E$,
\begin{equation*}
\sum_{e \in E} g_e(f_e) \leq F^* + \delta,~~~~ \text{ and } \sum_{e = (j,i) \in E} \psi^{\mathrm{in}}_e(f_e) - \sum_{e = (i,j) \in E} \psi^{\mathrm{out}}_e(f_e) \geq d_i - \delta, ~~\forall i \in V,
\end{equation*}
where $F^*$ denotes the optimal objective value of \eqref{eq:convex_generalized_flow_intro}, and 
$W$ is a complexity parameter of the problem.
\end{theorem}

\paragraph{Approach and Technical Tools.} To obtain our results we provide a number of technical tools of potential independent interest. Our first technical contribution is a general robust IPM framework for rank-$r$ finite-sum optimization. This robust IPM handles feasibility in a general way such that it also allows random sampling for more efficient implementations.
Second, we provide an efficient implementation of this robust IPM specialized to $2$-sparse finite-sum optimization. Our implementation exploits the problem's inherent block matrix structure and robustness of the Schur complement, and crucially relies on a new asymmetric sampling procedure to efficiently maintain feasibility. Finally, we design a dynamic sparsifier for $2$-sparse matrices to maintain spectral approximations of the Schur complements. We believe that the techniques we develop could have broader applications beyond the problems considered in this paper.

% !TEX root = main.tex

\section{Overview of Approach}\label{sec:overview}

To obtain our results we build upon a variety of recent advances in solving linear programs \cite{cls19,lsz19,b20,blss20} and graph structured optimization problems \cite{bln+20,bll+21,jkls25}, in particular the recent work of \cite{jkls25} on solving the generalized lossy flow problem. 

In this paper, we assume each $g_i$ in \eqref{eq:rank-k-problem-setup} admits a $(\nu_i,R,\Gamma)$-\textit{direct bounded-epigraph barrier access} around $\mr_iy^\star$ with $y^\star=\arg\min F(y)$ defined as follows.
\begin{definition}[Direct Barrier Access]\leavevmode\phantomsection\label{def:direct_barrier_access}%
We say a convex set $K \subset \R^k$ admits $(\nu,R,\Gamma)$-direct barrier access if its radius $\mathrm{rad}(K)\leq R$, and we are given a $\nu$-self-concordant barrier $\phi: \mathrm{int}(K) \to \R$ such that the gradient $\nabla\phi(y)$ and the Hessian $\nabla^2\phi_i(y)$ can be computed in $O(1)$ time for any $y\in \mathrm{int}(K)$, and $\allzero_k \in \mathrm{int}(K)$ such that $\|\nabla\phi(\allzero_k)\|\leq \Gamma$ and $\nabla^2\phi(\allzero_k)\preceq\Gamma\mI_k$, where $\Gamma\geq1$.

We say a convex function $g\colon \R^{r}\to \R$ admits a $(\nu,R,\Gamma)$-direct bounded-epigraph barrier access around $x^\star \in \R^r$ if there exist parameters $U_1 > 0$ and $ U_2 \in \R$ such that the bounded epigraph 
\[
K = \left\{(x,z) \in \R^r \times \R \,\mid\, g(x) \leq z, \|x\| \leq U_1, z \leq U_2\right\} 
\]
admits $(\nu,R,\Gamma)$-direct barrier access, and $(x^\star, g(x^\star)) \in K$.
\end{definition}
Using the bounded epigraphs $K_1,\ldots, K_n$, we can rewrite \eqref{eq:rank-k-problem-setup} as follows (this is equivalent since, for each fixed feasible $y$, minimizing over $z_i$ subject to $(\mr_i y,z_i)\in K_i$ gives $z_i=g_i(\mr_i y)$, and the optimizer $y^\star$ remains feasible by the definition of bounded-epigraph barrier access),
\begin{equation}\label{eq:general_ERM_formulation}
\begin{aligned}
&~ \min_{y \in \R^d, z \in \R^n} \sum_{i\in [n]} z_i \\
&~ (\mr_i y, z_i) \in K_i,~~ \forall i \in [n].
\end{aligned}
\end{equation}

We obtain our results by carefully designing and implementing IPMs for solving \eqref{eq:general_ERM_formulation}. We first develop a general robust IPM for \eqref{eq:general_ERM_formulation}, which directly yields the deterministic algorithm for rank-$r$ finite-sum optimization stated in \Cref{thm:general_ERM}.
Next, we show how to efficiently instantiate this robust IPM for the $2$-sparse case to prove \Cref{thm:two_sparse_finite_sum}. Our implementation crucially relies on the block matrix structure of the problem, and effectively reduces the task to managing the smaller Schur complement of the Hessian. 
Finally, we introduce a dynamic sparsifier for $2$-sparse matrices to maintain spectral approximations of the Schur complement. We discuss the key ideas in each of these steps in sequence.

\subsection{Robust IPM}
\label{sec:overview:ipm}

We develop a general robust IPM for solving convex optimization problems of the form
\begin{equation}\label{eq:general_ERM_formulation2}
\min_{y \in \R^{d+n}} c^\top y \text{ such that }
 \ma_i y + b_i \in K_i \subseteq \R^{k_i},\ \forall i\in[n]\,.
\end{equation}
It is straightforward to see that \eqref{eq:general_ERM_formulation} is a special case of \eqref{eq:general_ERM_formulation2} with $c=(\allzero_d^\top,\allone_n^\top)^\top$, and
\begin{equation*}
k_i=r_i+1,\qquad
\ma_i=\begin{bmatrix}
\mr_i & \mzero_{r_i,n}\\ \mzero_{1,d} & \vec{1}_i^\top\end{bmatrix},\qquad
b_i=\allzero_{r_i+1},
\end{equation*}
for each $i\in[n]$. This formulation is equivalent to the optimization problem studied in~\cite{lsz19}, see the end of Section~\ref{sec:overview:ipm} for a detailed discussion. Our approach extends the IPM framework for finite-sum optimization developed in~\cite{lsz19} to a more robust and general formulation, which accommodates stochastic updates obtained via a sampling method that is a variant of~\cite{bln+20}. Moreover, in contrast to~\cite{lsz19}, our IPM is deterministic except for the stochastic update step. In the special case where the stochastic update is replaced by its expectation, the resulting algorithm is fully deterministic and solves the rank-$O(1)$ finite-sum optimization problem with the same asymptotic time complexity as~\cite{lsz19}, when combined with a deterministic data structure that is a variant of those in~\cite{b20,lee2021tutorial}. 

Recently, \cite{liu2025adaptive} develops an algorithm that solves \eqref{eq:general_ERM_formulation2} to high accuracy in time $\widetilde O(Nd+d^6\sqrt N) \log(\frac{1}{\delta}) \leq \widetilde O(Nd+d^{11}) \log(\frac{1}{\delta})$. Their IPM shares a similar high-level structure with ours, but is developed independently with a different focus.

\paragraph{Path Following.} For each $i \in [n]$, let $\phi_i: \mathrm{int}(K_i) \to \R$ be the self-concordant barrier on $\mathrm{int}(K_i)$ as defined in Definition~\ref{def:direct_barrier_access}, \eqref{eq:general_ERM_formulation2} is equivalent to solving the following regularized problem as $t \to 0$:
\begin{equation*}
\begin{aligned}
\min_{y\in\R^{n+d}}\; c^\top y + t\sum_{i\in[n]} \phi_i(\ma_i y + b_i)
\quad \text{s.t. } \ma_i y + b_i \in K_i,\ \forall i\in[n].
\end{aligned}
\end{equation*}
Introducing variables $x, s \in \R^k$ with $k=\sum_{i\in[n]}k_i = N + n$, the optimality condition of \eqref{eq:general_ERM_formulation2} is 
\begin{equation*}
\begin{aligned}
s/t + \nabla \phi(x) = &~ 0 \\
\ma y + b = &~ x \\
\ma^{\top} s = &~ c
\end{aligned}
\end{equation*}
The set of solutions $(x,s,t)$ to the above problem, as $t$ varies over $(0,\infty)$, forms a continuous curve known as the \emph{central path}. Our method follows a standard reduction from solving \eqref{eq:general_ERM_formulation2} to following this central path, consisting of the following steps: (i) construct a modified convex program for which an initial point $y^{\init}$ is exactly centered; (ii) follow the central path of this modified program toward the interior of the feasible region by increasing $t$; (iii) show that this procedure reaches a point that is centered for the original problem \eqref{eq:general_ERM_formulation2}; (iv) follow the central path of \eqref{eq:general_ERM_formulation2} while decreasing $t$; and (v) show that the resulting point is near-optimal for \eqref{eq:general_ERM_formulation2} when $t$ is sufficiently small. See Appendix~\ref{append:initialization-and-termination} for details on implementing steps (i), (iii), and (v).  

\paragraph{Centrality Measure.}
To measure whether the current iteration $(x,s,t)$ is close to the central path, we use the following softmax potential
\begin{align*}
\Psi^{t}(x,s)=\sum_{i \in [n]}\exp\left(\lambda\|\mu_i\|_{\nabla^2\phi_i(x_i),*}\right)
\end{align*}
for some parameter $\lambda$, where we define $\mu_i \defeq s_i/t + \nabla \phi(x_i),\forall i\in[n]$. This potential, introduced in~\cite{lsz19} and also used in~\cite{liu2025adaptive}, is a variant of the potentials in~\cite{cls19,b20,bln+20,blss20}.

\paragraph{Improvement Step (Robust Step).}
Our IPM follows the central path by taking improvement steps (referred to as \textit{robust steps}) $x^{\new} = x + \delta_x$, $s^{\new} = s + \delta_s$ where the directions $\delta_x$ and $\delta_s$ are computed via a (robust) Newton-type update (see Algorithm~\ref{alg:robust-step} in Section~\ref{sec:robust_step} for the complete pseudocode). At each iteration, given a point that is approximately optimal for the current parameter $t$, we decrease $t$ and compute these directions so that the updated iterate remains close to the central path for the new parameter. Formally, $\delta_x$ is defined by the following equation
\begin{align}\label{eq:delta_x_def_intro}
\delta_x=\ma \ov\mh^{-1}\ma^\top\mv^{1/2} h,
\end{align}
where $\mv=\nabla^2\phi(\ov x)$ for some $\ov x\in\R^k$ satisfying $\|\ov x_i-x_i\|_{\nabla^2\phi_i(\ov x_i)}\leq \alpha$ for some small $\alpha$ and any $i\in[n]$, $\ov \mh$ is a spectral approximation of $\ma^\top \mv\ma$, and $h\in\R^k$ is a rounded approximate steepest descent direction.

$\delta_s$ is drawn from a distribution that yields a \textit{valid stochastic update} (Definition~\ref{def:valid_stochastic_update}), and its expectation satisfies
\begin{align}\label{eq:delta_s_def_intro}
    \E[\delta_s]=t(\mI-\mv \ma \overline \mh^{-1}\ma ^\top)h-\mv\ma \overline \mh^{-1}(\ma ^\top s-c).
\end{align}
The notion of a valid stochastic update generalizes the sampling scheme of~\cite{bln+20}. 
This stochastic update allows us to incorporate a tailored sampling step when computing $\delta_s$ for two-sparse finite-sum optimization, and by reducing the dimension via sampling, we can efficiently maintain approximate feasibility that $\ma^{\top} s \approx c$.

\paragraph{Comparison with \cite{lsz19} on the Problem Setup.} In \cite{lsz19}, the authors study the following optimization problem that generalizes empirical risk minimization. For each $i \in [n]$, let $K_i \subseteq \R^{k_i}$ be a closed nonempty convex set. Let $\ov{\ma}_i \in \R^{k_i \times \ov{d}}$ for $i \in [n]$, and let $\ov{b} \in \R^{\ov{d}}$, $\ov{c} \in \R^n$. The problem considered in \cite{lsz19} is
\begin{equation}\label{eq:lsz_formulation}
\min_{\substack{\sum_{i\in[n]} \ov{\ma}_i^{\top} x_i = \ov{b} \\ x_i \in K_i, \forall i \in [n]}} \ov{c}^{\top} x 
\end{equation}
The problem \eqref{eq:general_ERM_formulation2} studied in this paper is equivalent to the problem \eqref{eq:lsz_formulation}. To see this, first denote $\ma \defeq [\ma_1^{\top}, \cdots, \ma_n^{\top}]^{\top} \in \R^{N \times d}$ as the concatenation of the matrices $\ma_i$ from \eqref{eq:general_ERM_formulation2}, and similarly denote $\ov{\ma} \defeq [\ov{\ma}_1^{\top}, \cdots, \ov{\ma}_n^{\top}]^{\top} \in \R^{N\times \ov{d}}$ as the concatenation of the matrices $\ov{\ma}_i$ from \eqref{eq:lsz_formulation}. 
Given any instance of \eqref{eq:general_ERM_formulation2}, we can convert it into an instance of \eqref{eq:lsz_formulation} by letting $\ov{d} = n $, choosing $\ov{\ma}$ so that $\mathrm{im}[\ov{\ma}]$ is the orthogonal complement of $\mathrm{im}[\ma]$, letting $\ov{b} = \ov{\ma} b$, and choosing $\ov{c}$ such that $c = \ma^{\top} \ov{c}$. It is then straightforward to verify that the constraints and objective function of \eqref{eq:lsz_formulation} with these choices are exactly the same as the original instance of \eqref{eq:general_ERM_formulation2}. The reverse direction of the equivalence follows from a similar change of variables.

In this paper we consider the formulation of \eqref{eq:general_ERM_formulation2}, because it better captures the structure of rank-$k$ finite sum optimization.

\subsection{Schur Complements for Two-Sparse Finite-Sum Optimization}
\label{sec:overview:schur-complement}
Next we show how to instantiate the robust IPM for two-sparse finite-sum optimization, and how to implement it efficiently using Schur complement techniques and specialized data structures.

\paragraph{Implementing Robust IPM with Schur Complement.}
It is convenient to view the two-sparse finite-sum optimization problem from a graph perspective. Let $G = (V,E)$ be a graph with $|V| = d$ vertices and $|E| = n$ edges.\footnote{For notational consistency with other sections, we use the unconventional notation $|V| = d$ and $|E| = n$.}
We index the convex functions in \eqref{eq:rank-k-problem-setup} by edges in $E$, denoting them as $f_e$ and $g_e$ for $e \in E$, where the two endpoints $u_e, v_e \in V$ of $e$ correspond to the coordinates that $f_e$ depends on. Two-sparse finite-sum optimization is a special case of \eqref{eq:general_ERM_formulation2} with $k_i = r_i + 1 = 3$. To see this, let $K_e$ denote the epigraph of $g_e$, let $c \in \R^{V\cup E}$ such that $c_v = 0$ for all $v \in V$ and $c_e = 1$ for all $e \in E$, and let $\ma_e \in \R^{3 \times (V \cup E)}$ have three rows $\indicVec{u_e}$, $\indicVec{v_e}$, and $\indicVec{e}$. Then the two-sparse finite-sum optimization problem can be written as 
\begin{equation}\label{eq:two_sparse_epigraph_formulation}
\min_{y \in \R^{V\cup E}} c^\top y \text{ such that }
 \ma_e y \in K_e \subseteq \R^{3},\ \forall e\in E\,.
\end{equation}
We instantiate the robust IPM described in \Cref{sec:overview:ipm} for this problem. We begin by describing how to efficiently compute the update $\delta_x=\ma \ov\mh^{-1}\ma^\top\mv^{1/2} h$ in each iteration. The update $\delta_s$ can be computed in a similar way, except that we add an additional sampling step to maintain approximate feasibility, and we defer the description of this sampling step to the end of this section.

To efficiently compute $\delta_x$, we rely on the following key observation: The Schur complement of the matrix $\mh = \ma^{\top} \mv \ma$ on to the set $V$, 
\[
\sc(\mh,V) \defeq \mh_{V,V} - \mh_{V,E} (\mh_{E,E})^{-1} \mh_{E,V} \in \R^{V \times V},
\]
can be decomposed into the product of two-sparse matrices: 
\[
\sc(\mh,V) = \mb^{\top} \mb,
\]
where $\mb \in \R^{2E \times V}$ has at most two non-zero entries per row. This decomposition follows from the structure that $\mh = \sum_{e \in E} \mh_e$, where each $\mh_e \defeq \ma_e^{\top} \nabla^2 \phi_e(\ov{x}_e) \ma_e$ only has non-zero entries on a $3 \times 3$ submatrix by definition. Taking the Schur complement of $\mh$ onto $V$ is equivalent to taking the Schur complement of each $\mh_e$ onto the two coordinates corresponding to $u_e$ and $v_e$, and the resulting $2 \times 2$ non-zero submatrix has a straightforward two-sparse factorization (see Lemma~\ref{lem:block_structure_two_sparse} for the formal proof).

To exploit the two-sparse factorization of the Schur complement, we write $\mh^{-1}$ as
\begin{align*}
\mh^{-1} = &~ \begin{bmatrix}
\mI & -(\mh_{E,E})^{-1} \mh_{E,V} \\
0 & \mI
\end{bmatrix}
\begin{bmatrix}
(\mh_{E,E})^{-1} & 0 \\
0 & \sc(\mh,V)^{-1}
\end{bmatrix}
\begin{bmatrix}
\mI & 0 \\
-\mh_{V,E} (\mh_{E,E})^{-1} & \mI
\end{bmatrix},
\end{align*}
and compute $\delta_x$ by
\begin{equation}\label{eq:delta_x_schur_complement}
\delta_{x} = \ma_{:,E} (\mh_{E,E})^{-1} (\ma^{\top} h)_E + \Big(\ma_{:,V} - \ma_{:,E} (\mh_{E,E})^{-1} \mh_{E,V}\Big) \sc(\mh,V)^{-1} g_p,
\end{equation}
where $g_p = (\ma^{\top} h)_V - \mh_{V,E} (\mh_{E,E})^{-1} (\ma^{\top} h)_E$. 
It suffices to solve the linear system $\sc(\mh,V)^{-1} g_p$ approximately, because a spectral approximation to the Schur complement leads to a spectral approximation of the original matrix $\mh$, and the resulting $\delta_x=\ma \ov\mh^{-1}\ma^\top\mv^{1/2} h$, where $\ov{\mh}$ is a spectral approximation of $\mh$.

\paragraph{Data Structures for Two-Sparse Matrices.} 
Two-sparse matrices admit much faster data structures than general matrices. For example, heavy hitter data structures with nearly linear query time are known for two-sparse matrices \cite{jkls25}.
We combine existing data structures with new ones that we develop for two-sparse matrices to efficiently compute $\delta_x$ as in \eqref{eq:delta_x_schur_complement}. We divide the computation of $\delta_x$ into two steps: (1) Approximately solve the linear system $u = \sc(\mh,V)^{-1} g_p$. (2) Approximately update the vector $\ov{x}$ from the matrix-vector product $\Big(\ma_{:,V} - \ma_{:,E} (\mh_{E,E})^{-1} \mh_{E,V}\Big) \cdot u$. (The other term, $\ma_{:,E} (\mh_{E,E})^{-1} (\ma^{\top} h)_E$, can be computed more directly.)

For the first step, we develop a simpler and more direct method to dynamically maintain a spectral sparsifier of a two-sparse matrix undergoing row deletions and insertions, which we describe in detail in \Cref{sec:overview:sparsification}. This dynamic spectral sparsifier has $\wt{O}(d)$ rows and satisfies $\mb^{\top} \mw \mb \approx \mb^{\top} \mb = \sc(\mh, V)$. Then using the nearly linear time M-matrix solver from \cite{ds08,st04}, we can solve the linear system $u = \sc(\mh,V)^{-1} g_p$ approximately in $\wt{O}(d)$ time.

For the second step, we combine the heavy hitter data structure for two-sparse matrices from \cite{jkls25} with a new vector maintenance data structure we designed, which extends the data structure of \cite{blss20} to support full row updates (see \Cref{sec:vector_maintenance}). Together these data structures allow us to compute sparse updates to the approximate vector $\ov{x}$ in $\wt{O}(d + \sqrt{n})$ time.

Since the IPM has $\wt{O}(\sqrt{n} \log(\frac{1}{\delta}))$ iterations, the total runtime is $\wt{O}((d \sqrt{n} + n)\log(\frac{1}{\delta}))$.

\paragraph{Asymmetric Sampling Procedure for $\delta_s$.} It remains to describe how to compute $\delta_s$. Our algorithm maintains exact feasibility for the edge constraints, i.e., $(\ma^{\top} s - c)_E = \allzero_E$, while maintaining approximate feasibility for the vertex constraints such that $\|(\ma^{\top} s - c)_V\|_2$ is bounded. 

Sampling-based techniques have previously been used to handle infeasibility in IPMs \cite{bln+20}. Our sampling procedure exploits the block matrix structure: we sample the Schur-complement term of the slack update while preserving the edge constraints exactly. This procedure may be of independent interest, as it shows how to apply randomized sampling to only part of an update while maintaining the remaining part exactly, thereby avoiding any $O(n)$ costs.

More precisely, using the Schur complement in the same way as for $\delta_x$, we can write $\delta_s$ as
\begin{equation*}
\E[\delta_{s}] = t \cdot \left(h - \ov{\mv} \ma_{:,E} (\ov{\mh}_{E,E})^{-1} (\ma^{\top} h)_E - \ov{\mv}^{1/2} \delta'_r\right),
\end{equation*}
where $\delta'_{r} = \ov{\mv}^{1/2} \left(\ma_{:,V} - \ma_{:,E} (\ov{\mh}_{E,E})^{-1} \ov{\mh}_{E,V}\right) \sc(\mh,V)^{-1} (g_p + t^{-1} g_c)$, $g_c = (\ma^{\top} s - c)_V$, and $g_p$ is defined the same as before. We apply sampling only to the term $\ov{\mv}^{1/2} \delta'_r$. Specifically, we define a sampling matrix $\mr$ according to the $\ell_2$ weights of $\delta'_r$ and the leverage scores of $\mb$, and compute $\delta_s$ as
\[
\delta_s = t \cdot \left(h - \ov{\mv} \ma_{:,E} (\ov{\mh}_{E,E})^{-1} (\ma^{\top} h)_E - \ov{\mv}^{1/2} \mr \delta'_r\right).
\]
For the analysis, we couple this sampling scheme to an auxiliary sampling scheme that generates a valid stochastic update as required by the IPM. The two sampling schemes agree with high probability in each phase, which allows us to apply the convergence analysis to the implemented algorithm. Furthermore, the sampling matrix $\mr$ has sparsity $O(d + \sqrt{n})$, allowing the algorithm to efficiently maintain $(\ma^{\top} s - c)_V$.

\subsection{Dynamic Sparsification for Two-Sparse Matrices}
\label{sec:overview:sparsification}

Finally in this section we present the spectral sparsifiers for two-sparse matrices that are used in our algorithm for two-sparse finite-sum optimization. 
For our target time complexity, we require a way of maintaining spectral sparsifiers in amortized $\wt{O}(1)$ update time, and $\wt{O}(n)$ query time. We note that the existence of such spectral sparsifiers follows from the work of \cite{bll+21,jkls25}. It was shown in \cite{bll+21}\footnote{We note here that the reduction in \cite{bll+21} is written to only support dynamic changes of the form of row rescalings of the matrix $\ma$, while we require arbitrary row insertions and deletions. However, we believe that their reduction can be made to also support arbitrary row insertions and deletions.} that the problem of maintaining leverage scores reduces to the problem of heavy hitters, which was solved by \cite{jkls25}. 

We present a different way of constructing spectral sparsifiers, which may be of independent interest. Our approach highlights some of the spectral properties of the dynamic lossy expander decomposition constructed in \cite{jkls25}. 

For the sake of exposition in this section, consider the following approach to dynamically sparsifying Laplacians. We can use $\cite{sw21}$ and standard bucketing techniques to maintain a decomposition with $O(\polylog{n})$ recourse of the graph into a collection of unweighted $\Omega(\frac{1}{\polylog{n}})$ expanders, each undergoing only edge deletions. Since we have that $\md^{-1/2}\mL_{\gbar}\md^{-1/2} \approx_{\polylog{n}}\mI - \frac{1}{\allone_{n}^\top d}d^{1/2}(d^{1/2})^\top$ for $\Omega(\frac{1}{\polylog{n}})$ expanders, for each of the components in this decomposition, we can approximate the Laplacian by:
\begin{align*}
    \mL_{\gbar} \approx_{\polylog{n}} \md - \frac{1}{\allone_{n}^\top d}dd^\top.
\end{align*}
This allows us to compute the leverage scores in constant time per edge, since this is a diagonal matrix minus a rank one term. If we use a more powerful expander decomposition, such as the one in \cite{bcklppss23} that maintains an approximately $d$-regular expander decomposition, the problem becomes even easier, since we can approximate all leverage scores in each component by $1/d$, and only have to update our leverage scores every time $d$ changes by a constant factor, which can occur at most $O(\log{n})$ times. This attains the time complexity desired of $\wt{O}(1)$ for updates, and $\wt{O}(n)$ for queries. 

\cite{jkls25} maintains a similar decomposition of two-sparse matrices into balanced lossy expanders that has low recourse, rewritten in Lemma~\ref{lem:jkls_decomposition}. For each of these balanced lossy expanders, they show that the normalized Laplacian can be approximated by a rank one term:
\begin{align*}
    \md^{-1/2}\mL_G\md^{-1/2} \approx_{\polylog{n}}\mI - (1 - \lambda)vv^\top.
\end{align*}
up to some small inverse polynomial additive error, where $v$ is a unit vector that is low Rayleigh quotient with respect to $\md^{-1/2}\mL_G\md^{-1/2}$, in that $v^\top (\md^{-1/2}\mL_G\md^{-1/2})v \leq 2 \lambda_1(\md^{-1/2}\mL_G\md^{-1/2})$, and $\lambda = v^\top (\md^{-1/2}\mL_G\md^{-1/2})v$. We note that this is almost an exact analogue of an expander in the traditional sense, with the approximation $v$ replacing the usual exact rank one term of $\frac{d}{\allone_{n}^\top d}$. 

However, both the expander pruning algorithm of \cite{sw21} for expanders, as well as the decomposition theorem in \cite{jkls25} for lossy expanders perform vertex deletions, causing serious difficulties. For $d$-regular expanders, even if vertices are deleted, the leverage score of each edge is still $1/d$, and does not need to be further maintained. For lossy expanders, when vertices are deleted, the spectral approximation $\md^{-1/2}\mL_G\md^{-1/2} \approx_{\polylog{n}}\mI - (1 - \lambda)vv^\top$ no longer makes any sense, since the dimensions change. Since $\Omega(n)$ vertices can be deleted throughout the course of the entire IPM, we can not afford to spend $\wt{O}(m)$ time recomputing leverage scores every time this happens. \cite{jkls25} get around this by simply restricting $v$ to the new support $S$, and use the new spectral approximation $\mI - (1 - \lambda_S)v_Sv_S^\top$ instead, where $\lambda_S = v_S^\top(\md^{-1/2}\mL_G\md^{-1/2})v_S$. The requirement for this to still be a spectral approximation of the normalized lossy Laplacian is for $v_S$ to be low Rayleigh quotient for $\md_S^{-1/2}\mL_G\md_S^{-1/2}$, which they argue can only occur some $\log{\lambda_1^{-1}}$ times, where $\lambda_1$ is some lower bound on the smallest eigenvalue of these matrices, since the smallest eigenvalue of $\md_S^{-1/2}\mL_G\md_S^{-1/2}$ can only decrease. 

However, they do not maintain a $v$ that is always low Rayleigh quotient for each of their components. The time complexity of their algorithm is bounded by the norm $\|\mb(\mI - vv^\top)h\|_2$ for some query vector $h$, so instead, they maintain a JL sketch of this vector, bounding their time complexity without necessarily guaranteeing that their $v$ maintained is always low Rayleigh quotient. We demonstrate how to maintain a $v$ that is always low Rayleigh quotient by showing how to efficiently detect if $\mI - (1 - \lambda)vv^\top$ and $\md^{-1/2}\mL_G\md^{-1/2}$ are a constant spectral approximation of each other. 

A simple way of detecting if these two matrices are spectrally close is to use Lanczos iteration on $(\mI +(\lambda^{-1/2}-1)vv^\top)\md^{-1/2}\mL_G\md^{-1/2} (\mI +(\lambda^{-1/2}-1)vv^\top)$, checking after if the eigenvalues deviate from $1$. However, while multiplying by $\mI + (\lambda^{-1/2}-1)vv^\top$ is efficient and can be done in $\wt{O}(n)$ time, multiplying by $\md^{-1/2}\mL_G\md^{-1/2}$ takes $\wt{O}(m)$ time, even with fast Laplacian solvers. Ideally, we would like to compare two sparse objects, but spectrally sparsifying $\md^{-1/2}\mL_G\md^{-1/2}$ was precisely the problem we were originally trying to solve. 

We show a general method to detect if two matrices $\mm = \ma^\top \ma$ and $\mU$ are spectrally close to each other given one matrix's leverage scores with respect to the other, i.e., $a_i^\top \mU^{-1} a_i$, by sparsifying $\mm$ with respect to these leverage scores, instead of its own. Importantly these leverage scores are easy to maintain, since when $\mm$ is our generalized Laplacian, and when $\mU$ is our spectral approximation $\mI - (1 - \lambda)vv^\top$, even if vertices are deleted, the leverage scores of $\mm$ with respect to $\mU$ do not change that much, even after renormalization. 

% !TEX root = main.tex

\section{Preliminaries}

\paragraph{Vectors and Matrices.}
We use $\indicVec{i}$ to denote the $i$-th standard unit vector. We use $\allone_n$ and $\allzero_n$ to denote all-ones and all-zeros vectors in $\R^{n}$, we use $\mzero_{m,n}$ to denote the all-zeros matrix of dimension $m \times n$, and we use $\mI_n$ to denote the identity matrix of dimension $n \times n$. When the dimension of the vector or the matrix is clear from context, we omit the subscripts. For any two $n \times n$ matrices $\ma$ and $\mb$, we say that $\ma$ is an $\epsilon$-spectral approximation of $\mb$, denoted as $\ma \approx_{\epsilon} \mb$, if $\frac{1}{(1+\epsilon)} \ma \preceq \mb \preceq (1+\epsilon) \ma$. In addition to the usual case where we think of $\epsilon$ as small, we will also deal with cases where the multiplicative factor $(1 + \epsilon)$ is large. In these cases, for $k \geq 1$, we may write $\ma \sim_k \mb$ to mean $\frac{1}{k}\ma \preceq \mb \preceq k\ma$, so as to highlight the large multiplicative error, as opposed to the usual small relative error. 

For any matrix $\mm \in \R^{X \times Y}$, $X' \subseteq X$, and $Y' \subseteq Y$, we use $\mm_{X',Y'}$ to denote the submatrix of $\mm$ with rows in $X'$ and columns in $Y'$. We also define $\mm_{:,Y'} \defeq \mm_{X,Y'}$ and $\mm_{X',:} \defeq \mm_{X',Y}$. 

For any $d\times d$ symmetric matrix $\mm \succeq 0$, define $\|v\|_\mm\defeq \sqrt{v^\top \mm v},\forall v\in\R^d$ to be the norm induced by $\mm$, and define $\|v\|_{\mm,*}\defeq \sqrt{v^\top \mm^{-1}v}$ to be its dual norm. We use $\mathbb{S}_+^d$ to denote the set of $d \times d$ symmetric positive semidefinite matrices.

For any non-degenerate (i.e., full column rank) matrix $\ma \in \R^{m \times n}$, we denote the leverage scores of $\ma$ as $\sigma(\ma) \in \R^{m}$ where $\sigma_i(\ma) = (\ma (\ma^{\top} \ma)^{-1} \ma^{\top})_{i,i}$.

\paragraph{Schur Complement.}
Given any matrix $\mh \in \R^{(E\cup V) \times (E\cup V)}$, we define the Schur complement of $\mh$ onto the subset $V$ as
\begin{align*}
\sc(\mh,V) \defeq \mh_{V,V} - \mh_{V,E} (\mh_{E,E})^{-1} \mh_{E,V} \in \R^{V \times V}.
\end{align*}

The Schur complement satisfies the following basic facts. %
\begin{fact}[Basic Facts of Schur Complement]\label{fact:schur}
\begin{enumerate}
\item $(\mh^{-1})_{V,V} = \sc(\mh,V)^{-1}$.
\item For any vector $g \in \R^{E \cup V}$, $\|g_V - \mh_{V,E} (\mh_{E,E})^{-1} g_E\|_{\sc(\mh,V)^{-1}} \leq \|g\|_{\mh^{-1}}$.
\item $\lambda_{\min}(\sc(\mh,V)) \geq \lambda_{\min}(\mh)$ and $\lambda_{\max}(\sc(\mh,V)) \leq \lambda_{\max}(\mh)$.
\end{enumerate}
\end{fact}

\paragraph{Self-concordant barriers.}

We collect several standard concepts and facts about self-concordant barriers. For any bounded convex set $K \subset \R^k$, let $\mathrm{rad}(K) \defeq \frac12\max_{x \in K, y \in K} \|x  - y\|$ denote its radius. 
\begin{definition}[Self-concordance, see e.g., Definition 4 of \cite{lee2019solving}]
A convex, thrice continuously differentiable function $\phi \colon K \to \mathbb{R}$ is a
$\nu$-self-concordant barrier function for an open convex set $K \subset \mathbb{R}^n$
if the following conditions hold:
\begin{itemize}
    \item $\lim_{i\to\infty} \phi(x_i) = \infty$ for all sequences $x_i \in K$
    converging to the boundary of $K$.
    \item $\lvert D^3 \phi(x)[h,h,h] \rvert \le 2 \lvert D^2 \phi(x)[h,h] \rvert^{3/2}$
    for all $x \in K$ and $h \in \mathbb{R}^n$.
    \item $\lvert D\phi(x)[h] \rvert \le \sqrt{\nu}\,\lvert D^2 \phi(x)[h,h] \rvert^{1/2}$
    for all $x \in K$ and $h \in \mathbb{R}^n$.
\end{itemize}
\end{definition}

\begin{lemma}[Theorem 4.1.6 in \cite{nesterov1998introductory}]\label{lem:hessiansc}
If $\Phi\colon K\to\R$ is a self-concordant barrier of a convex set $K$, for any $x,y\in K$ with $r = \|y-x\|_{\nabla^2\Phi(x)} < 1$, we have 
$
(1-r)^2\nabla^2\Phi(x)
\leq \nabla^2\Phi(y)
\leq (1-r)^{-2}\nabla^2\Phi(x)$.
\end{lemma}

\begin{lemma}[Theorem 4.1.7, Lemma 4.2.4 in~\cite{nesterov1998introductory}]
Let $\phi$ be any $\nu$-self-concordant barrier. Then, for any $x_1,x_2\in\mathrm{dom}\,\phi$, we have
\[
\langle\nabla\phi(x_2),x_1-x_2\rangle \le \nu,
\]
\[
\langle\nabla\phi(x_2)-\nabla\phi(x_1),x_2-x_1\rangle \ge \frac{\|x_2-x_1\|_{\nabla^2\phi(x_1)}^2}{1+\|x_2-x_1\|_{\nabla^2\phi(x_1)}}.
\]
Let $x^*=\arg\min_x \phi(x)$. For any $x\in\mathbb R^n$ such that $\|x-x^*\|_{\nabla^2\phi(x^*)}\le 1$, we have that $x\in\mathrm{dom}\,\phi$.
\label{lem:self-concordant-gradient-bounds}
\end{lemma}

\begin{lemma}[Theorem 2.1.1 in~\cite{nn94}]\label{lem:self-concordant-Hessian-lower}
    Let $K$ be a closed convex set in $\R^n$ and let $\phi$ be a self-concordant barrier for $K$. Then for any $x$ in the interior of $K$, we have that
    \[
    \{y\mid (y-x)^\top\nabla^2\phi(x)(y-x)\leq 1\}\subseteq K.
    \]
    In particular, we have $\nabla^2\phi(x)\succeq \operatorname{rad}(K)^{-2}\mI$ for any $x$ in the interior of $K$.
\end{lemma}

\section{IPM}\label{sec:IPM}

In this section, we present a path-following algorithm (Algorithm~\ref{alg:IPM-meta}) for advancing along the central path of the convex program\footnote{For simplicity, the parameter $d$ in this section corresponds to $d+n=O(N)$ in Section~\ref{sec:overview:ipm}. Moreover, without loss of generality, we assume $b_i=\allzero_{k_i}$ for all $i\in[n]$.}.
\begin{align}\label{eq:path-following-setup}
\min_{y\in\R^d}\; c^\top y + t\sum_{i\in[n]} \phi_i(\ma_i y)
\quad \text{s.t. } \ma_i y \in K_i,\ \forall i\in[n],
\end{align}
where each $\ma_i\in\R^{k_i\times d}$ with $\sum_{i\in[n]} k_i = k$, each $K_i\subseteq\R^{k_i}$ is convex, and $\phi_i$ is a $\nu_i$-self-concordant barrier for $K_i$. Formally, it maintains an approximate solution of \eqref{eq:path-following-setup} while incrementally increasing or decreasing $t$. The update in each iteration is computed via the subroutine \textsc{RobustStep}. Building on Algorithm~\ref{alg:IPM-meta}, we obtain an algorithm that computes an approximate solution to \eqref{eq:path-following-setup}, given an initial point $y^{\init}$ such that $x^{\init}=\ma y^{\init}\in \mathrm{int}(K)$. We will later instantiate this algorithm to solve~\eqref{eq:general_ERM_formulation} and $2$-sparse finite-sum optimization.

Throughout the IPM analysis and Appendix~\ref{append:initialization-and-termination}, assume that the stacked matrix $\ma$ has full column rank. For a feasible problem with finite optimal value, $c$ is orthogonal to $\ker\ma$. Thus, retaining a maximal set $J$ of independent columns and replacing $(\ma,c)$ by $(\ma_{:,J},c_J)$ preserves the feasible images and objective values. A reduced solution lifts to the original variables by setting the omitted coordinates to zero. For the $2$-sparse formulation, this reduction only deletes unused coordinates and costs $O(n+d)$. For the general rank-$r$ formulation, column-basis preprocessing takes $N^{\omega+o(1)}$ time under the convention $d+n=O(N)$ in Section~\ref{sec:overview:ipm}, which is covered by the initialization cost.

\subsection{The Path Following Algorithm}

\begin{definition}\label{def:ERM-central-path-parameters}
For each $i\in[n]$, we define $\mu_{i}^{t}(x,s)\in\R^{k_i}$
and $\gamma_{i}^{t}(x,s)\in\R$ as follows:%
\begin{align}
\mu_{i}^{t}(x,s)\defeq s_{i}/t+\nabla\phi_{i}(x_{i})\enspace\text{ and }\enspace
\gamma_{i}^{t}(x,s)\defeq  \big\|\mu_{i}^{t}(x,s)\big\|_{\nabla^2\phi_i(x_i),*},\label{eq:def_gamma_mu_t}
\end{align}
Moreover, we define the potential function $\Psi^t\colon\mathrm{int}(K)\times\R^k\to\R$ as $\Psi^{t}(x,s)\defeq\sum_{i \in [n]}\exp(\lambda\gamma_{i}^{t}(x,s))$ for some parameter $\lambda$.
\end{definition}
Intuitively, this $\Psi^{t}(x,s)$ measures the distance of $(x,s)$ from the central path.

\begin{algorithm2e}[ht!]
\caption{\textsc{PathFollowing}}\label{alg:IPM-meta}
\textbf{Input: } $x^{\init}\in\R^k$, $s^{\init}\in\R^k$, $t^{\init}>0$, $t^{\mathrm{end}}>0$, $c\in\R^d$

$x\leftarrow x^{\init},s\leftarrow s^{\init}, t\leftarrow t^{\init}$

\While{$t\neq t^{\mathrm{end}}$}{

$\hat x\leftarrow x,\hat s\leftarrow s,\hat t\leftarrow t$

\For{$i=1,2,\ldots, \lceil \epsilon\sqrt n/(16\kappa)\rceil$}{\label{lin:phase-start}

$t^{\new}\leftarrow$median$\big(t^{\mathrm{end}},\big(1-\frac\kappa{\sqrt\nu}\big)t,\big(1+\frac{\kappa}{\sqrt\nu}\big)t\big)$

$(x,s)\leftarrow$\textsc{RobustStep}$(x,s,t,t^{\new})$

$t\leftarrow t^{\new}$

Compute $p_1\approx_{1/10}\Psi^t(x,s)$, $p_2\approx_{1/10}\|\ma^\top s-c\|_{\ma^\top\nabla^2\phi(x)\ma,*}$\label{lin:checking_satisfied}

\lIf{$p_1\geq  512n/\alpha$ or $p_2\geq\frac45\epsilon\alpha t$}{break}\label{lin:phase-end}
}

\lIf {$p_1\geq 128n/\alpha$ or $p_2\geq \frac45\epsilon\alpha t$}{
    $x\leftarrow \hat x,s\leftarrow \hat s,t\leftarrow \hat t$
}\label{lin:reset-trigger}
}
\Return $(x,s)$
\end{algorithm2e}

\begin{definition}\label{def:centered-point}
    For any $\epsilon_c>0$ and $\epsilon_f\geq 0$, denote $\lambda =\epsilon_c^{-1}$. We call $(x,s,t)\in\mathrm{int}(K)\times \R^{k}\times\R_{>0}$ $(\epsilon_c,\epsilon_f)$-centered if the following hold
    \begin{itemize}
        \item (Approximate Centrality) $\Psi^t(x,s)\leq \frac{2^{30}\cdot n}{\epsilon_c^2}$.
        \item (Primal Feasibility) There exists $y\in\R^d$ such that $\ma y=x$.
        \item (Approximate Dual Feasibility) $\|\ma ^\top s-c\|_{\ma^\top \nabla^2\phi(x)\ma,*}\leq \epsilon_f t$.%
    \end{itemize}
    We also call $(x,s,t)\in\mathrm{int}(K)\times\R^k\times\R_{>0}$ $(0,0)$-centered if $s/t+\nabla\phi(x)=0$, $\ma y=x$ for some $y\in\R^d$, and $\ma^\top s=c$.
\end{definition}

\begin{definition}\leavevmode\phantomsection\label{def:robust_step}%
We say that \textsc{RobustStep}$(x,s,t,t^{\new})$ is an $(\epsilon,\rho,\kappa)$-robust step procedure with parameters
\[
\epsilon\in(0,2^{-10}/\log \nu],\qquad
\lambda=\epsilon^{-1},\qquad
\alpha=2^{-20}\epsilon^{2},\qquad
\kappa=2^{-10}\alpha,\qquad
\rho\in[0,\kappa/\sqrt{\nu}]
\]
if the following holds: Given any inputs $x,s\in\R^k$ and $t,t^{\new}\in\R_{\geq 0}$ such that $(x,s,t)$ is $(\epsilon,\epsilon\alpha)$-centered and $\big|1-\frac{t^{\new}}t\big|\leq \frac\kappa{\sqrt{\nu}}$, the procedure outputs $(x^{\new},s^{\new})$ such that
\begin{enumerate}
    \item $\ma y^{\new}=x^{\new}$ for some $y^{\new}\in\R^d$,
    \item $\E[\Psi^{t^{\new}}(x^{\new},s^{\new})]\leq \Big(1-\frac{\alpha\lambda}{20\sqrt{n}}\Big)\Psi^t(x,s)+\frac{\lambda\sqrt{n}}{2}\exp(192\lambda\sqrt{\alpha})$, and
    \item $\Pr\left[\|\ma ^\top s^{\new}-c\|_{\ma ^\top \nabla^2\phi(x^{\new})\ma,*}\leq \epsilon\alpha t^{\new}/2\right]\geq 1-\rho$.
\end{enumerate}
Furthermore, we say that \textsc{RobustStep}$(x,s,t,t^{\new})$ is an $(\epsilon,\kappa)$-deterministic robust step procedure if it additionally satisfies the following stronger properties:
\begin{enumerate}
    \item[2'] $\Psi^{t^{\new}}(x^{\new},s^{\new})\leq \Big(1-\frac{\alpha\lambda}{20\sqrt{n}}\Big)\Psi^t(x,s)+\frac{\lambda\sqrt{n}}{2}\exp(192\lambda\sqrt{\alpha})$, and
    \item[3'] $\ma ^\top s^{\new}-c=0$.
\end{enumerate}
\end{definition}

\begin{theorem}\label{thm:IPM-main}
Suppose for some $\epsilon\in(0,2^{-10}/\log \nu]$, $\kappa =2^{-30}\epsilon^2$, and $\rho\in[0,\kappa/\sqrt\nu]$, there exists a subroutine $\textsc{RobustStep}(x,s,t,t^{\mathrm{new}})$ that is an $(\epsilon,\rho,\kappa)$-robust step procedure. Assume $\epsilon\leq1$, that $(x^{\init},s^{\init},t^{\init})$ is $(\epsilon,\epsilon\alpha)$-centered, and that $\Psi^{t^{\init}}(x^{\init},s^{\init})\leq128n/\alpha$. Then, Algorithm~\ref{alg:IPM-meta} outputs $(x^{\mathrm{end}},s^{\mathrmend})$ such that $(x^{\mathrm{end}},s^{\mathrmend},t^{\mathrmend})$ is $(\epsilon,\epsilon\alpha)$-centered in expected time
\[
O\left(\frac{\mathcal T\sqrt\nu}{\epsilon^3}\cdot \left(1+\left|\log\frac{t^{\mathrmend}}{t^{\init}}\right|\right)\right),
\]
where $\mathcal T$ is the expected time to compute $p_1,p_2$ in Line~\ref{lin:checking_satisfied} and to run such subroutine \textsc{RobustStep} once on average. %

Additionally, if $\textsc{RobustStep}(x,s,t,t^{\mathrm{new}})$ is an $(\epsilon,\kappa)$-deterministic robust step procedure and $(x^{\init},s^{\init},t^{\init})$ is $(\epsilon,0)$-centered, it outputs $(x^{\mathrm{end}},s^{\mathrmend})$ such that $(x^{\mathrm{end}},s^{\mathrmend},t^{\mathrmend})$ is $(\epsilon,0)$-centered deterministically in time
\[
O\left(\frac{\mathcal T_{\mathrm{det}}\sqrt\nu}{\epsilon^3}\cdot \left(1+\left|\log\frac{t^{\mathrmend}}{t^{\init}}\right|\right)\right),
\]
where $\mathcal T_{\mathrm{det}}$ is the time to run the subroutine \textsc{RobustStep} once on average.
\end{theorem}

The proof of Theorem~\ref{thm:IPM-main} is deferred to \Cref{append:path-following-proof}.

\subsection{Robust Step}\label{sec:robust_step}
Here we present an algorithm that is a robust step procedure in Algorithm~\ref{alg:robust-step}.
Throughout this section, we define $k_{[1:i]}\defeq\sum_{j=1}^ik_j$. 

We present Algorithm~\ref{alg:robust-step} in a general form that remains valid for any slack update $\delta_s$ that is a valid stochastic update as defined below. For the deterministic algorithm for rank-$r$ finite-sum optimization, we instantiate Algorithm~\ref{alg:robust-step} by choosing $\delta_s=t(h-\mv^{1/2}\delta_r)$ deterministically. For the randomized algorithm for $2$-sparse finite-sum optimization, we design a sampling step to compute $\delta_s$ and maintain feasibility more efficiently.

\begin{definition}[Valid stochastic update]\label{def:valid_stochastic_update}
Given $t\geq0$, $h\in\R^k$, $\delta_r\in \R^k$ that satisfy $\delta_r=\mv^{1/2}\ma\hat\delta_r$ for some $\hat\delta_r\in\R^d$, and $\mv =\diag(\mv _1,\ldots,\mv _n)$ where each $\mv _i\in\R^{k_i\times k_i}$ is symmetric and positive definite.
We call a random vector $\delta_s\in\R^k$ a $(c_0,c_1,c_2,c_3,\rho,\eta)$-valid stochastic update at $(t,h,\delta_r,\mv)$ if the following conditions hold:
\begin{itemize}
    \item (Expectation) $\E[\delta_s]=t(h-\mv ^{1/2}\delta_r)$.
    \item (Maximum) $\max_i\|\delta_{s,i}\|_{\mv_i,*}\leq c_0t(\|h\|_{\mv ,*}+\|\delta_r\|)$.
    \item (First moment) $\sum_{i\in[n]}\E\|\delta_{s,i}\|_{\mv_i,*}\leq c_1t\sqrt{n}(\|h\|_{\mv ,*}+\|\delta_r\|)$.
    \item (Second moment) $\sum_{i\in[n]}u_i\E\|\delta_{s,i}\|^2_{\mv _i,*}
    \leq c_2t^2\|u\|(\|h\|_{\mv ,*}^2+\|\delta_r\|^2)$ for any $u\in\R^n_{\geq 0}$.
    \item (Deviation) $\|\ma^\top (\delta_s-t(h-\mv^{1/2}\delta_r))\|_{\ma ^\top \mv \ma ,*}\leq c_3 \eta t \|\hat\delta_r\|_{\ma^\top \mv\ma}$ with probability at least $1-\rho$.
\end{itemize}
Furthermore, we refer to $\delta_s=t(h-\mv^{1/2}\delta_r)$ as the expected update at $(t,h,\delta_r,\mv)$. It is automatically a $(1,1,2,0,0,0)$-valid stochastic update.
\end{definition}

\begin{algorithm2e}[htbp!]
\caption{\textsc{RobustStep}}\label{alg:robust-step}
\textbf{Input:} $x\in\R^k$, $s\in\R^k$, $t>0$, $t^{\new}>0$, $c_0,c_1,c_2>0$, $0\leq\rho\leq1$, $0\leq c_3\leq2$

\textbf{Parameters:} $0<\epsilon\leq\min\big\{\frac{1}{2^{20}\log \nu},c_0^{-1},c_1^{-1/2},c_2^{-1}\big\}$, $\lambda=\epsilon^{-1}$, $\alpha=2^{-20}\epsilon^{2}$, $\kappa=2^{-10}\alpha$

Pick $\overline x$, $\ov \mu$, and positive-definite matrices $\mv_i\approx_{\epsilon\alpha/8}\nabla^2\phi_i(\ov x_i)$ such that $\|\ov x_{i}-x_{i}\|_{\mv_i}\leq\alpha/2$ and $\|\ov\mu_i-\mu_i^t(x,s)\|_{\mv _i,*}\leq \alpha$ for all $i\in[n]$, and set $\mv =\diag(\mv_1,\ldots,\mv_n)$. \label{lin:x-s-mu-gamma-distances}

Set $\ov\gamma_i\leftarrow \|\ov\mu_i\|_{\mv _i,*}$

Compute $h=(h_1^\top,\ldots,h_n^\top)^\top\in\R^k$ where
\[
h_i=\begin{cases}
-\frac{\alpha\exp(\lambda\overline\gamma_i)}{(\sum_{j=1}^{n}\exp(2\lambda\overline\gamma_j))^{1/2}}\cdot\frac{\ov\mu_i}{\ov\gamma_i} & \text{if }\ov\gamma_i\geq96\sqrt{\alpha}\\
0 & \text{otherwise}\\
\end{cases}\,
\]

Find $\overline \mh$ such that $\overline \mh\approx_{\epsilon\alpha} \ma ^\top \mv  \ma $, and set $\mP=\mv ^{1/2}\ma \overline \mh^{-1}\ma ^\top \mv ^{1/2} $\label{lin:spectral-approx-robust-step}. 

Let $\delta_p=\mP\mv ^{-1/2}h$, $\delta_c=t^{-1}\mv ^{1/2}\ma \overline \mh^{-1}(\ma ^\top s-c)$, and $\delta_r=\delta_p+\delta_c$\label{lin:delta_p_delta_c}

Set $\delta_x= \mv^{-1/2}\delta_p$ and let $\delta_s$ be a $(c_0,c_1,c_2,c_3,\rho,\epsilon\alpha)$-valid stochastic update at $(t,h,\delta_r,\mv)$ \tcp{Definition~\ref{def:valid_stochastic_update}} \label{lin:dx-ds-def}

\textbf{Output} $x^{\new}\leftarrow x+\delta_{x}$, $s^{\new}\leftarrow s+\delta_{s}$\label{lin:x&s-new}
\end{algorithm2e}

\begin{proposition}\label{prop:robust-step-guarantee}
Algorithm~\ref{alg:robust-step} is an $(\epsilon,\rho,\kappa)$-robust step procedure if the $(c_0,c_1,c_2,c_3,\rho,\epsilon\alpha)$-valid stochastic update used in Line~\ref{lin:dx-ds-def} satisfies $0\leq\rho\leq\kappa/\sqrt{\nu}$. Furthermore, if $\ov\mh=\ma^\top\mv\ma$ in Line~\ref{lin:spectral-approx-robust-step} and $\delta_s$ is set deterministically to be the expected update in Line~\ref{lin:dx-ds-def}, then Algorithm~\ref{alg:robust-step} is additionally an $(\epsilon,\kappa)$-deterministic robust step procedure.
\end{proposition}
The detailed analysis of Algorithm~\ref{alg:robust-step}, as well as the proof of Proposition~\ref{prop:robust-step-guarantee}, is deferred to \Cref{append:robust-step-variable-changes,append:robust-step-centrality-analysis,append:robust-step-feasibility-analysis,append:robust-step-guarantee-proof}.

% !TEX root = main.tex

\section{IPM for Two-Sparse Finite Sums}
In this section we present the algorithm for two-sparse finite-sum optimization. We apply the general IPM algorithm (Algorithm~\ref{alg:robust-step}) to this problem, and show how to implement it using its inherent block matrix structures.

\paragraph{Notation.}
We first introduce the notation that will be used throughout this section. 

For any set $X$ and any integer $c \geq 1$, we define $c X \defeq X\times[c]$. %

Consider a fixed undirected graph $G = (V,E)$ with $|V| = d$ vertices and $|E| = n$ edges, and we denote the two endpoints of edge $e \in E$ as $e = (u_e, v_e)$. In this section we consider the two-sparse finite sum optimization problem $\min_{y\in\R^d}\sum_{e\in E} f_e(y)$, where each $f_e: \R^d \to \R$ is defined by $f_e(y) = g_{e}(y_{u_e}, y_{v_e})$ for some convex functions $g_e: \R^2 \to \R$.

We let $K_e \subseteq \R^3$ denote the epigraph of $g_e$, and let $\phi_e: \mathrm{int}(K_e) \to \R$ be a self-concordant barrier for $K_e$, and define $\phi: \prod_{e \in E}\mathrm{int}(K_e) \to \R$ by $\phi(x)= \sum_{e \in E} \phi_e(x_e)$.
Let $\ma_e \in \R^{3 \times (V \cup E)}$ have three rows $\indicVec{u_e}$, $\indicVec{v_e}$, and $\indicVec{e}$, and let $\ma \defeq [\ma_{e_1}^{\top}, \cdots, \ma_{e_{n}}^{\top}]^{\top} \in \R^{ 3E \times (V \cup E)}$.
For any $x = [x_{e_1}^{\top}, \cdots, x_{e_{n}}^{\top}]^{\top} \in \prod_{e \in E}\mathrm{int}(K_e)$, let $\mv(x)\defeq\nabla^2\phi(x) \in \R^{3E \times 3E}$, and let $\mv_e(x_e)\defeq \nabla^2\phi_e(x_e) \in \R^{3 \times 3}$ for all $e\in E$. Let $\mh_e(x_e) \defeq \ma_e^{\top} \mv_e(x_e) \ma_e \in \R^{(V\cup E) \times (V \cup E)}$, and let $\mh(x) \defeq \ma^\top \mv(x) \ma \in \R^{(V\cup E) \times (V \cup E)}$.

For any full column rank matrix $\ma \in \R^{N \times d}$ where $N = \sum_{i\in[n]} k_i$, let $\ma_i \in \R^{k_i\times d}$ be its $i$-th row block. For any $i \in [n]$, we define the block leverage score $\sigma^{(i)}(\ma) \defeq \sum_{k=\ell+1}^{\ell+k_i}\sigma_{k}(\ma) = \operatorname{tr}(\ma_i(\ma^\top\ma)^{-1}\ma_i^\top)$, where $\ell \defeq k_1+\cdots+k_{i-1}$.

We also define two-sparse matrices and their magnitude parameters as follows:
\begin{definition}[Two-sparse matrix and its magnitude parameter]\label{def:W_A}
We say a matrix $\ma$ is a \emph{two-sparse matrix} if every row of $\ma$ has at most two non-zero entries. For any nonzero matrix $\ma$, we define
\[
W_{\ma} \defeq \max_{i,j:\ma_{i,j} \neq 0}\left(\max(|\ma_{i,j}|, \frac{1}{|\ma_{i,j}|})\right)\,.
\]
Set $W_{\mzero}=1$.
\end{definition}

\subsection{Block Matrix Properties}
In this section we provide the basic properties of the matrices $\mv(x)$, $\mh(x)$, and the Schur complement $\sc(\mh(x), V)$. We first show the following lemma that characterizes the block matrix structure of these matrices.
\begin{lemma}[Block Structures of Matrices in Two-Sparse Finite-Sum Optimization]\leavevmode\phantomsection\label{lem:block_structure_two_sparse}%
Consider any fixed $x = [x_{e_1}^{\top}, \cdots, x_{e_{n}}^{\top}]^{\top} \in \R^{3 E}$ where each $x_e \in \mathrm{int}(K_e)$. The Hessian satisfies the following block structures:
\begin{enumerate}
\item $\mv(x)$ is a block diagonal matrix with blocks $\mv_e(x_e)$, and $\mh(x) = \sum_{e \in E} \mh_e(x_e)$.
\item $(\mh_e(x_e))_{E,E}$ has a single non-zero entry at position $(e,e)$. Consequently, $\mh(x)_{E,E}$ is a diagonal matrix where each entry $\mh(x)_{e,e}$ only depends on $x_{e}$.
\item $(\mh_e(x_e))_{E,V}$ has non-zero entries only in row $e$, and this row has at most two non-zero entries in columns $u_e$ and $v_e$. Consequently, $\mh(x)_{E,V}$ is a two-sparse matrix, and its row $e$ only depends on $x_e$.
\item The Schur complement $\sc(\mh(x),V) = \mb^{\top} \mb$, where $\mb \defeq [\mb_{e_1}^{\top},\cdots,\mb_{e_n}^{\top}]^{\top} \in \R^{2E \times V}$, $\mb_e \in \R^{2 \times V}$ has non-zero entries only in the two columns corresponding to $u_e$ and $v_e$, and $\mb_e^{\top} \mb_e = (\mh_e)_{V,V} - \frac{1}{(\mh_e)_{e,e}}(\mh_e)_{V,e} (\mh_e)_{e,V}$. %
Furthermore, given $\mv_e(x_e)$, the matrix $\mb_e$ can be computed in $O(1)$ time.
\end{enumerate}
\end{lemma}
\begin{proof}
For simplicity, in the proof we will use $\mv$, $\mv_e$, $\mh$, and $\mh_e$ as shorthands for $\mv(x)$, $\mv_e(x_e)$, $\mh(x)$, and $\mh_e(x_e)$.

For Part 1, from the definition $\phi(x)= \sum_{e \in E} \phi_e(x_e)$, and since all $x_e$'s are disjoint from each other, we have that $\mv$ is a block diagonal matrix with blocks $\mv_e$. Using the block diagonal structure of $\mv$, the matrix $\mh$ can be written as
\begin{align*}
\mh = &~ \ma^{\top} \mv \ma
= \begin{bmatrix}
\ma_{e_1}^{\top} & \cdots & \ma_{e_{n}}^{\top}
\end{bmatrix} \begin{bmatrix}
\mv_{e_1} & & \\
& \ddots & \\
& & \mv_{e_n}
\end{bmatrix} \begin{bmatrix}
\ma_{e_1} \\ \vdots \\ \ma_{e_{n}}
\end{bmatrix}
= \sum_{e \in E} \ma_e^{\top} \mv_e \ma_e 
= \sum_{e \in E} \mh_e.
\end{align*}

For Part 2, fix $e \in E$, and consider any $e_1, e_2 \in E$, the $(e_1,e_2)$-th entry of $(\mh_e)_{E,E}$ is
\begin{align*}
(\mh_e)_{e_1,e_2} =  \sum_{i=1}^3 \sum_{j=1}^3 (\ma_e)_{i,e_1} (\mv_e)_{i,j} (\ma_e)_{j,e_2} 
=  \begin{cases}
0 & \text{if }e_1 \neq e \text{ or }e_2 \neq e \\
(\mv_{e})_{3,3} & \text{if }e_1 = e_2 = e
\end{cases}
\end{align*}
where we used that the three rows of $\ma_e$ are $\indicVec{u_e}$, $\indicVec{v_e}$, and $\indicVec{e}$. The equation above also implies that $\mh_{E,E}$ is a diagonal matrix, and each $\mh_{e,e}$ only depends on $x_{e}$ because $\mv_e \in \R^{3 \times 3}$ only depends on $x_e$.

For Part 3, fix $e \in E$, and consider any $e' \in E$ and any $v \in V$, the $(e', v)$-th entry of $(\mh_e)_{E,V}$ is
\begin{align*}
(\mh_e)_{e',v} = \sum_{i=1}^3 \sum_{j=1}^3 (\ma_e)_{i,e'} (\mv_{e})_{i,j} (\ma_e)_{j,v} 
= \begin{cases}
0 & \text{if }v \notin \{u_e,v_e\} \text{ or } e' \neq e \\
(\mv_{e})_{3,1} & \text{if }v = u_e \text{ and }e' = e \\
(\mv_{e})_{3,2} & \text{if }v = v_e \text{ and }e' = e
\end{cases}
\end{align*}
where we again used that the three rows of $\ma_e$ are $\indicVec{u_e}$, $\indicVec{v_e}$, and $\indicVec{e}$. This equation also implies that the only potentially non-zero entries on row $e$ of $\mh_{E,V}$ are $\mh_{e,u_e}$ and $\mh_{e,v_e}$, and these two values only depend on $x_e$ because $\mv_e \in \R^{3 \times 3}$ only depends on $x_e$.

For Part 4, we first define a matrix $\mm_e \in \R^{V \times V}$ for each $e \in E$ as follows:
\[
\mm_e \defeq (\mh_e)_{V,V} - \frac{1}{(\mh_e)_{e,e}}(\mh_e)_{V,e} (\mh_e)_{e,V}.
\]
By definition, $\mm_e$ is only non-zero on the four entries $(i,j)$ where $i,j \in S_e \defeq \{u_e, v_e\}$. Defining $T_e \defeq \{u_e, v_e, e\}$, by the definition of Schur complements and $\ma_e$, the submatrix $(\mm_e)_{S_e,S_e}$ satisfies 
\[
(\mm_e)_{S_e,S_e} = \sc((\mh_e)_{T_e,T_e}, S_e)
= \sc(\mv_e, S_e).
\]
Since $\mv_e$ is PSD, its Schur complement $(\mm_e)_{S_e,S_e}$ is also PSD. We can use standard algorithms, e.g., the Cholesky algorithm to compute a matrix $\mb'_e \in \R^{2 \times 2}$ such that $(\mb'_e)^{\top} \mb'_e = (\mm_e)_{S_e,S_e}$ in $O(1)$ time. Adding all-zero columns to $\mb_e'$, we obtain a matrix $\mb_e \in \R^{2 \times V}$ that has non-zero entries only in column corresponding to $u_e$ and $v_e$ and satisfies $\mm_e = \mb_e^{\top} \mb_e$. Also note that $\mb_e$ only depends on $x_e$ because $\mv_e$ only depends on $x_e$.

Finally, since $\mh = \sum_{e \in E} \mh_e$, we have
\begin{align*}
\sc(\mh, V) = &~ \mh_{V,V} - \mh_{V,E} \mh_{E,E}^{-1} \mh_{E,V} = \sum_{e \in E} \mm_e = \sum_{e \in E} \mb_e^{\top} \mb_e.
\end{align*}
Defining $\mb \defeq [\mb_{e_1}^{\top},\cdots,\mb_{e_n}^{\top}]^{\top} \in \R^{2E \times V}$, the Schur complement can be written as $\sc(\mh, V) = \mb^{\top} \mb$.
\end{proof}

To control the magnitude parameters of the two-sparse matrices $(\mh_{E,E})^{-1} \mh_{E,V}$ and $\mb$, we prove in the next lemma that we can add a small perturbation to each Hessian $\mh_e$ to obtain a spectral approximation $\wt{\mh}_e$ with a bounded magnitude parameter.
\begin{lemma}[Perturbations of Hessian and Schur Complement]\label{lem:perturbation_hessian}
Consider any fixed edge $e \in E$, any fixed $x_e \in \mathrm{int}(K_e)$, and $0<\epsilon\leq1/10$. There exists an algorithm $\textsc{Perturb}(e, x_e, \epsilon)$ that runs in $O(1)$ time and outputs $\ov{\mv}_e \in \R^{3 \times 3}$ and $\ov{\mb}_e \in \R^{2 \times V}$ such that defining $\ov{\mh}_e = \ma_e^{\top} \ov{\mv}_e \ma_e$ and $\ov{\mm}_e = (\ov{\mh}_e)_{V,V} - \frac{1}{(\ov{\mh}_e)_{e,e}}(\ov{\mh}_e)_{V,e} (\ov{\mh}_e)_{e,V}$, the outputs satisfy
\begin{align*}
&\ov{\mv}_e \approx_{\epsilon} \mv_e(x_e), ~~\ov{\mb}_e^{\top} \ov{\mb}_e \approx_{\epsilon} \ov{\mm}_e, \\
\text{ and } ~~ & W_{(\ov{\mh}_e)_{e,e}^{-1} (\ov{\mh}_e)_{e,V}} \leq O(\kappa/\epsilon), ~~ W_{\ov{\mb}_e} \leq O(\sqrt{\kappa}/\epsilon), \text{ where }\kappa \defeq \frac{\max(1,\lambda_{\max}(\mv_e(x_e)))}{\min(1,\lambda_{\min}(\mv_e(x_e)))}.
\end{align*}
\end{lemma}
\begin{proof}
In this proof we use the shorthand $\mv_e = \mv_e(x_e)$, and $\lambda_{\max} = \lambda_{\max}(\mv_e)$ and $\lambda_{\min} = \lambda_{\min}(\mv_e)$. %

We first describe the algorithm \textsc{Perturb}. The algorithm first computes $\mv_e = \nabla^2 \phi_e(x_e) \in \R^{3 \times 3}$ in $O(1)$ time. Then it lets $\sigma_1 = -1$ if $(\mv_e)_{3,1}<0$ and $\sigma_1 = 1$ otherwise, and similarly lets $\sigma_2 = -1$ if $(\mv_e)_{3,2}<0$ and $\sigma_2 = 1$ otherwise. Define a vector $u = [\sigma_1, \sigma_2, 1]^{\top}$, and the first output of the algorithm is
\[
\ov{\mv}_e = \mv_e + \frac{\epsilon \lambda_{\min}}{100} \cdot u u^{\top}.
\]
Letting $S_e \defeq \{u_e, v_e\}$, the algorithm next computes the eigen-decomposition $(\ov{\mm}_e)_{S_e,S_e} = \lambda_1 v_1 v_1^{\top} + \lambda_2 v_2 v_2^{\top}$ in $O(1)$ time, with $0<\lambda_1\leq\lambda_2$ and orthonormal $v_1,v_2$. For $i,j\in\{1,2\}$, set $s_{i,j}=1$ if $v_{i,j}\geq0$ and $s_{i,j}=-1$ otherwise. The algorithm computes
\[
\ov{v}_i = v_i + \frac{\epsilon\sqrt{\lambda_1}}{100\sqrt{\lambda_i}}s_i\quad(i\in\{1,2\}), \qquad \ov{\mb}'_e =
\begin{bmatrix}
\sqrt{\lambda_1} \ov{v}_1^{\top} \\
\sqrt{\lambda_2} \ov{v}_2^{\top}
\end{bmatrix}
\]
Finally the algorithm adds all-zero columns to $\ov{\mb}'_e$ to obtain $\ov{\mb}_e$.

It is straightforward to see that \textsc{Perturb} runs in $O(1)$ time. Next we prove the correctness of the outputs. For the spectral approximation of $\ov{\mv}_e$, we have $\frac{\epsilon \lambda_{\min}}{100} \cdot u u^{\top} \preceq \epsilon \mv_e$, so $\ov{\mv}_e \approx_{\epsilon} \mv_e$. For the spectral approximation of $\ov{\mb}_e$, write $S=(\ov{\mm}_e)_{S_e,S_e}$, let $\mb'_e$ have rows $\sqrt{\lambda_i}v_i^\top$, and set $\Delta=\ov{\mb}'_e-\mb'_e$. Each entry of $\Delta$ has magnitude $\epsilon\sqrt{\lambda_1}/100$, so $\|\Delta S^{-1/2}\|\leq\|\Delta\|_F/\sqrt{\lambda_1}=\epsilon/50$. Since $(\mb'_e)^\top\mb'_e=S$, we obtain
\[
\left\|S^{-1/2}\big((\ov{\mb}'_e)^\top\ov{\mb}'_e-S\big)S^{-1/2}\right\|
\leq\frac{2\epsilon}{50}+\frac{\epsilon^2}{2500}\leq\frac\epsilon2.
\]
Thus $(\ov{\mb}'_e)^\top\ov{\mb}'_e\approx_\epsilon S$, since $1-\epsilon/2\geq1/(1+\epsilon)$.

Finally we bound the magnitude parameters. By definition, the two non-zero entries of $(\ov{\mh}_e)_{e,e}^{-1} (\ov{\mh}_e)_{e,V}$ are $(\ov{\mv}_e)_{3,3}^{-1} \cdot (\ov{\mv}_e)_{3,1}$ and $(\ov{\mv}_e)_{3,3}^{-1} \cdot (\ov{\mv}_e)_{3,2}$. Since $\lambda_{\min} \mI \preceq \mv_e \preceq \lambda_{\max} \mI$, we have $(\mv_e)_{3,3} \geq \lambda_{\min}$ and $|(\mv_e)_{3,1}|, |(\mv_e)_{3,2}|, (\mv_e)_{3,3} \leq \lambda_{\max}$. 
Combining these bounds with the definition of $\ov{\mv}_e$,
\begin{align*}
(\ov{\mv}_e)_{3,3}^{-1} \cdot |(\ov{\mv}_e)_{3,1}| = &~ (\ov{\mv}_e)_{3,3}^{-1} \cdot \left(|(\mv_e)_{3,1}| + \frac{\epsilon \lambda_{\min}}{100}\right) \in [\frac{\epsilon \lambda_{\min}}{200 \lambda_{\max}}, \frac{\lambda_{\max}}{\lambda_{\min}}].
\end{align*}
We can bound $(\ov{\mv}_e)_{3,3}^{-1} \cdot |(\ov{\mv}_e)_{3,2}|$ in the same way. So we have
\[
W_{(\ov{\mh}_e)_{e,e}^{-1} (\ov{\mh}_e)_{e,V}} = \max_{i\in \{1,2\}}\left(\max\left((\ov{\mv}_e)_{3,3}^{-1} |(\ov{\mv}_e)_{3,i}|, (\ov{\mv}_e)_{3,3} |(\ov{\mv}_e)_{3,i}|^{-1}\right)\right) \leq O\left(\frac{\lambda_{\max}}{\epsilon \lambda_{\min}}\right).
\]

Since $\ov{\mv}_e \approx_{\epsilon} \mv_e$, and $(\ov{\mm}_e)_{S_e,S_e}$ is a Schur complement of $\ov{\mv}_e$, its eigenvalues satisfy that $\lambda_1 \geq (1-\epsilon) \lambda_{\min}$ and $\lambda_2 \leq (1+\epsilon) \lambda_{\max}$. The eigenvectors $v_1$ and $v_2$ of $(\ov{\mm}_e)_{S_e,S_e}$ are unit vectors and the magnitudes of their entries are upper bounded by $O(1)$. So we can bound $W_{\ov{\mb}_e}$ by
\begin{align*}
W_{\ov{\mb}_e} = &~ \max_{i,j\in\{1,2\}}\max\left\{\sqrt{\lambda_i}|\ov v_{i,j}|,\frac{1}{\sqrt{\lambda_i}|\ov v_{i,j}|}\right\} \\
\leq &~ \max\left\{O(\sqrt{\lambda_2}),O\left(\frac{1}{\epsilon\sqrt{\lambda_1}}\right)\right\}
\leq O\left(\frac{\max(1, \sqrt{\lambda_{\max}})}{\epsilon \min(1,\sqrt{\lambda_{\min}})}\right). \qedhere
\end{align*}
\end{proof}

Finally, we present the following helpful lemma that provides the closed-form formula for the steps of the robust IPM when applied to two-sparse finite-sum optimization.
\begin{lemma}[Helpful Lemma of Robust Step with Schur Complement]\label{lem:helpful_lemma_schur_complement}
Given any $\ma \in \R^{(3E) \times (V\cup E)}$, any $\mh \in \R^{(V\cup E) \times (V\cup E)}$ with $\mh\succ0$, and any $g \in \R^{V \cup E}$. %
Let $\ov{\mh} \in \R^{(V\cup E) \times (V\cup E)}$ be any matrix that satisfies $\ov{\mh} \approx_{\alpha} \mh$, and let $\mm \in \R^{V \times V}$ be any matrix that satisfies $\mm \approx_{\alpha} \sc(\ov{\mh},V) \in \R^{V \times V}$. Let
\begin{align}
\wt{\mh} \defeq &~ \begin{bmatrix}
\mI & 0 \\
\ov{\mh}_{V,E} (\ov{\mh}_{E,E})^{-1} & \mI
\end{bmatrix}
\begin{bmatrix}
\ov{\mh}_{E,E} & 0 \\
0 & \mm
\end{bmatrix}
\begin{bmatrix}
\mI & (\ov{\mh}_{E,E})^{-1} \ov{\mh}_{E,V} \\
0 & \mI
\end{bmatrix} \label{eq:ov_H}
\end{align}
Then $\wt{\mh} \approx_{2\alpha+\alpha^2} \mh$, and %
\begin{equation*}
\ma \wt{\mh}^{-1} g = \ma_{:,E} (\ov{\mh}_{E,E})^{-1} g_E + \Big(\ma_{:,V} - \ma_{:,E} (\ov{\mh}_{E,E})^{-1} \ov{\mh}_{E,V}\Big) \mm^{-1}\Big(g_V - \ov{\mh}_{V,E} (\ov{\mh}_{E,E})^{-1} g_E \Big). %
\end{equation*}

\end{lemma}
\begin{proof}
The block Cholesky decomposition of the matrix $\ov{\mh}$ is
\begin{equation*}
\ov{\mh} = \begin{bmatrix}
\mI & 0 \\
\ov{\mh}_{V,E} (\ov{\mh}_{E,E})^{-1} & \mI
\end{bmatrix}
\begin{bmatrix}
\ov{\mh}_{E,E} & 0 \\
0 & \sc(\ov{\mh},V)
\end{bmatrix}
\begin{bmatrix}
\mI & (\ov{\mh}_{E,E})^{-1} \ov{\mh}_{E,V} \\
0 & \mI
\end{bmatrix}.
\end{equation*}
Since $\mm \approx_{\alpha} \sc(\ov{\mh}, V)$, we have that $\wt{\mh} \approx_{\alpha} \ov{\mh}$. Combining this with $\ov{\mh} \approx_{\alpha} \mh$ gives $\wt{\mh} \approx_{2\alpha+\alpha^2} \mh$, since $(1+\alpha)^2=1+2\alpha+\alpha^2$.

Next we compute $\ma \wt{\mh}^{-1} g$:
\begin{align*}
&~ \ma \wt{\mh}^{-1} g \\
= &~ 
\begin{bmatrix}\ma_{:,E} & \ma_{:,V}\end{bmatrix}
\begin{bmatrix}
\mI & -(\ov{\mh}_{E,E})^{-1} \ov{\mh}_{E,V} \\
0 & \mI
\end{bmatrix}
\begin{bmatrix}
(\ov{\mh}_{E,E})^{-1} & 0 \\
0 & \mm^{-1}
\end{bmatrix}
\begin{bmatrix}
\mI & 0 \\
-\ov{\mh}_{V,E} (\ov{\mh}_{E,E})^{-1} & \mI
\end{bmatrix}
\begin{bmatrix} g_E \\g_V \end{bmatrix} \\
= &~ 
\begin{bmatrix}\ma_{:,E} & \left(\ma_{:,V} - \ma_{:,E} (\ov{\mh}_{E,E})^{-1} \ov{\mh}_{E,V}\right)\end{bmatrix}
\begin{bmatrix}
(\ov{\mh}_{E,E})^{-1} g_E \\ \mm^{-1}\Big(g_V - \ov{\mh}_{V,E} (\ov{\mh}_{E,E})^{-1} g_E \Big)
\end{bmatrix} \\
=  &~ \ma_{:,E} (\ov{\mh}_{E,E})^{-1} g_E
+ \Big(\ma_{:,V} - \ma_{:,E} (\ov{\mh}_{E,E})^{-1} \ov{\mh}_{E,V}\Big) \mm^{-1}\Big(g_V - \ov{\mh}_{V,E} (\ov{\mh}_{E,E})^{-1} g_E \Big). \qedhere
\end{align*}

\end{proof}

\subsection{Robust IPM Step for Two-sparse Finite-sum Optimization}
In this section we apply the robust IPM (Algorithm~\ref{alg:robust-step}) to two-sparse finite-sum optimization. To efficiently implement the robust IPM step, we heavily exploit the block matrix structures as shown in the previous section. We first present the algorithm in Algorithm~\ref{alg:robust-step-two-sparse}, and then we prove that it can be coupled to an instantiation of Algorithm~\ref{alg:robust-step} in \Cref{thm:correctness_two_sparse_ipm}.

\begin{algorithm2e}[ht!]
\caption{Robust step for two-sparse finite sums}\label{alg:robust-step-two-sparse}
\DontPrintSemicolon
\textbf{Input:} $x\in\R^{3E}$, $s\in\R^{3E}$, $t>0$, $t^{\new}>0$, $\rho \in \R$, $c_0 = 4, c_1 = 1, c_2 = 64, c_3 = 2$

\textbf{Parameters:} $0<\epsilon\leq\min\big\{\frac{1}{2^{20}\log\nu},c_0^{-1},c_1^{-1/2},c_2^{-1}\big\}$, $\lambda=\epsilon^{-1}$, $\alpha=2^{-20}\epsilon^{2}$, $\kappa=2^{-10}\alpha$

Pick $\ov{x} \in \R^{3E}$ and $\ov{\mu} \in \R^{3E}$ such that $\|\ov x_{e}-x_{e}\|_{\ov{\mv}_e}\leq\alpha/2$ and $\|\ov\mu_e-\mu_e^t(x,s)\|_{\ov{\mv}_e,*}\leq \alpha$ for all $e\in E$, using the perturbations computed below. Set $\mv\defeq\nabla^2\phi(\ov{x})$ and $\mv_e\defeq \nabla^2\phi_e(\ov{x}_e),\forall e\in E$. \label{algline:g_start}

Let $\ov{\mv}_e, \ov{\mb}_e \leftarrow \textsc{Perturb}(e, \ov{x}_e, \epsilon \alpha / 8)$ for all $e\in E$ \tcp*{Lemma~\ref{lem:perturbation_hessian}}

Let $\ov{\mv} = \diag(\ov{\mv}_{e_1},\cdots,\ov{\mv}_{e_n}) \in \R^{3E \times 3E}$, $\ov{\mb} = [\ov{\mb}_{e_1}^{\top}, \cdots, \ov{\mb}_{e_n}^{\top}]^{\top} \in \R^{2E \times V}$

Set $\ov{\gamma}_e\leftarrow \|\ov{\mu}_e\|_{\ov{\mv}_e,*}$ for all $e \in E$

Compute $h\in\R^{3E}$ where for every $e \in E$,
\[
h_e\leftarrow \begin{cases}
-\frac{\alpha\exp(\lambda\ov{\gamma}_e)}{(\sum_{e'\in E} \exp(2\lambda\ov{\gamma}_{e'}))^{1/2}}\cdot\frac{\ov{\mu}_e}{\ov{\gamma}_e} & \text{if }\ov{\gamma}_e\geq96\sqrt{\alpha}\\
0 & \text{otherwise}\\
\end{cases}\,
\]

Let $\ov{\mh} \leftarrow \ma^{\top} \ov{\mv} \ma \in \R^{(V \cup E) \times (V \cup E)}$, and let $\mm \in \R^{V \times V}$ such that $\mm \approx_{\epsilon\alpha/8} \ov{\mb}^{\top} \ov{\mb}$

Let $g_p \leftarrow (\ma^{\top} h)_V - \ov{\mh}_{V,E} (\ov{\mh}_{E,E})^{-1} (\ma^{\top} h)_E \in \R^V$ and $g_c \leftarrow (\ma^{\top} s - c)_V \in \R^V$ \tcp*{Algorithm maintains $(\ma^{\top} s - c)_E = \allzero$}\label{algline:g_end}

Let $\delta'_{r} \leftarrow \ov{\mv}^{1/2} \Big(\ma_{:,V} - \ma_{:,E} (\ov{\mh}_{E,E})^{-1} \ov{\mh}_{E,V}\Big) \mm^{-1} (g_p + t^{-1} g_c) \in \R^{3E}$ \label{algline:inverse}

Set\label{algline:sample} $\zeta\defeq\|\mm^{-1}(g_p+t^{-1}g_c)\|_{\mm}$. If $\zeta=0$, set $\mr=\mzero$ and proceed directly to Line~\ref{algline:delta_x}. Otherwise, choose $q \in \R^E_{>0}$ with $\sum_{e\in E}q_e=\wt O(d+\sqrt n)$ such that for the $j$-th edge $e_j \in E$,
\begin{equation}\label{eq:sample_probability}
q_{e_j} \geq \frac{\sqrt{n}\|\delta'_{r,e_j}\|^2}{\zeta^2} + \frac{1}{\sqrt{n}} + \sigma^{(j)}(\ov{\mb}).
\end{equation}
Let $S=C_0^{-1}\lceil C_0\sum_{e\in E}q_e\rceil$, where $C_0$ is defined below. Let $X\in\R^E$ be a random variable which equals $q_e^{-1} \indicVec{e}$ with probability $q_e/S$ for all $e \in E$, and $\allzero$ otherwise. Let
\[
\eta \defeq \epsilon\alpha, ~~
\rho \defeq \frac{\kappa}{\sqrt\nu},~~ 
C_0 \defeq 100 \eta^{-2} \log(n/\rho).
\]
Set $r=C_0^{-1} \sum_{j=1}^{C_0 S} X_j \in \R^{E}$, where $X_j$ are i.i.d. copies of $X$. Define a diagonal matrix $\mr=\diag(r_{e_1}\mI_{3},\cdots,r_{e_n}\mI_{3}) \in \R^{3E \times 3E}$.

Set $\delta_{x} \leftarrow \ma_{:,E} (\ov{\mh}_{E,E})^{-1} (\ma^{\top} h)_E + \Big(\ma_{:,V} - \ma_{:,E} (\ov{\mh}_{E,E})^{-1} \ov{\mh}_{E,V}\Big) \mm^{-1} g_p \in \R^{3E}$ \label{algline:delta_x}

Set $\delta_s \leftarrow t \cdot \left(h - \ov{\mv} \ma_{:,E} (\ov{\mh}_{E,E})^{-1} (\ma^{\top} h)_E - \ov{\mv}^{1/2} \mr \delta'_r\right)$ \label{algline:delta_s}

\textbf{Output} $x^{\new}\leftarrow x + \delta_{x}$, $s^{\new}\leftarrow s+\delta_{s}$
\end{algorithm2e}

In Algorithm~\ref{alg:robust-step-two-sparse} we compute $\delta_s$ using a sampling matrix $\mr$ to make feasibility maintenance more efficient. Similar sampling techniques were used in \cite{bll+21}. We define below valid sampling distributions for our purposes, and similar to \cite{bll+21}, we show that proportional sampling gives a valid sampling distribution.

\begin{definition}[Valid sampling distribution]\label{def:valid-sampling}
For any vector $u=(u_1^\top,\ldots,u_n^\top)^\top\in\R^N$ with $u_i\in\R^{k_i},\forall i\in[n]$, and any matrix $\ov{\ma} \in \R^{N \times d}$, we say $r\in\R^n_{\geq 0}$ is $(\zeta,\eta,\rho)$-valid for $u$ and $\ov{\ma}$ if $r$ and the random diagonal matrix $\mr=\diag(r_1\mI_{k_1},\cdots,r_n\mI_{k_n})$ satisfy the following properties.
\begin{itemize}
\item (Expectation) We have that $\mathbb{E}[\mr] = \mI$.
\item (Maximum) We have that $\max_i \|(r_i-1)u_i\|\leq\zeta$ with probability at least $1 - \rho$.
\item (Matrix approximation) We have that $\ov{\ma}^\top \mr \ov{\ma} \approx_\eta \ov{\ma}^\top \ov{\ma}$ with probability at least $1 - \rho$.
\end{itemize}
\end{definition}

\begin{lemma}[Proportional sampling]\label{lem:proportional-sampling}
Let $0<\zeta,\eta\leq1$ and $0<\rho<1$. For any vector $u=(u_1^\top,\ldots,u_n^\top)^\top\in\R^N$ with $u_i\in\R^{k_i},\forall i\in[n]$, and any full column rank matrix $\ov{\ma} \in \R^{N \times d}$, suppose we are given a vector $q \in \mathbb{R}_{> 0}^n$ satisfying
\[
q_i \ge \|u_i\| + \|u_i\|^2 + \sigma^{(i)}(\overline\ma).
\]
Let $S \ge \sum_{i\in[n]} q_i$ satisfy $C_0S\in\mathbb{Z}_{>0}$, where $C_0$ is defined below. Let $X\in\R^n$ be a random variable which equals $q_i^{-1} \indicVec{i}$ with probability $q_i/S$ for all $i$, and $\vec{0}$ otherwise. For $C_0 = 100 \zeta^{-2} \eta^{-2} \log(2N/\rho)$, set $r=C_0^{-1} \sum_{j=1}^{C_0 S} X_j$, where $X_j$ are i.i.d. copies of $X$. Then $r$ is a $(\zeta,\eta,\rho)$-valid distribution for $u$ and $\ov{\ma}$.
\end{lemma}
\begin{proof}
By construction, $\E[r_i]=1$ for every $i\in[n]$. For the maximum requirement, write $\|u_i\|(r_i-1)=\sum_{j=1}^{C_0S}Z_{j,i}$, where $Z_{j,i}=C_0^{-1}\|u_i\|(X_{j,i}-1/S)$. These independent, mean-zero summands satisfy
\[
|Z_{j,i}|\leq\frac{\|u_i\|}{C_0q_i}\leq\frac1{C_0},\qquad
\sum_{j=1}^{C_0S}\E[Z_{j,i}^2]\leq\frac{\|u_i\|^2}{C_0q_i}\leq\frac1{C_0}.
\]
Scalar Bernstein and a union bound, using $\zeta\leq1$ and $n\leq N$, give
\[
\Pr\left[\max_{i\in[n]}\|(r_i-1)u_i\|>\zeta\right]
\leq2n\exp(-3C_0\zeta^2/8)\leq\rho.
\]
For the matrix requirement, set $\mb_i=\ov{\ma}_i(\ov{\ma}^\top\ov{\ma})^{-1/2}$, where $\ov{\ma}_i$ is the $i$-th row block. We have $\sum_{i\in[n]}\mb_i^\top\mb_i=\mI_d$ and $\|\mb_i^\top\mb_i\|\leq\sigma^{(i)}(\ov{\ma})\leq q_i$. Hence the independent PSD summands satisfy
\[
C_0^{-1}\sum_{i\in[n]}X_{j,i}\mb_i^\top\mb_i\preceq\frac{\mI_d}{C_0},
\]
and their expectations sum to $\mI_d$. Matrix Chernoff \cite[Corollary 5.2]{tropp10}, with deviation $\eta/2$, gives
\[
\Pr\left[\ov{\ma}^\top\mr\ov{\ma}\not\approx_\eta\ov{\ma}^\top\ov{\ma}\right]
\leq2d\exp(-C_0\eta^2/12)\leq\rho,
\]
where $1-\eta/2\geq1/(1+\eta)$ and $d\leq N$. Thus all requirements in Definition~\ref{def:valid-sampling} hold.
\end{proof}
Using the properties of a valid sampling distribution, and the structural lemmas proved in the previous section, we next prove the correctness of Algorithm~\ref{alg:robust-step-two-sparse}.
\begin{theorem}[Correctness of Algorithm~\ref{alg:robust-step-two-sparse}]\label{thm:correctness_two_sparse_ipm}
Assume that the input satisfies $(\ma^\top s-c)_E=\allzero$. Conditional on all previous operations, Algorithm~\ref{alg:robust-step-two-sparse} can be coupled to an instantiation of Algorithm~\ref{alg:robust-step} for two-sparse finite-sum optimization with parameters $c_0 = 4$, $c_1 = 1$, $c_2 = 64$, and $c_3 = 2$, such that their outputs agree with probability at least $1-\rho/4$. Algorithm~\ref{alg:robust-step-two-sparse} maintains an extra invariant that $(\ma^{\top} s - c)_E = \vzero$. Furthermore, there are at most $\wt{O}(\eta^{-2}(d+\sqrt{n})\log(n/\rho))$ non-zero entries in the sampling matrix $\mr$, where $\eta=\epsilon\alpha$.
\end{theorem}
\begin{proof}
We instantiate Algorithm~\ref{alg:robust-step} with its metric $\mv$ equal to $\ov{\mv}$ from Algorithm~\ref{alg:robust-step-two-sparse}; Lemma~\ref{lem:perturbation_hessian} gives the required Hessian approximation.
{\bf Correctness of $\delta_x$.} We first prove that the $\delta_x$ computed in Algorithm~\ref{alg:robust-step-two-sparse} satisfies what is required in Algorithm~\ref{alg:robust-step}. By Lemma~\ref{lem:helpful_lemma_schur_complement} and the formula of $\delta_x$ and $g_p$, we have
\begin{align*}
\delta_x = &~ \ma_{:,E} (\ov{\mh}_{E,E})^{-1} (\ma^{\top} h)_E + \Big(\ma_{:,V} - \ma_{:,E} (\ov{\mh}_{E,E})^{-1} \ov{\mh}_{E,V}\Big) \mm^{-1} g_p 
= \ma \wt{\mh}^{-1} \ma^{\top} h, \\
\text{ where } \wt{\mh} \defeq &~ \begin{bmatrix}
\mI & 0 \\
\ov{\mh}_{V,E} (\ov{\mh}_{E,E})^{-1} & \mI
\end{bmatrix}
\begin{bmatrix}
\ov{\mh}_{E,E} & 0 \\
0 & \mm
\end{bmatrix}
\begin{bmatrix}
\mI & (\ov{\mh}_{E,E})^{-1} \ov{\mh}_{E,V} \\
0 & \mI
\end{bmatrix}.
\end{align*}
By Lemma~\ref{lem:perturbation_hessian}, $\ov{\mb}^\top\ov{\mb}\approx_{\epsilon\alpha/8}\sc(\ov{\mh},V)$. Together with $\mm\approx_{\epsilon\alpha/8}\ov{\mb}^\top\ov{\mb}$ and the block factorization in Lemma~\ref{lem:helpful_lemma_schur_complement}, this gives $\wt{\mh}\approx_{\epsilon\alpha}\ov{\mh}=\ma^\top\ov{\mv}\ma$, since $(1+\epsilon\alpha/8)^2\leq1+\epsilon\alpha$. Thus $\delta_x=\ma\wt{\mh}^{-1}\ma^\top h$ is correct.

{\bf Extra invariant $(\ma^{\top} s - c)_E = \vzero$.} Before proving the correctness of $\delta_s$, we prove the extra invariant that $(\ma^{\top} s - c)_E = \vzero$ is maintained throughout the algorithm. The invariant holds initially by assumption. Assume the input to Algorithm~\ref{alg:robust-step-two-sparse} satisfies $(\ma^{\top} s - c)_E = \vzero$, our goal is to prove $(\ma^{\top} s^{\new} - c)_E = \allzero$.
\begin{align*}
(\ma^{\top} s^{\new} - c)_E = &~ (\ma^{\top} s - c)_E + (\ma^{\top} \delta_s)_E \\
= &~ t \cdot \left( (\ma^{\top} h)_E - (\ma^{\top} \ov{\mv} \ma_{:,E} (\ov{\mh}_{E,E})^{-1} (\ma^{\top} h)_E )_E - (\ma^{\top} \ov{\mv}^{1/2} \mr \delta'_r)_E \right) \\
= &~ t \cdot \left( (\ma^{\top} h)_E - \ov{\mh}_{E,E} (\ov{\mh}_{E,E})^{-1} (\ma^{\top} h)_E - (\ma^{\top} \ov{\mv}^{1/2} \mr \delta'_r)_E \right) \\
= &~ - t (\ma^{\top} \ov{\mv}^{1/2} \mr \delta'_r)_E,
\end{align*}
where the second step follows from the invariant $(\ma^{\top} s - c)_E = 0$ and the closed-form formula of $\delta_s$ in Algorithm~\ref{alg:robust-step-two-sparse}.

It suffices to prove that $(\ma^{\top} \ov{\mv}^{1/2} \mr \delta'_r)_E = (\sum_{e \in E} r_e \ma_e^{\top} \ov{\mv}_e^{1/2} \delta'_{r,e})_E = \allzero$. Consider any fixed edge $e \in E$, 
\begin{align*}
\ma_e^{\top} \ov{\mv}_e^{1/2} \delta'_{r,e} = &~ \ma_e^{\top} \ov{\mv}_e \Big((\ma_e)_{:,V} - (\ma_e)_{:,E} (\ov{\mh}_{E,E})^{-1} \ov{\mh}_{E,V}\Big) \mm^{-1} (g_p + t^{-1} g_c) \\
= &~ \left((\ov{\mh}_e)_{:,V} - (\ov{\mh}_e)_{:,e} (\ov{\mh}_{e,e})^{-1} (\ov{\mh}_e)_{e,V} \right) \mm^{-1} (g_p + t^{-1} g_c) \\
= &~ \begin{bmatrix}
0_{E,V} \\ \mb_e^{\top} \mb_e
\end{bmatrix}\mm^{-1} (g_p + t^{-1} g_c),
\end{align*}
where $\mb_e \in \R^{2 \times V}$ is defined such that $\mb_e^{\top} \mb_e = (\ov{\mh}_e)_{V,V} - (\ov{\mh}_e)_{V,e} (\ov{\mh}_{e,e})^{-1} (\ov{\mh}_e)_{e,V}$ and note that $\sum_{e \in E} \mb_e^{\top} \mb_e = \sc(\ov{\mh},V)$. Therefore
\begin{align}
(\ma_e^{\top} \ov{\mv}_e^{1/2} \delta'_{r,e})_E = &~ \allzero, \label{eq:AVR_delta_r_E_part} \\
(\ma_e^{\top} \ov{\mv}_e^{1/2} \delta'_{r,e})_V = &~ \mb_e^{\top} \mb_e \mm^{-1} (g_p + t^{-1} g_c). \label{eq:AVR_delta_r_V_part}
\end{align}
\eqref{eq:AVR_delta_r_E_part} implies that $(\ma^{\top} \ov{\mv}^{1/2} \mr \delta'_r)_E = \allzero$.

{\bf Correctness of $\delta_s$.} Define $\hat{\delta}_r = \wt{\mh}^{-1} (\ma^{\top} h + t^{-1} (\ma^{\top} s - c))$ and $\delta_r = \ov{\mv}^{1/2} \ma \hat{\delta}_r$ as defined in Algorithm~\ref{alg:robust-step}. 
Since Algorithm~\ref{alg:robust-step-two-sparse} maintains the invariant $(\ma^{\top} s - c)_E = \allzero$, by Lemma~\ref{lem:helpful_lemma_schur_complement},
\begin{equation}\label{eq:delta_r_two_sparse}
\delta_r = \delta'_r + \ov{\mv}^{1/2} \ma_{:,E} (\ov{\mh}_{E,E})^{-1} (\ma^{\top} h)_E.
\end{equation}
For any $e \in E$, the norm of $\delta_{r,e} - \delta'_{r,e}$ can be bounded by
\begin{align}\label{eq:delta_r_diff_bound}
\|\delta_{r,e} - \delta'_{r,e}\| = &~ \|\ov{\mv}_e^{1/2} (\ma_e)_{:,E} (\ov{\mh}_{e,e})^{-1} ((\ma_e)_{:,E})^{\top} h_e \| \notag \\
= &~ \|\mP_e \ov{\mv}_e^{-1/2} h_e\|
\leq \|h_e\|_{\ov{\mv}_e,*}.
\end{align}
where in the second step, we define a projection matrix $\mP_e \defeq \ov{\mv}_e^{1/2} (\ma_e)_{:,E} (\ov{\mh}_{e,e})^{-1} ((\ma_e)_{:,E})^{\top} \ov{\mv}_e^{1/2}$.

The spectral approximations and $\delta'_{r,e}=(\mI-\mP_e)\delta_{r,e}$, which follows from Eq.~\eqref{eq:AVR_delta_r_E_part} and Eq.~\eqref{eq:delta_r_two_sparse}, give
\[
\frac12\|\delta'_r\|^2\leq\zeta^2\leq2\|\delta'_r\|^2\leq2\|\delta_r\|^2.
\]
If $\zeta=0$, then $\delta'_r=0$, and setting $\mr=\mzero$ produces the deterministic mean update, which satisfies the stochastic-update bounds with the stated constants. Henceforth assume $\zeta>0$.

We first construct an auxiliary sampler for the analysis. All expectations and probabilities below are conditional on the operations before the sample step in Line~\ref{algline:sample}. Let $\tau$ be the first $k\in[C_0S]$ for which
\[
\max_{e\in E}\|\delta'_{r,e}\|
\left|C_0^{-1}\sum_{j=1}^{k}X_{j,e}-\frac{k}{C_0S}\right|
\geq\frac{\zeta}{2},
\]
and set $\tau=C_0S$ if no such $k$ exists. Define
\[
\widetilde r=\left(1-\frac{\tau}{C_0S}\right)\allone
+C_0^{-1}\sum_{j=1}^{\tau}X_j.
\]
In particular, $\widetilde r\geq0$, and $\widetilde r=r$ whenever $\tau=C_0S$.

For each $e\in E$, $C_0^{-1}\sum_{j=1}^{k}(X_{j,e}-1/S)$ is a martingale, and
\[
\E[\widetilde r_e]=1,\qquad
\Var(\widetilde r_e)
=\frac{\E[\tau](1-q_e/S)}{C_0^2Sq_e}
\leq\frac{1-q_e/S}{C_0q_e}.
\]
By \eqref{eq:sample_probability},
\[
q_e\geq\frac{\sqrt n\|\delta'_{r,e}\|^2}{\zeta^2}+\frac1{\sqrt n}
\geq\frac{2\|\delta'_{r,e}\|}{\zeta}.
\]
Therefore, after multiplying by $\|\delta'_{r,e}\|$, each martingale increment has absolute value at most $\zeta/(2C_0)$, and the sum of its conditional variances is at most $\zeta^2/(C_0\sqrt n)$. The definition of $\tau$ then gives
\[
\max_{e\in E}\|(\widetilde r_e-1)\delta'_{r,e}\|
\leq\frac{\zeta}{2}+\frac{\zeta}{2C_0}\leq\zeta.
\]
Moreover, by Freedman's inequality for martingales and a union bound,
\[
\Pr[\widetilde r\neq r]
\leq2n\exp\left(-\frac{C_0}{8(1/\sqrt n+1/12)}\right)
\leq2n(\rho/n)^{10}\leq\rho/4,
\]
where we used $C_0=100\eta^{-2}\log(n/\rho)$, $\eta\leq1$, and the parameter choices in Algorithm~\ref{alg:robust-step-two-sparse}.

Consider the auxiliary version of Algorithm~\ref{alg:robust-step-two-sparse} obtained by replacing $r$ with $\widetilde r$. Its $\delta_x$ is unchanged, and \eqref{eq:AVR_delta_r_E_part} shows that it maintains the same extra invariant. In the remainder of the correctness proof, $r$, $\mr$, and $\delta_s$ refer to this auxiliary version. We prove that $\delta_s$ is a $(c_0,c_1,c_2,c_3,\rho,\epsilon\alpha)$-valid stochastic update at $(t,h,\delta_r,\ov{\mv})$ (Definition~\ref{def:valid_stochastic_update}).

For the (Expectation) property, using \eqref{eq:delta_r_two_sparse} and $\E[\mr]=\mI$ we have
\[
\E[\delta_s]=
t \cdot \left(h - \ov{\mv} \ma_{:,E} (\ov{\mh}_{E,E})^{-1} (\ma^{\top} h)_E - \ov{\mv}^{1/2} \E[\mr] \delta'_r\right)
=t(h-\ov{\mv}^{1/2}\delta_r).
\]

For the (Maximum) property, the auxiliary sampler satisfies $\max_{e\in E}\|(r_e-1)\delta'_{r,e}\|\leq\zeta$ with probability $1$. Using \eqref{eq:delta_r_two_sparse}, for any $e\in E$,
\begin{align*}
\|\delta_{s,e}\|_{\ov{\mv}_e,*}
= &~ t\big\|\ov{\mv}_e^{-1/2}h_e-\delta_{r,e}-(r_e-1)\delta'_{r,e}\big\| \\
\leq &~ t\big(\|h_e\|_{\ov{\mv}_e,*}+\|\delta_{r,e}\|+\zeta\big) \\
\leq &~ 4t\big(\|h\|_{\ov{\mv},*}+\|\delta_r\|\big),
\end{align*}
where we used $\zeta\leq\sqrt2\|\delta_r\|$. So the (Maximum) property is satisfied with $c_0=4$.

For the (First moment) property, Eq.~\eqref{eq:AVR_delta_r_E_part} gives $\mP_e\delta'_{r,e}=0$, so Eq.~\eqref{eq:delta_r_two_sparse} implies $\delta'_{r,e}=(\mI-\mP_e)\delta_{r,e}$. Since $r_e\geq0$ and $\E[r_e]=1$,
\begin{align*}
\E[\|\delta_{s,e}\|_{\ov{\mv}_e,*}] = &~ t\E\big\|(\mI-\mP_e)\ov{\mv}_e^{-1/2}h_e-r_e\delta'_{r,e}\big\|_2 \\
\leq &~ t\big\|(\mI-\mP_e)\ov{\mv}_e^{-1/2}h_e\big\|_2+t\E[r_e]\|\delta'_{r,e}\|_2 \\
\leq &~ t \|h_e\|_{\ov{\mv}_e,*} + t \|\delta_{r,e}\|_{2},
\end{align*}
where the last step uses that $\mI-\mP_e$ is an orthogonal projection.

Using the inequality above, we can bound the sum of $\E[\|\delta_{s,e}\|_{\ov{\mv}_e,*}]$ over all $e \in E$ by Cauchy-Schwarz inequality,
\begin{align*}
\sum_{e \in E} \E[\|\delta_{s,e}\|_{\ov{\mv}_e,*}] \leq &~ t \sum_{e \in E} \|h_e\|_{\ov{\mv}_e,*} + t \sum_{e \in E} \|\delta_{r,e}\|_{2} 
\leq t \sqrt{n} \|h\|_{\ov{\mv},*} + t \sqrt{n} \|\delta_r\|_{2},
\end{align*}
so the (First moment) property is satisfied with $c_1 = 1$.

For the (Second moment) property, the auxiliary sampler satisfies $\Var(r_e)\leq(1-q_e/S)/(C_0q_e)$. Using the (Expectation) property and Eq.~\eqref{eq:sample_probability}, for any $u\in\R^n_{\geq 0}$ we have
\begin{align*}
\sum_{e \in E} u_e \E\|\delta_{s,e}\|^2_{\ov{\mv}_e,*}
= &~ t^2\sum_{e\in E}u_e\left(\|\ov{\mv}_e^{-1/2}h_e-\delta_{r,e}\|_2^2+\Var(r_e)\|\delta'_{r,e}\|_2^2\right) \\
\leq &~ 2t^2\|u\|(\|h\|_{\ov{\mv},*}^2+\|\delta_r\|^2)+\frac{t^2\zeta^2}{C_0\sqrt n}\sum_{e\in E}u_e \\
\leq &~ 64 t^2\|u\| (\|h\|_{\ov{\mv} ,*}^2+\|\delta_r\|^2),
\end{align*}
where we used $\sum_{e\in E}u_e\leq\sqrt n\|u\|$, $C_0^{-1}\leq1$, and $\zeta^2\leq2\|\delta_r\|^2$. Thus the (Second moment) property is satisfied with $c_2 = 64$.

The same (Expectation), (First moment), and (Second moment) calculations also apply to the original proportional sampler, since it is nonnegative, has expectation $1$, and satisfies $\Var(r_e)=(1-q_e/S)/(C_0q_e)$. These bounds do not condition on the two samplers agreeing, and will be used to bound the running time of the implemented algorithm.

Finally, for the (Deviation) property, define $\mb\defeq[\mb_{e_1}^{\top},\cdots,\mb_{e_n}^{\top}]^{\top}$, where $\mb_e$ is defined above. By the spectral approximations in Lemma~\ref{lem:perturbation_hessian}, for each $e_j\in E$,
\[
\sigma^{(j)}(\mb)\leq(1+\epsilon\alpha/2)^2\sigma^{(j)}(\ov{\mb})\leq4q_{e_j}.
\]
For the original proportional sampler, the matrix Chernoff bound therefore gives
\[
\Pr\left[\mb^\top\mr'\mb\not\approx_\eta\mb^\top\mb\right]
\leq2d\exp(-C_0\eta^2/48)\leq\rho/2,
\]
where $\mr'\defeq\diag(r_{e_1}\mI_2,\cdots,r_{e_n}\mI_2)$. Here we used $d\leq2n$, $\rho\leq1/16$, and $C_0\eta^2=100\log(n/\rho)$. The auxiliary sampler differs from the original sampler with probability at most $\rho/4$. Thus, by a union bound, the same matrix approximation holds for the auxiliary sampler with probability at least $1-3\rho/4$. On this event, we have
\begin{align*}
\|\ma^\top (\delta_s-t(h-\ov{\mv}^{1/2}\delta_r))\|_{\ma ^\top \ov{\mv} \ma ,*}
= &~ t\|\ma^\top \ov{\mv}^{1/2}(\mr-\mI) \delta'_r\|_{\ma ^\top \ov{\mv} \ma ,*}\\
= &~ t \left\|\mb^{\top} (\mr' - \mI) \mb \mm^{-1} (g_p + t^{-1} g_c) \right\|_{((\ma ^\top \ov{\mv} \ma)^{-1})_{V,V}} \\
= &~ t \left\|\mb^{\top} (\mr' - \mI) \mb \mm^{-1} (g_p + t^{-1} g_c) \right\|_{\mb^{\top} \mb ,*} \\
\leq &~ \eta (1 + \epsilon \alpha) t \left\|\mm^{-1} (g_p + t^{-1} g_c) \right\|_{\mb^{\top} \mb} \\
\leq &~ \eta (1 + \epsilon \alpha)^2 t \|\hat\delta_r\|_{\ma^\top \ov{\mv}\ma}.
\end{align*}
where the second step follows from \eqref{eq:AVR_delta_r_E_part} that $(\ma_e^{\top} \ov{\mv}_e^{1/2} \delta'_{r,e})_E = \allzero$ and \eqref{eq:AVR_delta_r_V_part} that $(\ma_e^{\top} \ov{\mv}_e^{1/2} \delta'_{r,e})_V = \mb_e^{\top} \mb_e \mm^{-1} (g_p + t^{-1} g_c)$, the third step follows from $((\ma ^\top \ov{\mv} \ma)^{-1})_{V,V} = \sc(\ov{\mh}, V)^{-1} = (\mb^{\top} \mb)^{-1}$, the fourth step follows from $\mb^\top\mr'\mb\approx_\eta\mb^\top\mb$, and the last step follows from part 2 of Fact~\ref{fact:schur}. So the (Deviation) property holds with $c_3 = 2$.

{\bf Sparsity of the implemented sampler.} If $\zeta=0$, then $\mr=\mzero$. Otherwise, since $\|\delta'_r\|^2/\zeta^2\leq2$ and $\sum_{j\in[n]}\sigma^{(j)}(\ov{\mb})=d$, the right-hand sides of Eq.~\eqref{eq:sample_probability} sum to at most $3\sqrt n+d$. Thus the prescribed overestimates can have total mass $\wt O(d+\sqrt n)$, and the number of non-zero entries in $\mr$ is at most $3C_0S$, where
\begin{equation*}
C_0S=\left\lceil C_0\sum_{e\in E}q_e\right\rceil
\leq\wt O\left(\eta^{-2}(d+\sqrt n)\log(n/\rho)\right). \qedhere
\end{equation*}
\end{proof}

% !TEX root = main.tex

\section{Data Structures for Two-Sparse Finite Sums}\label{sec:data_structures_two_sparse}
The goal of this section is to prove our main result \Cref{thm:two_sparse_finite_sum} by implementing Algorithm~\ref{alg:robust-step-two-sparse} using efficient data structures. In \Cref{sec:vector_maintenance} we present a vector maintenance data structure that is used to efficiently maintain $\ov{x}$ and $\ov{\mu}$. In \Cref{sec:combine_two_sparse} we prove \Cref{thm:two_sparse_finite_sum} by using the vector maintenance data structure and the dynamic spectral sparsifier of \Cref{sec:dynamic_sparsifier}.

\subsection{Vector Maintenance}\label{sec:vector_maintenance}
In this section, we present a data structure for maintaining a vector $\ov{x}^{(t)} \approx x^{(t)}$ for the IPM algorithm. Our data structure is similar to the vector maintenance data structure of \cite{blss20}. The main difference is that we maintain vectors of form $x^{(t)} = x^{(0)} + \sum_{k=1}^t \ma^{(k)} h^{(k)} + \sum_{k=1}^t \delta^{(k)}$, where $\ma^{(k)}$ is a two-sparse matrix that undergoes complete row updates, instead of just re-scaling operations considered in \cite{blss20}. To handle the two-sparse matrices efficiently, we build our vector maintenance data structure using the heavy hitter data structure of \cite{jkls25} specialized to two-sparse matrices.
\begin{theorem}[Vector Maintenance for Two-Sparse Matrices]\label{thm:vector_maintenance}
Let $x_i \in \R^{k_i}$ for $i \in [n]$ where $k_i \leq O(1)$, and let $x \in \R^N$ be the concatenation of all $x_i$ where $N = \sum_{i\in [n]} k_i$. For each $i \in [n]$, let $\phi_i$ be a self-concordant barrier with positive-definite Hessian evaluable in $O(1)$ time, and set $f_i=\nabla^2\phi_i$ and $f(x)=\diag(f_1(x_1),\cdots,f_n(x_n))$. Assume the iterates defined below lie in the barrier domains and satisfy $\|x_i^{(t)}-x_i^{(t-1)}\|_{f_i(x_i^{(t-1)})}\leq1/100$ for all $i,t$.
Let $\ma \in \R^{N\times d}$ be a dynamic matrix undergoing block updates, where the rows in each block collectively have nonzero entries in at most two columns. Let $0<\lambda_1\leq1$ be a uniform lower bound on the Rayleigh quotients of all internal heavy hitter Gram matrices on their nonzero accumulated query vectors, after whitening, deletion of marked rows, and the padding described in Lemma~\ref{lem:accumulated_sum}. Let $W_A$ be the maximum of $1$ and the magnitudes and reciprocal magnitudes of nonzero entries stored by these instances throughout the execution (Definition~\ref{def:W_A}).
There exists a randomized data structure that works against an adaptive adversary supporting the following operations:
\begin{itemize}
\item \textsc{Initialize}$(\ma \in \R^{N \times d}, \delta \in \R^N, x^{(0)} \in \R^N, \epsilon \in (0,0.1))$: Initializes with a two-sparse matrix $\ma \in \R^{N \times d}$, two vectors $\delta, x^{(0)} \in \R^N$, and an accuracy parameter $\epsilon$ in $\wt{O}(N (1+|\log\lambda_1|)^2 (1+\log W_A)^8)$ time.
\item \textsc{ChangeMat}$(i \in [n], \mb \in \R^{k_i \times d})$: Updates the rows of $\ma$ corresponding to $x_i$ to be $\mb$, which has nonzero entries in at most two columns, in $\wt{O}(k_i (1+|\log\lambda_1|)^2 (1+\log W_A)^6)$ time.
\item \textsc{ChangeVec}$(i \in [n], b \in \R^{k_i})$: Updates the entries of $\delta$ corresponding to $x_i$ to be $b$ in $\wt{O}(k_i (1+|\log\lambda_1|)^2 (1+\log W_A)^6)$ time.
\item \textsc{Query}$(h^{(t)} \in \R^d)$: For any $k \leq t$, let $\ma^{(k)}$ and $\delta^{(k)}$ denote the matrix $\ma$ and the vector $\delta$ during the $k$-th query. Define
\[
x^{(t)} = x^{(0)} + \sum_{k=1}^t \ma^{(k)} h^{(k)} + \sum_{k=1}^t \delta^{(k)}.
\]
Then w.h.p.~\textsc{Query} returns a vector $\ov{x}^{(t)} \in \R^N$ such that $\|\ov{x}^{(t)}_i - x^{(t)}_i\|_{f_i(x^{(t)}_i)}  \leq \epsilon$ for all $i \in [n]$, which is given in a compact representation of a set $I = \{i \in [n] \mid \ov{x}^{(t)}_i \neq \ov{x}^{(t-1)}_i\}$ and the corresponding vectors $\ov{x}^{(t)}_i$ for $i \in I$. The amortized cost of $\textsc{Query}$ is
\[
\wt{O}\left(\left[\sqrt N\,\epsilon^{-2}\left(\|\ma^{(t)}h^{(t)}\|_{f(x^{(t)})}^2+\|\delta^{(t)}\|_{f(x^{(t)})}^2\right)+d+\sqrt N\right](1+|\log\lambda_1|)^2(1+\log W_A)^8\right).
\]
\end{itemize}
\end{theorem}

The rest of this section is dedicated to proving \Cref{thm:vector_maintenance}. The proof of \Cref{thm:vector_maintenance} is similar to that of Theorem~8 of \cite{blss20}. We include a proof in this section for completeness. 

\subsubsection{Maintaining Accumulated Sum}
Similar to \cite{blss20}, we first design a data structure that maintains accumulated sums of the form $\sum_{k=1}^t (\ma^{(k)} h^{(k)} + \delta^{(k)})$, and detects the heavy entries of this accumulated vector using a heavy hitter data structure. The main difference between our Lemma~\ref{lem:accumulated_sum} and Lemma~36 of \cite{blss20} is again that we need to handle complete row updates to $\ma$ instead of just row scaling. We also need to maintain the vector $\delta$, since reading it in $O(N)$ time per query is too slow for our IPM.
\begin{lemma}[Maintaining Accumulated Sum]\label{lem:accumulated_sum}
For any dynamic two-sparse matrix $\ma\in\R^{N\times d}$, using the notation of \Cref{thm:vector_maintenance}, there exists a randomized data structure that works against an adaptive adversary and supports the following operations:
\begin{itemize}
\item \textsc{Initialize}$(\ma \in \R^{N \times d}, \delta \in \R^N)$: Initializes with a two-sparse matrix $\ma \in \R^{N \times d}$ and a vector $\delta \in \R^N$ in $\wt{O}(N (1+|\log\lambda_1|)^2 (1+\log W_A)^8)$ time.
\item \textsc{ChangeMat}$(i \in [N], a \in \R^d)$: Changes the $i$-th row of $\ma$ to the two-sparse vector $a$ in amortized $\wt{O}((1+|\log\lambda_1|)^2 (1+\log W_A)^6)$ time.
\item \textsc{ChangeVec}$(i \in [N], b \in \R)$: Changes the $i$-th entry of $\delta$ to $b$ in amortized $\wt{O}((1+|\log\lambda_1|)^2 (1+\log W_A)^6)$ time.
\item \textsc{Update}$(h \in \R^d)$: Processes a new vector $h$ in $O(d)$ time.
\item \textsc{MarkExact}$(i \in [N])$: Marks the $i$-th entry to be computed exactly in the next call to \textsc{Query} in amortized $\wt{O}((1+|\log\lambda_1|)^2 (1+\log W_A)^6)$ time.
\item \textsc{Query}$(\epsilon \in (0,0.1))$: Let $t$ denote the number of calls to \textsc{Update} since the last call to \textsc{Query}. For each $k \in [t]$, let $h^{(k)}$ be the vector in the $k$-th \textsc{Update}, and let $\ma^{(k)}$ and $\delta^{(k)}$ denote the values of $\ma$ and $\delta$ during that \textsc{Update}. Define a diagonal matrix $\mf \in \R^{N \times N}$ such that $\mf_{i,i} = 1$ if \textsc{MarkExact}$(i)$, \textsc{ChangeMat}$(i,\cdot)$, or \textsc{ChangeVec}$(i,\cdot)$ was called since the last \textsc{Query}, and $\mf_{i,i} = 0$ otherwise. Then w.h.p.~\textsc{Query} returns a vector $v \in \R^N$ such that
\[
v_i = \begin{cases}
\sum_{k=1}^t (\ma^{(k)} h^{(k)} + \delta^{(k)})_i & \text{ if } |\sum_{k=1}^t (\ma^{(k)} h^{(k)} + \delta^{(k)})_i| \geq \epsilon \text{ or } \mf_{i,i} = 1 \\
0 & \text{ otherwise.}
\end{cases}
\]
The amortized cost of $\textsc{Query}$ is
\[
\wt{O}\left(\epsilon^{-2}  \cdot \left( \|(\mI - \mf)\sum_{k=1}^t \ma^{(k)} h^{(k)}\|_2^2 +\|(\mI - \mf)\sum_{k=1}^t \delta^{(k)}\|_2^2 \right) + d (1+|\log\lambda_1|)^2(1+\log W_A)^6 \right).
\]
\item \textsc{ComputeExact}$(i \in [N])$: Let $w = \sum_{k=1}^t (\ma^{(k)} h^{(k)} + \delta^{(k)})$ be the vector approximated by the last call to \textsc{Query}. Returns the exact value $w_i$ in $\wt{O}(1)$ time.
\end{itemize}
\end{lemma}
\begin{proof}
The algorithm maintains an instance of the heavy hitter data structure from Theorem~7.1 of \cite{jkls25}, denoted as $D$. It also maintains a counter $t \in \mathbb{N}$ that records the number of calls to \textsc{Update} since the last \textsc{Query}, together with the following objects that are all reset after each \textsc{Query}:
\begin{itemize}
\item $\ma^{(0)} \in \R^{N \times d}$ and $\delta^{(0)} \in \R^N$ that equal the values of $\ma$ and $\delta$ at the time of the last \textsc{Query}. 
\item Vectors $h^{(1)}, \cdots, h^{(t)} \in \R^d$ which are the input vectors to \textsc{Update}, and vectors $\ov{h}^{(1)}, \cdots, \ov{h}^{(t)} \in \R^d$ such that $\ov{h}^{(k)} = \sum_{j=1}^k h^{(j)}$.
\item A diagonal matrix $\mf \in \R^{N\times N}$ as described in the lemma statement.
\item Sets $S_M^{(0)}, \cdots, S_M^{(t)}$ that are maintained as follows: For each $k \in [t]$, let $a_i^{(k)}$ denote the $i$-th row of $\ma$ during the $k$-th \textsc{Update}, and let $a_i^{(0)}$ and $a_i^{(t+1)}$ denote the $i$-th row of $\ma$ at the last and current \textsc{Query} respectively. For each $k \in [0:t]$, if $a_i^{(k+1)} \neq a_i^{(k)}$, the pair $(i \in [N], a_i^{(k+1)} \in \R^d)$ is stored in $S_M^{(k)}$.

Similarly, sets $S_v^{(0)}, \cdots, S_v^{(t)}$ store vector changes of form $(i\in [N], \delta_i^{(k+1)} \in \R)$.
\end{itemize}

We now describe each operation and analyze their correctness and time complexity.

{\bf Initialize.} In \textsc{Initialize}$(\ma, \delta)$, the algorithm sets $t = 0$, $\ov{h}^{(0)} = \allzero_d$, $\ma^{(0)} = \ma$, $\delta^{(0)} = \delta$, $\mf = \mzero_{N,N}$, and $S_M^{(0)} = S_v^{(0)} = \emptyset$. It also initializes the heavy hitter data structure $D$ by calling $D.\textsc{Initialize}(\ma,\allzero_N)$.

By Theorem~7.1 of \cite{jkls25}, \textsc{Initialize} takes amortized time $\wt{O}(N (1+|\log\lambda_1|)^2 (1+\log W_A)^8)$.

{\bf ChangeMat, ChangeVec, and MarkExact.} In \textsc{ChangeMat}$(i,a)$, the algorithm sets $\mf_{i,i} = 1$, and adds $(i,a)$ to the set $S_M^{(t)}$ to replace any existing pair with coordinate $i$. The operation \textsc{ChangeVec}$(i,b)$ is analogous. The operation \textsc{MarkExact}$(i)$ simply sets $\mf_{i,i} = 1$.

Each operation takes $O(1)$ worst-case time. We later show that its amortized running time is $\wt{O}((1+|\log\lambda_1|)^2 (1+\log W_A)^6)$, by charging part of the cost of \textsc{Query} to these operations.

{\bf Update.} In \textsc{Update}$(h)$, the algorithm sets $h^{(t+1)} = h$, computes $\ov{h}^{(t+1)} = \ov{h}^{(t)} + h$, initializes $S_M^{(t+1)} = S_v^{(t+1)} = \emptyset$, and increments $t$ to $t+1$. This operation takes $O(d)$ time.

{\bf ComputeExact.} 
The internal operation \textsc{ComputeCurrent}$(i)$ evaluates coordinate $i$ of the current accumulated sum for use within \textsc{Query}. It initializes $a_i$ and $\delta_i$ to be the $i$-th row and entry of $\ma^{(0)}$ and $\delta^{(0)}$ respectively, and sets $v_i =  a_i^{\top} \ov{h}^{(t)} + \delta_i \cdot t$. For each $k \in [0:t]$ such that $S_M^{(k)}$ contains a pair $(i, a_i^{(k+1)})$ or $S_v^{(k)}$ contains a pair $(i, \delta_i^{(k+1)})$, the algorithm updates $v_i$ to be
\[
v_i = v_i + (a_i^{(k+1)} - a_i)^{\top} (\ov{h}^{(t)} - \ov{h}^{(k)}) + (\delta_i^{(k+1)} - \delta_i) \cdot (t-k),
\]
and then sets $a_i = a_i^{(k+1)}$ and $\delta_i = \delta_i^{(k+1)}$. It is straightforward to see that $v_i = \sum_{k=1}^t (\ma^{(k)} h^{(k)} + \delta^{(k)})_i$.

This internal operation runs in $O(1+s_i)$ time, where $s_i$ is the number of $\textsc{ChangeMat}$ or $\textsc{ChangeVec}$ calls on $i$ since the last query. Each query evaluates a marked coordinate at most twice, so its $O(s_i)$ cost is charged to these changes.

{\bf Query.} In \textsc{Query}$(\epsilon)$, the algorithm initializes $v =\allzero_N$. 
For all $i$ with $\mf_{i,i} =1$, it computes $v_i$ exactly by $v_i = \textsc{ComputeCurrent}(i)$, and removes row $i$ from $D$ by calling $D.\textsc{Delete}(i)$. To preserve a positive lower Rayleigh-quotient bound, it temporarily inserts the $d$ rows of $\epsilon\mI_d/[4(1+\|\ov h^{(t)}\|_2)]$ into $D$. It then calls $D.\textsc{QueryHeavy}(\ov{h}^{(t)}, \epsilon/2)$, retains the original row indices to obtain a set $I \subseteq [N]$ of heavy entries, and deletes the padding rows. It then lets $I = I \cup \{i \in [N] \mid t |\delta^{(0)}_i| \geq \epsilon/2\}$, and computes $v_i$ exactly for all $i \in I$ by $v_i = \textsc{ComputeCurrent}(i)$. It then sets $v_i=0$ for every $i\in I$ with $\mf_{i,i}=0$ and $|v_i|<\epsilon$.

Next, for each $i$ with $\mf_{i,i} = 1$, the algorithm finds the largest $k \in [0:t]$ where $S_M^{(k)}$ contains a pair $(i, a_i^{(k+1)})$, calls $D.\textsc{Insert}(a_i^{(k+1)})$, and also updates the $i$-th row of $\ma^{(0)}$ to be $a_i^{(k+1)}$. If no such $k$ exists, it instead calls $D.\textsc{Insert}(a_i^{(0)})$ and leaves the $i$-th row of $\ma^{(0)}$ unchanged. Similarly the algorithm also updates $\delta^{(0)}$ using the sets $\{S_v^{(k)}\}_{k\in [0:t]}$. Before resetting, the algorithm saves $T=t$, $g=\ov{h}^{(t)}$, and $J=\{i:\mf_{i,i}=1\}$, and caches the exact accumulated value $w_i=v_i$ for each $i\in J$. It then resets $t=0$, $\mf=\mzero_{N\times N}$, and $S_M^{(0)}=S_v^{(0)}=\emptyset$, and outputs $v$. Until the next query, \textsc{ComputeExact}$(i)$ returns the cached value if $i\in J$, and $(a_i^{(0)})^\top g+T\delta_i^{(0)}$ otherwise, where $a_i^{(0)}$ is the $i$-th row of the stored matrix $\ma^{(0)}$. These calls take $O(1)$ time because each row is two-sparse and $\ma^{(0)},\delta^{(0)}$ remain unchanged between queries.

The correctness of \textsc{Query} follows from a case analysis: any $i \in [N]$ with $|\sum_{k=1}^t (\ma^{(k)} h^{(k)} + \delta^{(k)})|_i \geq \epsilon$ is detected either because (1) it was explicitly updated and so $\mf_{i,i} = 1$, or because (2) $\mf_{i,i} = 0$, and $|\sum_{k=1}^t \ma^{(k)} h^{(k)}|_i = |\ma^{(0)} \ov{h}^{(t)}|_i \geq \epsilon/2$, which is detected by $D.\textsc{QueryHeavy}(\ov{h}^{(t)}, \epsilon/2)$, or because (3) $\mf_{i,i} = 0$, and $|\sum_{k=1}^t \delta^{(k)}|_i = t |\delta^{(1)}_i| \geq \epsilon/2$, which is also detected explicitly by the algorithm. Finally, all such $v_i$ entries are computed exactly by \textsc{ComputeCurrent}.

The padded matrix has squared smallest singular value at least $\epsilon^2/[16(1+\|\ov h^{(t)}\|_2)^2]$. Its padding contributes at most $\epsilon^2/16$ to the squared query norm, so no padding coordinate reaches the threshold $\epsilon/2$ and the additional query-energy cost is $O(1)$.
The runtime of \textsc{Query} has three parts: (1) For every $i$ with $\mf_{i,i} = 1$, the algorithm calls \textsc{ComputeCurrent}, $D.\textsc{Delete}$, $D.\textsc{Insert}$, and updates $\ma^{(0)}$ and $\delta^{(0)}$, and by Theorem 7.1 of \cite{jkls25} all these computations can be performed in $(1+s_i) \cdot \wt{O}((1+|\log\lambda_1|)^2 (1+\log W_A)^6)$ time, which is charged to the corresponding \textsc{ChangeMat}, \textsc{ChangeVec}, and \textsc{MarkExact} operations. (2) Including the $d$ padding insertions and deletions, the amortized cost of $D.\textsc{QueryHeavy}$ is $\wt{O}(\epsilon^{-2} \|(\mI - \mf)\sum_{k=1}^t \ma^{(k)} h^{(k)}\|_2^2 + d (1+|\log\lambda_1|)^2(1+\log W_A)^6)$ by Theorem 7.1 of \cite{jkls25}. (3) The time to call \textsc{ComputeCurrent} for $i$ with $\mf_{i,i}=0$ and $t |\delta^{(0)}_i| \geq \epsilon/2$ is $O(\epsilon^{-2} \|(\mI - \mf)\sum_{k=1}^t \delta^{(k)}\|_2^2)$. Saving $T,g,J$ and the cached values takes $O(d+|J|)$ time, which is covered by the preceding charges. Summing these time costs gives the claimed time complexity in the lemma statement.
\end{proof}

Both Lemma~\ref{lem:accumulated_sum} and \Cref{thm:vector_maintenance} also allow $\delta$ to be multiplied by a positive scalar supplied with each \textsc{Update} or \textsc{Query}. Whenever $t$, $t-k$, or the saved counter $T$ multiplies $\delta$, replace it by the corresponding sum of these scalars, including in \textsc{ComputeExact}. The same correctness and running time guarantees hold, with $O(1)$ additional time per update.

\subsubsection{Vector Maintenance}
In this section we prove \Cref{thm:vector_maintenance} using Lemma~\ref{lem:accumulated_sum}. The proof closely follows that of Theorem~8 of \cite{blss20}. In particular, our Lemma~\ref{lem:accumulated_sum} supports the same set of operations as Lemma~36 of \cite{blss20} except that we support complete row changes in \textsc{ChangeMat} and \textsc{ChangeVec}, rather than the row scaling operation of \cite{blss20}. For simplicity, we omit a full algorithmic description, and instead we only describe the high-level ideas of the algorithm and the modifications needed to replace \textsc{Scale} with \textsc{ChangeMat} and \textsc{ChangeVec}.
\begin{proof}[Proof of \Cref{thm:vector_maintenance}]
We first restate the high-level ideas of the algorithm in Theorem~8 of \cite{blss20} in order to introduce the notations needed to describe our modifications. 
Recall that the goal of the algorithm is to maintain an approximation to $x^{(t)} = x^{(0)} + \sum_{k=1}^t \ma^{(k)} h^{(k)} + \sum_{k=1}^t \delta^{(k)}$. The algorithm restarts after every $\lceil\sqrt N\rceil$ queries. Each reinitialization costs $\wt{O}(N(1+|\log\lambda_1|)^2(1+\log W_A)^8)$, contributing $\wt{O}(\sqrt N(1+|\log\lambda_1|)^2(1+\log W_A)^8)$ amortized time per query. It therefore suffices to describe an interval of at most $\lceil\sqrt N\rceil$ queries. The algorithm maintains $(\lceil \log N \rceil+1)$ partial sum data structures of Lemma~\ref{lem:accumulated_sum} (in \cite{blss20} partial sums are maintained using their Lemma~36), denoted as $D^{(0)},\cdots,D^{(\lceil \log N \rceil)}$. In addition, for any $\ell \in [0:\lceil \log N \rceil]$, the algorithm also maintains a block diagonal matrix $\mz^{(\ell)}\in \R^{N \times N}$ and a set $F^{(\ell)} \subseteq [n]$ of changed blocks for each $D^{(\ell)}$. Write $\mz^{(\ell,k)}$ for the value of $\mz^{(\ell)}$ during the $k$-th query. Levels with $2^\ell>\lceil\sqrt N\rceil$ are not queried before a restart. After $t$ queries, each $D^{(\ell)}$ maintains the partial sum
\[
\sum_{k = t' - 2^{\ell} + 1}^{t'} (\ov{\ma}^{(\ell,k)} h^{(k)} + \ov{\delta}^{(\ell,k)}), \text{ where } \ov{\ma}^{(\ell,k)} = \mz^{(\ell,k)} \ma^{(k)},~\ov{\delta}^{(\ell,k)} = \mz^{(\ell,k)} \delta^{(k)},~  t' = 2^{\ell} \cdot \lfloor t/2^{\ell} \rfloor,
\]
and each unmarked block satisfies $(\mz_i^{(\ell,k)})^\top\mz_i^{(\ell,k)}\approx_{1/2}f_i(x_i^{(k)})$. At each query, the algorithm detects all $i \in [n]$ where one of its corresponding $k_i$ entries in the maintained partial sums has absolute value greater than $\epsilon/[4k_i(\lceil\log N\rceil+1)]$. Each block returned by a queried instance is evaluated exactly, and $\ov{x}_i$ is replaced by $x_i$ only if $\|x_i-\ov{x}_i\|_{f_i(\ov{x}_i)}\geq\epsilon/4$.

Next we describe the modifications needed to replace the \textsc{Scale} operation in \cite{blss20} with \textsc{ChangeMat} and \textsc{ChangeVec}. The modifications appear in two places. First, to support \textsc{ChangeMat}$(i \in [n], \mb \in \R^{k_i \times d})$, we call $D^{(\ell)}.\textsc{ChangeMat}$ for every $\ell \in [0:\lceil \log N \rceil]$ to update the $k_i$ rows to be $\mz^{(\ell)}_i \mb \in \R^{k_i \times d}$. Since $\mb$ has nonzero entries in at most two columns, every row of $\mz^{(\ell)}_i\mb$ is two-sparse. The operation \textsc{ChangeVec} is supported analogously. Second, whenever $\ov{x}_i$ changes, we put $i$ in every $F^{(\ell)}$ and call \textsc{MarkExact} on its rows in every $D^{(\ell)}$. After that instance's next query, we set $\mz^{(\ell)}_i=f_i(\ov{x}_i)^{1/2}$ using \textsc{ChangeMat} and \textsc{ChangeVec}, and remove $i$ from $F^{(\ell)}$.

For an unmarked block, the stored metric is $f_i(\ov{x}_i)$. At its last exact evaluation the residual was less than $\epsilon/4$, or it was output and the residual became zero. The subsequent interval decomposes into at most $2(\lceil\log N\rceil+1)$ dyadic pieces; if none triggers an exact evaluation, the detection thresholds bound its additional displacement in this metric by $\epsilon/2$. Thus its residual after a query is at most $3\epsilon/4$. The small-step assumption bounds the displacement before the next query by $3\epsilon/4+1/[100(1-3\epsilon/4)]<1/10$. Consequently, Lemma~\ref{lem:hessiansc} gives $(9/10)^2f_i(\ov{x}_i)\preceq f_i(x_i)\preceq(10/9)^2f_i(\ov{x}_i)$, proving the stored-metric invariant and an error of at most $5\epsilon/6<\epsilon$ in the current metric.
For the cost, Cauchy--Schwarz bounds each length-$2^\ell$ accumulated squared norm by $2^\ell$ times the sum of the individual squared norms. The queried intervals at each level are disjoint, and $\sum_{\ell:\,2^\ell\leq\lceil\sqrt N\rceil}2^\ell<2\lceil\sqrt N\rceil$. Applying Lemma~\ref{lem:accumulated_sum} and the metric comparison therefore gives the stated $\sqrt N\,\epsilon^{-2}$ energy charge. Each output also costs a block refresh at all levels; the $\epsilon/4$ displacement test and the same Cauchy--Schwarz bound charge these outputs to this energy term. Explicit matrix/vector changes are charged to their update operations, and rebuilds supply the remaining $\sqrt N$ term.
\end{proof}
The same construction supports externally supplied block metrics that are fixed between explicit changes: on a metric change, refresh the affected block exactly and update its whitened rows and vector entries in every instance. Each such change is charged at the block-update cost; between changes the metric is fixed, so this variant needs no self-concordance or small-step assumption.

\subsection{Implementing IPM using Data Structures}\label{sec:combine_two_sparse}
In this section we prove our main result \Cref{thm:two_sparse_finite_sum} by using the vector maintenance data structure from \Cref{thm:vector_maintenance} and the dynamic spectral sparsifier from \Cref{thm:spectral_sparsification_two_sparse} to implement \textsc{RobustStep} of Algorithm~\ref{alg:robust-step-two-sparse}. 
\begin{theorem}[Two-Sparse Finite Sums Implemented with Data Structures]\label{thm:two_sparse_implementation}
Consider running Algorithm~\ref{alg:IPM-meta} on input $(x^{\init},s^{\init},t^{\init},t^{\mathrm{end}})$, where $(x^{\init},s^{\init},t^{\init})$ is $(\epsilon,\epsilon\alpha)$-centered, $(\ma^\top s^{\init}-c)_E=\allzero$, $\nabla^2\phi(x^{\init})\preceq\Gamma\mI$, $\operatorname{rad}(K_e)\leq R$ for all $e\in E$, $\Gamma\geq1$, $\Psi^{t^{\init}}(x^{\init},s^{\init})\leq128n/\alpha$, and $0<\epsilon\leq\min\{1,2^{-20}/\log\nu\}$, and \textsc{RobustStep} is implemented by Algorithm~\ref{alg:robust-step-two-sparse}. Then  Algorithm~\ref{alg:IPM-meta} outputs $(x^{\mathrm{end}},s^{\mathrm{end}})$ such that $(x^{\mathrm{end}},s^{\mathrm{end}},t^{\mathrm{end}})$ is $(\epsilon,\epsilon \alpha)$-centered
in expected time
\[
    \widetilde{O}\!\left(\frac1{\epsilon^3}\left(d \sqrt{n} + n\right)\cdot
    \polylog\left(\frac{R\Gamma}{\epsilon}
    \left(\frac{t^{\mathrmend}}{t^{\init}}+\frac{t^{\init}}{t^{\mathrmend}}\right)\right)\right).
\]
\end{theorem}
\begin{proof}
We first explain how to apply the path-following analysis to the implemented sampler. By \Cref{thm:correctness_two_sparse_ipm}, each call to Algorithm~\ref{alg:robust-step-two-sparse} can be coupled to an auxiliary call satisfying the requirements of Algorithm~\ref{alg:robust-step}, with disagreement probability at most $\rho/4$.

At the beginning of each phase, imagine that we start an auxiliary execution at the same iterate as the implemented algorithm. Couple their updates as long as their previous operations agree. After the first disagreement, continue the auxiliary execution at its own iterates. Since a phase contains at most $\lceil\epsilon\sqrt{\nu}/\kappa\rceil$ iterations, the probability of a disagreement during the phase is at most
\[
\frac{\rho}{4}\left\lceil\frac{\epsilon\sqrt{\nu}}{\kappa}\right\rceil
\leq\frac{\epsilon+\rho}{4}.
\]
By Lemma~\ref{lem:IPM-meta-revert-probability}, the implemented phase therefore completes without triggering Line~\ref{lin:reset-trigger} with probability at least
\[
\frac14-\frac{\epsilon+\rho}{4},
\]
which is bounded below by a positive constant. Moreover, every phase accepted by the implemented algorithm satisfies the centrality and feasibility conditions checked by $p_1,p_2$, regardless of whether the two executions agree. The primal update is unchanged by the auxiliary construction. Therefore, the proof of \Cref{thm:IPM-main} gives the same bound on the expected number of attempted phases, up to a constant factor.

At the beginning of each attempted phase, initialize the maintained state from $(\hat x,\hat s,\hat t)$, resetting all accumulated histories and refresh counters. This costs $\wt{O}(n+d)$ per attempted phase, which is absorbed in the final bound using the expected number of attempted phases.

We bound the cost of each attempted phase using the implemented algorithm, conditional on the previous phases. This does not require the cost of a phase to be independent of its acceptance. Thus, the expected total running time of Algorithm~\ref{alg:IPM-meta} is
\begin{equation}\label{eq:two_sparse_implementation_1}
O\left(\frac{\mathcal{T} \sqrt{n}}{\epsilon^3}\cdot \left|\log\frac{t^{\mathrmend}}{t^{\init}}\right|\right),
\end{equation}
plus $\wt{O}(n+d)$ per attempted phase, where $\mathcal{T}$ is the expected amortized time of \textsc{RobustStep} (Algorithm~\ref{alg:robust-step-two-sparse}), since $\nu \leq O(n)$, and it's easy to see that the time to compute $p_1,p_2$ in Line~\ref{lin:checking_satisfied} of Algorithm~\ref{alg:IPM-meta} is dominated by the time of \textsc{RobustStep}.

Next we bound the amortized time of \textsc{RobustStep}. By Lemma~\ref{lem:self-concordant-Hessian-lower} and Lemma~\ref{lem:hessian_upper_bound}, we have
\[
R^{-2}\mI\preceq\nabla^2\phi(x)
\preceq O\left(\nu^8n^4\Gamma
\max\left\{\frac{t}{t^{\init}},\frac{t^{\init}}t\right\}^{2}\right)\mI.
\]
The Schur complement and its maintained spectral approximation are also bounded below by $\Omega(R^{-2})\mI$. The energy bound in Step 4 below gives $\|\mm^{-1}g_p\|_2\leq O(R)\|\mm^{-1}g_p\|_{\mm}=O(R\alpha)$, so each accumulated heavy hitter query over at most $\lceil\sqrt N\rceil$ iterations has $\|\ov h^{(t)}\|_2=O(R\alpha\sqrt N)$. The detection thresholds are $\Theta(\alpha/(1+\log N))$, so the reciprocal padding coefficients are $\wt O(R\sqrt N+\alpha^{-1})$. The original rows use $\ov{\mb}_e$, whose magnitude parameters are bounded by Lemma~\ref{lem:perturbation_hessian}. Thus the padding lower bound in Lemma~\ref{lem:accumulated_sum}, $\alpha=2^{-20}\epsilon^2$, and the block implementations below bound the numerical factors in the data-structure runtimes by
\[
\polylog\left(\frac{R\Gamma}{\epsilon}
\left(\frac{t^{\mathrmend}}{t^{\init}}+\frac{t^{\init}}{t^{\mathrmend}}\right)\right).
\]
We suppress these common factors in the per-iteration bounds below and restore them in the total running time.

We denote the variables in the $i$-th iteration of \textsc{RobustStep} with the superscript $^{(i)}$. We define the sparsity of the update to $\ov{x}$ and $\ov{\mu}$ in the $i$-th iteration as
\[
s^{(i)} \defeq |\{e: \ov{x}_e^{(i)} \neq \ov{x}_e^{(i-1)}\}| + |\{e: \ov{\mu}_e^{(i)} \neq \ov{\mu}_e^{(i-1)}\}|.
\]
We first analyze the running time of the $i$-th iteration of \textsc{RobustStep} as a function of $s^{(i)}$, and later prove upper bounds on $s^{(i)}$. We divide \textsc{RobustStep} (Algorithm~\ref{alg:robust-step-two-sparse}) into four steps, and implement them using different data structures:
\begin{enumerate}
\item Compute $g_p$ and $g_c$ (Line~\ref{algline:g_start} to \ref{algline:g_end}): This step is computed directly using the sparsity guarantees.
\item Compute $\mm^{-1} g_p$ and $\mm^{-1} g_c$: These two vectors are used to compute $\delta'_r$, $\delta_x$, and $\delta_s$. They are computed using the dynamic spectral sparsifier from \Cref{thm:spectral_sparsification_two_sparse}.
\item Compute sampling matrix $\mr$ (Line~\ref{algline:inverse} to \ref{algline:sample}): This step uses the leverage score overestimates given by \Cref{thm:spectral_sparsification_two_sparse}, and the sampler on two-sparse matrices from Theorem~7.1 of \cite{jkls25}.
\item Compute $\delta_x$ and $\delta_s$ (Line~\ref{algline:delta_x} and \ref{algline:delta_s}): This step uses the vector maintenance data structure of \Cref{sec:vector_maintenance}.
\end{enumerate}
Next we describe the four steps in detail, and analyze their running time.

{\bf Step 1.} Given the updates to $\ov{x}$ and $\ov{\mu}$, we first compute the updates to $\mv$, $\ov{\mv}$, $\ov{\mb}$, $\ov{\gamma}$, $h$, and $\ov{\mh}$. By the definitions of $\mv$ in Algorithm~\ref{alg:robust-step-two-sparse}, $|\{e : \mv_e^{(i)} \neq \mv_e^{(i-1)}\}| \leq s^{(i)}$. Analogous sparsity guarantees hold for $\ov{\gamma}$, $h$, $\ov{\mv}$, and $\ov{\mb}$ with their common scalar factor omitted. We maintain the scalar $\sum_{e\in E}\exp(2\lambda\ov{\gamma}_e)$ separately, updating it in $O(s^{(i)})$ time. Furthermore, by Lemma~\ref{lem:block_structure_two_sparse}, at most $s^{(i)}$ diagonal entries of $\ov{\mh}_{E,E}^{(i)}$ differ from those of $\ov{\mh}_{E,E}^{(i-1)}$, and at most $s^{(i)}$ rows of $\ov{\mh}_{E,V}^{(i)}$ differ from $\ov{\mh}_{E,V}^{(i-1)}$. So the updates to these variables can all be computed in $O(s^{(i)})$ time.

To compute $g_p$, the algorithm maintains the unnormalized versions of $\ma^\top h$ and $\ov{\mh}_{V,E}(\ov{\mh}_{E,E})^{-1}(\ma^\top h)_E$. These vectors can be updated in $O(s^{(i)})$ time. Applying the common normalization factor to their difference in $\R^V$ gives $g_p$ in $O(d)$ time.

To compute $g_c$, note that the update to $g_c$ is
\begin{align*}
g_c^{(i)} - g_c^{(i-1)} = &~ (\ma^{\top} \delta_s^{(i-1)})_V \\
= &~ t^{(i-1)} \cdot \Big( (\ma^{\top} h^{(i-1)})_V - \ov{\mh}^{(i-1)}_{V,E} (\ov{\mh}^{(i-1)}_{E,E})^{-1} (\ma^{\top} h^{(i-1)})_E \\
&\qquad\qquad - \ma_{:,V}^{\top} (\ov{\mv}^{(i-1)})^{1/2} \mr^{(i-1)} \delta'^{(i-1)}_r\Big).
\end{align*}
The difference of the first two terms is the already computed $g_p^{(i-1)}$, and since $\mr^{(i-1)}$ has $\wt{O}(d + \sqrt{n})$ non-zero entries (see \Cref{thm:correctness_two_sparse_ipm}), the last term $\ma_{:,V}^{\top} (\ov{\mv}^{(i-1)})^{1/2} \mr^{(i-1)} \delta'^{(i-1)}_r$ can be computed in $\wt{O}(d + \sqrt{n})$ time.

In summary, Step 1 takes $\wt{O}(s^{(i)} + d + \sqrt{n})$ time. 

{\bf Step 2.} In the first iteration, the algorithm initializes the dynamic spectral sparsifier from \Cref{thm:spectral_sparsification_two_sparse} with $\ov{\mb}^{(1)}$. In the $i$-th iteration, the algorithm updates at most $2s^{(i)}$ rows of $\ov{\mb}$, which takes $\wt{O}(s^{(i)})$ time. The algorithm then uses \textsc{Sparsify} of \Cref{thm:spectral_sparsification_two_sparse} to compute a $\wt{O}(d)$-sparse vector $w$ such that $\ov{\mb}^{\top} \mw \ov{\mb} \approx_{\epsilon\alpha/64} \ov{\mb}^{\top} \ov{\mb}$ in $\wt{O}(d)$ time, and there is an additional $\wt{O}(n)$ time required across all calls to Sparsify. Following a similar reduction to Lemma~7.8 of \cite{jkls25}, with a sufficiently small positive multiple of the identity added using the eigenvalue bounds above, we apply the M-matrix solver (see Theorem~4.5 of \cite{ds08} and \cite{st04}) to obtain a fixed symmetric positive-definite linear approximation to $(\ov{\mb}^{\top}\mw\ov{\mb})^{-1}$ with accuracy $\epsilon\alpha/32$. Denote this map by $\mm^{-1}$ and use it for all inverse products in this iteration. Then $\mm\approx_{\epsilon\alpha/8}\ov{\mb}^{\top}\ov{\mb}$, and we can compute $\mm^{-1}g_p$ and $\mm^{-1}g_c$ in $\wt{O}(d)$ time.

In summary, Step 2 takes $\wt{O}(s^{(i)} + d + \sqrt{n})$ amortized time.

{\bf Step 3.} Since the non-zero rows of $\ma_{:,V}$ and $\ma_{:,E}$ are disjoint, $\ma_{:,V} - \ma_{:,E} (\ov{\mh}_{E,E})^{-1} \ov{\mh}_{E,V}$ has at most two non-zero entries per row. Since $\ov{\mv}$ is a block diagonal matrix, and by the definition of $\ma$, the matrix $\ov{\mv}^{1/2} (\ma_{:,V} - \ma_{:,E} (\ov{\mh}_{E,E})^{-1} \ov{\mh}_{E,V})$ also has at most two non-zero entries per row. So initialize the sampler data structure for two-sparse matrices from Theorem 7.1 of \cite{jkls25} with $\ov{\mb}$, and using the leverage score overestimates of $\ov{\mb}$ given by \Cref{thm:spectral_sparsification_two_sparse}, we can compute the sampling matrix $\mr$ in amortized $\wt{O}(d + \sqrt{n})$ time per iteration.

Compute $\zeta^2=(g_p+t^{-1}g_c)^\top\mm^{-1}(g_p+t^{-1}g_c)$ in $O(d)$ time using the two inverse products already computed. If $\zeta=0$, skip sampling. Otherwise, the data structure implements the proportional sampler in Line~\ref{algline:sample}, using $2\sqrt n\|\ov{\mb}_e\mm^{-1}(g_p+t^{-1}g_c)\|^2/\zeta^2$ for the direction term in $q_e$, together with $1/\sqrt n$ and the leverage-score overestimates. By Lemma~\ref{lem:perturbation_hessian} and the spectral approximation of $\mm$, this satisfies Eq.~\eqref{eq:sample_probability}, and the total mass is $\wt O(d+\sqrt n)$. The sampling probabilities and inverse weights use the same chosen $q_e$. The auxiliary sampler in the proof of \Cref{thm:correctness_two_sparse_ipm} is used only for the analysis and is never implemented.

{\bf Step 4.} We first describe how the algorithm computes the update to $\ov{x}$ from $\delta_x$. Recall that $\delta_{x} = \ma_{:,E} (\ov{\mh}_{E,E})^{-1} (\ma^{\top} h)_E + \Big(\ma_{:,V} - \ma_{:,E} (\ov{\mh}_{E,E})^{-1} \ov{\mh}_{E,V}\Big) \mm^{-1} g_p$. We instantiate the vector maintenance data structure from \Cref{thm:vector_maintenance} with accuracy $\alpha/4$, where the function $f_i$ is set to be $\nabla^2\phi_i$, the two-sparse matrix $\ma$ is set to be $\ma_{:,V} - \ma_{:,E} (\ov{\mh}_{E,E})^{-1} \ov{\mh}_{E,V}$, the query vector $h$ is set to be $\mm^{-1} g_p$, and the vector $\delta$ that undergoes sparse update is set to be $\ma_{:,E} (\ov{\mh}_{E,E})^{-1} (\ma^{\top} h)_E$ with the common scalar factor of $h$ omitted. This factor is supplied at each query. Each block of the maintained matrix is supported on the two endpoints of its edge. Initialization takes $\wt{O}(n)$ time. Since in the $i$-th iteration there are at most $O(s^{(i)})$ row updates to $\ma_{:,V} - \ma_{:,E} (\ov{\mh}_{E,E})^{-1} \ov{\mh}_{E,V}$ and at most $O(s^{(i)})$ entry updates to $\ma_{:,E} (\ov{\mh}_{E,E})^{-1} (\ma^{\top} h)_E$ omitting the common scalar factor, the cost of \textsc{ChangeMat} and \textsc{ChangeVec} is bounded by $O(s^{(i)})$. The amortized cost of \textsc{Query} is bounded by $\wt{O}(d+\sqrt n+\sqrt n\,\alpha^{-2}(\|\ma_{:,E} (\ov{\mh}_{E,E})^{-1} (\ma^{\top} h)_E\|_{\mv}^2 + \|(\ma_{:,V} - \ma_{:,E} (\ov{\mh}_{E,E})^{-1} \ov{\mh}_{E,V}) \mm^{-1} g_p\|_{\mv}^2))$. Here self-concordance compares the query metric $\nabla^2\phi(x+\delta_x)$ with $\mv$ within a constant factor, using $\|\ov{x}_i-x_i\|_{\mv_i}<\alpha$ and the bounds below, which also imply the theorem's small-step assumption. The norms are bounded as follows:
\[
\|\ma_{:,E} (\ov{\mh}_{E,E})^{-1} (\ma^{\top} h)_E\|_{\mv}
\leq \sqrt{1+\epsilon}\|(\ma^\top h)_E\|_{(\ov{\mh}_{E,E})^{-1}}
\leq \sqrt{1+\epsilon}\|h\|_{\ov{\mv}^{-1}}
\leq (1+\epsilon)\|h\|_{\mv^{-1}}
\]
and
\begin{align*}
&\|(\ma_{:,V} - \ma_{:,E} (\ov{\mh}_{E,E})^{-1} \ov{\mh}_{E,V}) \mm^{-1} g_p\|_{\mv}\\
&\leq \sqrt{1+\epsilon}\|\mm^{-1}g_p\|_{\sc(\ov{\mh},V)}
\leq 2\sqrt{1+\epsilon}\|g_p\|_{\sc(\ov{\mh},V)^{-1}}
\leq 2(1+\epsilon)\|h\|_{\mv^{-1}},
\end{align*}
where the first inequality uses $\ov{\mv}\approx_\epsilon\mv$ and the identity
\begin{align*}
&~ (\ma_{:,V} - \ma_{:,E} (\ov{\mh}_{E,E})^{-1} \ov{\mh}_{E,V})^{\top} \ov{\mv} (\ma_{:,V} - \ma_{:,E} (\ov{\mh}_{E,E})^{-1} \ov{\mh}_{E,V}) \\
= &~ \ov{\mh}_{V,V} - \ov{\mh}_{V,E} (\ov{\mh}_{E,E})^{-1} \ov{\mh}_{E,V} 
= \sc(\ov{\mh},V).
\end{align*}
The second inequality uses $\sc(\ov{\mh},V)/2\preceq\mm\preceq2\sc(\ov{\mh},V)$, which follows from $\mm\approx_\epsilon\ov{\mb}^\top\ov{\mb}$, Lemma~\ref{lem:perturbation_hessian}, and the parameter choices in Algorithm~\ref{alg:robust-step-two-sparse}. The last inequality follows from Fact~\ref{fact:schur} and $\ov{\mh}=\ma^\top\ov{\mv}\ma$. Since $\|h\|_{\mv^{-1}}\leq\sqrt{1+\epsilon\alpha/8}\,\|h\|_{\ov{\mv}^{-1}}\leq\sqrt{1+\epsilon\alpha/8}\,\alpha$ by Lemma~\ref{lem:basic-step-size-bounds} applied with metric $\ov{\mv}$, the amortized query cost is $\wt{O}(d+\sqrt n)$, and the total amortized time to update $\ov{x}$ is $\wt{O}(s^{(i)} + d + \sqrt{n})$.

For this application, the heavy hitter data structure detects the matrix contribution using $\ov{\mb}_e$ for each block. By $\ov{\mv}_e\approx_{\epsilon}\mv_e$ and the blockwise Schur-complement approximation in Lemma~\ref{lem:perturbation_hessian}, its block norm is within constant factors of the required weighted block norm. We reduce the detection threshold by a constant factor and compute each detected block exactly using the original accumulated sums. Changes to a matrix block or its weight mark the entire block exact; its stored block is replaced at the end of the next \textsc{Query}. This changes the running time by constant factors only.

To update $\ov{s}$ from $\delta_s$, maintain $\|(\ov{s}_i-s_i)/t\|_{\mv_i,*}\leq\alpha/2$ for every $i\in[n]$, and recompute $\ov{\mu}_i=\ov{s}_i/t+\nabla\phi_i(\ov{x}_i)$ whenever $\ov{x}_i$ or $\ov{s}_i$ changes. Also recompute all blocks every sufficiently small constant multiple of $\sqrt N$ iterations. The preceding $\alpha/4$ accuracy guarantee for $\ov{x}$ and self-concordance give
\[
\|\nabla\phi_i(\ov{x}_i)-\nabla\phi_i(x_i)\|_{\mv_i,*}\leq\frac{\alpha}{4-2\alpha}\leq\frac{\alpha}{3}.
\]
Between recomputations, changes in $t$ contribute at most $\alpha/12$ in each block norm. Indeed, centrality and the barrier gradient bound give $\|\ov{s}_i/t\|_{\mv_i,*}=O(1)$, while the relative change in $t$ per iteration is at most $\kappa/\sqrt\nu$. The full recomputations, including their induced updates, cost $\wt{O}(\sqrt n)$ amortized time per iteration.
Consequently, $\|\ov{\mu}_i-\mu_i^t(x,s)\|_{\mv_i,*}\leq\alpha/2+\alpha/3<\alpha$. The maintained approximations satisfy the requirements of Algorithm~\ref{alg:robust-step-two-sparse}, since $\|\ov{x}_i-x_i\|_{\ov{\mv}_i}\leq\sqrt{1+\epsilon\alpha/8}\,\alpha/(4-\alpha)<\alpha/2$ and $\|\ov{\mu}_i-\mu_i^t(x,s)\|_{\ov{\mv}_i,*}\leq\sqrt{1+\epsilon\alpha/8}\cdot5\alpha/6<\alpha$. To maintain $\ov{s}$, use the externally supplied metric variant with whitening $\mv_i^{-1/2}$ divided by the temperature at the start of each restart interval, and accuracy $\alpha/4$. The temperature stays within a factor of two of this value over $\lceil\sqrt N\rceil$ iterations, since its relative change per iteration is $O(\alpha/\sqrt\nu)$ and $N=O(\nu)$. This implies the required error after division by the current $t$. Whenever $\ov{x}_i$ changes, refresh the corresponding slack block exactly and update its metric, charging this work to that primal refresh.

Here we maintain the unnormalized version of $h-\ov{\mv}\ma_{:,E}(\ov{\mh}_{E,E})^{-1}(\ma^\top h)_E$ under sparse changes, and apply the sampled contribution directly on the sampled blocks. After normalization, its $\ov{\mv}^{-1}$-norm is at most that of $h$, since it is an orthogonal projection in this norm. Multiplication by the current $t$ and normalization factor is handled using prefix sums of their products, as described after Lemma~\ref{lem:accumulated_sum}.

In this fixed scaling, the dense contribution has squared energy $O(\alpha^2)$, so its amortized maintenance cost is $\wt{O}(d+\sqrt n)$. Store the cumulative sampled correction exactly on its affected blocks and add it to the maintained dense contribution; this introduces no approximation error and costs $\wt{O}(1)$ per sampled block. Including the sampled-block bound from Step 3 and the metric refreshes, the amortized time to update $\ov{s}$ is $\wt{O}(s^{(i)}+d+\sqrt n)$ in expectation.

In summary, Step 4 takes expected amortized $\wt{O}(s^{(i)} + d + \sqrt{n})$ time.

{\bf Total time.} The preceding dense-maintenance bounds, primal-triggered metric refreshes, periodic $\ov{\mu}$ recomputations, and sampled-block charges give expected amortized update size $\wt{O}(d+\sqrt n)$; full rebuilds contribute $\wt{O}(\sqrt n)$ amortized time. So the expected amortized time of \textsc{RobustStep} (Algorithm~\ref{alg:robust-step-two-sparse}) is bounded by $\mathcal{T}\leq\wt{O}(d+\sqrt n)$, and restoring the common numerical factors gives the expected total runtime claimed in the theorem statement.
\end{proof}

\begin{proof}[Proof of \Cref{thm:two_sparse_finite_sum}]
We consider solving the equivalent form \eqref{eq:two_sparse_epigraph_formulation}. Set
\[
\epsilon=\frac{2^{-20}}{\log \nu}, \quad
\alpha=2^{-20}\epsilon^2,\quad
y^{\init}=\allzero_{n+d},\quad
x^{\mathrm{init}}=\ma y^{\mathrm{init}}, \quad s^{\mathrm{init}}=-\nabla\phi(x^{\mathrm{init}}),
\]
and $\hat{c}=\ma^\top s^{\mathrm{init}}=-\ma^\top\nabla\phi(x^{\mathrm{init}})$. As shown in Lemma~\ref{lem:initialization}, $\bigl(x^{\mathrm{init}},s^{\mathrm{init}},1\bigr)$ is $(0,0)$-centered for the following auxiliary problem:
\begin{align}
\min_{y\in\mathbb{R}^{V\cup E}}\hat{c}^{\top}y+t\sum_{e\in E}\phi_e(\ma_ey),
\qquad \ma_ey\in K_e,\quad \forall e\in E. \label{eq:two_sparse_auxilliary}
\end{align}
Since for each $e$ we are given $(\nu_e,R,\Gamma)$-direct barrier access to $K_e$ as per Definition~\ref{def:direct_barrier_access}, we have
\[
\operatorname{rad}(K)
\leq
\left(\sum_{e\in E} \operatorname{rad}(K_e)^2\right)^{1/2}
\leq
\sqrt n R
\]
and
\begin{align*}
    \|\nabla\phi(x^{\init})\|
    \leq \left(\sum_{i\in[n]}\|\nabla\phi_i(x_i^{\init})\|^2\right)^{1/2}
    \leq \sqrt n \Gamma.
\end{align*}
Moreover, $\nabla^2\phi(x^{\init})\preceq\Gamma\mI$.
Set
\begin{equation}
\hat{\epsilon}=\frac{\epsilon}{4\log(2^{30}n/\epsilon^2)}
,\qquad
\hat{t}=\frac{2\sqrt nR}{\epsilon}
\left(\big\|\ma(\ma^\top \ma)^{-1}c\big\|+\sqrt n\Gamma\right). \label{eq:two_sparse_initialization_parameters}
\end{equation}
By \Cref{thm:two_sparse_implementation}, applying Algorithm~\ref{alg:IPM-meta} to the auxiliary problem starting at $\bigl(x^{\mathrm{init}},s^{\mathrm{init}},1\bigr)$ and ending at $\hat{t}$, we obtain $\bigl(\hat{x},\hat{s},\hat{t}\bigr)$ that is $(\hat{\epsilon},2^{-20}\hat{\epsilon}^3)$-centered for \eqref{eq:two_sparse_auxilliary}, in time
\[
\widetilde{O}\left(\frac{1}{\hat{\epsilon}^{3}}(d\sqrt{n}+n)\polylog(\hat{t})\right)=\widetilde{O}\left((d\sqrt{n}+n)\polylog(\hat{t})\right).
\]
Given the form of $\ma$ in \eqref{eq:two_sparse_epigraph_formulation}, we have
\[
\ma^\top \ma=\operatorname{diag}\left((\deg(v))_{v\in V},\mI_E\right), \qquad (\ma^\top \ma)^{-1}c=c.
\]
Moreover, for every $e\in E$, $\ma_ec=(0,0,1)^\top$, and therefore
\[
\big\|\ma(\ma^\top \ma)^{-1}c\big\|^2=\|\ma c\|^2=\sum_{e\in E}\|\ma_ec\|^2=n.
\]
Consequently, we have $\hat{t}=2nR(1+\Gamma)/\epsilon$. Write $\hat{s}'\defeq\hat{s}+\ma(\ma^\top \ma)^{-1}(c-\hat{c})$. Since $\hat{\epsilon}\leq\epsilon$, we have $2^{-20}\hat{\epsilon}^3\leq\hat{\epsilon}\alpha$, and hence $(\hat{x},\hat{s},\hat{t})$ is also $(\hat{\epsilon},\hat{\epsilon}\alpha)$-centered for \eqref{eq:two_sparse_auxilliary}. Furthermore, by our choice of $\hat{\epsilon}$ and $\hat{t}$ in
\eqref{eq:two_sparse_initialization_parameters}, we have
\[
\hat{\epsilon}\log\left(\frac{2^{30}n}{\hat{\epsilon}^2}\right)
+\frac{\operatorname{rad}(K)}{\hat{t}}\left(\left\|\ma(\ma^\top\ma)^{-1}c\right\|+\left\|\nabla\phi(x^{\mathrm{init}})\right\|\right)\leq\epsilon.
\]
Therefore, by Lemma~\ref{lem:initialization},
$(\hat{x},\hat{s}',\hat{t})$ is $(\epsilon,\epsilon\alpha)$-centered for
\eqref{eq:two_sparse_epigraph_formulation}. Finally, since $\ma^\top \ma$ is diagonal and $\ma$ has $3n$ nonzero entries, $\hat{s}'$ can be computed in $O(n+d)$ time. Set
\[
t^{\mathrm{end}}=\frac{\delta}{2(\nu+n)}.
\]
By Lemma~\ref{lem:hessian_upper_bound}, $\nabla^2\phi(\hat{x})\preceq O(\nu^8n^4\hat{t}^{\,2}\Gamma)\mI$. We use this bound in place of $\Gamma$ in the next invocation of \Cref{thm:two_sparse_implementation}. By \Cref{thm:two_sparse_implementation}, applying Algorithm~\ref{alg:IPM-meta} to \eqref{eq:two_sparse_epigraph_formulation} starting at $(\hat{x},\hat{s}',\hat{t})$ and ending at $t^{\mathrm{end}}$, we obtain $(x^{\mathrm{end}},s^{\mathrm{end}},t^{\mathrm{end}})$ that is $(\epsilon,\epsilon\alpha)$-centered for \eqref{eq:two_sparse_epigraph_formulation}, in time
\[
\widetilde O\left(\frac{1}{\epsilon^3}(d\sqrt n+n)\polylog\left(\frac{\hat{t}}{t^{\mathrm{end}}}\right)\right)=\widetilde O\left((d\sqrt n+n)\polylog\left(\frac{(\nu+n)\hat{t}}{\delta}\right)\right).
\]
By Lemma~\ref{lem:termination}, there exists a unique $y^{\mathrm{end}}\in\mathbb R^{V\cup E}$ satisfying $\ma y^{\mathrm{end}}=x^{\mathrm{end}}$ and
\[
c^\top y^{\mathrm{end}}\leq c^\top y^\star+2(\nu+n)t^{\mathrm{end}}=c^\top y^\star+\delta,
\]
where $y^\star$ is an optimal solution to \eqref{eq:two_sparse_epigraph_formulation}. Moreover, the vector $y^{\mathrm{end}}=(\ma^\top \ma)^{-1}\ma^\top x^{\mathrm{end}}$ can be computed in $O(n+d)$ time since $\ma^\top \ma$ is diagonal and $\ma$ has $3n$ nonzero entries. Write
\[
y^{\mathrm{end}}=(\overline y^{\mathrm{end}},z^{\mathrm{end}})\in\mathbb R^V\times\mathbb R^E.
\]
For every $e\in E$, primal feasibility gives
\[
\ma_ey^{\mathrm{end}}=\bigl(\overline y^{\mathrm{end}}_{u_e},\overline y^{\mathrm{end}}_{v_e},z^{\mathrm{end}}_e\bigr)\in K_e.
\]
Since $K_e$ is the epigraph of $g_e$, it follows that
\[
f_e(\overline y^{\mathrm{end}})=g_e\bigl(\overline y^{\mathrm{end}}_{u_e},\overline y^{\mathrm{end}}_{v_e}\bigr)\leq z^{\mathrm{end}}_e.
\]
Consequently,
\[
\begin{aligned}
\sum_{e\in E}f_e(\overline y^{\mathrm{end}})
\leq \sum_{e\in E}z^{\mathrm{end}}_e
=c^\top y^{\mathrm{end}}
\leq c^\top y^\star+\delta
=\min_{y\in\mathbb R^V}\sum_{e\in E}f_e(y)+\delta,
\end{aligned}
\]
where the last equality follows from the equivalence between the original finite-sum problem \eqref{eq:general_finite_sums} and its epigraph formulation \eqref{eq:two_sparse_epigraph_formulation}.
Thus $\overline y^{\mathrm{end}}$ is a $\delta$-accurate solution to \eqref{eq:general_finite_sums}. The total runtime is
\[
\widetilde O\left((d\sqrt n+n)\polylog\left(\frac{(\nu+n)\hat{t}}{\delta}\right)\right)=\widetilde O\left((d\sqrt n+n)\polylog\left(\frac{R\Gamma}{\delta}\right)\right). \qedhere
\]
\end{proof}

\section{Dynamic Spectral Sparsifiers for Two-Sparse Matrices}\label{sec:dynamic_sparsifier}

The goal of this section is to construct a fully dynamic spectral sparsifier for matrices $\ma^\top\ma$ for a two-sparse matrix $\ma \in \R^{n \times d}$ undergoing row additions and deletions in $\wt{O}(1)$ update time and $\wt{O}(d)$ query time. For the purposes of this section, let $\mm = \sum_{i \in [n]} a_ia_i^\top$ be the matrix the last time we constructed a sparsifier, let $\mm_w = \sum_{i \in \supp(w)}w_ia_ia_i^\top$ be the sparsifier constructed, let $F$ be the current set of rows of $\ma$, let $\mm_F = \ma_F^\top \ma_F =  \sum_{i \in F}a_ia_i^\top$ be the current matrix we want to sparsify, and let $\mm_{F,w} = \sum_{i \in F \cap \supp(w)}w_ia_ia_i^\top$. We will also treat the two-sparse matrix as being of dimension $n\times d$, while the edge-vertex incidence matrix of any Laplacian or lossy Laplacian as being of dimension $m \times n$. 

Consider the following general approach to maintaining dynamic spectral sparsifiers. If we have a way to compute leverage score overestimates, and a way of detecting if two matrices are spectral approximations of each other, then one simple way of constructing dynamic spectral sparsifiers is to simply recompute the leverage score overestimates and resample every time the current sparsifier $\mm_w$ is no longer a spectral sparsifier of our desired matrix $\mm_F$. However, the time complexity required to determine if these two matrices are spectral sparsifiers of each other usually involves their sparsity, and while $\mm_w$ is a sparse object, $\mm_F$ need not be. For example, if these were Laplacians, we can use fast Laplacian solvers to determine if $\mm_F$ and $\mm_w$ are spectral sparsifiers of each other in $\wt{O}(m)$ time. In the first part of this section, we demonstrate that comparing the sparse objects $\mm_w$ and $\mm_{F,w}$ suffices, even though there is no guarantee that $\mm_{F,w}$ is a spectral sparsifier of $\mm_F$. 

In the second section, we will describe how to obtain fully dynamic spectral sparsifiers for two-sparse matrices. We will first use a structural decomposition from \cite{jkls25} to reduce the dynamic spectral sparsifier problem on two-sparse matrices to maintaining a dynamic spectral sparsifier on balanced lossy expanders that are undergoing only edge deletions. Next, we will demonstrate how to compute leverage scores, as well as detect spectral deviation for balanced lossy expanders. Finally, we will combine these to prove our main spectral sparsification theorem.

\begin{theorem}[Spectral Sparsification for Two-Sparse Matrices]\label{thm:spectral_sparsification_two_sparse}
There exists a randomized data structure that supports the following operations with probability at least $1-\delta$, for $0<\delta\leq1/2$:
\begin{itemize}
\item \textsc{Initialize}$(\ma\in\R^{m\times n},0<\epsilon<1)$: Initializes with a matrix $\ma$ with at most two non-zero entries per row in $O\!\left(m\log^7(m)\log\!\left(\frac{nmW_A(1+\lambda_1^{-1})}{\epsilon}\right)\log(n/\delta_*)\right)$ time.
\item \textsc{Update}$(e\in[m],i\in V,j\in V,b_1,b_2\in\R)$: Updates the $e$-th row of $\ma$ to have $b_1$ on the $i$-th entry, $b_2$ on the $j$-th entry, and $0$ on other entries in amortized time
\[
O\!\left(\log^{14}(m)\log^2\!\left(\frac{nmW_A(1+\lambda_1^{-1})}{\epsilon}\right)\log(n/\delta_*)\right).
\]
\item \textsc{Sparsify}$()$: Returns a vector $w$ with $O(n\log^{32}(m)\log^2(W_A)\log(n/\delta_*)\epsilon^{-2})$ non-zero entries such that $\ma^\top\ma\approx_\epsilon\ma^\top\mw\ma$, in
\[
O\!\left(n\log^2(W_A)\log(n/\delta_*)\left[\log^{74}(m)\log(n\log m)\log(n/\delta_*)+\epsilon^{-2}\log^{33}(m)\right]\right)
\]
time, plus a total of $O\!\left(m\log^7(m)\log^2\!\left(\frac{nmW_A(1+\lambda_1^{-1})}{\epsilon}\right)\log(n/\delta_*)\right)$ across all calls. Also returns access to an efficient sampling data structure for $\tau$, a set of leverage score overestimates for $\ma$.
\end{itemize}
Here $W_A\geq1$ bounds the size and reciprocal size of every non-zero entry across all updates:
\[
W_A=\max_{i,j,t:\ma^{(t)}_{i,j}\ne0}
\max\{|\ma^{(t)}_{i,j}|,|\ma^{(t)}_{i,j}|^{-1}\},
\]
and $\lambda_1>0$ is a lower bound on $\lambda_{\min}((\ma^{(t)})^\top\ma^{(t)})$ across any iteration $t$.
\end{theorem}

\subsection{Spectral Deviation Detection}

In this section, we discuss a general framework to detect if two matrices $\mm$ and $\mU$ are spectrally close to each other, given leverage score overestimates of $\mm$ with respect to $\mU$. Note that in the following lemmas, we will compute all errors with respect to some other matrix $\mU$, since this is necessary for the two-sparse case, but it is helpful to think of $\mU$ as the starting matrix $\mm$.

We first begin with a lemma showing that if we sparsify $\mm$ using the leverage score overestimates of $\mm$ with respect to $\mU$, then the sparsified matrix is close to $\mm$ in terms of error measured in $\mU$. Consider the case when applying the lemma to $\mm = \mm_F$ and $\mU = \mm$. Since the leverage scores of $\mm$ can arbitrarily increase when considering a submatrix $\mm_F$, one cannot obtain a spectral sparsifier of $\mm_F$ using the leverage score overestimates of $\mm$. However, while the sparsified matrix may have large error measured in terms of $\mm_F$, it will have error that is small when measured in terms of $\mm$. 

\begin{lemma}\label{lem:AS-ASw}
    Let $\ma \in \R^{n \times d}$, $\mm = \ma^\top\ma$, and let $\mU \in \R^{d \times d}$  be a positive definite matrix. Let $u\geq\max\{1,\lambda_{\max}(\mU^{-1/2}\mm\mU^{-1/2})\}$, so that $u\mU\succeq\mm$. Let $0<\epsilon\leq1$ be an error parameter and $0<\delta\leq1/2$ be a failure probability. Let $\tau \in \R^{n}_{\geq 0}$ be an overestimate of the leverage scores of $\ma$ with respect to $\mU$, i.e., $\tau_i \geq a_i^\top \mU^{-1}a_i$. Let $x$ be the random vector such that $x = p_i^{-1}\onesVec_{i}$ with probability $p_i = \tau_i/\|\tau\|_1$. Let $w = \frac{1}{q}\sum_{i=1}^{q}{x_i}$ be the average of $q = \lceil C\|\tau\|_1\log(d/\delta)\epsilon^{-2}\rceil$ independent copies of $x$, for a sufficiently large absolute constant $C$, and let $\mm_w = \sum_{i}w_ia_ia_i^\top$. Furthermore, for any fixed $F \subseteq [n]$ chosen before the samples are drawn, let $\mm_F = \sum_{i \in F}a_ia_i^\top$ and $\mm_{F,w} = \sum_{i \in F \cap \supp(w)}w_ia_ia_i^\top$.
    Then:
    \begin{align*}
        -\epsilon \sqrt{u} \mU \preceq\mm_F - \mm_{F,w}\preceq \epsilon \sqrt{u} \mU.
    \end{align*}
    with probability at least $1-\delta$. In particular, if $\mU = \mm$, taking $u=1$ gives
    \begin{align*}
        -\epsilon \mm \preceq\mm_F - \mm_{F,w}\preceq \epsilon \mm.
    \end{align*}
\end{lemma}

These types of inequalities were first proven in \cite{ss08}, using a matrix Chernoff bound originating from \cite{rv07}. Here, we make use of a slightly different matrix Chernoff inequality from \cite{tropp10}.

\begin{lemma}[Theorem 6.1 of Tropp~\cite{tropp10}]\label{lem:matrix_chernoff}
    Let $\mx_1,\ldots,\mx_q$ be independent, mean-zero, self-adjoint $d\times d$ matrices such that $\|\mx_j\|_2\leq L$ and $\|\sum_{j=1}^q\E[\mx_j^2]\|_2\leq\sigma^2$. Then for any $t>0$,
    \begin{align*}
        \Pr\left(\left\|\sum_{j=1}^q \mx_j\right\|_2\geq t\right)
        \leq 2d\exp\left(-\frac{t^2}{2(\sigma^2+Lt/3)}\right).
    \end{align*}
\end{lemma}

\begin{corollary}
\label{cor:concentration_rescaled}
There is some constant $c>0$ such that for any distribution $x \in \R^d$
such that $\|x\|_2 \leq M$ with $M>0$ and $\|\E [xx^\top]\|_2 \leq N$ with $N\geq1$, and $x_1,x_2,\ldots,x_q$ sampled independently from $x$, for $0<\epsilon\leq1$,
    \begin{align*}
        \Pr\left(\left\|\frac{1}{q}\sum_{i = 1}^q x_i x_i^\top - \E[xx^\top]\right\|_2 > \epsilon \sqrt{N}\right) \leq 2d\exp\left(\frac{-c\epsilon^2 q}{M^2}\right).
    \end{align*}
\end{corollary}

\begin{proof}
Let $\mz_i=x_ix_i^\top$ and $\mx_i=\mz_i-\E[\mz_i]$. Since $0\preceq \mz_i\preceq M^2\mI$, we have $\|\mx_i\|_2\leq M^2$. Furthermore,
\begin{align*}
    \E[\mx_i^2]=\E[\mz_i^2]-(\E[\mz_i])^2\preceq M^2\E[\mz_i],
\end{align*}
so $\|\sum_{i=1}^q\E[\mx_i^2]\|_2\leq qM^2N$. Applying Lemma~\ref{lem:matrix_chernoff} with $L=M^2$, $\sigma^2=qM^2N$, and $t=q\epsilon\sqrt{N}$ gives
\begin{align*}
    \Pr\left(\left\|\frac{1}{q}\sum_{i=1}^q x_ix_i^\top-\E[xx^\top]\right\|_2>\epsilon\sqrt{N}\right)
    &\leq 2d\exp\left(-\frac{q\epsilon^2N}{2M^2(N+\epsilon\sqrt{N}/3)}\right)\\
    &\leq 2d\exp\left(-\frac{3q\epsilon^2}{8M^2}\right),
\end{align*}
where the last inequality uses $\epsilon\sqrt{N}\leq N$. This gives the result with $c=3/8$.
\end{proof}

We will now use this lemma to prove Lemma~\ref{lem:AS-ASw}.

\begin{proof}[Proof of Lemma~\ref{lem:AS-ASw}]
     Let $\mx_F = p_i^{-1}a_ia_i^\top$ with probability $p_i = \tau_i/\|\tau\|_1$ for $i \in F$, and $0$ otherwise. Then for $(\mx_F)_i, i \in [q]$, $q$ independent copies of $\mx_F$, we have that $\mm_{F,w}$ and $\frac{1}{q}\sum_{i = 1}^q(\mx_F)_i$ are identically distributed, and further that $\E[\mx_F] = \sum_{i \in F}p_ip_i^{-1}a_ia_i^\top = \mm_F$. Consider now the random variable $y = p_i^{-1/2}\mU^{-1/2}a_i$ with probability $p_i = \tau_i/\|\tau\|_1$ for $i \in F$, and $0$ otherwise. By the above discussion, we have that $\|\E[yy^\top]\|_2 = \|\mU^{-1/2}\mm_F\mU^{-1/2}\|_2 \leq u$, since $\mm_F \preceq \mm \preceq u \mU$. 

     Next, we have that:
    \begin{align*}
        \|y\|_2 &\leq \max_{i \in F} \|p_i^{-1/2}\mU^{-1/2}a_i\|_2
        = \sqrt{\max_{i \in F} p_i^{-1}a_i^\top \mU^{-1}a_i}
        \leq \sqrt{\|\tau\|_1}.
    \end{align*}
Applying Corollary~\ref{cor:concentration_rescaled} to $y$, for $M = \sqrt{\|\tau\|_1}$ and $N=u$ and $q = \lceil C\|\tau\|_1\log(d/\delta)\epsilon^{-2}\rceil$, we get:
\begin{align*}
    \Pr(\|\frac{1}{q}\sum_{i=1}^q y_iy_i^\top - \E[yy^\top]\|_2 >\epsilon\sqrt{u}) \leq \delta
\end{align*}
for a sufficiently large absolute constant $C$. Here the fixed factor $2$ in the tail bound is absorbed into $C$, since $d/\delta\geq2$. 

Since $\E[yy^\top] = \mU^{-1/2}\mm_F\mU^{-1/2}$, and $yy^\top$ has the same distribution as $\mU^{-1/2}\mx_F\mU^{-1/2}$, and since $\mm_{F,w}$ and $\frac{1}{q}\sum_{i = 1}^q(\mx_F)_i$ have the same distribution, we have that the above is equivalent to:

\begin{align*}
    \Pr(\|\mU^{-1/2}\mm_F\mU^{-1/2} - \mU^{-1/2}\mm_{F,w}\mU^{-1/2} \|_2 > \epsilon \sqrt{u} ) \leq \delta
\end{align*}
or that:
\begin{align*}
    -\epsilon \sqrt{u} \mU \preceq \mm_F - \mm_{F,w} \preceq \epsilon \sqrt{u} \mU
\end{align*}
with probability at least $1-\delta$ as desired. 
\end{proof}

We now show that we can detect if $\mm$ and $\mU$ are indeed spectral approximations of each other by comparing if the sparsified versions $\mm_w$ and $\mU$ are spectrally close. 

\begin{lemma}\label{lem:AF=A_implies_AFw=Aw_unbounded}
    Let $\ma \in \R^{n \times d}$, $\mm = \ma^\top\ma$, and let $\mU \in \R^{d \times d}$  be another positive definite matrix. Let $\tau \in \R^{n}_{\geq 0}$ be an overestimate of the leverage scores of $\ma$ with respect to $\mU$, i.e., $\tau_i \geq a_i^\top \mU^{-1}a_i$. Let $x$ be the random vector such that $x = p_i^{-1}\onesVec_{i}$ with probability $p_i = \tau_i/\|\tau\|_1$. Let $c > 1$ be some error parameter, and $\epsilon_1$ be another such that $0<\epsilon_1 < \frac{1}{\sqrt{2}}c^{-1.5}$. Let $w = \frac{1}{q}\sum_{i=1}^{q}{x_i}$ be the average of $q = \lceil C\|\tau\|_1\log(d/\delta)\epsilon_1^{-2}\rceil$ independent copies of $x$, and let $\mm_w = \sum_{i}w_ia_ia_i^\top$. For $0<\delta\leq1/2$ and a sufficiently large absolute constant $C$, the following implications hold simultaneously with probability at least $1-\delta$: 
    
    \begin{itemize}
        \item If $\mm \sim_{c} \mU$, we have that: $\mm_{w} \sim_{(\frac{1}{c} - \sqrt{2c}\epsilon_1)^{-1}} \mU$.
        \item If $\mm_{w} \sim_{c} \mU$, we have that: $\mm \sim_{(\frac{1}{c} - \sqrt{2c}\epsilon_1)^{-1}} \mU$.
    \end{itemize}
\end{lemma}

\begin{proof}

    Suppose that $\mm \preceq 2c\mU$. Consider now applying Lemma~\ref{lem:AS-ASw} to $\mm$ and $2c\mU \succeq \mm$. We have that with failure probability at most $\delta/2$:
    \begin{equation}\label{eq:ss4}
        -\epsilon_1 \sqrt{2c}\mU \preceq \mm - \mm_{w} \preceq \epsilon_1 \sqrt{2c}\mU 
    \end{equation}

    We can now prove Lemma~\ref{lem:AF=A_implies_AFw=Aw_unbounded}. For the first part, by the assumptions in the lemma, if we have that $\mm$ is a factor-$c$ spectral approximation of $\mU$, then $\frac{1}{c}\mU \preceq \mm \preceq c \mU$.
    Since $\mm \preceq c \mU \preceq 2c\mU$, \cref{eq:ss4} holds. Summing with \cref{eq:ss4}, we have that:
    \begin{align*}
        \left(\frac{1}{c}-\sqrt{2c}\epsilon_1\right) \mU \preceq \mm_{w} \preceq (c + \sqrt{2c}\epsilon_1) \mU 
    \end{align*}
    giving us the result as desired, since $c+\sqrt{2c}\epsilon_1\leq(1/c-\sqrt{2c}\epsilon_1)^{-1}$. 

    In the other direction, the assumption that $\mm_{w} \sim_{c} \mU$ gives us that $\frac{1}{c}\mU \preceq \mm_{w}\preceq c\mU$.

    We wish to bound $\mm \preceq 2c\mU$, so that we can use \cref{eq:ss4} again. If $\mm \preceq \mU$, this holds immediately. Suppose for now that we are not guaranteed that $\mm \preceq \mU$. Let $u = \lambda_{\max}(\mU^{-1/2}\mm\mU^{-1/2}) \geq 1$ be such that $u\mU \succeq \mm$. By Lemma~\ref{lem:AS-ASw}, we have that with failure probability at most $\delta/2$:
    \begin{align*}
        -\epsilon_1 \sqrt{u}\mU \preceq \mm - \mm_{w} \preceq \epsilon_1 \sqrt{u}\mU 
    \end{align*}
    or that:
    \begin{align*}
                -\epsilon_1 \sqrt{u}\mI \preceq \mU^{-1/2}(\mm - \mm_{w})\mU^{-1/2} \preceq \epsilon_1 \sqrt{u}\mI 
    \end{align*}
    by conjugating with $\mU^{-1/2}$. Now, applying $v$, a unit eigenvector corresponding to an eigenvalue of $u$ for $\mU^{-1/2}\mm\mU^{-1/2}$, to the above inequality, we have:
    \begin{align*}
        v^\top \mU^{-1/2}\mm_{w}\mU^{-1/2}v \geq u - \epsilon_1\sqrt{u}. 
    \end{align*}
    As such, if we have that $u\geq 2c$, then
    \begin{align*}
        \lambda_{\max}(\mU^{-1/2}\mm_w\mU^{-1/2})
        \geq u-\epsilon_1\sqrt{u}
        \geq 2c-\epsilon_1\sqrt{2c}>2c-\frac1c>c.
    \end{align*}
    Here $u-\epsilon_1\sqrt{u}$ is increasing for $u\geq1$. By the contrapositive, if we have that $\mm_w\preceq c\mU$, then $\mm\preceq2c\mU$.
    As such, \cref{eq:ss4} holds. Summing with the assumption that $\mm_w \sim_c \mU$, we have:
    \begin{equation*}
        \left(\frac{1}{c} - \sqrt{2c}\epsilon_1\right) \mU \preceq \mm\preceq (c + \sqrt{2c}\epsilon_1) \mU.
    \end{equation*}
\end{proof}

We also include in the appendix versions of the above lemma, Lemmas~\ref{lem:AF=A_implies_AFw=Aw_u=m} and~\ref{lem:AF=A_implies_AFw=Aw}, for when $\mU = \mm$ and when $\mU \succeq \mm$, where tighter bounds are possible, and when we can also show these statements for any submatrix $\mm_F$.

Next, we show how we can leverage the above lemma to detect when a $\mm_{F}$ is no longer a spectral sparsifier of $\mm$. We do so by making use of the leverage score overestimates computed for $\ma$. However, $\tau \in \R^{n}$ is a vector of size $n$, and we wish to use $o(n)$ time implementing $\textsc{DetectSpectralDeviation}$, so we will instead access $\tau$ by an efficient sampling data structure. 

\begin{definition}[Efficient Sampling Data Structure]
    Given a vector $p \in \R_{\geq0}^{n}$, an efficient sampling data structure for $p$ is a data structure that supports the following operations:
    
\begin{itemize}
\item \textsc{Initialize}$(p \in \R_{\geq 0}^{n})$: Initializes with a vector $p$ in $O(n\log{n})$ time. 
\item \textsc{Delete}$(i \in [n])$: Deletes the row i of $p$ in $O(\log{n})$ time.
\item \textsc{Sample}$()$: Returns $i$ with probability proportional to $p_i$ in $O(\log{n})$ time.  
\end{itemize}
\end{definition}

Note that this data structure is easily implemented with a segment tree.

\begin{theorem}\label{thm:detect_spectral_deviation}
    Let $\ma \in \R^{n \times d}$, $\mm = \ma^\top\ma\succ0$ and let $\tau \in \R^{n}_{\geq 0}$ be an overestimate of the leverage scores of $\ma$, i.e., $\tau_i \geq a_i^\top (\ma^{\top}\ma)^{-1}a_i$. Further, suppose we are given an efficient sampling data structure for $\tau$. Let $F \subseteq [n]$ be fixed before sampling, and let $\mm_F = \sum_{i \in F}a_ia_i^\top$. Let $0<\epsilon<1$ be some error parameter. Then there is an algorithm (Algorithm \ref{alg:spectral_deviation_detection}) that detects if $\mm$ and $\mm_F$ are $\epsilon$-spectral approximations of each other:
    \begin{enumerate}
        \item If $\mm$ and $\mm_F$ are not $\epsilon$-spectral approximations of each other, the algorithm returns false. 
        \item If $\mm$ and $\mm_F$ are $\frac{\epsilon}{2}$-spectral approximations of each other, the algorithm returns true. 
        \item Otherwise, the algorithm can return true or false. 
    \end{enumerate}
    Furthermore, the algorithm succeeds with probability at least $1-\delta$, for any $0<\delta\leq1/2$, and runs in time:
    \begin{align*}
        O(q\log n+T_0+r((\operatorname{nnz}(\mc)+T_{\mathrm{solve}}+q)k+k^2)),
    \end{align*}
    for $q=\lceil C_0\|\tau\|_1\log(d/\delta)\epsilon^{-2}\rceil$, $k=O(\epsilon^{-1/2}\log(q/\epsilon))$, and $r=O(\log(1/\delta))$, where $C_0$ is a sufficiently large absolute constant. Here $\mc$ is the sampled, rescaled row matrix, with at most $q$ rows and $\mc^\top \mc=\mm_w$, and $\mb=\mm_{F,w}$. Let $a=\epsilon/100$. The setup cost $T_0$ includes forming $\mc$ and its restriction to $F$, testing whether $\mb$ is singular, and, if $\mb\succ0$, preparing a fixed symmetric linear map $\mz$ such that
    \[
    (1-a)\mb^{-1}\preceq \mz\preceq \mb^{-1}.
    \]
    The cost $T_{\mathrm{solve}}$ is the time to apply this map to a vector. If setup is randomized, this operator inequality must hold simultaneously for all right-hand sides with probability at least $1-\delta/4$, and its randomness is fixed before the Lanczos runs.
\end{theorem}

We state here the basic guarantees of Lanczos iteration, which we will use. 

\begin{theorem}[Lanczos Iteration, see Theorem 10.1 in \cite{sv14}]\label{thm:krylov_iteration}
    Let $\ma \in \R^{n\times n}$ be a symmetric positive-semidefinite, and let $\eta > 0$ be an error parameter. The Lanczos method, after $k = O(\frac{1}{\sqrt{\eta}}\cdot\log{(n/\eta}))$ iterations, outputs a value $\mu \in [(1 - \eta)\lambda_n(\ma), \lambda_n(\ma)]$ with constant probability. The total number of operations required is $O((t_\ma + n)k + k^2)$, where $t_\ma$ is the number of operations required to multiply $\ma$ with a given vector. 
\end{theorem}

Repeating independently $O(\log(1/\delta))$ times and taking the largest returned value reduces the failure probability to $\delta$. In the algorithms below, \textsc{LanczosIteration} uses this amplification, with the indicated error parameter and an allocated failure probability.

\begin{algorithm2e}[htbp!]
\caption{Spectral Deviation Detection}\label{alg:spectral_deviation_detection}
\DontPrintSemicolon
\textbf{Parameters:} Error parameter $\epsilon$, failure probability $\delta$.\\
\textbf{Input:} Matrix $\ma \in \R^{n\times d}$, $\mm = \ma^\top \ma$, efficient sampling data structure for leverage score overestimates $\tau \in \R^{n}$, and subset $F \subseteq [n].$

\SetKwFunction{DetectSpectralDeviation}{DetectSpectralDeviation}
\SetKwProg{Fn}{procedure}{:}{}

\Fn{\DetectSpectralDeviation{$\ma, F, \tau, \epsilon$ }}
{Sample $q = \lceil C_0\|\tau\|_1\log(d/\delta)\epsilon^{-2}\rceil$ rows of $\ma$ proportional to $\tau$ with probability $p_i=\tau_i/\|\tau\|_1$ and weight $1/(qp_i)$ per draw, and let $w \in \R^{n}$ be the $O(q)$-sparse weight vector obtained. \\
Let $\mm_w = \sum_{i \in [n]} w_ia_ia_i^\top$ be the sampled approximation of $\mm$, adding weights for repeated draws.\\
Let $\mb=\mm_{F,w} = \sum_{i \in F} w_ia_ia_i^\top$, and form $\mc$ from the rows $\sqrt{w_i}a_i^\top$ with positive weight, so that $\mc^\top \mc=\mm_w$.\\
If $\mb$ is singular, return False.\\
Prepare the fixed symmetric approximate inverse $\mz$ from \Cref{thm:detect_spectral_deviation}, with $a=\epsilon/100$.\\
Let $\lambda = \textsc{LanczosIteration}(\mc\mz\mc^\top,a)$, with failure probability $\delta/4$. Apply this operator by computing $\mc^\top x$, applying $\mz$, and multiplying by $\mc$.\\
\lIf{$\lambda \geq 1 + \frac{3\epsilon}{4}$}{
Return False.}
\lElse{
Return True.
}
}
\end{algorithm2e}

\begin{proof}[Proof of \Cref{thm:detect_spectral_deviation}]
    By Lemma~\ref{lem:AS-ASw}, with $a=\epsilon/100$, we have simultaneously
    \[
    (1-a)\mm\preceq\mm_w\preceq(1+a)\mm,\qquad
    -a\mm\preceq\mm_F-\mm_{F,w}\preceq a\mm.
    \]
    Since $\mb=\mm_{F,w}\preceq\mm_w$, nonsingularity of $\mb$ also ensures nonsingularity of $\mm_w$. We have
    \[
    \lambda_{\max}(\mc\mb^{-1}\mc^\top)
    =\lambda_{\max}(\mm_w^{1/2}\mb^{-1}\mm_w^{1/2}).
    \]
    The equality holds because these matrices have the same nonzero eigenvalues. We only use the square root in this identity, not in the algorithm.
    The guarantee on $\mz$ gives
    \[
    (1-a)\mc\mb^{-1}\mc^\top\preceq \mc\mz\mc^\top\preceq \mc\mb^{-1}\mc^\top.
    \]
    By the guarantees of \textsc{LanczosIteration}, we therefore have
    \[
    (1-a)^2\lambda_{\max}(\mc\mb^{-1}\mc^\top)\leq\lambda\leq\lambda_{\max}(\mc\mb^{-1}\mc^\top).
    \]
    These events hold with probability at least $1-\delta$ by allocating $\delta/4$ to each of the two concentration events, solver setup, and amplified Lanczos.

    We first prove the first guarantee of the algorithm. Suppose that the algorithm returns true. Then $\lambda<1+3\epsilon/4$, and as such we have that
    \begin{align*}
        \mm_F&\succeq\mm_{F,w}-a\mm
        \succeq\left(\frac{(1-a)^3}{1+3\epsilon/4}-a\right)\mm
        \succeq\frac{1}{1+\epsilon}\mm.
    \end{align*}
    The last scalar inequality holds for $a=\epsilon/100$ and $0<\epsilon<1$. Combined with the fact that $\mm_F\preceq\mm$, this gives $\mm\approx_\epsilon\mm_F$ as desired.

    For the second guarantee of the algorithm, suppose now that $\mm$ and $\mm_F$ are $\epsilon/2$-spectral approximations of each other. Then
    \[
    \mm_{F,w}\succeq\left(\frac{1}{1+\epsilon/2}-a\right)\mm\succ0.
    \]
    Hence both sampled matrices are nonsingular, and
    \[
    \lambda\leq\lambda_{\max}(\mm_w^{1/2}\mm_{F,w}^{-1}\mm_w^{1/2})
    \leq\frac{1+a}{1/(1+\epsilon/2)-a}<1+\frac{3\epsilon}{4}.
    \]
    Thus the algorithm returns true. Each application of $\mc\mz\mc^\top$ costs $O(\operatorname{nnz}(\mc)+T_{\mathrm{solve}})$, and its dimension is at most $q$. The sampling, setup, and amplified Lanczos costs give the stated running time.

\end{proof}

\subsection{Fully Dynamic Spectral Sparsification for Two-sparse Matrices}

We first begin with a structure theorem implicit in \cite{jkls25}. Given any lossy graph $G$ undergoing edge deletions and additions, we can decompose $G$ into the sum of $\balloss$-balanced lossy $\phi$-expanders while ensuring that the degree of any graph never drops below a $c_1$ fraction of its original degree. Furthermore, the recourse of this structural decomposition is bounded by $\wt{O}(1)$. 

\begin{lemma} [Section 7 in \cite{jkls25}]\label{lem:jkls_decomposition}
    Let $\ma \in \R^{m\times n}$ be a dynamic two-sparse matrix undergoing row insertions and deletions. Let $\mr h=\begin{bmatrix}h\\-h\end{bmatrix}\in\R^{2n}$. There is a structural decomposition that maintains a partitioning of the rows of $\ma$, $\{S_i\}$, $S_i \subseteq [m]$. For the component corresponding to $S_i$, let $V_i^+,V_i^-\subseteq[n]$ index its positive and negative coordinate copies in the signed lifting, respectively. Explicitly, its vertex set is identified with
    \[
        J_i=V_i^+\cup\{n+j:j\in V_i^-\}\subseteq[2n],
        \qquad (\mr h)_j=h_j,\quad (\mr h)_{n+j}=-h_j\quad(j\in[n]).
    \]
    Thus $S_i$ indexes rows of $\ma$, whereas $J_i$ indexes the signed column coordinates used by their component. The sets $V_i^+$ and $V_i^-$ may overlap: a component can contain both copies of a coordinate. Set $n^{(i)}=|J_i|$ and $\mr_i h=(\mr h)_{J_i}$. There are unweighted lossy adjacency matrices $\mb^{(i)} \in \R^{S_i \times n^{(i)}}$ and positive diagonal rescalings $\ms^{(i)} \in \R^{n^{(i)} \times n^{(i)}}$ whose diagonal entries lie in $[W_A^{-1},W_A]$ up to absolute constants, and diagonal row-scaling matrices $\mg_i\in\R^{S_i\times S_i}$, where:
    \begin{enumerate}
        \item For any $h \in \R^{n}$, we have that: $(\ma h)_{S_i} = \mg_i\mb^{(i)}\ms^{(i)}
            \left(\begin{bmatrix}h\\-h\end{bmatrix}\right)_{J_i}$.

        Each row belongs to exactly one component. The diagonal entries $g_e$ of $\mg_i$ retain its row-scaling factors, including signs. For each component there is a bucket scale $\alpha_i>0$ such that $\alpha_i\leq |g_e|<2\alpha_i$ for every $e\in S_i$. In particular,
        \[
            \alpha_i^2(\mb^{(i)})^\top\mb^{(i)}
            \preceq (\mb^{(i)})^\top \mg_i^2\mb^{(i)}
            \preceq 4\alpha_i^2(\mb^{(i)})^\top\mb^{(i)}.
        \]
        The degrees and expansion below are those of the unweighted component represented by $\mb^{(i)}$, without the factors $\mg_i$. The exact quadratic-form identity is
        \[
            \ma^\top\ma=\sum_i \mr_i^\top\ms^{(i)}
            (\mb^{(i)})^\top \mg_i^2\mb^{(i)}\ms^{(i)}\mr_i.
        \]
        \item (Degree Conservation) Each $\mb^{(i)}$ only undergoes edge deletions, and maintains the property that every vertex has degree either $0$, or at least a $1/9$ fraction of its original degree $d$. Further, each $\mb^{(i)}$ also either has $0$ edges, or at least a $1/2$ fraction of its total edge count. 
        \item (Lossy Expansion) Each $\mb^{(i)}$ is the adjacency matrix of a $\balloss$-balanced lossy $\phi$-expander  with $\balloss \leq \frac{\phi^2}{2\cdot10^4\log^2{m}}$. 
        \item (Low Recourse) For every $k$ edge additions or deletions made to $\ma$, the total number of deletions made to all of the $\mb^{(i)}$, as well as the total number of edges in new $\mb^{(i)}$ created is bounded by $O(k\cdot\phi^{-2}\log{m})$ in amortization. %
        \item (Time Complexity) The time required to initialize this decomposition is $O(m\log^7{(m)})$. For every $k$ edge additions or deletions made to $\ma$, the time complexity required to maintain the decomposition is $O(k\cdot \phi^{-3}\log^2m)$.
        \item (Small Support Blowup) $\sum_i n^{(i)} = O(n\cdot \log^3(m) \log^2(W_{A}) \balloss^{-1})$, and each vertex appears at most $O(\log^3(m) \log^2(W_{A}) \balloss^{-1})$ times. 
    \end{enumerate}
\end{lemma}

\begin{proof}
    The reduction in \cite{jkls25} involves the following steps. We discuss the impact on the recourse and the sum of $n$ in each step, as well as the time required.
    \begin{itemize}
        \item \textbf{Two-sparse matrices to lossy Laplacians} (Lemma 7.8) Constant recourse impact, $n$ increases by a constant factor, constant time. 
        \item \textbf{Lossy Laplacians to $\balloss$-balanced lossy Laplacians} (Lemma 7.7) No recourse impact, $n$ increases by a factor of $O(\log{(m)} \log{(W_A)}\balloss^{-1})$, computable in $O(\log{n})$ time. 
        \item \textbf{Weight bucketing} (Theorem 7.6) Constant recourse impact, $n$ increases by a factor of $O(\log{W_A})$, computable in constant time. 
        \item \textbf{Fully dynamic to deletion only} (Theorem 7.6) $O(\log{m})$ amortized recourse, $n$ increases by a factor of $O(\log{m})$, computable in constant time. 
        \item \textbf{Expander maintenance} (Lemma 7.4) $O(\phi^{-1})$ recourse, $n$ increases by a factor of $O(\log{m})$, requires $O(\phi^{-2}\log{m})$ time per update. 
        \item \textbf{Degree conservation} (Lemma 7.5) $O(\phi^{-1})$ recourse, no blowup in $n$, computable in constant time. 
        \item \textbf{Edge conservation} (Theorem 6.1) Constant recourse, constant blowup in $n$, computable in constant time. 
    \end{itemize}

    Since the degree conservation recourse also affects the expander maintenance cost, the amortized time required per update to compute this decomposition is:
    \begin{align*}
        O(\log{(m)} + \log{(m)}\cdot \phi^{-3}\log{(m)} + \phi^{-1}\log{(m)} \cdot \phi^{-1})
    \end{align*}

    Further, the initialization cost is dominated by the cost of constructing the initial expander decomposition, which takes $O(m \log^7{(m)})$ time. 
\end{proof}

Note that if we have that $w \in \R^{m}$ is a weight rescaling so that $\mw_{S_i}$ spectrally sparsifies $\ms^{(i)}(\mb^{(i)})^\top \mg_i^2\mb^{(i)}\ms^{(i)}$, in that we have: %
\begin{align*}
    \ms^{(i)}(\mb^{(i)})^\top \mg_i^2\mb^{(i)}\ms^{(i)} \approx_\epsilon \ms^{(i)}(\mb^{(i)})^\top \mg_i\mw_{S_i}\mg_i \mb^{(i)}\ms^{(i)},
\end{align*}
then since $(\ma h)_{S_i} = \mg_i\mb^{(i)}\ms^{(i)}
            \left(\begin{bmatrix}h\\-h\end{bmatrix}\right)_{J_i}$, we have that $\mw$ is also a weight rescaling that spectrally sparsifies $\ma^\top \ma$. We have that for any $h \in \R^n$,
\begin{align*}
    h^\top \ma^\top \ma h &= \sum_{i}(\mr_i h)^\top\ms^{(i)}(\mb^{(i)})^\top \mg_i^2\mb^{(i)}\ms^{(i)} \left(\begin{bmatrix}h\\-h\end{bmatrix}\right)_{J_i}\\
            &\approx_\epsilon \sum_{i}(\mr_i h)^\top\ms^{(i)}(\mb^{(i)})^\top \mg_i\mw_{S_i}\mg_i \mb^{(i)}\ms^{(i)} \left(\begin{bmatrix}h\\-h\end{bmatrix}\right)_{J_i}
            = h^\top \ma^\top \mw \ma h.
\end{align*}

As such, it suffices to maintain a spectral sparsifier on the structural decomposition, to maintain a spectral sparsifier for $\ma^\top \ma$. Just as in \cite{jkls25}, we will keep track of the condition number of the matrix we are trying to sparsify. Note that even if $\ma^\top\ma$ has condition number bounded by $\kappa$, there is no guarantee that each of the $(\mb^{(i)})^\top\mb^{(i)}$ produced in the structural decomposition also has bounded condition number, and that these can in fact have a kernel. This can result in the spectral sparsification problem being artificially more difficult in the decomposition. To resolve this issue, we do as \cite{jkls25} does, and add a small $\epsad \mI$ term to each of the matrices we are trying to sparsify, to account for the spectral sparsification problem at the topmost layer of $\ma^\top \ma$ tolerating some $\kappa^{-1}$ additive error. We will do so by adding a small diagonal matrix to $\mb$, constructing the \emph{extended adjacency matrix}:
\begin{align*}
    \wt{\mb} = \begin{bmatrix}
            \mb \\
            \epsad^{1/2}\md^{1/2}
            \end{bmatrix}
\end{align*}
so that:
\begin{align*}
    \wt{\mb}^\top\wt{\mb} = \mL + \epsad\md. 
\end{align*}

The matrices $\mb$, $\mL$, and $\md$ in the component algorithms below refer to the unweighted graph, and $\wt{\mb}$ is its extended adjacency matrix. The row factors are used when producing the final sparsifier. For component $i$, let $F$ be its surviving edge set, let $S$ be its positive-degree vertex support, and let $\mg_{i,F}$ be $\mg_i$ restricted to $F$. Write
\[
\mh_{i,F}=(\mb_F^{(i)})^\top\mb_F^{(i)}+\epsad\md_S^{(i)},\qquad
\mh_{i,F}^{g}=(\mb_F^{(i)})^\top \mg_{i,F}^2\mb_F^{(i)}+\alpha_i^2\epsad\md_S^{(i)}.
\]
The bucket bounds give $\alpha_i^2 \mh_{i,F}\preceq \mh_{i,F}^{g}\preceq4\alpha_i^2 \mh_{i,F}$. Thus, whenever $\tau_e\geq b_e^\top \mh_{i,F}^{-1}b_e$, we have
\[
(g_e b_e)^\top(\mh_{i,F}^{g})^{-1}(g_e b_e)
\leq \frac{g_e^2}{\alpha_i^2}b_e^\top \mh_{i,F}^{-1}b_e\leq4\tau_e.
\]
Consequently we can sample the weighted original rows using $4\tau$, keeping the diagonal term $\alpha_i^2\epsad\md_S^{(i)}$ deterministic. The unweighted leverage scores and detector remain unchanged.

We continue with the notation used in the previous section. We abuse notation, and also refer to the added rows with a single entry as $b_e$. For matrices of $\wt{\mL}$ that are defined by vertex or edge sets, we automatically include the corresponding diagonal rows in the extended adjacency matrix, always with deterministic weight $1$. Let $\wt{\mL} = \wt{\mb}^\top\wt{\mb}$ be the matrix the last time we constructed a sparsifier, let $\wt{\mL}_w = \sum_{e \in \supp(w)}w_eb_eb_e^\top$ be the sparsifier constructed. Let $S$ be the current vertex support, and let $\wt{\mL}_S = \sum_{e = (u,v),u,v \in S}b_eb_e^\top$ be the edges of the graph the last time we constructed a sparsifier, restricted to the current edge vertex set. Let $\wt{\mL}_{S,w} = \sum_{e = (u,v),u,v \in S}w_eb_eb_e^\top$. Let $F$ be the current set of edges of $\wt{\mb}$, let $\wt{\mL}_F = \wt{\mb}_F^\top \wt{\mb}_F =  \sum_{e \in F}b_eb_e^\top$ be the current matrix we want to sparsify, and let $\wt{\mL}_{F,w} = \sum_{e \in F \cap \supp(w)}w_eb_eb_e^\top$. We also define $\wt{\mn}$ analogues, for the normalized versions of these matrices, multiplied by $\md^{-1/2}$, restricted to the correct support, on the left and right. For example, $\wt{\mn}_F = \md^{-1/2}_S\wt{\mL}_F\md_S^{-1/2}$.

We next follow up with a spectral result from \cite{jkls25} about these $\balloss$-balanced lossy graphs:
\begin{lemma}[Theorem 4.1 in \cite{jkls25}]\label{lem:jkls_spectral_approx}
    Let $c_1, c_2 \geq 1$, let $0 \leq \epsad \leq 1$, let $G = (V,E,\eta,w)$ be a $\balloss$-balanced lossy flow graph with $\lambda_2(\mn_{\gbar}) \geq 20\balloss$, let $d\in \R_{\geq 0}^V$ be a vector that satisfies $d_G \leq d \leq c_1 d_G$. 
    Furthermore, let $v \in \R^V$ be a unit vector such that $v^\top (\md^{-1/2}\mL_G \md^{-1/2} + \epsad \mI)v \leq c_2 \lambda_1(\md^{-1/2}\mL_G \md^{-1/2} + \epsad \mI)$ where $\md = \mdiag(d)$. 
    Then, for $\lambda \defeq  v^\top (\md^{-1/2}\mL_G \md^{-1/2} + \epsad \mI)v$, 
    \begin{align*}
        \frac{(\lambda_2(\mn_{\gbar}))^2}{12c_1^2c_2^2}\left(\mI - (1 - \lambda)vv^\top\right) \preceq \md^{-1/2}\mL_G\md^{-1/2} + \epsad\mI \preceq \frac{24c_1c_2}{\lambda_2(\mn_{\gbar})}\left(\mI - (1 - \lambda)vv^\top\right).
    \end{align*}
\end{lemma}

For any matrix $\mm = \sum_{i \in [n]} a_ia_i^\top \in \R^{d \times d}$, it is well known that if we have some overestimate of the leverage scores of $\ma$, i.e., $\tau_i \geq a_i^\top (\ma^\top\ma)^{-1}a_i$, then sampling $q = \lceil C\|\tau\|_1\log(d/\delta)\epsilon^{-2}\rceil$ rows of $a_i$ proportional to $\tau$ produces a matrix $\mm_w = \sum_{i \in [n]}w_ia_ia_i^\top$ that is an $\epsilon$-spectral sparsifier of $\mm$ with probability at least $1-\delta$, for $0<\epsilon<1$, $0<\delta\leq1/2$, and sufficiently large $C$, using weight $1/(qp_i)$ per draw. %

Lemma~\ref{lem:jkls_spectral_approx} allows us to get a set of leverage scores as follows. If we have that $\wt{\mn} \sim_{\polylog{(n)}} \mI - (1 - \lambda)vv^\top$, then $\wt{\mL} \sim_{\polylog{(n)}} \md - (1 - \lambda) \md^{1/2}vv^\top \md^{1/2}$. To get leverage score overestimates of $\wt{\mb}$, we can use $\polylog{(n)}\cdot b_e^\top(\md^{-1} + (\lambda^{-1} - 1)\md^{-1/2}vv^\top \md^{-1/2})b_e$ instead. Note that each of these is computable in $O(1)$ time, since $b_e$ is $2$-sparse.

We continue by building on the framework in the previous section. First, we demonstrate how to compute the leverage scores of $\wt{\mb}$. 

\begin{algorithm2e}[htbp!]
\caption{Leverage Score Computation for Balanced Lossy Expanders}\label{alg:leverage_score_two_sparse}
\DontPrintSemicolon
\textbf{Parameters:} Additive error parameter $0<\epsad\leq1$ and failure probability $0<\delta\leq1/2$.\\
\textbf{Input:} Lossy adjacency matrix $\mb \in \R^{m \times n}$ of a $\balloss$-balanced lossy $\phi$-expander with $\balloss \leq \frac{\phi^2}{2\cdot10^4\log^2m}$, $d$ is such that $d_{\gbar} \leq d \leq 9d_{\gbar}$, extended adjacency matrix $\wt{\mb} = \begin{bmatrix}
            \mb \\
            \epsad^{1/2}\md^{1/2}
            \end{bmatrix}$.
\SetKwFunction{ComputeLeverageScores}{ComputeLeverageScores}
\;

\SetKwProg{Fn}{procedure}{:}{}

\Fn{\ComputeLeverageScores{$\wt{\mb} \in \R^{(m+n)\times n}$}}
{$v \leftarrow \textsc{PowerIteration}\big(4 \mI - (\md^{-1/2}\mL\md^{-1/2}+\epsad \mI),\epsad/4\big)$\\
Repeat independently $O(\log(n/\delta))$ times, normalize each result, and retain the vector with smallest Rayleigh quotient.\\
$\lambda \leftarrow v^\top (\md^{-1/2}\mL\md^{-1/2}+ \epsad \mI)v$.\\
$\tau_e \leftarrow 2\cdot10^4\phi^{-4}b_e^\top \md^{-1/2}(\mI + (\lambda^{-1}-1)vv^\top)\md^{-1/2}b_e$ for every original or diagonal row.\\
Return $\tau$ and store $v,\lambda$.
}
\end{algorithm2e}

\begin{lemma}\label{lem:leverage_score_two_sparse_correctness}
    Assume $0<\epsad\leq1$ and restrict to vertices with positive degree. For a $\wt{\mb}$ that is the extended adjacency matrix of a $\balloss$-balanced lossy $\phi$-expander with $\balloss \leq \frac{\phi^2}{2\cdot10^4\log^2m}$, and $d \in \R^{V}_{\geq 0}$ a vector that satisfies $d_G \leq d \leq 9 d_G$, Algorithm~\ref{alg:leverage_score_two_sparse} returns, with probability at least $1-\delta$, a vector $\tau$ with $\tau_e \geq b_e^\top (\mL + \epsad\md)^{-1} b_e$ with $\|\tau\|_1 \leq \frac{3\cdot10^7}{\phi^6}\cdot n$.
\end{lemma}

\begin{proof}

By Theorem 4.10 in \cite{jkls25}, we have that $v$ satisfies:
\begin{align*}
    v^\top (\md^{-1/2}\mL \md^{-1/2} + \epsad \mI)v \leq 2 \lambda_1(\md^{-1/2}\mL \md^{-1/2} + \epsad \mI),
\end{align*}
satisfying the requirements of Lemma~\ref{lem:jkls_spectral_approx} for $c_1 = 9$ and $c_2 = 2$. As such, we have that:
\begin{align*}
    \frac{(\lambda_2(\mn_{\gbar}))^2}{12c_1^2c_2^2}\left(\mI - (1 - \lambda)vv^\top\right) \preceq \md^{-1/2}\mL\md^{-1/2} + \epsad\mI \preceq \frac{24c_1c_2}{\lambda_2(\mn_{\gbar})}\left(\mI - (1 - \lambda)vv^\top\right).
\end{align*}
Hence, we have that:
\begin{align*}
    \frac{(\lambda_2(\mn_{\gbar}))}{24c_1c_2}\left(\mI - (1 - \lambda)vv^\top\right)^{-1} \preceq (\md^{-1/2}\mL\md^{-1/2} + \epsad\mI)^{-1} \preceq \frac{12c_1^2c_2^2}{\lambda_2(\mn_{\gbar})^2}\left(\mI - (1 - \lambda)vv^\top\right)^{-1}.
\end{align*}
Applying Cheeger's inequality, and using the fact that $(\mI - (1 - \lambda)vv^\top)^{-1} = \mI + (\lambda^{-1}-1)vv^\top$, we have that:
\begin{align*}
    \frac{\phi^2}{48c_1c_2}\left(\mI + (\lambda^{-1}-1)vv^\top\right) \preceq (\md^{-1/2}\mL\md^{-1/2} + \epsad\mI)^{-1} \preceq \frac{48c_1^2c_2^2}{\phi^4}\left(\mI+ (\lambda^{-1}-1)vv^\top\right).
\end{align*}

Conjugating the above inequality by $\md^{-1/2}$ gives the leverage score overestimates of $\wt{\mb}$, since $48c_1^2c_2^2=15552<2\cdot10^4$.
The above inequality also bounds $\|\tau\|_1$. Indeed,
\[
\|\tau\|_1=2\cdot10^4\phi^{-4}\operatorname{tr}\!\left((\mI+(\lambda^{-1}-1)vv^\top)\wt{\mn}\right)
\leq 2\cdot10^4\phi^{-4}\frac{48c_1c_2}{\phi^2}n
\leq\frac{3\cdot10^7}{\phi^6}n.
\]
Here we used $\sum_e\md^{-1/2}b_eb_e^\top\md^{-1/2}=\wt{\mn}$, including the diagonal rows.
\end{proof}

Next, we show that so long as the smallest eigenvalue of $\wt{\mn}_F$ has not dropped by too much, our leverage score approximations will also not deteriorate by too much. 

\begin{lemma}\label{lem:leverage_increase_vertex_deletion}
    For a $\wt{\mb}$ that is the extended adjacency matrix of a $\balloss$-balanced lossy $\phi$-expander with $\balloss \leq \frac{\phi^2}{2\cdot10^4\log^2m}$, and $d \in \R^{V}_{\geq 0}$ a vector that satisfies $d_G \leq d \leq 9 d_G$. Assume $0<\epsad\leq1$. Suppose $v$ is a unit vector that is $2$-approximate low Rayleigh quotient for $\wt{\mn}$, in that $v^\top\wt{\mn}v \leq 2\lambda_1(\wt{\mn})$, and let $S \subseteq V, F \subseteq E$. Suppose also that $\lambda_1(\wt{\mn}_F) \geq \frac{1}{c}\lambda_1(\wt{\mn})$ for some $c > 1$. 
    Then, for every surviving row supported on $S$, we have that:
    \begin{align*}
        b_e^\top \md_S^{-1/2} \left(\mI_{S} + (\lambda_{F}^{-1}-1)v_Sv_S^\top/\|v_S\|_2^2 \right) \md_S^{-1/2}b_e \leq \frac{2c}{\|v_S\|_2^2}\cdot b_e^\top \md^{-1/2} \left(\mI + (\lambda^{-1} - 1)vv^\top \right)\md^{-1/2}b_e
    \end{align*}
    for $\lambda = v^\top\wt{\mn}v$ and $\lambda_{F} = v_S^\top\wt{\mn}_Fv_{S}/\|v_S\|_2^2$.
\end{lemma}
\begin{proof}
Firstly, note that:
\begin{align*}
    \lambda_{F} &= v_S^\top\wt{\mn}_Fv_{S}/\|v_S\|_2^2
    \geq \lambda_1(\wt{\mn}_F)
    \geq \frac{1}{c}\lambda_1(\wt{\mn})
    \geq \frac{1}{2c}\lambda.
\end{align*}
Consider any row $b_e$, with both non-zero entries of $b_e$ in $S$. Since $b_e$, $v$ and $\md$ all do not change in value, and only change in support, we then have that $v^\top \md^{-1/2} b_e = v^\top_S\md^{-1/2}_Sb_e$. Hence, our leverage score approximation cannot increase by too much: 
\begin{align*}
    b_e^\top \md^{-1/2} \left(\mI + (\lambda^{-1} - 1)vv^\top \right)\md^{-1/2}b_e &\geq b_e^\top \md^{-1/2} \left(\mI -vv^\top + \frac{1}{2c}\lambda^{-1}_{F}vv^\top \right)\md^{-1/2}b_e\\
    &\geq b_e^\top \md_S^{-1/2} \left(\mI_{S,S} - v_Sv_S^\top/\|v_S\|_2^2 + \frac{1}{2c}\lambda_{F}^{-1}v_Sv_S^\top \right) \md_S^{-1/2}b_e\\
    &\geq \frac{\|v_S\|_2^2}{2c} \cdot b_e^\top \md_S^{-1/2} \left(\mI_{S,S} + (\lambda_{F}^{-1} - 1)v_Sv_S^\top/\|v_S\|_2^2 \right) \md_S^{-1/2}b_e.
\end{align*}
Here $0<\|v_S\|_2^2\leq1$, so $\mI_S-v_Sv_S^\top/\|v_S\|_2^2$ is positive semidefinite and $\|v_S\|_2^2/(2c)\leq1$.
\end{proof}

Next, we show how to detect if $\lambda_1(\wt{\mn}_F) < \frac{1}{c}\lambda_1(\wt{\mn})$. We will make use of Lemma~\ref{lem:AF=A_implies_AFw=Aw_unbounded}. We first show how the smallest eigenvalue relates to the spectral approximation problem.

\begin{lemma}\label{lem:low_rayleigh_quotient_iff_spectral_approx}
    For a $\wt{\mb}$ that is the extended adjacency matrix of a $\balloss$-balanced lossy $\phi$-expander with $\balloss \leq \frac{\phi^2}{2\cdot10^4\log^2m}$, and $d \in \R^{V}_{\geq 0}$ a vector that satisfies $d_G \leq d \leq 9 d_G$. Assume $0<\epsad\leq1$, $0<\phi\leq1$, and $c\geq1$. Suppose $v$ is a unit vector that is $2$-approximate low Rayleigh quotient for $\wt{\mn}$, in that $\lambda = v^\top\wt{\mn}v \leq 2\lambda_1(\wt{\mn})$, and let $S \subseteq V, F \subseteq E$, so that $\wt{\mb}_F$ is the extended adjacency matrix of a $\balloss$-balanced lossy $\phi$-expander with $\balloss \leq \frac{\phi^2}{2\cdot10^4\log^2m}$, and $d \in \R^{S}_{\geq 0}$ a vector that satisfies $d_{G_F} \leq d \leq 9 d_{G_F}$. Assume also $0<\lambda\leq1$. Then we have that:
    \begin{enumerate}
        \item If $\wt{\mn}_F\sim_{c}\mI_S - (1 - \lambda)v_Sv_S^\top/\|v_S\|_2^2$ then $\lambda_1(\wt{\mn}_F) \geq \frac{1}{c}\cdot\lambda_1(\wt{\mn})$.
        \item If $\lambda_1(\wt{\mn}_F) \geq \frac{1}{c}\cdot \lambda_1(\wt{\mn})$, then $\wt{\mn}_F\sim_{4\cdot10^4c^3\phi^{-4}\|v_S\|_2^{-4}}\mI_S - (1 - \lambda)v_Sv_S^\top/\|v_S\|_2^2$. 
    \end{enumerate}
\end{lemma}

\begin{proof}
    The first direction holds trivially, since $\lambda_1(\wt{\mn}_F) \geq \frac{\lambda}{c} \geq \frac{1}{c}\lambda_1(\wt{\mn})$. The second direction holds by Lemma~\ref{lem:jkls_spectral_approx}. We have that:
    \begin{align*}
        v_S^\top\wt{\mn}_Fv_S 
        \leq v^\top\wt{\mn}v 
        \leq 2\lambda_1(\wt{\mn})
        \leq 2c\lambda_1(\wt{\mn}_F).
    \end{align*}
    As such, $v_S/\|v_S\|_2$ is $2c\|v_S\|_2^{-2}$-approximate low Rayleigh quotient for $\wt{\mn}_F$. Now, applying Lemma~\ref{lem:jkls_spectral_approx} to $v_S/\|v_S\|_2$ and $\wt{\mb}_F$ with $c_1 = 9, c_2 = 2c\|v_S\|_2^{-2}$ along with Cheeger's inequality gives us that:
    \begin{align*}
        \frac{\phi^4}{48\cdot9^2\cdot 4c^2\|v_S\|_2^{-4}}\left(\mI - (1 - \lambda_S)v_Sv_S^\top/\|v_S\|_2^2\right) \preceq \wt{\mn}_F \preceq \frac{48\cdot9\cdot2c\|v_S\|_2^{-2}}{\phi^2}\left(\mI - (1 - \lambda_S)v_Sv_S^\top/\|v_S\|_2^2\right).
    \end{align*}
    for $\lambda_S = (v_S/\|v_S\|_2)^\top\wt{\mn}_Fv_S/\|v_S\|_2$. Since
    \[
    \frac{\lambda}{2c}\leq\lambda_1(\wt{\mn}_F)\leq\lambda_S
    \leq\frac{\lambda}{\|v_S\|_2^2},
    \]
    Along $v_S$, these bounds compare the eigenvalues $\lambda_S$ and $\lambda$. On its orthogonal complement both matrices are the identity. Thus
    \[
    \begin{aligned}\frac1{2c}\left(\mI_S-(1-\lambda)v_Sv_S^\top/\|v_S\|_2^2\right)&\preceq\mI_S-(1-\lambda_S)v_Sv_S^\top/\|v_S\|_2^2\\&\preceq\frac1{\|v_S\|_2^2}\left(\mI_S-(1-\lambda)v_Sv_S^\top/\|v_S\|_2^2\right).\end{aligned}
    \]
    Substituting these inequalities into the preceding display, we have that:
    \begin{align*}
        \frac{\phi^4}{48\cdot9^2\cdot 8c^3\|v_S\|_2^{-4}}\left(\mI - (1 - \lambda)v_Sv_S^\top/\|v_S\|_2^2\right) \preceq \wt{\mn}_F \preceq \frac{48\cdot9\cdot4c^2\|v_S\|_2^{-4}}{\phi^2}\left(\mI - (1 - \lambda)v_Sv_S^\top/\|v_S\|_2^2\right),
    \end{align*}
    as desired. 
\end{proof}

Choose $0<\phi\leq1/10$, $0<\epsad\leq\balloss\leq c_0\phi^2/\log^2 m$ for a sufficiently small absolute constant $c_0>0$. Let $C$ be a sufficiently large absolute constant, and set
\[
\tau_e=32C\log^{12}(m)\,b_e^\top\md^{-1/2}(\mI+(\lambda^{-1}-1)vv^\top)\md^{-1/2}b_e,
\]
a leverage score overestimate for row $b_e$ of the reference matrix $\wt{\mb}$.

\begin{algorithm2e}[htbp!]
\caption{Spectral Deviation Detection for balanced Lossy Expanders}\label{alg:spectral_deviation_detection_two_sparse}
\DontPrintSemicolon
\textbf{Parameters:} Additive error parameter $\epsad$ as above and failure probability $0<\delta\leq1/2$.\\
\textbf{Input:} Lossy adjacency matrix $\mb \in \R^{m \times n}$ of a $\balloss$-balanced lossy $\phi$-expander with $\balloss \leq \frac{\phi^2}{2\cdot10^4\log^2m}$, $d$ is such that $d_{\gbar} \leq d \leq 9d_{\gbar}$, extended adjacency matrix $\wt{\mb} = \begin{bmatrix}
            \mb \\
            \epsad^{1/2}\md^{1/2}
            \end{bmatrix}$, $v$ that is $2$-approximate low Rayleigh quotient for $\wt{\mn}$, $\lambda = v^\top\wt{\mn}v$, leverage score overestimates $\tau$, where $\tau_e = 32C\log^{12}(m)  \cdot b_e^\top \md^{-1/2}(\mI + (\lambda^{-1}-1)vv^\top)\md^{-1/2}b_e$, efficient sampling data structure for leverage score overestimates $\tau \in \R^{m}$ for $\wt{\mb}$, new vertex support $S \subseteq [n]$, and new edge set $F\subseteq\{e\in[m]:\operatorname{endpoints}(e)\subseteq S\}.$

\SetKwFunction{DetectSpectralDeviation}{DetectSpectralDeviation}
\SetKwProg{Fn}{procedure}{:}{}

\Fn{\DetectSpectralDeviation{$\wt{\mb}, S,  F, \tau$ }}
{$\epsilon \leftarrow 1/(100C^{3/2}\log^{18}(m))$.\\
Sample $q = \lceil C\|\tau\|_1\log(n/\delta)\epsilon^{-2}\rceil$ original rows of $\mb_F$ proportional to $\tau$ with probability $p_e=\tau_e/\|\tau\|_1$ and weight $1/(qp_e)$ per draw, and let $w \in \R^{F\cup S}$ be the $O(q)$-sparse weight vector obtained. \\
Let $\wt{\mn}_{F,w} = \md^{-1/2}_S\sum_{e \in F} w_eb_eb_e^\top\md^{-1/2}_S+\epsad\mI_S$.\\
Let $\lambda_{\max}=\textsc{LanczosIteration}\Big(\left(\mI_S+(\lambda^{-1/2}-1)\frac{v_Sv_S^\top}{\|v_S\|_2^2}\right)\wt{\mn}_{F,w}\left(\mI_S+(\lambda^{-1/2}-1)\frac{v_Sv_S^\top}{\|v_S\|_2^2}\right),\frac12\Big)$, using failure probability $\delta/4$.\\
Let $\lambda_{\min}=\textsc{LanczosIteration}\Big(10\mI_S-\left(\mI_S+(\lambda^{-1/2}-1)\frac{v_Sv_S^\top}{\|v_S\|_2^2}\right)\wt{\mn}_{F,w}\left(\mI_S+(\lambda^{-1/2}-1)\frac{v_Sv_S^\top}{\|v_S\|_2^2}\right),\frac{1}{160C\log^{12}(m)}\Big)$, using failure probability $\delta/4$.\\
\lIf{$\lambda_{\max}\geq2C\log^{12}(m)$ or $\lambda_{\min}>10-1/(2C\log^{12}(m))$}{Return True.}
\lElse{
Return False.
}
}
\end{algorithm2e}

\begin{lemma}\leavevmode\phantomsection\label{lem:detect_spectral_deviation_two_sparse_correctness}%
    Under the preceding hypotheses, with probability at least $1-\delta$, if Algorithm~\ref{alg:spectral_deviation_detection_two_sparse} returns True, then $\lambda_1(\wt{\mn}_F) \leq \frac{1}{2}\lambda_1(\wt{\mn})$. If Algorithm~\ref{alg:spectral_deviation_detection_two_sparse} returns False, then $\tau$ is still a set of valid leverage score overestimates for $\wt{\mb}_F$. 
\end{lemma}

\begin{proof}
    Firstly, by the decomposition lemma and the volume retirement rule, the remaining support has at least half the reference $d$-volume. Corollary 5.2 of \cite{jkls25} applies to the exact positive unit least eigenvector $z$ of $\wt{\mn}$, rather than directly to the computed vector $v$. With the above choice of $c_0$ it gives
    \[
    \frac{\max_j z_j/\sqrt{d_j}}{\min_j z_j/\sqrt{d_j}}\leq\sqrt{9/8},
    \qquad \|z_S\|_2^2\geq\frac89\frac{\operatorname{vol}_d(S)}{\operatorname{vol}_d(V)}\geq\frac49.
    \]
    The spectral gap is $g\geq c_g\phi^2$ for an absolute constant $c_g>0$, by Lemma 4.6 of \cite{jkls25} and Cheeger's inequality. Also $\lambda_1(\wt{\mn})\leq10\balloss+\epsad$. Writing $v=az+z_\perp$, and choosing its sign so $a\geq0$, we obtain
    \[
    \|z_\perp\|_2^2\leq\frac{v^\top\wt{\mn}v-\lambda_1(\wt{\mn})}{g}
    \leq\frac{11\balloss}{c_g\phi^2},\qquad
    \|v-z\|_2^2\leq2\|z_\perp\|_2^2\leq\frac1{36}.
    \]
    Thus $\|v_S\|_2\geq2/3-1/6=1/2$, and $\|v_S\|_2^2\geq1/4$. The same choice of $c_0$ ensures $\lambda\leq22\balloss\leq1$. At a rebuild the reference support is a subset of the initial support, so the volume guarantee continues to hold.

    We will use $\mU=\md_S-(1-\lambda)\md_S^{1/2}v_Sv_S^\top\md_S^{1/2}/\|v_S\|_2^2$ as the matrix we are comparing to $\wt{\mL}_F$ when applying Lemma~\ref{lem:AF=A_implies_AFw=Aw_unbounded}.
    Since, for rows $b_e$ supported only on $S$,
    \[
    b_e^\top\md^{-1/2}(\mI+(\lambda^{-1}-1)vv^\top)\md^{-1/2}b_e
    =b_e^\top\md_S^{-1/2}(\mI_S+(\lambda^{-1}-1)v_Sv_S^\top)\md_S^{-1/2}b_e,
    \]
    we have that:
    \begin{align*}
    \tau_e&=32C\log^{12}(m)\,b_e^\top\md_S^{-1/2}(\mI_S+(\lambda^{-1}-1)v_Sv_S^\top)\md_S^{-1/2}b_e\\
    &\geq b_e^\top\md_S^{-1/2}(\mI_S+(\lambda^{-1}-1)v_Sv_S^\top/\|v_S\|_2^2)\md_S^{-1/2}b_e\\
    &=b_e^\top\mU^{-1}b_e,
    \end{align*}
    since $\|v_S\|_2^2\geq1/4$. As such $\tau$ is still a set of leverage score overestimates for $\wt{\mb}_F$ with respect to $\mU$.

    The bound $\|\wt{\mn}_F\|_2\leq4$, together with $v_S^\top\wt{\mn}_Fv_S\leq\lambda$, gives
    \begin{align*}
    \wt{\mn}_F
    &\preceq\frac{2\lambda}{\|v_S\|_2^2}\frac{v_Sv_S^\top}{\|v_S\|_2^2}
    +8\left(\mI_S-\frac{v_Sv_S^\top}{\|v_S\|_2^2}\right)\\
    &\preceq8\left(\mI_S-(1-\lambda)\frac{v_Sv_S^\top}{\|v_S\|_2^2}\right).
    \end{align*}
    Applying Lemma~\ref{lem:AS-ASw} with $u=8$ therefore bounds the matrix used in \textsc{LanczosIteration} between $0$ and $10\mI_S$, with failure probability at most $\delta/2$. Allocate $\delta/4$ to each amplified eigenvalue test.

    Suppose $\lambda_1(\wt{\mn}_F)\geq\frac12\lambda_1(\wt{\mn})$. Using Lemma~\ref{lem:low_rayleigh_quotient_iff_spectral_approx} and the fact that $\|v_S\|_2^2\geq1/4$, we have that
    \[
    \wt{\mn}_F\sim_{C\log^{12}(m)}\mI_S-(1-\lambda)v_Sv_S^\top/\|v_S\|_2^2.
    \]
    Hence, we have that $\wt{\mL}_F\sim_{C\log^{12}(m)}\mU$.

    Now, applying Lemma~\ref{lem:AF=A_implies_AFw=Aw_unbounded} to $\ma=\wt{\mb}_F$, $\mU=\md_S-(1-\lambda)\md_S^{1/2}v_Sv_S^\top\md_S^{1/2}/\|v_S\|_2^2$, $c=C\log^{12}(m)$, and $\epsilon_1=1/(100C^{3/2}\log^{18}(m))$, we have that:
    \[
    \wt{\mn}_{F,w}\sim_{2C\log^{12}(m)}\mI_S-(1-\lambda)v_Sv_S^\top/\|v_S\|_2^2.
    \]
    This then gives us that
    \[
    10-\lambda_{\min}\geq\lambda_{\min}\!\left(\left(\mI_S+(\lambda^{-1/2}-1)\frac{v_Sv_S^\top}{\|v_S\|_2^2}\right)\wt{\mn}_{F,w}\left(\mI_S+(\lambda^{-1/2}-1)\frac{v_Sv_S^\top}{\|v_S\|_2^2}\right)\right)
    \geq\frac1{2C\log^{12}(m)},
    \]
    Also $\lambda_{\max}\leq10<2C\log^{12}(m)$, and as such, \textsc{DetectSpectralDeviation} will return False. By the contrapositive, we have that if \textsc{DetectSpectralDeviation} returns True, then the smallest eigenvalue of $\wt{\mn}_F$ has dropped by at least a factor of $2$.

    Suppose now on the other hand that \textsc{DetectSpectralDeviation} returns False. By the guarantees of \textsc{LanczosIteration},
    \begin{align*}
    \lambda_{\min}\!\left(\left(\mI_S+(\lambda^{-1/2}-1)\frac{v_Sv_S^\top}{\|v_S\|_2^2}\right)\wt{\mn}_{F,w}\left(\mI_S+(\lambda^{-1/2}-1)\frac{v_Sv_S^\top}{\|v_S\|_2^2}\right)\right)
    &\geq10-\lambda_{\min}-\frac1{16C\log^{12}(m)}\\
    &\geq\frac1{4C\log^{12}(m)}.
    \end{align*}
    Together with the upper bound above, this gives:
    \[
    \wt{\mn}_{F,w}\sim_{4C\log^{12}(m)}\mI_S-(1-\lambda)v_Sv_S^\top/\|v_S\|_2^2.
    \]
    Now, applying Lemma~\ref{lem:AF=A_implies_AFw=Aw_unbounded} to $\ma=\wt{\mb}_F$, the same $\mU$, $c=4C\log^{12}(m)$, and $\epsilon_1=1/(100C^{3/2}\log^{18}(m))$, we have that:
    \[
    \wt{\mn}_F\sim_{8C\log^{12}(m)}\mI_S-(1-\lambda)v_Sv_S^\top/\|v_S\|_2^2.
    \]
    This gives us that:
    \begin{align*}
    \wt{\mL}_F^{-1}
    &\preceq8C\log^{12}(m)\,\md_S^{-1/2}(\mI_S+(\lambda^{-1}-1)v_Sv_S^\top/\|v_S\|_2^2)\md_S^{-1/2}\\
    &\preceq32C\log^{12}(m)\,\md_S^{-1/2}(\mI_S+(\lambda^{-1}-1)v_Sv_S^\top)\md_S^{-1/2}.
    \end{align*}
    Hence, our leverage scores are still overestimates of the true leverage scores:
    \[
    \tau_e=32C\log^{12}(m)\,b_e^\top\md^{-1/2}(\mI+(\lambda^{-1}-1)vv^\top)\md^{-1/2}b_e
    \geq b_e^\top\wt{\mL}_F^{-1}b_e.\qedhere
    \]
\end{proof}

We are now equipped to prove the guarantees of our spectral sparsifier.

\begin{proof}[Proof of \Cref{thm:spectral_sparsification_two_sparse}]

\begin{algorithm2e}[htbp!]
\caption{Dynamic Spectral Sparsification for Balanced Lossy Expanders (Deletion Only)}\label{alg:spectral_sparsification_two_sparse}
\DontPrintSemicolon
\textbf{Parameters:} Error parameter $0<\epsilon<1$, additive error parameter $\epsad$ as above, and failure probability $\delta$ for each randomized call.\\
\textbf{Input:} Lossy adjacency matrix $\mb \in \R^{m \times n}$ of a $\balloss$-balanced lossy $\phi$-expander with $\balloss \leq \frac{\phi^2}{2\cdot10^4\log^2m}$, $d$ is such that $d_{\gbar} \leq d \leq 9d_{\gbar}$, extended adjacency matrix $\wt{\mb} = \begin{bmatrix}
            \mb \\
            \epsad^{1/2}\md^{1/2}
            \end{bmatrix}$ undergoing only deletions, and fixed row factors $g_e$ with $\alpha\leq|g_e|<2\alpha$.

\SetKwFunction{Initialize}{Initialize}
\SetKwFunction{Delete}{Delete}
\SetKwFunction{Sparsify}{Sparsify}

\SetKwProg{Fn}{procedure}{:}{}

\Fn{\Initialize{$\wt{\mb}$}}
{Run $\textsc{ComputeLeverageScores}(\wt{\mb})$ to obtain $v,\lambda$, and set $\tau_e=32C\log^{12}(m)\,b_e^\top\md^{-1/2}(\mI+(\lambda^{-1}-1)vv^\top)\md^{-1/2}b_e$.\\
$S \leftarrow [n]$, $F \leftarrow [m]$. Store $v,\lambda$ and an efficient sampling data structure for $\tau$, keeping $\md$ fixed for the component lifetime.
}

\Fn{\Delete{$i \in [m]$}}
{Delete $i$ from $F$ and from the sampling data structure. If a vertex $j$ now has zero support, also delete $j$ from $S$. Retire the component if $\operatorname{vol}_d(S)<\operatorname{vol}_d(V)/2$.
}

\Fn{\Sparsify{}}
{\If{$\textsc{DetectSpectralDeviation($\wt{\mb},S,F,\tau$)}$}{
Run $\textsc{ComputeLeverageScores}(\wt{\mb}_F)$ and recompute $\tau$ using the displayed leverage score formula. Reset the reference matrix, $v,\lambda$, and sampling dictionary to this surviving component, keeping $\md$ fixed.}
Sample $q = \lceil C\|4\tau\|_1\log(n/\delta)\epsilon^{-2}\rceil$ weighted original rows $g_e b_e$ of $\mg_F\mb_F$ with probabilities $p_e=\tau_e/\|\tau\|_1$ and weight $1/(qp_e)$ per draw, adding repeated weights. Keep the diagonal rows of $\alpha\epsad^{1/2}\md_S^{1/2}$ at weight $1$, and let $w\in\R^F$ be the $O(q)$-sparse vector of original-row weights obtained. \\
Return $w,4\tau$.
}
\end{algorithm2e}

Suppose the minimum eigenvalue of $\ma^\top \ma$ is lower bounded by $\lambda_1$. 

We will first use Lemma~\ref{lem:jkls_decomposition} to reduce the problem to the sparsification problem on lossy Laplacians. We will construct a sparsifier for each lossy Laplacian with a small additive $\epsad$ error. This suffices to ensure that the sum produced is a spectral sparsifier.

Solving the dynamic spectral sparsification on each component can be done with Algorithm~\ref{alg:spectral_sparsification_two_sparse}. For each component, whenever we perform an edge deletion, we will update the data structures in Algorithm~\ref{alg:leverage_score_two_sparse} and Algorithm~\ref{alg:spectral_deviation_detection_two_sparse}. Whenever we wish to construct a spectral sparsifier, we use Algorithm~\ref{alg:spectral_deviation_detection_two_sparse} to detect when our leverage scores are no longer a good enough estimate and Algorithm~\ref{alg:leverage_score_two_sparse} to recompute them. After computing the spectral approximation $\mI - (1 - \lambda)vv^\top$ of $\wt{\mn}$, we can compute the leverage scores of $\ma$ through $(\ma h)_{S_i} = \mg_i\mb^{(i)}\ms^{(i)}
            \left(\begin{bmatrix}h\\-h\end{bmatrix}\right)_{J_i}$, and using the fact that each row is two-sparse, and hence computable in constant time. We justify below the leverage score overestimates after lifting and removing the added diagonal matrices. 

\paragraph{Correctness} The correctness of this algorithm constructing an $\epsilon$-spectral sparsifier for each lossy Laplacian follows from Lemma~\ref{lem:detect_spectral_deviation_two_sparse_correctness}, since if Algorithm~\ref{alg:spectral_deviation_detection_two_sparse} returns False, $\tau$ is still a set of valid leverage score overestimates. After a True result, Algorithm~\ref{alg:leverage_score_two_sparse} supplies fresh overestimates. The bucket comparison above makes $4\tau$ valid leverage score overestimates for the weighted extended matrix $(\mb_F^{(i)})^\top\mg_{i,F}^2\mb_F^{(i)}+\alpha_i^2\epsad\md_S^{(i)}$. Sampling with these leverage scores gives the claimed weighted component approximation. The fixed diagonal rows cancel in the sampling error.

We now show that the sum produced is a sparsifier for the whole matrix. We have from Lemma~\ref{lem:jkls_decomposition} that for any vector $h$, we have:
\begin{align*}
    h^\top \ma^\top \ma h &= \sum_{i} (\ma h)_{S_i}^\top (\ma h)_{S_i}.
\end{align*}
Here, it suffices to construct an $\epsilon/4$-spectral sparsifier of the extended matrix, provided that the total added diagonal error is small enough. By Lemma~\ref{lem:jkls_decomposition}, we have that:
        \begin{align*}
            (\ma h)_{S_i}=\mg_i\mb^{(i)}\ms^{(i)}\mr_i h
            =\mg_i\mb^{(i)}\ms^{(i)}\left(\begin{bmatrix}h\\-h\end{bmatrix}\right)_{J_i}.
        \end{align*}
The diagonal term in component $i$ is $\alpha_i^2\epsad\md^{(i)}$. Each vertex appears at most $O(\log^3 m\log^2 W_A\balloss^{-1})$ times. Since the components are unweighted and balanced, $\md^{(i)}\preceq O(m)\mI$. The diagonal entries of $\ms^{(i)}$ are at most $O(W_A)$, and $\alpha_i\leq O(W_A^2)$. Hence we have
\[
\left\|\sum_i\alpha_i^2\mr_i^\top\ms^{(i)}\md^{(i)}\ms^{(i)}\mr_i\right\|_2
\leq O(mW_A^6\log^3(m)\log^2(W_A)\balloss^{-1}).
\]
We will set
\[
\epsad=\min\left\{\balloss,\frac{\epsilon\lambda_1}{C mW_A^6\log^{14}(m)\log^2(W_A)}\right\},
\qquad \phi=c_\phi\log^{-3}m,\qquad \balloss=c_\beta\log^{-11}m,
\]
for a sufficiently large absolute constant $C$ and sufficiently small positive absolute constants $c_\phi,c_\beta$. Thus
\[
0\preceq\epsad\sum_i\alpha_i^2\mr_i^\top\ms^{(i)}\md^{(i)}\ms^{(i)}\mr_i
\preceq\frac{\epsilon\lambda_1}{100}\mI\preceq\frac{\epsilon}{100}\ma^\top\ma.
\]
\begin{table}[!ht]
\renewcommand{\arraystretch}{1.2}
\centering
\begin{tabular}{|c|c|c|c|}
\hline
{\bf Param}&$\phi$&$\balloss$&$\epsad$\\ \hline
{\bf Value}&$c_\phi\log^{-3}m$&$c_\beta\log^{-11}m$&
$\min\left\{\balloss,\frac{\epsilon\lambda_1}{C mW_A^6\log^{14}(m)\log^2(W_A)}\right\}$\\ \hline
\end{tabular}
\caption{Choice of parameters for \Cref{thm:spectral_sparsification_two_sparse}.}
\label{tab:parameters}
\end{table}

The diagonal rows are kept with weight $1$ in every component. Summing the component approximations therefore gives
\begin{align*}
&\ma^\top\mw\ma+\epsad\sum_i\alpha_i^2\mr_i^\top\ms^{(i)}\md^{(i)}\ms^{(i)}\mr_i\\
&\qquad\approx_{\epsilon/4}\ma^\top\ma+\epsad\sum_i\alpha_i^2\mr_i^\top\ms^{(i)}\md^{(i)}\ms^{(i)}\mr_i.
\end{align*}
Subtracting the added diagonal terms from the corresponding additive inequalities yields
\[
-\frac{\epsilon}{4}(1+\epsilon/100)\ma^\top\ma
\preceq\ma^\top\mw\ma-\ma^\top\ma
\preceq\frac{\epsilon}{4}(1+\epsilon/100)\ma^\top\ma.
\]
Since $\frac{\epsilon(1+\epsilon/100)}{4-\epsilon(1+\epsilon/100)}\leq\epsilon$ for $0<\epsilon<1$, this gives the required spectral approximation using only original rows.

Finally, the component leverage scores also give leverage score overestimates for $\ma$. Since
\begin{align*}
&\mr_i^\top\ms^{(i)}\left((\mb^{(i)})^\top\mg_i^2\mb^{(i)}+\alpha_i^2\epsad\md^{(i)}\right)\ms^{(i)}\mr_i\\
&\qquad\preceq\ma^\top\ma+\epsad\sum_j\alpha_j^2\mr_j^\top\ms^{(j)}\md^{(j)}\ms^{(j)}\mr_j,
\end{align*}
we have
\begin{align*}
&\ms^{(i)}\mr_i\left(\ma^\top\ma+\epsad\sum_j\alpha_j^2\mr_j^\top\ms^{(j)}\md^{(j)}\ms^{(j)}\mr_j\right)^{-1}\mr_i^\top\ms^{(i)}\\
&\qquad\preceq\left((\mb^{(i)})^\top\mg_i^2\mb^{(i)}+\alpha_i^2\epsad\md^{(i)}\right)^{-1}.
\end{align*}
For a row $a_e^\top=g_e b_e^\top\ms^{(i)}\mr_i$, the bound on the added diagonal terms then gives
\begin{align*}
a_e^\top(\ma^\top\ma)^{-1}a_e
&\leq(1+\epsilon/100)g_e^2b_e^\top
\left((\mb^{(i)})^\top\mg_i^2\mb^{(i)}+\alpha_i^2\epsad\md^{(i)}\right)^{-1}b_e\\
&\leq4(1+\epsilon/100)\tau_e.
\end{align*}
Multiplying the returned leverage scores $4\tau$ by $1+\epsilon/100$ therefore supplies the claimed sampling data structure for $\ma$.

We now bound the amortized time complexity of this algorithm. 

\paragraph{Initialize} The time required to initialize the decomposition is $O(m\log^7 m)$ by Lemma~\ref{lem:jkls_decomposition}. Initializing a single component requires running \textsc{ComputeLeverageScores} and constructing its sampling data structure. This is dominated by the calls to \textsc{PowerIteration}, which take
\[
O(m^{(i)}\phi^{-2}\log(n/\epsad)\log(n/\delta_*))
\]
time by Theorem 4.10 of \cite{jkls25}. Note that since $b_e$ is two-sparse, each $\tau_e$ can be computed in constant time. Summing across all components, we have that the total time complexity of \textsc{Initialize} is:
\begin{align*}
    O\!\left(m\log^7(m)\log\!\left(\frac{nmW_A(1+\lambda_1^{-1})}{\epsilon}\right)\log(n/\delta_*)\right).
\end{align*}

\paragraph{Update} By Lemma~\ref{lem:jkls_decomposition}, the recourse of this decomposition is $O(\phi^{-2}\log m)$. Each deletion from the sampling data structure takes $O(\log m)$ time. For new components that are created and also need to be initialized, the amortized time complexity is the recourse multiplied by the per-edge initialization cost. Including the decomposition's update time gives us an amortized time complexity of:
\begin{align*}
    O\!\left(k\log^{14}(m)\log\!\left(\frac{nmW_A(1+\lambda_1^{-1})}{\epsilon}\right)\log(n/\delta_*)\right)
\end{align*}
for $k$ updates.

\paragraph{Sparsify} Whenever $\textsc{Sparsify}(\epsilon)$ is called for a two-sparse matrix, we call $\textsc{Sparsify}(\epsilon/4)$ on each component, and return the summed result. The sparsity of the returned vector for each component is bounded by $q=O(\|\tau\|_1\log(n/\delta_*)\epsilon^{-2})$. By Lemma~\ref{lem:leverage_score_two_sparse_correctness}, $\|\tau\|_1=O(n^{(i)}\phi^{-6})$. Summing over all components, and using the bound on the sum of $n^{(i)}$ in Lemma~\ref{lem:jkls_decomposition}, we have that the total sparsity of the vector returned is:
\begin{align*}
    O(n\log^{32}(m)\log^2(W_A)\log(n/\delta_*)\epsilon^{-2}).
\end{align*}
Algorithm~\ref{alg:spectral_deviation_detection_two_sparse} uses $O(n^{(i)}\phi^{-18}\log(n/\delta_*))$ sampled rows and $O(\phi^{-2}\log(n\phi^{-4})\log(n/\delta_*))$ matrix-vector products per component. Including the time to sample the output rows, the time required for a query, before recomputing leverage scores, is:
\begin{align*}
    O\!\left(n\log^2(W_A)\log(n/\delta_*)\left[\log^{74}(m)\log(n\log m)\log(n/\delta_*)+\epsilon^{-2}\log^{33}(m)\right]\right).
\end{align*}

The remaining amortized time complexity is bounded by the number of times that \textsc{DetectSpectralDeviation} returns True times the time required to run \textsc{ComputeLeverageScores}. By Lemma~\ref{lem:detect_spectral_deviation_two_sparse_correctness}, if Algorithm~\ref{alg:spectral_deviation_detection_two_sparse} returns True, then $\lambda_1(\wt{\mn}_F)\leq\frac12\lambda_1(\wt{\mn})$. Since the smallest eigenvalue is bounded below by $\epsad$ and above by $4$, this can occur at most $O(\log(\epsad^{-1}))$ times for each component. As discussed in the analysis of \textsc{Initialize}, recomputing the leverage scores and rebuilding the sampling data structure takes $O(m^{(i)}\phi^{-2}\log(n/\epsad)\log(n/\delta_*))$ time.

Over the course of $k$ updates, given that the recourse of the decomposition is $O(\phi^{-2}\log m)$, the total number of edges that can appear in all components is $O(m+k\phi^{-2}\log m)$. This bounds the total amortized cost by:
\begin{align*}
    &O\!\left((m+k\phi^{-2}\log m)\phi^{-2}\log(n/\epsad)\log(n/\delta_*)\log(\epsad^{-1})\right)\\
    ={}&O\!\left((m\log^7(m)+k\log^{14}(m))\log^2\!\left(\frac{nmW_A(1+\lambda_1^{-1})}{\epsilon}\right)\log(n/\delta_*)\right).
\end{align*}
We amortize the latter term into the time complexity of \textsc{Update}, to get the desired bounds.

Finally, allocate failure probability $\delta/(j(j+1))$ to the $j$-th randomized call, with fresh randomness conditional on the preceding history. The union bound $\sum_{j\geq1}\delta/(j(j+1))=\delta$ gives simultaneous correctness for the update and query sequence. For any finite prefix, let $\delta_*$ be its smallest allocated failure probability in the bounds above.
\end{proof}

\section{Data Structures and a Deterministic Algorithm for Rank-$r$ Finite-sum Optimization}

In this section, we instantiate our robust IPM in Section~\ref{sec:IPM} to develop a deterministic algorithm that solves the rank-$r$ finite-sum optimization problem  \eqref{eq:rank-k-problem-setup}, which proves Theorem~\ref{thm:general_ERM}. We first introduce two data structures in Sections~\ref{sec:general_ERM_x_mu_maintenance} and~\ref{sec:general_ERM_inverse_maintenance}. Then, we use them to implement the subroutine \textsc{RobustStep} (Algorithm~\ref{alg:robust-step}) and solve \eqref{eq:rank-k-problem-setup} in Section~\ref{sec:IPM_deterministic_runtime}. We consider a specialized version of Algorithm~\ref{alg:robust-step} where $\mv=\nabla^2\phi(\ov x)$, the matrix $\overline\mh$ in Line~\ref{lin:spectral-approx-robust-step} satisfies $\overline\mh=\ma^\top\mv\ma$, and the update $\delta_s$ is deterministically set as $\delta_s \leftarrow t(h - \mv^{1/2}\delta_r)$. Our data structure is largely inspired by and builds upon the deterministic data structures for linear programs in~\cite{b20,lee2021tutorial}.

\subsection{Data Structure for Maintaining $\ov x$ and $\ov\mu$}\label{sec:general_ERM_x_mu_maintenance}

Here we present a data structure for maintaining $\ov x$ and $\ov\mu$ when performing the update \textsc{RobustStep} in Algorithm~\ref{alg:robust-step}.

\begin{algorithm2e}[htbp!]
\caption{Data structure for maintaining $\ov x$ and $\ov\mu$}
\label{alg:x_mu_maintenance_deterministic}
\textbf{Parameter: }$0<\sigma\leq 1/10$

\Members{}{$p\in \mathbb{N},\mathcal S_x,\mathcal S_\mu\subseteq \mathbb{N}$\\
$\ov x,x^{(1)},x^{(2)},\ldots\in\R^k$\\
$\ov \mu,\mu^{(1)},\mu^{(2)},\ldots\in\R^k$
}

\Procedure{\textsc{Initialize}$(x^{(0)}\in\R^k,\mu^{(0)}\in\R^k)$}{
$p\leftarrow 0$, $\ov x\leftarrow x^{(0)}$, $\ov \mu\leftarrow\mu^{(0)}$
}

\Procedure{\textsc{Update}$(x,\mu\in\R^k)$}{
$p\leftarrow p+1$, $x^{(p)}\leftarrow x$, $\mu^{(p)}\leftarrow\mu, \mathcal S_x\leftarrow\emptyset$

\For{$\ell=0,1,\ldots,\lceil\log k\rceil$}{
    \If{$p=0\ \mathrm{mod}\ 2^{\ell}$}{
    \lIf{$\ell =\lceil \log k\rceil$}{
    $\mathcal{S}_x\leftarrow [n]$
    }
    \lElse{
        $\mathcal{S}_x\leftarrow\mathcal{S}_x\cup \Big\{i\colon\big\|x_i^{(p)}-x_i^{(p-2^\ell)}\big\|_{\nabla^2\phi_i(x_i^{(p-2^{\ell})})}\geq\frac{\sigma}{4\lceil\log k\rceil}\Big\}$
        }
    }
}
$\mathcal S_\mu\leftarrow\mathcal S_x$\;
\For{$\ell=0,1,\ldots,\lceil\log k\rceil$}{
    \If{$p=0\ \mathrm{mod}\ 2^{\ell}$}{
    \lIf{$\ell =\lceil \log k\rceil$}{
    $\mathcal{S}_\mu\leftarrow [n]$
    }
    \lElse{
        $\mathcal{S}_\mu\leftarrow\mathcal{S}_\mu\cup \Big\{i\colon\big\|\mu_i^{(p)}-\mu_i^{(p-2^\ell)}\big\|_{\nabla^2\phi_i(x_i^{(p-2^{\ell})})}^*\geq\frac{\sigma}{4\lceil\log k\rceil}\Big\}$
        }
    }
}
$\ov x_i\leftarrow x_i$ for all $i\in \mathcal S_x$, $\ov \mu_i\leftarrow \mu_i$ for all $i\in \mathcal S_\mu$

Return $\ov x,\ov \mu$.
}
\end{algorithm2e}

\begin{lemma}\leavevmode\phantomsection\label{lem:x_mu_data_structure_guarantee}%
The data structure described in Algorithm~\ref{alg:x_mu_maintenance_deterministic} supports the following operations.
\begin{itemize}
\item \textsc{Initialize}($x^{(0)}, \mu^{(0)}\in\R^k$): initialize two vectors $\ov x\leftarrow x^{(0)}$ and $\ov\mu\leftarrow \mu^{(0)}$ and a counter $p\leftarrow 0$.
\item \textsc{Update}($x,\mu\in\R^k$): increase the counter $p$ by $1$, store the values of $(x,\mu)$ in $(x^{(p)},\mu^{(p)})$, and update the values of $(\ov x,\ov \mu)$ such that $\|x_i-\ov x_i\|_{\nabla^2\phi_i(\ov x_i)}\leq \sigma$, $\|\mu_i-\ov \mu_i\|_{\nabla^2\phi_i(\ov x_i)}^*\leq \sigma$ for all $i\in[n]$, and output the current values of $\ov x$ and $\ov\mu$.
\end{itemize}
Consider an update sequence $(x^{(0)},\mu^{(0)}),\ldots,(x^{(p)},\mu^{(p)})$ that satisfies %
\[
\big\|\mu^{(\tau)}-\mu^{(\tau-1)}\big\|_{\nabla^2\phi(x^{(\tau-1)})}^*\leq \beta_\mu,\quad \big\|x^{(\tau)}-x^{(\tau-1)}\big\|_{\nabla^2\phi(x^{(\tau-1)})}\leq \beta_x.
\]
for any $1\leq\tau\leq p$. Then, we have $\|\ov x^{(\tau)}-\ov x^{(\tau-1)}\|_0\leq O\left((\max_{i\in[n]}k_i)2^{2\ell_\tau}(\beta_x/\sigma)^2\lceil\log k\rceil^2\right)$ and $\|\ov \mu^{(\tau)}-\ov \mu^{(\tau-1)}\|_0\leq O\left((\max_{i\in[n]}k_i)2^{2\ell_\tau}\lceil\log k\rceil^2(\beta_x^2+\beta_\mu^2)/\sigma^2\right)$ for all $1\leq\tau\leq p$ with $2^{\lceil\log k\rceil}\nmid\tau$, where $\ov x^{(\tau)}$ and $\ov \mu^{(\tau)}$ denote the value of $\ov x$ and $\ov \mu$ after calling \textsc{Update} for the $\tau$-th time, and $\ell_\tau$ is the largest integer $\ell$ with $\tau=0$ mod $2^\ell$. When $2^{\lceil\log k\rceil}\mid\tau$, both coordinate-change counts are at most $k$.
\end{lemma}

Before proving Lemma~\ref{lem:x_mu_data_structure_guarantee}, we first present the following two results.

\begin{lemma}\label{lem:sequence-Hessian-norm-upper-bound-x}
For any $i\in [n]$ and a sequence of points $x^{(0)},\ldots,x^{(\omega)}$ satisfying $\big\|x_i^{(j)}-x_i^{(j-1)}\big\|_{\nabla^2\phi_i(x_i^{(j-1)})}\leq \hat\sigma$,
for some $\omega,\hat\sigma$ satisfying $\omega\hat\sigma\leq1/6$, we have $\big\|x_i^{(\omega)}-x_i^{(0)}\big\|_{\nabla^2\phi_i(x_i^{(0)})}\leq 2\omega\hat{\sigma}$.
\end{lemma}
\begin{proof}
Since $\omega\hat\sigma\leq 1/6$, for any $1\leq j\leq \omega$ we have
\begin{align*}
\nabla^2\phi_i(x_i^{(j)})
\succeq (1-\hat\sigma)^{2j}\nabla^2\phi_i(x_i^{(0)})
\succeq \frac12\nabla^2\phi_i(x_i^{(0)})
\end{align*}
by Lemma~\ref{lem:hessiansc}. Then,
\begin{align*}
\big\|x_i^{(\omega)}-x_i^{(0)}\big\|_{\nabla^2\phi_i(x_i^{(0)})}
&\leq \sum_{j\in[\omega]} \big\|x_i^{(j)}-x_i^{(j-1)}\big\|_{\nabla^2\phi_i(x_i^{(0)})}\\
&\leq 2\sum_{j\in[\omega]} \big\|x_i^{(j)}-x_i^{(j-1)}\big\|_{\nabla^2\phi_i(x_i^{(j-1)})}\leq 2\omega\hat{\sigma}. \qedhere
\end{align*}
\end{proof}

\begin{lemma}\label{lem:sequence-Hessian-norm-lower-bound-x}
For any $i\in [n]$ and a sequence of points $x^{(0)},\ldots,x^{(\omega)}$ satisfying $\big\|x_i^{(\omega)}-x_i^{(0)}\big\|_{\nabla^2\phi_i(x_i^{(0)})}\geq \hat{\sigma}$ for some $\hat\sigma\leq 1/4$, we have $\sum_{j\in[\omega]}\big\|x_i^{(j)}-x_i^{(j-1)}\big\|_{\nabla^2\phi_i(x_i^{(j-1)})}\geq \hat\sigma/2$.
\end{lemma}
\begin{proof}
We use $\widehat \omega$ to denote the smallest $j$ satisfying $\big\|x_i^{(j)}-x_i^{(0)}\big\|_{\nabla^2\phi_i(x_i^{(0)})}\geq \hat{\sigma}$. Then by Lemma~\ref{lem:hessiansc}, for any $j\leq \widehat\omega$ we have
\begin{align*}
\nabla^2\phi_i(x_i^{(j-1)})
\succeq(1-2\hat\sigma)\nabla^2\phi_i(x_i^{(0)})
\succeq\frac{1}{2}\nabla^2\phi_i(x_i^{(0)}),
\end{align*}
and
\begin{align*}
\big\|x_i^{(j)}-x_i^{(j-1)}\big\|_{\nabla^2\phi_i(x_i^{(j-1)})}
\geq \frac{1}{2}\big\|x_i^{(j)}-x_i^{(j-1)}\big\|_{\nabla^2\phi_i(x_i^{(0)})},
\end{align*}
which gives
\begin{align*}
\sum_{j\in[\omega]}\big\|x_i^{(j)}-x_i^{(j-1)}\big\|_{\nabla^2\phi_i(x_i^{(j-1)})}
&\geq \sum_{j\in[\widehat\omega]}\big\|x_i^{(j)}-x_i^{(j-1)}\big\|_{\nabla^2\phi_i(x_i^{(j-1)})}\\
&\geq \frac{1}{2}\sum_{j\in[\widehat\omega]}\big\|x_i^{(j)}-x_i^{(j-1)}\big\|_{\nabla^2\phi_i(x_i^{(0)})}\\
&\geq\frac{1}{2}\big\|x_i^{(\widehat\omega)}-x_i^{(0)}\big\|_{\nabla^2\phi_i(x_i^{(0)})}\geq\frac{\hat\sigma}{2}. \qedhere
\end{align*}
\end{proof}

\begin{proof}[Proof of Lemma~\ref{lem:x_mu_data_structure_guarantee}]
We first prove that \textsc{Update}$(x,\mu)$ achieves the claimed guarantee that $\|x_i-\ov x_i\|_{\nabla^2\phi_i(\ov x_i)}\leq \sigma$, $\|\mu_i-\ov \mu_i\|_{\nabla^2\phi_i(\ov x_i)}^*\leq \sigma$.

For any $\tau$ and any $i\in[n]$, if $\ov x_i$ is updated in this update, we directly have
\[
\|\ov x_i^{(\tau)}-x^{(\tau)}_i\|_{\nabla^2\phi_i(\ov x_i^{(\tau)})}=0\leq \sigma.
\]
Otherwise, we use $\tau'$ to denote the update when $\ov x_i$ was last updated. Then, there exists a sequence
\[
\tau'=\tau_0\leq\tau_1\leq\cdots\leq \tau_\omega=\tau
\]
with $\omega \leq 2\lceil \log k \rceil$, such that for each $1 \leq j \leq \omega$, the difference $\tau_j - \tau_{j-1}$ is a power of two that divides $\tau_j$. By the description of \textsc{Update}, this implies
\begin{align*}
    \big\|x_i^{(\tau_j)}-x^{(\tau_{j-1})}_i\big\|_{\nabla^2\phi_i( x_i^{(\tau_{j-1})})}
    \leq \frac{\sigma}{4\lceil \log k\rceil},\quad\forall j\leq \omega.
\end{align*}
Applying Lemma~\ref{lem:sequence-Hessian-norm-upper-bound-x}, we obtain
\begin{align*}
\big\|x_i^{(\tau)}-x^{(\tau')}_i\big\|_{\nabla^2\phi_i( x_i^{(\tau')})}\leq 2\omega\cdot\frac{\sigma}{4\lceil \log k\rceil}\leq \sigma,
\end{align*}
or equivalently,
\[
\|\ov x_i^{(\tau)}-x^{(\tau)}_i\|_{\nabla^2\phi_i(\ov x_i^{(\tau)})}\leq \sigma.
\]
Similarly, if $\ov \mu_i$ is updated in this iteration, we directly have
\[
\|\ov \mu_i^{(\tau)}-\mu^{(\tau)}_i\|_{\nabla^2\phi_i(\ov x_i^{(\tau)})}^*=0\leq \sigma.
\]
Otherwise, we use $\tau'$ to denote the iteration when $\ov\mu_i$ was last updated. Then, there exists a sequence of iterations
\[
\tau'=\tau_0\leq\tau_1\leq\cdots\leq \tau_\omega=\tau
\]
with $\omega \leq 2\lceil \log k \rceil$, such that for each $1 \leq j \leq \omega$, the difference $\tau_j - \tau_{j-1}$ is a power of two that divides $\tau_j$. By the description of \textsc{Update}, this implies
\begin{align*}
    \big\|\mu_i^{(\tau_j)}-\mu^{(\tau_{j-1})}_i\big\|^*_{\nabla^2\phi_i( x_i^{(\tau_{j-1})})}
    \leq \frac{\sigma}{4\lceil \log k\rceil},\quad\forall j\leq \omega.
\end{align*}
Since $\ov x_i$ also has not been updated since $\tau'$, the already proved $x$-accuracy bound and Lemma~\ref{lem:hessiansc}, with $(1-\sigma)^{-1}\leq2$, give
\begin{align*}
\big\|\ov \mu_i^{(\tau)}-\mu^{(\tau)}_i\big\|_{\nabla^2\phi_i(\ov x_i^{(\tau)})}^*
&\leq 2\sum_{j=1}^{\omega}\big\|\mu_i^{(\tau_j)}-\mu_i^{(\tau_{j-1})}\big\|_{\nabla^2\phi_i(x_i^{(\tau_{j-1})})}^*\\
&\leq 2\omega\cdot\frac{\sigma}{4\lceil \log k\rceil}\leq \sigma.
\end{align*}

Next, we bound the number of coordinates that change between $\ov x^{(\tau)}$ and $\ov x^{(\tau-1)}$. If $2^{\lceil\log k\rceil}\mid\tau$, the algorithm refreshes every block, and both coordinate-change counts are at most $k$. Below assume $2^{\lceil\log k\rceil}\nmid\tau$. For any $\ell\leq \ell_\tau$, define
\[
\mathcal S_x^\ell\defeq \Big\{i\colon\big\|x_i^{(\tau)}-x_i^{(\tau-2^\ell)}\big\|_{\nabla^2\phi_i(x_i^{(\tau-2^{\ell})})}\geq\frac{\sigma}{4\lceil\log k\rceil}\Big\}.
\]
By Lemma~\ref{lem:sequence-Hessian-norm-lower-bound-x}, for each $i\in \mathcal S_x^\ell$ we have
\[
\sum_{j=\tau-2^{\ell}+1}^{\tau} \big\|x_i^{(j)}-x_i^{(j-1)}\big\|_{\nabla^2\phi_i( x_i^{(j-1)})}\geq \frac{\sigma}{8\lceil \log k\rceil},
\]
and moreover,
\begin{align*}
\sum_{j=\tau-2^{\ell}+1}^{\tau} \big\|x_i^{(j)}-x_i^{(j-1)}\big\|_{\nabla^2\phi_i( x_i^{(j-1)})}^2
\geq \frac{1}{2^\ell}\cdot \Big(\frac{\sigma}{8\lceil \log k\rceil}\Big)^2.
\end{align*}
On the other hand, by the condition in the lemma statement, we have
\begin{align*}
\sum_{j=\tau-2^{\ell}+1}^{\tau} \big\|x^{(j)}-x^{(j-1)}\big\|_{\nabla^2\phi(x^{(j-1)})}^2\leq 2^{\ell}\beta_x^2.
\end{align*}
Combining the two, we obtain
\[
\frac{1}{2^\ell}\cdot \Big(\frac{\sigma}{8\lceil \log k\rceil}\Big)^2\big|\mathcal S_x^\ell\big|\leq 2^\ell\beta_x^2
\]
which implies
\[
\big|\mathcal S_x^\ell\big|\leq 2^{6+2\ell}(\beta_x/\sigma)^2\lceil\log k\rceil^2.
\]
Summing over all $\ell\leq \ell_\tau$, we can conclude that
\begin{align*}
\|\ov x^{(\tau)}-\ov x^{(\tau-1)}\|_0
\leq \sum_{\ell=0}^{\ell_\tau}\sum_{i\in\mathcal S_x^\ell}k_i
\leq O\left((\max_{i\in[n]}k_i)2^{2\ell_\tau}\frac{\beta_x^2}{\sigma^2}\lceil\log k\rceil^2\right).
\end{align*}
As for the number of coordinates that change between $\ov \mu^{(\tau)}$ and $\ov \mu^{(\tau-1)}$, for any $\ell\leq \ell_\tau$ we define
\[
\mathcal S_\mu^\ell\defeq \mathcal S_x^\ell\cup \Big\{i\colon\big\|\mu_i^{(\tau)}-\mu_i^{(\tau-2^\ell)}\big\|^*_{\nabla^2\phi_i(x_i^{(\tau-2^\ell)})}\geq\frac{\sigma}{4\lceil\log k\rceil}\Big\},
\]
which satisfies $|\mathcal S_\mu|\leq\sum_{\ell=0}^{\ell_\tau}|\mathcal S_\mu^\ell|$. To bound the size of $\mathcal S_\mu^{\ell}$ for any $\ell$, we define
\begin{align*}
\wt{\mathcal{S}}_{x}^{\ell}\defeq\left\{i\colon \exists\, 0<\omega\leq 2^\ell\text{ s.t. }\big\|x_i^{(\tau-2^\ell+\omega)}-x_i^{(\tau-2^\ell)}\big\|_{\nabla^2\phi_i(x_i^{(\tau-2^{\ell})})}\geq \frac{\sigma}{4\lceil \log k\rceil}\right\},
\end{align*}
which consists of all coordinates $i$ for which the variable $x_i$ experiences a non-negligible change at some point within the interval $[\tau - 2^\ell, \tau]$, and denote
\begin{align*}
\wt {\mathcal{S}}_{\mu}^\ell\defeq \Big\{i\notin \wt {\mathcal{S}}_{x}^\ell\,\Big|\,\big\|\mu_i^{(\tau)}-\mu_i^{(\tau-2^\ell)}\big\|_{\nabla^2\phi_i(x_i^{(\tau-2^\ell)})}^*\geq\frac{\sigma}{4\lceil\log k\rceil}\Big\}.
\end{align*}
Then, we have $\mathcal{S}_{\mu}^\ell\subseteq \wt {\mathcal{S}}_x^\ell\cup\wt {\mathcal{S}}_{\mu}^\ell$. By Lemma~\ref{lem:sequence-Hessian-norm-lower-bound-x}, for each $i\in \wt {\mathcal{S}}_x^\ell$ we have
\[
\sum_{j=\tau-2^{\ell}+1}^{\tau} \big\|x_i^{(j)}-x_i^{(j-1)}\big\|_{\nabla^2\phi_i( x_i^{(j-1)})}\geq \frac{\sigma}{8\lceil\log k\rceil},
\]
and moreover,
\begin{align*}
\sum_{j=\tau-2^{\ell}+1}^{\tau} \big\|x_i^{(j)}-x_i^{(j-1)}\big\|_{\nabla^2\phi_i( x_i^{(j-1)})}^2
\geq  \frac{1}{2^\ell}\cdot \Big(\frac{\sigma}{8\lceil \log k\rceil}\Big)^2.
\end{align*}
On the other hand, by the condition in the lemma statement, we have
\begin{align*}
\sum_{j=\tau-2^{\ell}+1}^{\tau} \big\|x^{(j)}-x^{(j-1)}\big\|_{\nabla^2\phi(x^{(j-1)})}^2\leq 2^{\ell}\beta_x^2.
\end{align*}
Combining the two, we obtain
\[
\frac{1}{2^\ell}\cdot \Big(\frac{\sigma}{8\lceil \log k\rceil}\Big)^2\big|\wt {\mathcal{S}}_x^\ell\big|
\leq 2^\ell\beta_x^2,
\]
which implies
\[
\big|\wt {\mathcal{S}}_x^\ell\big|
\leq 2^{6+2\ell}(\beta_x/\sigma)^2\lceil\log k\rceil^2.
\]
As for the size of $\wt {\mathcal{S}}_\mu^\ell$, observe that for any $i \in \wt {\mathcal{S}}_\mu^\ell$, we have $i \notin \wt {\mathcal{S}}_x^\ell$ by definition. Consequently, it follows that
\begin{align*}
\big\|x_i^{(\tau-2^\ell+\omega)}-x_i^{(\tau-2^\ell)}\big\|_{\nabla^2\phi_i(x_i^{(\tau-2^{\ell})})}\leq \sigma,\quad\forall 0<\omega\leq 2^\ell.
\end{align*}
Applying Lemma~\ref{lem:hessiansc}, this gives
\begin{align*}
\nabla^2\phi_i(x_i^{(\tau-2^\ell+\omega)})
\preceq \frac{1}{(1-\sigma)^2}\nabla^2\phi_i(x_i^{(\tau-2^\ell)})
\preceq 2\nabla^2\phi_i(x_i^{(\tau-2^\ell)}),\quad\forall\, 0\leq\omega\leq 2^\ell.
\end{align*}
Then, by the definition of $\wt {\mathcal{S}}_\mu^\ell$, we have
\[
\sum_{j=\tau-2^{\ell}+1}^{\tau} \big\|\mu_i^{(j)}-\mu_i^{(j-1)}\big\|_{\nabla^2\phi_i( x_i^{(j-1)})}^*
\geq \frac{1}{2}\sum_{j=\tau-2^{\ell}+1}^{\tau} \big\|\mu_i^{(j)}-\mu_i^{(j-1)}\big\|_{\nabla^2\phi_i(x_i^{(\tau-2^\ell)})}^*
\geq \frac{\sigma}{8\lceil \log k\rceil},
\]
and moreover,
\begin{align*}
\sum_{j=\tau-2^{\ell}+1}^{\tau} \big\|\mu_i^{(j)}-\mu_i^{(j-1)}\big\|_{\nabla^2\phi_i( x_i^{(j-1)})}^{*\,2}
\geq \frac{1}{2^\ell}\cdot \Big(\frac{\sigma}{8\lceil \log k\rceil}\Big)^2.
\end{align*}
On the other hand, by the condition in the lemma statement, we have
\begin{align*}
\sum_{j=\tau-2^{\ell}+1}^{\tau} \big\|\mu^{(j)}-\mu^{(j-1)}\big\|_{\nabla^2\phi(x^{(j-1)})}^{*\,2}\leq 2^{\ell}\beta_{\mu}^2.
\end{align*}
Combining the two, we obtain
\[
\frac{1}{2^\ell}\cdot \Big(\frac{\sigma}{8\lceil \log k\rceil}\Big)^2\big|\wt {\mathcal{S}}_\mu^\ell\big|\leq 2^\ell\beta_{\mu}^2
\]
which implies
\[
\big|\wt {\mathcal{S}}_\mu^\ell\big|
\leq 2^{6+2\ell}(\beta_{\mu}/\sigma)^2\lceil\log k\rceil^2
\]
and
\[
|\mathcal{S}_\mu^\ell|\leq |\wt {\mathcal{S}}_x^\ell|+|\wt {\mathcal{S}}_\mu^\ell|\leq 2^{6+2\ell}\lceil\log k\rceil^2(\beta_x^2+\beta_\mu^2)/\sigma^2.
\]
Summing over all $\ell\leq \ell_\tau$, we can conclude that
\begin{equation*}
\|\ov\mu^{(\tau)}-\ov\mu^{(\tau-1)}\|_0
\leq \sum_{\ell=0}^{\ell_\tau}\sum_{i\in\mathcal S_\mu^\ell}k_i
\leq O\left((\max_{i\in[n]}k_i)2^{2\ell_\tau}\lceil\log k\rceil^2\frac{\beta_x^2+\beta_\mu^2}{\sigma^2}\right). \qedhere
\end{equation*}
\end{proof}

\subsection{Inverse Maintenance}\label{sec:general_ERM_inverse_maintenance}
In Algorithm~\ref{alg:robust-step}, note that when $\ma^\top s=c$, the updates $\delta_x$ and $\delta_s$ are solutions to the following linear system of equations:
\[
\begin{aligned}
\nabla ^2\phi(\ov x)\cdot\delta_x+ t^{-1}\delta_s &= h,\\
\ma^\top \delta_s &= 0,\\
\delta_x-\ma\delta_y &= 0,
\end{aligned}
\]
or equivalently, 
\begin{align*}
\begin{bmatrix}
-\dfrac{(\sum_{j=1}^n\exp(2\lambda\ov\gamma_j))^{1/2}}{\alpha}\begin{bmatrix}
    \delta_x\\
    t^{-1}\delta_s\\
    \delta_y
\end{bmatrix}\\[6pt]
    -1
\end{bmatrix}
=\mm(\ov x,\ov \mu)^{-1}\begin{bmatrix}
    0\\
    0\\
    0\\
    1
\end{bmatrix}
\end{align*}
where we denote
\begin{align}\label{eq:deterministic-inverse-def}
\mm(\ov x,\ov \mu)\defeq\begin{bmatrix}
 &\nabla^2\phi(\ov x) &\mI_k &0 & v(\ov x,\ov \mu)\\
 &0 &\ma^\top &0 &0\\
 &\mI_k &0 &-\ma &0\\
 &0 &0 &0 &-1
\end{bmatrix}
\end{align}
and $v(\ov x,\ov \mu)=(v_1(\ov x_1,\ov \mu_1)^\top,\ldots,v_n(\ov x_n,\ov \mu_n)^\top)^\top$ with
\[
v_i(\ov x_i,\ov\mu_i)\defeq\begin{cases}
\exp(\lambda\ov\gamma_i)\ov\mu_i/\ov\gamma_i, & \ov\gamma_i\geq96\sqrt{\alpha},\\
0, & \text{otherwise},
\end{cases}
\qquad \ov\gamma_i=\|\ov\mu_i\|_{\nabla^2\phi_i(\ov x_i),*}.
\]
Hence, to compute the update vectors $(\delta_x,\delta_s)$, it suffices to maintain the inverse matrix $\wt \mm = \mm(\ov x,\ov\mu)^{-1}$. Algorithm~\ref{alg:deterministic-inverse-maintenance} provides a data structure that maintains $\wt{\mm}$ across the iterations of Algorithm~\ref{alg:IPM-meta}.

\begin{algorithm2e}[htbp!]
\caption{Data structure for deterministic inverse maintenance}
\label{alg:deterministic-inverse-maintenance}

\Members{}{$\ov x,\ov \mu\in\R^k,\wt{\mm}\in\R^{(2k+d+1)\times (2k+d+1)}$
}

\Procedure{\textsc{Initialize}$(x^{(0)},\mu^{(0)}\in\R^k)$}{
$\ov x\leftarrow x^{(0)}$ and $\ov \mu\leftarrow\mu^{(0)}$

Compute $\wt{\mm}\leftarrow \mm(\ov x,\ov \mu)^{-1}$ according to \eqref{eq:deterministic-inverse-def}, and set $\tilde v$ to be the last column of $\wt{\mm}$.
}

\Procedure{\textsc{Query}$(\ov x^{\new},\ov \mu^{\new}\in\R^k)$}{
Compute and return the last column of $\mm(\ov x^{\new},\ov\mu^{\new})^{-1}$ using the current value of $\wt{\mm}$
}

\Procedure{\textsc{Update}$(\ov x^{\new},\ov \mu^{\new}\in\R^k)$}{
$\mm^{\new}\leftarrow \mm(\ov x^{\new},\ov \mu^{\new})$ 

Compute $\wt{\mm}\leftarrow [\mm^{\new}]^{-1}$ using the current value of $\wt{\mm}$.

Set $\ov x\leftarrow\ov x^{\new}$ and $\ov\mu\leftarrow\ov\mu^{\new}$.

Return $\wt{\mm}$.
}
\end{algorithm2e}

\begin{lemma}[see e.g., Lemma 21 of \cite{lee2021tutorial}]\label{lem:matrix_woodbury}
For any two invertible matrices $\mm,\mm^{\new}\in\R^{N\times N}$ such that $\mm$ and $\mm^{\new}$ differ by only $O(q)$ elements, if given $\mm^{-1}$, we can
\begin{enumerate}
    \item compute $[\mm^{\new}]^{-1}$ in time $O(T_{N,q,N})$, and
    \item compute any column of $[\mm^{\new}]^{-1}$ in time $O(T_{q,q,q}+Nq)$.
\end{enumerate}
\end{lemma}

\begin{lemma}[\cite{lotti1983asymptotic}]\label{lem:rectangular-matrix-multiplication}
Let $\alpha_{\mathrm{MM}}$ denote the dual exponent of matrix multiplication, denoted by $\alpha$ in \Cref{thm:general_ERM}. For any $q \le N$, we have $T_{N,q,N}
\leq N^{2+o(1)}
+ N^{\omega - \frac{\omega - 2}{1-\alpha_{\mathrm{MM}}} + o(1)} \,q^{\frac{\omega - 2}{1-\alpha_{\mathrm{MM}}}}$.
\end{lemma}

\subsection{A Deterministic Algorithm for Rank-$r$ Finite-sum Optimization}\label{sec:IPM_deterministic_runtime}

Here we present a deterministic algorithm for rank-$r$ finite-sum optimization and prove \Cref{thm:general_ERM}.

\begin{lemma}\label{lem:deterministic-IPM-time}
Consider running Algorithm~\ref{alg:IPM-meta} on input $(x^{\init},s^{\init},t^{\init},t^{\mathrm{end}})$, where $(x^{\init},s^{\init},t^{\init})$ is $(\epsilon,0)$-centered, $\Psi^{t^{\init}}(x^{\init},s^{\init})\leq128n/\alpha$, and $0<\epsilon\leq\min\{1,2^{-20}/\log\nu\}$. Assume $k_i=O(1)$ for all $i\in[n]$, that \textsc{RobustStep} is implemented by Algorithm~\ref{alg:robust-step}, with $\ov\mh=\ma^\top\mv\ma$ in Line~\ref{lin:spectral-approx-robust-step}, and that $\delta_s$ in Line~\ref{lin:dx-ds-def} is chosen deterministically as the expected update. Then, with the data structures from Algorithms~\ref{alg:x_mu_maintenance_deterministic} and~\ref{alg:deterministic-inverse-maintenance}, Algorithm~\ref{alg:IPM-meta} outputs $(x^{\mathrm{end}},s^{\mathrm{end}})$ such that $(x^{\mathrm{end}},s^{\mathrm{end}},t^{\mathrm{end}})$ is $(\epsilon,0)$-centered, and its running time is
\[
    \widetilde{O}\!\left(\frac1{\epsilon^3}\left(N^{\omega+o(1)} + N^{2.5-\alpha_{\mathrm{MM}}/2+o(1)} + N^{2+1/6+o(1)}\right)\cdot \left(1+\left|\log\frac{t^{\mathrmend}}{t^{\init}}\right|\right)\right).
\]
\end{lemma}

\begin{proof}
Throughout the algorithm, we use Algorithm~\ref{alg:x_mu_maintenance_deterministic} with parameter $\sigma=\alpha/2$ to maintain $(\ov x,\ov \mu)$ that satisfies $\|\ov x_{i}-x_{i}\|_{\mv_i}\leq\alpha/2$ and $\|\ov\mu_i-\mu_i^t(x,s)\|_{\mv_i}^*\leq \alpha$ for all $i\in[n]$, and use Algorithm~\ref{alg:deterministic-inverse-maintenance} to maintain an approximation $\wt\mm$ of $\mm(\ov x,\ov \mu)^{-1}$. In particular, at the beginning of the algorithm we initialize both data structures. In every iteration, we call \textsc{Update}$(x,\mu)$ in Algorithm~\ref{alg:x_mu_maintenance_deterministic}. If the current iteration number is divisible by $\bar p=2^{\lceil\log(\min\{k^{\alpha_{\mathrm{MM}}/2},k^{1/3}\})\rceil}$, we call both \textsc{Update}($\ov x,\ov\mu$) and \textsc{Query}($\ov x,\ov\mu$) in Algorithm~\ref{alg:deterministic-inverse-maintenance}. Otherwise, we just call \textsc{Query} in Algorithm~\ref{alg:deterministic-inverse-maintenance}.

By Lemma~\ref{lem:x_mu_data_structure_guarantee}, between every two consecutive calls to \textsc{Update}($\ov x,\ov\mu$) in Algorithm~\ref{alg:deterministic-inverse-maintenance}, the number of coordinate changes in $\ov x$, $\ov \mu$, and $v(\ov x,\ov \mu)$ is
\begin{align*}
q=O\left(\sum_{\tau=1}^{\bar p-1}2^{2\ell_\tau}\lceil\log k\rceil^2(\beta_x^2+\beta_\mu^2)/\sigma^2\right)\leq O\left(\bar p^2\lceil\log k\rceil^2(\beta_x^2+\beta_\mu^2)/\sigma^2\right)\leq O\left(\bar p^2\lceil\log k\rceil^2\right),
\end{align*}
where we apply Lemma~\ref{lem:x_mu_data_structure_guarantee} with $\beta_x=2\alpha$, $\beta_\mu=3\alpha$, and $\sigma=\alpha/2$. The bound for $\beta_x$ follows from Lemma~\ref{lem:basic-step-size-bounds} and self-concordance. For $\beta_\mu$, Lemma~\ref{lem:mu-changes}, self-concordance, and the change in $t$ give
\[
\|\mu^{t^{\new}}(x^{\new},s^{\new})-\mu^t(x,s)\|_{\nabla^2\phi(x),*}\leq \frac{2\alpha}{1-\alpha}+\frac{16\kappa\sqrt\nu}{\sqrt\nu-\kappa}\leq 3\alpha,
\]
using $\|s^{\new}/t\|_{\nabla^2\phi(x),*}\leq 16\sqrt\nu$, which follows from centeredness and the deterministic dual update. Then by Lemma~\ref{lem:matrix_woodbury}, the cost per iteration due to calling \textsc{Query}($\ov x,\ov\mu$) in Algorithm~\ref{alg:deterministic-inverse-maintenance} is at most
\begin{align}\label{eq:deterministic_inverse_query_cost_per_iteration}
O(T_{q,q,q}+(2k+d+1)q)=O(q^{\omega+o(1)}+kq).
\end{align}
As for the amortized cost due to calling \textsc{Update}($\ov x,\ov\mu$) in Algorithm~\ref{alg:deterministic-inverse-maintenance}, by Lemma~\ref{lem:matrix_woodbury} and Lemma~\ref{lem:rectangular-matrix-multiplication} it is at most
\begin{align}\label{eq:deterministic_inverse_update_cost_per_iteration}
\widetilde O\left(\sum_{\ell=\log \bar p}^{\lceil\log k\rceil}2^{-\ell}\cdot T_{k,k,\min\{k,2^{2\ell}\}}\right)=\widetilde O\left(k^{\omega-\frac12+o(1)}+\frac{k^2}{\bar p}\right).
\end{align}
Note that the sum of \eqref{eq:deterministic_inverse_query_cost_per_iteration} and \eqref{eq:deterministic_inverse_update_cost_per_iteration} dominates the other computational costs in each iteration. Additionally, the initializations for both data structures take $O(k^{\omega+o(1)})$ time. Then by Theorem~\ref{thm:IPM-main}, we can conclude that the overall time complexity is 
\begin{align*}
&\widetilde{O}\!\left(\frac1{\epsilon^3}\left(k^{\omega+o(1)} + k^{2.5-\alpha_{\mathrm{MM}}/2+o(1)} + k^{2+1/6+o(1)}\right)\cdot \left(1+\left|\log\frac{t^{\mathrmend}}{t^{\init}}\right|\right)\right)\\
&\qquad=\widetilde{O}\!\left(\frac1{\epsilon^3}\big(N^{\omega+o(1)} + N^{2.5-\alpha_{\mathrm{MM}}/2+o(1)} + N^{2+1/6+o(1)}\big)\cdot \left(1+\left|\log\frac{t^{\mathrmend}}{t^{\init}}\right|\right)\right). \qedhere
\end{align*}
\end{proof}

\begin{proof}[Proof of Theorem~\ref{thm:general_ERM}]
We consider solving the equivalent form \eqref{eq:general_ERM_formulation} of \eqref{eq:rank-k-problem-setup}, which is an instance of \eqref{eq:general_ERM_formulation2} with $c=(\allzero_d^\top,\allone_n^\top)^\top$, and
\begin{equation*}
k_i=r_i+1,\qquad
\ma_i=\begin{bmatrix}
\mr_i & \mzero_{r_i,n}\\ \mzero_{1,d} & \vec{1}_i^\top\end{bmatrix},\qquad
b_i=\allzero_{r_i+1}.
\end{equation*}
Here $k=N+n=O(N)$ and $d+n=O(N)$ since $n\leq N$ and $d\leq N$. Reading the matrices costs $O(Nd)=O(N^2)$, and the column reduction in Section~\ref{sec:IPM} costs $N^{\omega+o(1)}$. We apply this reduction and retain the same notation for the reduced problem.
Set $\epsilon=2^{-20}/\log\nu$, $y^{\init}=\allzero_{d+n}$, $x^{\init}=\ma y^{\init}=\allzero_k$, $s^{\init}=-\nabla\phi(x^{\init})$, and $\hat c=\ma^\top s^{\init}=-\ma^\top \nabla\phi(x^{\init})$. As shown in Lemma~\ref{lem:initialization}, $(x^{\init},s^{\init},1)$ is $(0,0)$-centered for the following new problem
\begin{align*}
\min_{y\in\R^{d+n}}\; \hat c^\top y + t\sum_{i\in[n]}\phi_i(\ma_i y)
\quad \text{s.t. } \ma_i y \in K_i,\ \forall i\in[n],
\end{align*}
defined in \eqref{eq:initialization-convex-program}. Since for each $i$ we are given $(\nu_i,R,\Gamma)$-direct barrier access to $K_i$ as per Definition~\ref{def:direct_barrier_access}, we have
\[
\operatorname{rad}(K)
\leq
\left(\sum_{i\in[n]} \operatorname{rad}(K_i)^2\right)^{1/2}
\leq \sqrt nR
\]
and
\begin{align*}
    \|\nabla\phi(x^{\init})\|
    \leq \left(\sum_{i\in[n]}\|\nabla\phi_i(x_i^{\init})\|^2\right)^{1/2}
    \leq \sqrt n\Gamma.
\end{align*}
Therefore, set
\begin{align*}
    \hat\epsilon=\frac{\epsilon}{4\log(2^{30}n/\epsilon^2)},\quad
    \hat t=
    \frac{2nR}{\epsilon}
    \left(\big\|\ma(\ma^\top \ma)^{-1}c\big\| +\Gamma\right),
\end{align*}
ensures that
\[
\hat\epsilon\log\left(\frac{2^{30}n}{\hat\epsilon^2}\right)
+\frac{\operatorname{rad}(K)}{\hat t}\left(
\big\|\ma(\ma^\top \ma)^{-1}c\big\|
+\left\|\nabla\phi(x^{\init})\right\|
\right)
\leq \epsilon.
\]
By Lemma~\ref{lem:deterministic-IPM-time} and Lemma~\ref{lem:initialization}, applying Algorithm~\ref{alg:IPM-meta} to the new problem \eqref{eq:initialization-convex-program} starting at $(x^\init,s^\init,1)$, we can obtain $(\hat x,\hat s,\hat t)$ such that $(\hat x,\hat s,\hat t)$ is $(\hat\epsilon,0)$-centered for \eqref{eq:initialization-convex-program} in time
\begin{align*}
& O\!\left(\frac1{\hat\epsilon^3}\big(N^{\omega+o(1)} + N^{2.5-\alpha_{\mathrm{MM}}/2+o(1)} + N^{2+1/6+o(1)}\big)\log\hat t\right)
\end{align*}
Define $\hat s'\defeq \hat s+\ma(\ma^\top \ma)^{-1}(c-\hat c)$, which can be computed in time $O(k(d+n)^{\omega-1+o(1)}+(d+n)^{\omega+o(1)})=O(N^{\omega+o(1)})$. By Lemma~\ref{lem:initialization}, $(\hat x,\hat s',\hat t)$ is $(\epsilon,0)$-centered for the original problem \eqref{eq:path-following-setup}. Set $t^{\mathrm{end}}=\delta/(4\nu)$. Applying Algorithm~\ref{alg:IPM-meta} starting at $(\hat x,\hat s',\hat t)$, we can obtain $(x^{\mathrm{end}},s^{\mathrm{end}},t^{\mathrm{end}})$ that is $(\epsilon,0)$-centered in time
\begin{align*}
& O\!\left(\frac{1}{\epsilon^3}\big(N^{\omega+o(1)} + N^{2.5-\alpha_{\mathrm{MM}}/2+o(1)} + N^{2+1/6+o(1)}\big)\log\frac{\hat t}{t^{\mathrm{end}}}\right),
\end{align*}
by Lemma~\ref{lem:deterministic-IPM-time}. Then by Lemma~\ref{lem:termination}, there exists a unique $y^{\mathrm{end}}\in\R^{d+n}$ that satisfies $\ma y^{\mathrm{end}}=x^{\mathrm{end}}$ and
\begin{align*}
c^\top y^{\mathrm{end}}
\leq c^\top y^* +2(\nu+n)t^{\mathrm{end}}
\leq c^\top y^*+\delta.
\end{align*}
Moreover, $y^{\mathrm{end}}$ can be computed in time $O(k(d+n)^{\omega-1+o(1)}+(d+n)^{\omega+o(1)})=O(N^{\omega+o(1)})$ from $x^{\mathrm{end}}$. Lifting through the column reduction and returning the original-variable coordinates of the epigraph solution takes an additional $O(N)$ time. Combining the two path-following phases, preprocessing, and the additional linear-algebra computations gives
\begin{align*}
&O\!\left(
\frac{1}{\hat\epsilon^3}
\big(N^{\omega+o(1)} + N^{2.5-\alpha_{\mathrm{MM}}/2+o(1)} + N^{2+1/6+o(1)}\big)\log\frac{\hat t}{t^{\mathrm{end}}}\right)\\
&\qquad=\widetilde O\!\left(\big(N^{\omega+o(1)} + N^{2.5-\alpha_{\mathrm{MM}}/2+o(1)} + N^{2+1/6+o(1)}\big)\log\left(\frac{\Gamma R}{\delta}\right)\right). \qedhere
\end{align*}
\end{proof}

\section{Applications of Two-Sparse Finite-Sum Optimization}\label{sec:applications}
$r$-sparse or rank-$r$ finite-sum optimization arises in a wide range of applications across optimization theory, machine learning, and statistics. In this section we present several key examples. We first show that the dual problem of convex generalized flow can be formulated as a two-sparse finite-sum optimization problem, allowing us to apply \Cref{thm:two_sparse_finite_sum} to obtain a faster algorithm with $\wt{O}(|V| \sqrt{|E|} + |E|)$ time. We then show how a market equilibrium problem and MAP inference in graphical models can also be formulated as $r$-sparse or rank-$r$ finite-sum optimization problems.

\subsection{Convex Generalized Flow}
Let $G = (V,E)$ be a graph, and let $\ell < u \in \R^{E}$ be lower and upper capacity bounds. For any $e \in E$, let $g_e \colon [\ell_e, u_e] \to \R$ and $\psi^{\mathrm{out}}_e\colon [\ell_e, u_e] \to \R$ be convex functions, and let $\psi^{\mathrm{in}}_e\colon [\ell_e, u_e] \to \R$ be a concave function. Given a demand vector $d \in \R^V$, the convex generalized flow problem is defined as
\begin{equation}\label{eq:convex_generalized_flow}
\begin{aligned}
\min_{\ell \leq f \leq u} \sum_{e \in E} g_e(f_e)
~~\text{ s.t.}~~ \sum_{e = (j,i) \in E} \psi^{\mathrm{in}}_e(f_e) - \sum_{e = (i,j) \in E} \psi^{\mathrm{out}}_e(f_e) \geq d_i, ~~\forall i \in V
\end{aligned}
\end{equation}
We refer to \eqref{eq:convex_generalized_flow} as the convex generalized flow problem $P = (G=(V,E), \ell, u, g, \psi^{\mathrm{out}}, \psi^{\mathrm{in}}, d)$.
We define the constraint residual at each vertex and its positive part as
\begin{align}
r_i(f) \defeq &~ d_i - \sum_{e = (j,i) \in E} \psi^{\mathrm{in}}_e(f_e) + \sum_{e = (i,j) \in E} \psi^{\mathrm{out}}_e(f_e) \label{eq:def_residual} \\
r_i^+(f) \defeq &~ \begin{cases}
r_i(f) & \text{ if } r_i(f) > 0 \\
0 & \text{ otherwise.}
\end{cases}
\label{eq:def_residual_plus}
\end{align}
Observe that the positive residual $r_i^+(f)$ measures the amount by which the feasibility constraint at vertex $i$ is violated. 
Similar to \cite{vegh2014concave}, we consider this formulation with inequality constraints $r_i(f) \leq 0$ since it is a convex optimization problem, while this is no longer true if we replace the inequality constraints by equality constraints.\footnote{In general, the equality and inequality formulations are not equivalent. However, in the special case of generalized maxflow, where the goal is to maximize the excess at a sink $t$, and all functions $\psi_e^{\mathrm{in}}$ and $\psi_e^{\mathrm{out}}$ are linear, the formulation with equality constraints $r_i(f)=0$ at all non-sink vertices can be reduced to the formulation with inequalities $r_i(f)\leq 0$ at all non-sink vertices. This reduction can be implemented in $O(m\log n)$ time using flow decomposition \cite{shigeno2004survey,goldberg1989network}.}

Introducing dual variables $y \in \R_{\geq 0}^V$, the Lagrangian of \eqref{eq:convex_generalized_flow} is
\begin{align*}
L(f,y) = &~ \sum_{e \in E} g_e(f_e) + \sum_{i \in V} y_i \cdot \left(d_i - \sum_{e = (j,i) \in E} \psi^{\mathrm{in}}_e(f_e) + \sum_{e = (i,j) \in E} \psi^{\mathrm{out}}_e(f_e) \right) \\
= &~ \sum_{i \in V} y_i \cdot d_i + \sum_{e = (i,j) \in E} \Big( g_e(f_e) - y_j \cdot \psi^{\mathrm{in}}_e(f_e) + y_i \cdot \psi^{\mathrm{out}}_e(f_e) \Big).
\end{align*}
For any $e \in E$, define $h_e: \R^2 \times [\ell_e, u_e] \to \R $ as
\begin{equation}\label{eq:def_h_e}
h_e(z; f_e) = g_e(f_e) - z_2 \cdot \psi^{\mathrm{in}}_e(f_e) + z_1 \cdot \psi^{\mathrm{out}}_e(f_e).
\end{equation}
We further define $H_e: \R^2 \to \R $ as
\begin{equation}\label{eq:def_H_e}
H_e(z) = \min_{\ell_e \leq f_e \leq u_e} h_e(z; f_e). %
\end{equation}
$H_e$ is a concave function because
\begin{align*}
H_e(\lambda z + (1-\lambda) z') = &~ \min_{\ell_e \leq f_e \leq u_e} \left(g_e(f_e) - (\lambda z_2 + (1-\lambda) z'_2) \cdot \psi^{\mathrm{in}}_e(f_e) + (\lambda z_1 + (1-\lambda) z'_1) \cdot \psi^{\mathrm{out}}_e(f_e)\right) \\
\geq &~ \lambda \min_{\ell_e \leq f_e \leq u_e} \left(g_e(f_e) - z_2 \cdot \psi^{\mathrm{in}}_e(f_e) + z_1 \cdot \psi^{\mathrm{out}}_e(f_e)\right) \\
&~ + (1-\lambda) \min_{\ell_e \leq f_e \leq u_e} \left(g_e(f_e) - z'_2 \cdot \psi^{\mathrm{in}}_e(f_e) + z'_1 \cdot \psi^{\mathrm{out}}_e(f_e)\right) \\
= &~ \lambda H_e(z) + (1-\lambda) H_e(z').
\end{align*}
The dual problem of \eqref{eq:convex_generalized_flow} is $\max_{y \in \R_{\geq 0}^V} \min_{\ell \leq f \leq u} L(f,y)$, which is equivalent to
\begin{equation}\label{eq:convex_generalized_flow_dual}
\max_{y \in \R_{\geq 0}^V} D(y), \text{ where } D(y) \defeq \sum_{i \in V} y_i \cdot d_i + \sum_{e= (i,j) \in E} H_e(y_i,y_j).
\end{equation}
This dual problem can be viewed as a $2$-sparse finite-sum optimization problem: by negating the objective of \eqref{eq:convex_generalized_flow_dual}, it can be rewritten as the minimization of a sum of convex functions, each of which depends on only two coordinates.

We can solve the dual problem \eqref{eq:convex_generalized_flow_dual} for a modified instance using our algorithm of \Cref{thm:two_sparse_finite_sum}, and convert the resulting approximate dual solution into an approximate solution of the convex generalized flow problem \eqref{eq:convex_generalized_flow}. The following theorem only requires mild assumptions: the convex functions $g_e, \psi_e^{\mathrm{out}}$ and the concave functions $\psi_e^{\mathrm{in}}$ are differentiable and Lipschitz, and that the modified dual problem admits direct bounded-epigraph barrier access.
\begin{theorem}[Algorithm for Convex Generalized Flow]\label{thm:convex_generalized_flow}
Let $0<\delta<1$, and let $P = (G=(V,E), \ell, u, \{g_e\}_{e \in E},\{\psi^{\mathrm{out}}_e\}_{e \in E}, \{\psi^{\mathrm{in}}_e\}_{e \in E}, d)$ be a convex generalized flow problem of \eqref{eq:convex_generalized_flow} such that $\ell < u$, and each $g_e$, $\psi^{\mathrm{in}}_e$, and $\psi^{\mathrm{out}}_e$ is differentiable, $L$-Lipschitz, and can be evaluated in $O(1)$ time. 
Assume that there exists an optimal dual solution $\ov{y}^\star$ of the instance $\ov{P}$ constructed by Lemma~\ref{lem:add_star} such that, for every edge $e=(u,v)\in\ov{E}$, we have $(O(1),R,\Gamma)$-direct bounded-epigraph barrier access to the dual function $H_e$ defined in \eqref{eq:def_H_e} for $\ov{P}$ around $(\ov{y}_u^\star,\ov{y}_v^\star)$.
Then there exists a randomized algorithm that in $\wt{O}((|V| \sqrt{|E|} + |E|)\cdot \polylog(\frac{R\Gamma |E| \lceil L\rceil \lceil W_f\rceil \lceil W_r\rceil}{\delta}))$ time computes a flow $f \in \R^E$ such that $f_e \in [\ell_e, u_e]$ for all $e \in E$, and
\begin{equation*}
\|r^+(f)\|_2 \leq \delta, ~~~ \sum_{e \in E} g_e(f_e) \leq F^\star + \delta,
\end{equation*}
where $F^\star$ denotes the optimal objective value of \eqref{eq:convex_generalized_flow}, $W_f \defeq \max_{e \in E}(u_e - \ell_e)$, $W_r \defeq \max_{v \in V} r_v^+(\frac{\ell+u}{2})$.
\end{theorem}
We remark that $W_r$ is trivially upper bounded by 
\[
W_r \leq \|d\|_{\infty} + |E| \cdot \left(\max_{e \in E}\left|\psi_e^{\mathrm{in}}\left(\frac{u_e + \ell_e}{2}\right) \right|+ \max_{e \in E}\left|\psi_e^{\mathrm{out}}\left(\frac{u_e + \ell_e}{2}\right)\right|\right).
\]
Furthermore, if the functions are shifted so that $\psi_e^{\mathrm{in}}(\ell_e) = \psi_e^{\mathrm{out}}(\ell_e) = 0$ for all $e \in E$, then the $L$-Lipschitz assumption implies $W_r \leq \|d\|_{\infty} + 2 |E| L W_f$.

Before proving \Cref{thm:convex_generalized_flow}, we first prove the following lemma which transforms an arbitrary convex generalized flow instance into one with better conditioning. The reduction augments the original graph with a star centered at a new vertex and also adds small quadratic regularization terms to the objective functions.
\begin{lemma}[Reduction to a Better-Conditioned Instance]\label{lem:add_star}
Given a convex generalized flow problem \eqref{eq:convex_generalized_flow} $P = (G=(V,E), \ell, u, \{g_e\}_{e \in E},\{\psi^{\mathrm{out}}_e\}_{e \in E},$ $ \{\psi^{\mathrm{in}}_e\}_{e \in E}, d)$ such that each $g_e$, $\psi^{\mathrm{in}}_e$, and $\psi^{\mathrm{out}}_e$ is differentiable and $L$-Lipschitz, for any $0 < \alpha < 1$, $0 < \rho \leq 1$, and $M > 1$, there exists another convex generalized flow problem $\ov{P} = (\ov{G}=(\ov{V},\ov{E}), \ov{\ell}, \ov{u}, $ $\{\ov{g}_e\}_{e \in \ov{E}}, \{\ov{\psi}^{\mathrm{out}}_e\}_{e \in \ov{E}}, \{\ov{\psi}^{\mathrm{in}}_e\}_{e \in \ov{E}}, \ov{d})$ such that $|\ov{V}| = |V| + 1$, $|\ov{E}| = |E| + |V|$, and
\begin{enumerate}
\item $\max_{e \in \ov{E}} (\ov{u}_e - \ov{\ell}_e) \leq \max_{e \in E} (u_e - \ell_e) + \max_{v \in V} (r^+_v(\frac{\ell+u}{2})) + 2 \rho$,
\item each $\ov{g}_e$ is $\alpha$-strongly convex,
\item each $\ov{g}_e$, $\ov{\psi}^{\mathrm{in}}_e$, and $\ov{\psi}^{\mathrm{out}}_e$ is differentiable and $\ov{L}$-Lipschitz where 
\[
\ov{L} = \max\left\{L + \alpha \max_{e \in E} (u_e - \ell_e), M + 4 \alpha \rho + 2 \alpha \max_{v \in V} r^+_v\left(\frac{\ell+u}{2}\right)\right\},
\]
\item there exists a strictly feasible flow $\ov{f} \in \R^{\ov{E}}$ satisfying $\ov{\ell}_e < \ov{f}_e < \ov{u}_e$ for all $e \in \ov{E}$, $\ov{r}_i(\ov{f}) \leq -\rho$ for all $i \in \ov{V} $where $\ov{r}_i(\ov{f})$ and $\ov{r}^+_i(\ov{f})$ are defined similarly as in \eqref{eq:def_residual} for $\ov{P}$, and $\sum_{e \in \ov{E}} \ov{g}_e(\ov{f}_e) \leq \ov{K}$ where 
\[
\ov{K} = \sum_{e \in E} g_e(\frac{\ell_e + u_e}{2}) + \sum_{v \in V} M \left(\rho + r^+_v\left(\frac{\ell+u}{2}\right)\right) + \alpha \sum_{v \in V} \left(\rho + r^+_v\left(\frac{\ell+u}{2}\right)\right)^2.
\]
\end{enumerate}
Furthermore, given any $\ov{f} \in \R^{\ov{E}}$ such that $\ov{\ell}_e \leq \ov{f}_e \leq \ov{u}_e$ for all $e \in \ov{E}$, $\|\ov{r}^+(\ov{f})\|_2 \leq \epsilon_r$, and $\sum_{e \in \ov{E}} \ov{g}_e(\ov{f}_e) \leq \ov{F}^\star + \epsilon_F$ where $\ov{F}^\star$ denotes the optimal value of $\ov{P}$, we can find a flow $f \in \R^{E}$ in $O(|E|)$ time such that
\begin{align*}
\|r^+(f)\|_2 \leq &~ \epsilon_r + M^{-1} \cdot \left(F^\star - \sum_{e \in E} \min_{x \in [\ell_e, u_e]}\{g_e(x)\} + \epsilon_F + \frac{\alpha}{4} \sum_{e \in E} (u_e - \ell_e)^2 \right), \\
\sum_{e \in E} g_e(f_e) \leq &~ F^\star + \epsilon_F + \frac{\alpha}{4} \sum_{e \in E} (u_e - \ell_e)^2.
\end{align*}
\end{lemma}
\begin{proof}
We first define the new convex generalized flow problem $\ov{P}$. We define $\ov{V} \defeq V \cup \{z\}$, and $\ov{E} \defeq E \cup \{(z,v) \mid v \in V\}$. For any $v \in V$, we set $\ov{d}_v = d_v$. For the extra vertex $z$, we set $\ov{d}_z = - |V| - \rho$. 
For any $e \in E$, we set $\ov{\ell}_e = \ell_e$, $\ov{u}_e = u_e$, $\ov{\psi}^{\mathrm{in}}_e = \psi_e^{\mathrm{in}}$, $\ov{\psi}^{\mathrm{out}}_e = \psi_e^{\mathrm{out}}$, and $\ov{g}_e(x) = g_e(x) + \alpha \left(x - \frac{u_e + \ell_e}{2}\right)^2$. 
For other edges of form $e = (z,v)$ in $\ov{E}$, we set $\ov{\ell}_e = 0$, $\ov{u}_e = r^+_v\left(\frac{\ell+u}{2}\right) + 2 \rho$, $\ov{\psi}^{\mathrm{in}}_e(x) = x$, $\ov{\psi}^{\mathrm{out}}_e(x) = 1$, and $\ov{g}_e(x) = M \cdot x + \alpha x^2$.

We first check the properties of the new convex generalized flow problem are satisfied.
\begin{enumerate}
\item By definition $\ov{u}_e - \ov{\ell}_e = u_e - \ell_e$ for $e \in E$, and $\ov{u}_e - \ov{\ell}_e = r^+_v\left(\frac{\ell+u}{2}\right) + 2 \rho$ for $e = (z,v)$, so $\max_{e \in \ov{E}} (\ov{u}_e - \ov{\ell}_e) \leq \max_{e \in E} (u_e - \ell_e) + \max_{v \in V} (r^+_v(\frac{\ell+u}{2})) + 2 \rho$.
\item By definition each $\ov{g}_e$ has an $\alpha x^2$ term, and it is $\alpha$-strongly convex.
\item By definition each $\ov{g}_e$, $\ov{\psi}^{\mathrm{in}}_e$, and $\ov{\psi}^{\mathrm{out}}_e$ is differentiable. For $e \in E$, $\ov{g}_e = g_e(x) + \alpha \left(x - \frac{u_e + \ell_e}{2}\right)^2$ is $(L + \alpha (u_e - \ell_e))$-Lipschitz, $\ov{\psi}^{\mathrm{in}}_e$ and $\ov{\psi}^{\mathrm{out}}_e$ are $L$-Lipschitz. 

For $e = (z,v)$, $\ov{g}_e = M x + \alpha x^2$ is $\left(M + 4 \alpha r^+_v\left(\frac{\ell+u}{2}\right) + 2 \alpha \rho\right)$-Lipschitz, $\ov{\psi}^{\mathrm{in}}_e$ is $1$-Lipschitz, and $\ov{\psi}^{\mathrm{out}}_e$ is $0$-Lipschitz. Taking the max over all Lipschitz factors, 
\[
\ov{L} = \max\left\{L + \alpha \max_{e \in E} (u_e - \ell_e), M + 4 \alpha \rho + 2 \alpha \max_{v \in V} r^+_v\left(\frac{\ell+u}{2}\right)\right\}.
\]
\item Consider the flow $\ov{f} \in \R^{\ov{E}}$ such that for all $e \in E$ the flow value is $\ov{f}_e = \frac{\ell_e + u_e}{2}$, and for all other edges $e = (z,v)$ in $\ov{E}$, the flow value is $\ov{f}_e = \rho + r^+_v\left(\frac{\ell+u}{2}\right)$. 
It is easy to check that all $e \in \ov{E}$ satisfy $\ov{\ell}_e < \ov{f}_e  <  \ov{u}_e$. Furthermore, for all $v \in V$,
\begin{align*}
\ov{r}_v(\ov{f}) = &~ \ov{d}_v - \sum_{e = (j,v) \in E} \ov{\psi}^{\mathrm{in}}_e(\ov{f}_e) + \sum_{e = (v,j) \in E} \ov{\psi}^{\mathrm{out}}_e(\ov{f}_e) - \ov{\psi}^{\mathrm{in}}_{(z,v)}(\ov{f}_{(z,v)}) 
=  r_v\left(\frac{\ell+u}{2}\right) - \ov{f}_{(z,v)}
\leq -\rho.
\end{align*}
And the extra vertex $z$ satisfies
\begin{align*}
\ov{r}_z(\ov{f}) = &~ \ov{d}_z + \sum_{v \in V} \ov{\psi}^{\mathrm{out}}_{(z,v)}(\ov{f}_{(z,v)}) 
= (-|V| - \rho) + |V| = -\rho.
\end{align*}
Furthermore, $\ov{f}$ satisfies that
\begin{align*}
\sum_{e \in \ov{E}} \ov{g}_e(\ov{f}_e) = &~ \sum_{e \in E} g_e(\frac{\ell_e + u_e}{2}) + \sum_{v \in V} M \left(\rho + r^+_v\left(\frac{\ell+u}{2}\right)\right) + \alpha \sum_{v \in V} \left(\rho + r^+_v\left(\frac{\ell+u}{2}\right)\right)^2 
= \ov{K}.
\end{align*}
\end{enumerate}

Next assume that we are given a flow $\ov{f} \in \R^{\ov{E}}$ such that $\ov{\ell}_e \leq \ov{f}_e \leq \ov{u}_e$ for all $e \in \ov{E}$, $\|\ov{r}^+(\ov{f})\|_2 \leq \epsilon_r$, and $\sum_{e \in \ov{E}} \ov{g}_e(\ov{f}_e) \leq \ov{F}^\star + \epsilon_F$. We define the flow $f \in \R^E$ such that $f_e = \ov{f}_e$ for all $e \in E$, and our goal is to prove that $f$ is a good approximate solution to $P$. Before proving this, we first prove two properties of $\ov{f}$.

The first property is an upper bound of the objective value of $\ov{f}$ by $F^\star$. Let $f^\star \in \R^E$ denote the optimal solution of $P$. Then the flow $f' \in \R^{\ov{E}}$ that is the same as $f^\star_e$ for all $e \in E$ and has zero flow on all $e = (z,v)$ is a feasible flow for $\ov{P}$. So we have 
\begin{align*}
\ov{F}^\star \leq \sum_{e \in \ov{E}} \ov{g}_e(f'_e) = \sum_{e \in E} g_e(f^\star_e) + \alpha \sum_{e \in E} \left(f^\star_e - \frac{u_e + \ell_e}{2}\right)^2 \leq F^\star + \frac{\alpha}{4} \sum_{e \in E} (u_e - \ell_e)^2
\end{align*}
where in the last step we used that $(f^\star_e - \frac{u_e + \ell_e}{2})^2 \leq \frac{(u_e - \ell_e)^2}{4}$ for $f^\star_e \in [\ell_e, u_e]$. So we can also upper bound the objective value of $\ov{f}$ as
\begin{equation}\label{eq:ov_f_property_1}
\sum_{e \in \ov{E}} \ov{g}_e(\ov{f}_e) \leq \ov{F}^\star + \epsilon_F \leq F^\star + \epsilon_F + \frac{\alpha}{4} \sum_{e \in E} (u_e - \ell_e)^2.
\end{equation}

The second property is an upper bound of $\sum_{v \in V} \ov{f}_{(z,v)}$. By definition,
\begin{align*}
\sum_{e \in \ov{E}} \ov{g}_e(\ov{f}_e) 
\geq M \cdot \sum_{v \in V} \ov{f}_{(z,v)} + \sum_{e \in E} \min_{x \in [\ell_e, u_e]}\{g_e(x)\},
\end{align*}
which combining with \eqref{eq:ov_f_property_1} implies that
\begin{align}\label{eq:ov_f_property_2}
\sum_{v \in V} \ov{f}_{(z,v)} \leq M^{-1} \cdot \left(F^\star - \sum_{e \in E} \min_{x \in [\ell_e, u_e]}\{g_e(x)\} + \epsilon_F + \frac{\alpha}{4} \sum_{e \in E} (u_e - \ell_e)^2 \right).
\end{align}

Now we are ready to prove that $f$ is a good approximate solution of $P$. The objective value is
\begin{align*}
\sum_{e \in E} g_e(f_e) = &~ \sum_{e \in \ov{E}} \ov{g}_e(\ov{f}_e) - \sum_{i \in V} \ov{g}_{(z,i)}(\ov{f}_{(z,i)}) - \sum_{e \in E} \alpha (\ov{f}_e - \frac{u_e + \ell_e}{2})^2 \\
\leq &~ \sum_{e \in \ov{E}} \ov{g}_e(\ov{f}_e) 
\leq F^\star + \epsilon_F + \frac{\alpha}{4} \sum_{e \in E} (u_e - \ell_e)^2,
\end{align*}
where the second step follows from $\sum_{i \in V} \ov{g}_{(z,i)}(\ov{f}_{(z,i)}) = M \sum_{i \in V} \ov{f}_{(z,i)} + \alpha \sum_{i \in V} (\ov{f}_{(z,i)})^2 \geq 0$, and the last step follows from \eqref{eq:ov_f_property_1}.

To prove that $f$ is approximately feasible, we upper bound $\|r^+(f)\|_2$ by
\begin{align*}
\|r^+(f)\|_2 \leq &~ \|\ov{r}^+(\ov{f})\|_2 + \|\ov{r}^+(\ov{f})_V - r^+(f)\|_2
\leq \epsilon_r + \|\ov{r}(\ov{f})_V - r(f)\|_2.
\end{align*}
By definition, we can upper bound $\|\ov{r}(\ov{f})_V - r(f)\|_2$ as
\begin{align*}
\|\ov{r}(\ov{f})_V - r(f)\|_2 = &~ \sqrt{\sum_{i \in V} \ov{\psi}^{\mathrm{in}}_{(z,i)}(\ov{f}_{(z,i)})^2}
= \sqrt{\sum_{i \in V} \ov{f}_{(z,i)}^2} 
\leq \sum_{v \in V} \ov{f}_{(z,v)}.
\end{align*}
Combining the above two upper bounds and \eqref{eq:ov_f_property_2}, we have that
\begin{align*}
\|r^+(f)\|_2 \leq &~ \epsilon_r + M^{-1} \cdot \left(F^\star - \sum_{e \in E} \min_{x \in [\ell_e, u_e]}\{g_e(x)\} + \epsilon_F + \frac{\alpha}{4} \sum_{e \in E} (u_e - \ell_e)^2 \right). \qedhere
\end{align*}
\end{proof}

The next lemma shows how to recover an approximate primal solution from an approximate dual solution for a sufficiently well-conditioned convex generalized flow instance.
\begin{lemma}[From Approximate Dual Solutions to Approximate Primal Solutions]\label{lem:primal_from_dual_convex_generalized_flow}
Given a convex generalized flow problem $(G=(V,E), \ell, u, \{g_e\}_{e \in E},\{\psi^{\mathrm{out}}_e\}_{e \in E},$ $ \{\psi^{\mathrm{in}}_e\}_{e \in E}, d)$ as defined in
\eqref{eq:convex_generalized_flow} where $|E| = m$ and $|V| = n$ and the problem satisfies (1) each $g_e$ is $\alpha$-strongly convex, (2) each $g_e$, $\psi^{\mathrm{in}}_e$, and $\psi^{\mathrm{out}}_e$ is differentiable and $L$-Lipschitz, (3) there exists a flow $f$ satisfying $\ell_e < f_e < u_e$, and $r_i(f) \leq -\rho$ for some $\rho > 0$, and $\sum_{e \in E} g_e(f_e) \leq K$ for some $K \in \R$. 

Then given any approximate dual solution $\ov{y} \in \R_{\geq 0}^V$ of \eqref{eq:convex_generalized_flow_dual} such that $D(\ov{y}) \geq D(y^\star) - \epsilon$ where $y^\star \defeq \arg\max_{y \in \R_{\geq 0}^V} D(y)$, we can find an approximate primal solution $\ov{f} \in \R^E$ using $O(m \log(\frac{W_f L m}{\epsilon}))$ number of function evaluations such that $\ell_e \leq \ov{f}_e \leq u_e$ for all $e \in E$, and
\begin{align*}
\|r^+(\ov{f})\|_2 \leq &~ 2 L \sqrt{\epsilon \alpha^{-1} \Delta} + \epsilon, \\
\sum_{e \in E} g_e(\ov{f}_e) \leq &~ F^\star + 2 L \sqrt{\epsilon \alpha^{-1} \Delta} \cdot \frac{K - F^\star + \epsilon}{\rho} + 3 \epsilon,
\end{align*}
where $F^\star$ denotes the optimal value of \eqref{eq:convex_generalized_flow}, and $\Delta \defeq \max_{i \in V} \deg_i$ and $\deg_i$ denotes the degree of the vertex $i$ in the graph. 
\end{lemma}
\begin{proof}
Since $\psi^{\mathrm{out}}_e$ and $-\psi^{\mathrm{in}}_e$ are convex, and $g_e$ is $\alpha$-strongly convex, for any $z \in \R_{\geq 0}^2$, the function $h_e(z;f_e) = g_e(f_e) - z_2 \cdot \psi^{\mathrm{in}}_e(f_e) + z_1 \cdot \psi^{\mathrm{out}}_e(f_e)$ is also $\alpha$-strongly convex in $f_e$. Given any $y' \in \R_{\geq 0}^V$, we use $f^\star(y') \in \R^E$ to denote the unique flow such that for any $e = (i,j)$, 
\[
f^\star_e(y') = \arg\min_{\ell_e \leq f_e \leq u_e} h_e(y'_i,y'_j;f_e).
\]
Set parameter $\delta = \frac{\epsilon}{2L m}$. Given the approximate dual solution $\ov{y} \in \R_{\geq 0}^V$ such that $D(\ov{y}) \geq D(y^\star) - \epsilon$, we perform golden-section search in the intervals $[\ell_e, u_e]$ to approximately solve for each $f^\star_e(\ov{y})$, and using $O(m \log(\frac{\max_e (u_e - \ell_e)}{\delta}))$ function evaluations, we can find a flow $\ov{f} \in \R^E$ such that
\begin{align*}
|\ov{f}_e - f^\star_e(\ov{y})| \leq \delta, ~~ \forall e \in E.
\end{align*}
Since $\ov{f}$ is found using golden-section search, $\ell_e \leq \ov{f}_e \leq u_e$ for all $e$. 

By Danskin's theorem and by the definition of $H_e$ in \eqref{eq:def_H_e}, for any $e = (i,j)$,
\begin{align*}
\frac{\partial H_e}{\partial y_i}(y_i, y_j) = &~ \psi_e^{\mathrm{out}}(f^\star_e(y)), ~~~ \frac{\partial H_e}{\partial y_j}(y_i, y_j) = -\psi_e^{\mathrm{in}}(f^\star_e(y)).
\end{align*}
Combining with the definition of $D(y)$ in \eqref{eq:convex_generalized_flow_dual} and $r(f)$ in \eqref{eq:def_residual}, the gradient of $D(y)$ is
\begin{align*}
\nabla_y D(y)_i = d_i - \sum_{e = (j,i) \in E} \psi^{\mathrm{in}}_e(f^\star_e(y)) + \sum_{e = (i,j) \in E} \psi^{\mathrm{out}}_e(f^\star_e(y)) = r_i(f^\star(y)).
\end{align*}

{\bf Proof that $r(f)$ is Lipschitz.} By definition of $r(f)$ in \eqref{eq:def_residual}, and since $\psi^{\mathrm{in}}_e$ and $\psi^{\mathrm{out}}_e$ are both $L$-Lipschitz, for any $f, f' \in \R^E$,
\begin{align*}
|r_i(f) - r_i(f')|^2 = &~ \Big|\sum_{e = (j,i) \in E} \left(\psi^{\mathrm{in}}_e(f'_e) - \psi^{\mathrm{in}}_e(f_e) \right) - \sum_{e = (i,j) \in E} \left(\psi^{\mathrm{out}}_e(f'_e) - \psi^{\mathrm{out}}_e(f_e) \right)\Big|^2 \\
\leq &~ \deg_i \cdot \Big(\sum_{e = (j,i) \in E} \left(\psi^{\mathrm{in}}_e(f'_e) - \psi^{\mathrm{in}}_e(f_e) \right)^2 + \sum_{e = (i,j) \in E} \left(\psi^{\mathrm{out}}_e(f'_e) - \psi^{\mathrm{out}}_e(f_e) \right)^2\Big) \\
\leq &~ \deg_i \cdot L^2 \cdot \sum_{e = (j,i) \text{ or }(i,j) \in E} (f'_e - f_e)^2.
\end{align*}
Summing over all $i \in V$,
\begin{align*}
\|r(f) - r(f')\|_2^2 \leq &~ \Delta \cdot L^2 \cdot \sum_{i \in V} \sum_{e = (j,i) \text{ or }(i,j) \in E} (f_e - f'_e)^2 
\leq  2 \Delta \cdot L^2 \cdot \|f - f'\|_2^2.
\end{align*}
So $r(f)$ is $L_r$-Lipschitz where $L_r \defeq \sqrt{2 \Delta} L$.

{\bf Proof that $f^\star(y)$ is Lipschitz.} Consider any fixed edge $e = (i,j)$ and any fixed $y,y' \in \R_{\geq 0}^V$. Since $h_e(y_i,y_j;f_e)$ and $h_e(y'_i,y'_j;f_e)$ are both $\alpha$-strongly convex in $f_e$, we have for any $f'_e \in [\ell_e, u_e]$,
\begin{align*}
h_e(y_i,y_j;f'_e) \geq h_e(y_i,y_j;f^\star_e(y)) + \langle \nabla_{f_e} h_e(y_i,y_j;f_e^\star(y)), f'_e - f^\star_e(y) \rangle + \frac{\alpha}{2} (f'_e - f^\star_e(y))^2.
\end{align*}
Since $f^\star_e(y)$ minimizes the function $h_e(y_i, y_j; f_e)$, the second term $\langle \nabla_{f_e} h_e(y_i,y_j;f_e^\star(y)), f'_e - f^\star_e(y) \rangle \geq 0$, combining this inequality and choosing $f' = f^\star(y')$, we derive that
\begin{align*}
h_e(y_i,y_j;f^\star_e(y')) \geq h_e(y_i,y_j;f^\star_e(y)) + \frac{\alpha}{2} (f^\star_e(y') - f^\star_e(y))^2.
\end{align*}
Similarly we can also prove 
\begin{align*}
h_e(y'_i,y'_j;f^\star_e(y)) \geq h_e(y'_i,y'_j;f^\star_e(y')) + \frac{\alpha}{2} (f^\star_e(y) - f^\star_e(y'))^2.
\end{align*}
Adding the above two inequalities, and plugging in the definition of $h_e$ in \eqref{eq:def_h_e} that $h_e(z; f_e) = g_e(f_e) - z_2 \cdot \psi^{\mathrm{in}}_e(f_e) + z_1 \cdot \psi^{\mathrm{out}}_e(f_e)$, we obtain that
\begin{align*}
\alpha (f^\star_e(y) - f^\star_e(y'))^2 \leq &~ (y'_j - y_j) \cdot (\psi^{\mathrm{in}}_e(f^\star_e(y')) - \psi^{\mathrm{in}}_e(f^\star_e(y))) - (y'_i - y_i) \cdot (\psi^{\mathrm{out}}_e(f^\star_e(y')) - \psi^{\mathrm{out}}_e(f^\star_e(y))).
\end{align*}
Summing over all edges $e$, and using the definition of $r_i(f)$ in \eqref{eq:def_residual} that $r_i(f) \defeq d_i - \sum_{e = (j,i) \in E} \psi^{\mathrm{in}}_e(f_e) + \sum_{e = (i,j) \in E} \psi^{\mathrm{out}}_e(f_e)$, we get that
\begin{align*}
&~ \alpha \|f^\star(y) - f^\star(y')\|_2^2 \\
\leq &~ \sum_{i \in V} (y'_i - y_i) \cdot \left( \sum_{e = (j,i) \in E} \left(\psi^{\mathrm{in}}_e(f^\star_e(y')) - \psi^{\mathrm{in}}_e(f^\star_e(y))\right) - \sum_{e = (i,j) \in E} \left(\psi^{\mathrm{out}}_e(f^\star_e(y')) - \psi^{\mathrm{out}}_e(f^\star_e(y))\right) \right) \\
= &~ \langle y' - y, r(f^\star(y)) - r(f^\star(y'))\rangle.
\end{align*}
Using that $r(f)$ is $L_r$-Lipschitz, we can further derive that
\begin{align*}
\|f^\star(y) - f^\star(y')\|_2^2 \leq &~ \alpha^{-1} \cdot \langle y' - y, r(f^\star(y)) - r(f^\star(y'))\rangle 
\leq \alpha^{-1} \cdot \|y' - y\|_2 \cdot L_r \|f^\star(y) - f^\star(y')\|_2.
\end{align*}
So $f^\star(y)$ is $L_{f^\star}$-Lipschitz where $L_{f^\star} \defeq \alpha^{-1} L_r = \alpha^{-1} \sqrt{2 \Delta} L$.

{\bf Proof that $D(y)$ is $\beta$-smooth.} For any $y$ and $y' \in \R_{\geq 0}^V$, using that $r(f)$ is $L_r$-Lipschitz and that $f^\star(y)$ is $L_{f^\star}$-Lipschitz,
\begin{align*}
\|\nabla D(y) - \nabla D(y') \|_2 = &~ \|r(f^\star(y)) - r(f^\star(y'))\|_2 
\leq  L_r \|f^\star(y) - f^\star(y')\|_2 
\leq  \alpha^{-1} L_r^2 \|y - y'\|_2.
\end{align*}
So $D(y)$ is $\beta$-smooth on $\R^V_{\geq 0}$ where $\beta \defeq \alpha^{-1} L_r^2 = 2 \alpha^{-1} L^2 \Delta$.

{\bf Bound on $\|r^+(f^\star(\ov{y}))\|_2$.}
$\beta$-smoothness of the convex function $-D(y)$ implies that for any $y' \geq 0$,
\begin{align}\label{eq:beta_smoothness_D}
-D(y') \leq -D(\ov{y}) - \langle \nabla D(\ov{y}), y'-\ov{y}\rangle + \frac{\beta}{2} \|y'-\ov{y}\|_2^2.
\end{align}
Choose $y' = \ov{y} + \frac{1}{\beta} r^+(f^\star(\ov{y}))$, since $\nabla D(\ov{y}) = r(f^\star(\ov{y}))$, this is equivalent to $y'_i = \ov{y}_i + \frac{1}{\beta} \nabla D_i(\ov{y})$ if $\nabla D_i(\ov{y}) > 0$, and $y'_i = \ov{y}_i$ otherwise. This ensures that $y' \geq 0$ is still in the domain of $D(\cdot)$. Plugging into \eqref{eq:beta_smoothness_D},
\begin{align*}
D(y^\star) \geq D(y') \geq &~ D(\ov{y}) + \langle \nabla D(\ov{y}), y'-\ov{y}\rangle - \frac{\beta}{2} \|y'-\ov{y}\|_2^2 \\
\geq &~ D(\ov{y}) + \langle \nabla D(\ov{y}), \frac{1}{\beta} r^+(f^\star(\ov{y}))\rangle - \frac{\beta}{2} \|\frac{1}{\beta} r^+(f^\star(\ov{y}))\|_2^2 \\
= &~ D(\ov{y}) + \frac{1}{2 \beta} \|r^+(f^\star(\ov{y}))\|_2^2.
\end{align*}
Combining with that $D(\ov{y}) \geq D(y^\star) - \epsilon$, we derive that
\begin{equation}\label{eq:r_plus_f_*}
\|r^+(f^\star(\ov{y}))\|_2^2 \leq 2 \beta (D(y^\star) - D(\ov{y})) \leq 2 \epsilon \beta.
\end{equation}

{\bf Bound on $\|r^+(\ov{f})\|_2$.}
Next we prove that $\ov{f}$ is an approximately feasible flow for \eqref{eq:convex_generalized_flow} by bounding $\|r^+(\ov{f})\|_2$. By the definition of $r^+$ in \eqref{eq:def_residual_plus},
\begin{align}\label{eq:r_plus_ov_f_1}
\|r^+(\ov{f}) - r^+(f^\star(\ov{y}))\|_2 \leq &~ \|r(\ov{f}) - r(f^\star(\ov{y}))\|_2.
\end{align}
Since $r(f)$ is $L_r$-Lipschitz, and since $\ov{f}$ is computed such that $|\ov{f}_e - f^\star_e(\ov{y})| \leq \delta$ for all $e \in E$, 
\begin{align}\label{eq:r_plus_ov_f_2}
\|r(\ov{f}) - r(f^\star(\ov{y}))\|_2 \leq &~ L_r \cdot \|\ov{f} - f^\star(\ov{y})\|_2 \leq L_r \cdot \sqrt{m} \cdot \delta.
\end{align}
Combining \eqref{eq:r_plus_f_*}, \eqref{eq:r_plus_ov_f_1}, and \eqref{eq:r_plus_ov_f_2}, we derive the approximate primal feasibility that
\begin{align*}
\|r^+(\ov{f})\|_2 \leq &~ \|r^+(\ov{f}) - r^+(f^\star(\ov{y}))\|_2 + \|r^+(f^\star(\ov{y}))\|_2 
\leq \sqrt{2 \epsilon \beta} + L_r \sqrt{m} \delta.
\end{align*}
Using that $L_r = \sqrt{2 \Delta} L$, $\beta = 2 \alpha^{-1} L^2 \Delta$, and $\delta = \frac{\epsilon}{2Lm}$, we have $\|r^+(\ov{f})\|_2 \leq 2 L \sqrt{\epsilon \alpha^{-1} \Delta} + \epsilon$.

{\bf Bound on $\|\ov{y}\|_2$.} 
In the lemma statement we assumed that there exists strictly feasible flow $f$ satisfying $r_i(f) \leq -\rho$ for some $\rho > 0$. By Slater's condition, this means the optimal primal value $F^\star = D(y^\star)$, so we have $D(\ov{y}) \geq D(y^\star) - \epsilon = F^\star - \epsilon$. 
Using that $r_i(f) \leq -\rho$ and that $\sum_{e \in E} g_e(f_e) \leq K$, we also have that
\begin{align*}
D(\ov{y}) \leq L(f, \ov{y}) = \sum_{e \in E} g_e(f_e) + \langle \ov{y}, r(f)\rangle \leq K - \rho \|\ov{y}\|_1.
\end{align*}
Combining the above two equations we have that $\|\ov{y}\|_1 \leq \frac{K - F^\star + \epsilon}{\rho}$, which then implies that $\|\ov{y}\|_2 \leq \frac{K - F^\star + \epsilon}{\rho}$.

{\bf Bound on final primal objective.}
Finally we bound the error in the objective value of $\ov{f}$. We first consider the objective value of $f^\star(\ov{y})$. By the definition of the dual function \eqref{eq:convex_generalized_flow_dual},
\begin{align}\label{eq:objective_1}
\sum_e g_e(f^\star_e(\ov{y})) = &~ D(\ov{y}) - \sum_{i \in V} \ov{y}_i \cdot \left(d_i - \sum_{e = (j,i) \in E} \psi^{\mathrm{in}}_e(f^\star_e(\ov{y})) + \sum_{e = (i,j) \in E} \psi^{\mathrm{out}}_e(f^\star_e(\ov{y}))\right) \notag \\
= &~ D(\ov{y}) - \langle r(f^\star(\ov{y})), \ov{y} \rangle 
\end{align}
Next we prove an upper bound of $-\langle r(f^\star(\ov{y})), \ov{y} \rangle $. If $\|\ov{y}\|_2 = 0$, then trivially $\langle r(f^\star(\ov{y})), \ov{y} \rangle = 0$. Now we assume $\|\ov{y}\|_2 \neq 0$. Using the $\beta$-smoothness of the convex function $-D(\cdot)$, for any $t \in [0,1]$,
\begin{align*}
-D((1-t)\ov{y}) \leq -D(\ov{y}) + t \langle \nabla D(\ov{y}), \ov{y}\rangle + \frac{\beta t^2}{2} \|\ov{y}\|_2^2.
\end{align*}
Using that $D((1-t)\ov{y}) \leq F^\star$ and $D(\ov{y}) \geq F^\star - \epsilon$, the above inequality becomes
\begin{align*}
F^\star \geq F^\star - \epsilon - t \langle \nabla D(\ov{y}), \ov{y}\rangle - \frac{\beta t^2}{2} \|\ov{y}\|_2^2,
\end{align*}
which then implies that
\begin{align*}
-\langle r(f^\star(\ov{y})), \ov{y} \rangle =  -\langle \nabla D(\ov{y}), \ov{y}\rangle 
\leq \frac{\epsilon}{t} + \frac{\beta t}{2} \|\ov{y}\|_2^2.
\end{align*}
Choosing $t = \min\{1, \frac{\sqrt{2 \epsilon}}{\|\ov{y}\|_2\sqrt{\beta}}\}$, and using that $\|\ov{y}\|_2 \leq \frac{K - F^\star + \epsilon}{\rho}$ and $\beta = 2 \alpha^{-1} L^2 \Delta$, the above upper bound becomes
\begin{align}\label{eq:objective_2}
-\langle r(f^\star(\ov{y})), \ov{y} \rangle \leq \|\ov{y}\|_2\sqrt{2 \epsilon \beta} + 2 \epsilon \leq 2 L \sqrt{\epsilon \alpha^{-1} \Delta} \cdot \frac{K - F^\star + \epsilon}{\rho} + 2 \epsilon.
\end{align}
Combining \eqref{eq:objective_1} and \eqref{eq:objective_2},  we have that
\begin{align*}
\sum_e g_e(f^\star_e(\ov{y})) \leq F^\star + 2 L \sqrt{\epsilon \alpha^{-1} \Delta} \cdot \frac{K - F^\star + \epsilon}{\rho} + 2 \epsilon.
\end{align*}
Finally, using that each $g_e$ is $L$-Lipschitz and that $|\ov{f}_e - f^\star_e(\ov{y})| \leq \delta = \frac{\epsilon}{2 L m}$ for all $e \in E$,  
\begin{align*}
\sum_e g_e(\ov{f}_e)  \leq &~ \sum_e g_e(f^\star_e(\ov{y})) + L \sum_e |f^\star_e(\ov{y}) - \ov{f}_e| 
\leq  F^\star + 2 L \sqrt{\epsilon \alpha^{-1} \Delta} \cdot \frac{K - F^\star + \epsilon}{\rho} + 3 \epsilon. \qedhere
\end{align*}
\end{proof}

Now we are ready to combine Lemma~\ref{lem:add_star} and Lemma~\ref{lem:primal_from_dual_convex_generalized_flow} to prove \Cref{thm:convex_generalized_flow}.
\begin{proof}[Proof of \Cref{thm:convex_generalized_flow}]
For simplicity in this proof we replace $L$, $W_f$, $W_r$ as $L+1$, $W_f+1$, $W_r+1$, which only increases the parameters used in the analysis and still preserves all upper bounds. 
Given the accuracy parameter $\delta$ and the convex generalized flow problem \eqref{eq:convex_generalized_flow} $P = (G=(V,E), \ell, u, \{g_e\}_{e \in E},\{\psi^{\mathrm{out}}_e\}_{e \in E},$ $ \{\psi^{\mathrm{in}}_e\}_{e \in E}, d)$, we first set the parameters 
\begin{align}\label{eq:parameters_convex_generalized_flow}
\alpha = \min\left\{\frac{1}{2}, \frac{\delta}{16 |E| W_f^2}\right\}, ~~~ \rho = 1, ~~~ M = \frac{64|E| L W_f W_r}{\delta}, ~~~ \epsilon = \frac{\alpha \delta^2}{2^{20} |E|^3 M^4 W_f^2 W_r^2}.
\end{align}
Using Lemma~\ref{lem:add_star}, there exists another convex generalized flow problem $\ov{P} = (\ov{G}=(\ov{V},\ov{E}), \ov{\ell}, \ov{u}, $ $\{\ov{g}_e\}_{e \in \ov{E}}, \{\ov{\psi}^{\mathrm{out}}_e\}_{e \in \ov{E}}, \{\ov{\psi}^{\mathrm{in}}_e\}_{e \in \ov{E}}, \ov{d})$ such that
\begin{enumerate}
\item $\max_{e \in \ov{E}} (\ov{u}_e - \ov{\ell}_e) \leq \max_{e \in E} (u_e - \ell_e) + \max_{v \in V} (r^+_v(\frac{\ell+u}{2})) + 2 \rho \leq O(W_f + W_r)$,
\item each $\ov{g}_e$ is $\alpha$-strongly convex,
\item each $\ov{g}_e$, $\ov{\psi}^{\mathrm{in}}_e$, and $\ov{\psi}^{\mathrm{out}}_e$ is differentiable and $\ov{L}$-Lipschitz where 
\[
\ov{L} = \max\left\{L + \alpha \max_{e \in E} (u_e - \ell_e), M + 4 \alpha \rho + 2 \alpha \max_{v \in V} r^+_v\left(\frac{\ell+u}{2}\right)\right\} \leq O(M),
\]
\item there exists a strictly feasible flow $\ov{f} \in \R^{\ov{E}}$ satisfying $\ov{\ell}_e< \ov{f}_e < \ov{u}_e$, $\ov{r}_i(\ov{f}) \leq -\rho$, and $\sum_{e \in \ov{E}} \ov{g}_e(\ov{f}_e) \leq \ov{K}$ where 
\begin{align*}
\ov{K} = &~ \sum_{e \in E} g_e(\frac{\ell_e + u_e}{2}) + \sum_{v \in V} M \left(\rho + r^+_v\left(\frac{\ell+u}{2}\right)\right) + \alpha \sum_{v \in V} \left(\rho + r^+_v\left(\frac{\ell+u}{2}\right)\right)^2 \\
\leq &~ F^\star + O(|E| L W_f + |V| M W_r).
\end{align*}
\end{enumerate}
Let $\ov{F}^\star$ denote the optimal value of $\ov{P}$, and let $\ov{\Delta} = |V| + 1$ denote the maximum degree in $\ov{E}$. 
Let $\ov{D}(\cdot)$ denote the dual function of $\ov{P}$ of \eqref{eq:convex_generalized_flow_dual}, and let $\ov{y}^\star \defeq \arg\max_{\ov{y} \in \R_{\geq 0}^{\ov{V}}} \ov{D}(\ov{y})$. Using the assumed barrier access and the algorithm of \Cref{thm:two_sparse_finite_sum}, we can solve the dual problem of $\ov{P}$ in $\wt{O}((|\ov{V}|\sqrt{|\ov{E}|} + |\ov{E}|)\cdot \polylog(2+\frac{R\Gamma}{\epsilon}))$ time to obtain a dual solution $\ov{y} \in \R_{\geq 0}^{\ov{V}}$ such that $\ov{D}(\ov{y}) \geq \ov{D}(\ov{y}^\star) - \epsilon$.
Then using Lemma~\ref{lem:primal_from_dual_convex_generalized_flow}, we can find an approximate primal solution $\ov{f} \in \R^{\ov{E}}$ of $\ov{P}$ in $O(|\ov{E}| \log(\frac{\max_e(\ov{u}_e-\ov{\ell}_e) \ov{L} |\ov{E}|}{\epsilon}))$ time such that $\ov{\ell}_e \leq \ov{f}_e \leq \ov{u}_e$ for all $e \in \ov{E}$, and
\begin{align*}
& \|\ov{r}^+(\ov{f})\|_2 \leq \epsilon_r ,~~~
\sum_{e \in \ov{E}} \ov{g}_e(\ov{f}_e) \leq \ov{F}^\star + \epsilon_F, \\
& \text{where } \epsilon_r = 2 \ov{L} \sqrt{\epsilon \alpha^{-1} \ov{\Delta}} + \epsilon, ~~~ \epsilon_F = 2 \ov{L} \sqrt{\epsilon \alpha^{-1} \ov{\Delta}} \cdot \frac{\ov{K} - \ov{F}^\star + \epsilon}{\rho} + 3 \epsilon.
\end{align*}
Using Lemma~\ref{lem:add_star}, we can compute a flow $f \in \R^E$ in $O(|E|)$ time such that
\begin{align*}
\|r^+(f)\|_2 \leq &~ 2 \ov{L} \sqrt{\epsilon \alpha^{-1} \ov{\Delta}} + \epsilon + M^{-1} \cdot \left(F^\star - \sum_{e \in E} \min_{x \in [\ell_e, u_e]}\{g_e(x)\} + \epsilon_F + \frac{\alpha}{4} \sum_{e \in E} (u_e - \ell_e)^2 \right), \\
\sum_{e \in E} g_e(f_e) \leq &~ F^\star + 2 \ov{L} \sqrt{\epsilon \alpha^{-1} \ov{\Delta}} \cdot \frac{\ov{K} - \ov{F}^\star + \epsilon}{\rho} + 3 \epsilon + \frac{\alpha}{4} \sum_{e \in E} (u_e - \ell_e)^2.
\end{align*}
Plugging in the parameters in \eqref{eq:parameters_convex_generalized_flow}, we obtain the claimed accuracy that $\|r^+(f)\|_2 \leq \delta$ and $\sum_{e \in E} g_e(f_e) \leq F^\star + \delta$. The total running time of the algorithm is
\begin{align*}
&~ \wt{O}\left(\left(|\ov{V}|\sqrt{|\ov{E}|} + |\ov{E}|\right)\cdot \polylog\left(2+\frac{R\Gamma}{\epsilon}\right)\right) + O\left(|\ov{E}| \log\left(\frac{\max_e(\ov{u}_e-\ov{\ell}_e) \ov{L} |\ov{E}|}{\epsilon}\right)\right) \\
\leq &~ \wt{O}\left(\left(|\ov{V}|\sqrt{|\ov{E}|} + |\ov{E}|\right)\cdot \polylog\left(2+\frac{R\Gamma |E| L W_f W_r}{\delta}\right)\right). \qedhere
\end{align*}
\end{proof}

\subsection{Market Equilibrium}

In the linear Fisher market problem, we are given a set of buyers $B$, and a set of goods $G$. Each buyer $i$ has a budget $m_i$, and has some utility $U_{ij}$ they gain when purchasing good $j$. The objective is to find a set of prices $p_j$ for the goods, as well as a set of allocations $x_{ij} \in [0,1]$, so that:
\begin{enumerate}
    \item All goods are allocated, in that $\forall j, \sum_{i}x_{ij} = 1$.
    \item All buyers use all their money, in that $\forall i, \sum_{j}x_{ij}p_{j} = m_i$.
    \item Each buyer maximizes their utility, based on the prices, in that
    \[
    \sum_{j}x_{ij}U_{ij} = \max_{\sum_{j}x_{ij}p_{j} = m_i}\sum_{j}x_{ij}U_{ij}\enspace \forall i\,.
    \]
\end{enumerate}

\cite{eg59} proved that the linear Fisher market problem reduces to a convex program: 
\begin{align*}
    &\max_{x \geq 0\, z \geq 0}~ {\sum_{i \in B}m_i\log z_i}\\
    \text{ s.t.} &~ z_i \leq \sum_{j \in G} U_{ij}x_{ij}, ~~~ \forall i\in B, \\
    &~ \sum_{i \in B} x_{ij} \leq 1, ~~~ \forall j \in G,
\end{align*}
while \cite{vegh2014concave} demonstrated that this can in fact be reduced to an instance of concave generalized flow, defined to be the problem:
\begin{align*}
&~ \max_{\ell \leq f \leq u} f_t \\
\text{ s.t.} &~ \sum_{e = (j,i) \in E} \psi_e(f_e) - \sum_{e = (i,j) \in E} f_e -  d_i \geq 0, ~~~\forall i \in V,
\end{align*}
for monotone increasing concave functions $\psi_e$. 

The graph instance reduced to is $V = B \cup G \cup t$, and the edges $E$ the union of:
\begin{itemize}
    \item For each $U_{ij} > 0$: add the edge $ji$ with gain function $\psi_{ji}(f) = U_{ij}f$.
    \item For each $i$: add the edge $it$ with gain function $\psi_{it}(f) = m_i\log(f)$.
\end{itemize}
The demands are set to be $\forall j \in G, d_j = -1, \forall i \in B, d_i = 0$. 

Note that if we let $m$ be the number of $U_{ij}$ that are greater than $0$, $n = |B| + |G|$, and $W$ be an upper bound on all $U_{ij}$, this is an instance of convex generalized flow with $m$ edges and $n$ vertices. %

\subsection{MAP Inference in Graphical Models}
Let $G = (V,E)$ be an undirected graph with $|V|=n$, and let $X = (X_1,\cdots,X_n)$ be random variables associated with each vertex. Let $\mathcal{C}$ denote the set of all cliques in $G$. In an undirected graphical model, also called a Markov Random Field (MRF), the joint probability of $X = x$ is
\begin{equation}\label{eq:graphical_model_joint_distribution}
\Pr[X = x] = \frac{1}{Z} \prod_{C \in \mathcal{C}} \psi_C(x_C),
\end{equation}
where $x_C$ denotes the subvector of $X_i$ for $i \in C$, $\psi_C$ are positive potential functions, and $Z$ is a normalization term.

In Maximum A Posteriori (MAP) inference, the potential functions $\psi_C$ are known, and a subset $S \subseteq [n]$ of the variables is observed, with values $X_S = x_S$. The goal is to find the unobserved variables $X_{\ov{S}}$, where $\ov{S} \defeq [n] \backslash S$, that are most probable given the observed variables:
\[
x^\star_{\ov{S}} = \arg\max_{x_{\ov{S}}} \Pr[X_{\ov{S}} = x_{\ov{S}} \mid X_S = x_S]
\]
From the joint distribution in \eqref{eq:graphical_model_joint_distribution}, this is equivalent to computing
\begin{align}
x^\star_{\ov{S}} = &~ \arg\min_{x_{\ov{S}}} -\log \Pr[X_{\ov{S}} = x_{\ov{S}} \mid X_S = x_S] 
= \arg\min_{x_{\ov{S}}} -\sum_{C \in \mathcal{C}} \log(\psi_C(x_C)) \label{eq:MAP_inference}
\end{align}
If we further assume that the maximum clique size in $G$ is at most $r$ (so the model is a degree-$r$ MRF), and that the potential functions $\psi_C$ are log-concave, e.g., in a Gaussian MRF, then \eqref{eq:MAP_inference} becomes an $r$-sparse finite-sum optimization problem, since each term in the sum depends on at most $r$ variables. In this case, the MAP estimate can be efficiently computed using the algorithms provided in this paper.

\section*{Acknowledgements}
LLMs were used in the drafting of this submission for literature searches, helpful discussions regarding proof approaches and counterexamples, finding typos, and helping refine the presentation by improving clarity and logical flow in parts of the paper. AS was supported in part by NSF Grant CCF1955039 and a PayPal research award. CZ was supported in part by the Shoucheng Zhang graduate fellowship. SJ was supported by the ETH Institute for Theoretical Studies (ETH-ITS), which is made possible by the generous support of the Walter Haefner Foundation and Dr. Max Rössler.

\addcontentsline{toc}{section}{References}
\bibliographystyle{alpha}
\bibliography{ref}

\newpage

\appendix

\section{Details of the IPM analysis}\label{append:IPM-analysis}

In this section, we provide the detailed proofs for the IPM analysis in Section~\ref{sec:IPM}. We begin by proving the path-following theorem (Theorem~\ref{thm:IPM-main}) in \Cref{append:path-following-proof}, which establishes the convergence of Algorithm~\ref{alg:IPM-meta} given a robust step procedure. We then analyze the robust step procedure (Algorithm~\ref{alg:robust-step}) in \Cref{append:robust-step-variable-changes,append:robust-step-centrality-analysis,append:robust-step-feasibility-analysis}, and prove Proposition~\ref{prop:robust-step-guarantee} in \Cref{append:robust-step-guarantee-proof}.

\subsection{Proof of the Path Following Theorem (Theorem~\ref{thm:IPM-main})}\label{append:path-following-proof}
The proof follows a similar approach as the proof of \cite[Lemma 4.4]{bln+20}. We refer to the operations performed inside the ``for'' loop, from Line~\ref{lin:phase-start} to Line~\ref{lin:phase-end}, as a phase of the algorithm. Observe that at any point during a phase, if either $p_1$ or $p_2$ becomes too large, so that the current iterate $(x,s,t)$ is no longer sufficiently centered, this phase is terminated, and Line~\ref{lin:reset-trigger} resets $(x,s,t)$ to its value at the beginning of that phase. 

\begin{lemma}\label{lem:IPM-meta-revert-probability}
    After each phase in Algorithm~\ref{alg:IPM-meta}, Line~\ref{lin:reset-trigger} is triggered with probability at most $3/4$. Additionally, if $\textsc{RobustStep}(x,s,t,t^{\mathrm{new}})$ is an $(\epsilon,\kappa)$-deterministic robust step procedure, both Line~\ref{lin:phase-end} and Line~\ref{lin:reset-trigger} are never triggered.
\end{lemma}

\begin{proof}
    We first track the change of $\|\ma ^\top s-c\|_{\ma^\top \nabla^2\phi(x)\ma,*}$ throughout each phase. Note that if the algorithm reaches $(x,s,t)$ without triggering the termination condition in Line~\ref{lin:phase-end}, we have that $(x,s,t)$ is $(\epsilon,\epsilon\alpha)$-centered, and therefore
    \[
    \|\ma ^\top s^{\new}-c\|_{\ma ^\top \nabla^2\phi(x^{\new})\ma,*}
    \leq \epsilon\alpha t^{\new}/2
    \]
    holds with probability at least $1-\rho$. Write $L=\lceil\epsilon\sqrt n/(16\kappa)\rceil$. Since each phase contains at most $L$ iterations, the probability of Line~\ref{lin:phase-end} being triggered due to $\|\ma ^\top s-c\|_{\ma^\top \nabla^2\phi(x)\ma,*}$ being too large is at most $\rho L\leq\epsilon/16+\rho<1/15$ by union bound.

    Next, we track the change of $\Psi^t(x,s)$ throughout each phase. Let $\tau$ be the first iteration in which Line~\ref{lin:phase-end} is triggered, with $\tau=\infty$ if it is never triggered. Write $\Psi^{(i)}$ for the potential after iteration $i$, held constant after $\tau$. The initial assumption and the reset rule imply $\Psi^{(0)}\leq(10/9)\cdot128n/\alpha$. Set
    \[
    a=\frac{\alpha\lambda}{20\sqrt n},\qquad b=\frac{\lambda\sqrt n}{2}\exp(192\lambda\sqrt\alpha).
    \]
    By the definition of a robust step, taking expectation over the current step gives
    \begin{align}\label{eq:IPM-meta-proof-func-decrease-expectation}
        \E[\Psi^{(i+1)}]\leq(1-a)\Psi^{(i)}+b,\qquad i<\tau.
    \end{align}
    Our parameter choices give $aL\geq16/5$, $b/a\leq13n/\alpha$, and $bL\leq42n/\alpha$. Applying Eq.~\eqref{eq:IPM-meta-proof-func-decrease-expectation} until $\tau$ gives $\E[\Psi^{(L)}]\leq\Psi^{(0)}+bL$. If Line~\ref{lin:phase-end} is triggered by $p_1$, the stopped potential is at least $(9/10)\cdot512n/\alpha$. Hence,
    \[
    \Pr(\text{Line~\ref{lin:phase-end} is triggered by }p_1)\leq\frac{\Psi^{(0)}+bL}{(9/10)\cdot512n/\alpha}<\frac25.
    \]

    To bound a final reset without early termination, nonnegativity and Eq.~\eqref{eq:IPM-meta-proof-func-decrease-expectation} give
    \[
    \E\!\left[\Psi^{(L)}\mathbf1_{\{\tau>L\}}\right]\leq(1-a)^L\Psi^{(0)}+\frac ba\leq\frac{19n}{\alpha}.
    \]
    On $\{\tau>L\}$, Line~\ref{lin:reset-trigger} can only be triggered by $p_1\geq128n/\alpha$, which implies $\Psi^{(L)}\geq(9/10)\cdot128n/\alpha$. Thus,
    \[
    \Pr(\text{Line~\ref{lin:reset-trigger} is triggered and }\tau>L)\leq\frac{19n/\alpha}{(9/10)\cdot128n/\alpha}<\frac16.
    \]
    Together with the dual-feasibility failure bound, these estimates show that Line~\ref{lin:reset-trigger} is triggered with probability at most $3/4$.

    Additionally, if $\textsc{RobustStep}(x,s,t,t^{\mathrm{new}})$ is an $(\epsilon,\kappa)$-deterministic robust step procedure, the recurrence in Eq.~\eqref{eq:IPM-meta-proof-func-decrease-expectation} holds deterministically. Consequently,
    \[
    \Psi^{(i)}\leq\max\{\Psi^{(0)},b/a\}\leq\frac{10}{9}\cdot\frac{128n}{\alpha},\qquad \Psi^{(L)}\leq(1-a)^L\Psi^{(0)}+\frac ba\leq\frac{19n}{\alpha}.
    \]
    Moreover, $\ma^\top s-c=0$ after each step by Definition~\ref{def:robust_step}. Hence, neither Line~\ref{lin:phase-end} nor Line~\ref{lin:reset-trigger} is triggered.
\end{proof}

\begin{proof}[Proof of Theorem~\ref{thm:IPM-main}]
If $t^{\mathrm{end}}=t^{\init}$, Algorithm~\ref{alg:IPM-meta} returns its input and the claimed centeredness follows from the respective initial assumptions; below we assume $t^{\mathrm{end}}\neq t^{\init}$.
We first note that $(x^{\mathrm{end}},s^{\mathrm{end}},t^{\mathrm{end}})$ is $(\epsilon,\epsilon\alpha)$-centered since we have
\[
\|\ma ^\top s^{\mathrm{end}}-c\|_{\ma^\top \nabla^2\phi(x^{\mathrm{end}})\ma,*}\leq \frac{10}9\cdot\frac45\epsilon\alpha t^{\mathrm{end}}\leq\epsilon \alpha t^{\mathrm{end}}
\]
and
\[
\Psi^{t^{\mathrm{end}}}(x^{\mathrm{end}},s^{\mathrm{end}})
\leq\frac{10}{9}\cdot\frac{128n}{\alpha}\leq \frac{2^{30}\cdot n}{\epsilon^2}.
\]
Let $L=\lceil\epsilon\sqrt n/(16\kappa)\rceil$. Every accepted phase, except possibly the last, changes $\log t$ by $\Theta(L\kappa/\sqrt\nu)$. Since Line~\ref{lin:reset-trigger} is triggered with probability at most $3/4$ by Lemma~\ref{lem:IPM-meta-revert-probability}, the expected number of phases before Algorithm~\ref{alg:IPM-meta} terminates is at most $O\big(1+(\sqrt\nu/(L\kappa))\big|\log(t^{\mathrm{end}}/t^{\mathrm{init}})\big|\big)$. Each phase contains at most $L$ iterations, and each iteration takes expected time $O(\mathcal T)$. Using $L\leq\sqrt\nu/\kappa$ and $\epsilon\leq1$, the expected running time of Algorithm~\ref{alg:IPM-meta} is
\[
O\left(\frac{\mathcal T\sqrt\nu}{\epsilon\kappa}\cdot \left(1+\left|\log\frac{t^{\mathrmend}}{t^{\init}}\right|\right)\right).
\]
Additionally, if $\textsc{RobustStep}(x,s,t,t^{\mathrm{new}})$ is an $(\epsilon,\kappa)$-deterministic robust step procedure, $(x^{\mathrm{end}},s^{\mathrm{end}},t^{\mathrm{end}})$ is $(\epsilon,0)$-centered since $\Psi^{t^{\mathrm{end}}}(x^{\mathrm{end}},s^{\mathrm{end}})\leq128n/\alpha\leq2^{30}n/\epsilon^2$ by the proof of Lemma~\ref{lem:IPM-meta-revert-probability} and $\ma ^\top s^{\mathrm{end}}-c=0$ by Definition~\ref{def:robust_step}. Since Line~\ref{lin:phase-end} and Line~\ref{lin:reset-trigger} are never triggered by Lemma~\ref{lem:IPM-meta-revert-probability}, we never need to compute $p_1$ and $p_2$, and the number of phases before Algorithm~\ref{alg:IPM-meta} terminates is at most $O\big(1+(\sqrt\nu/(L\kappa))\big|\log(t^{\mathrm{end}}/t^{\mathrm{init}})\big|\big)$. Each phase contains at most $L$ iterations, and each iteration takes time $O(\mathcal T_{\mathrm{det}})$. Therefore, the running time of Algorithm~\ref{alg:IPM-meta} is
\[
O\left(\frac{\mathcal T_{\mathrm{det}}\sqrt\nu}{\epsilon\kappa}\cdot \left(1+\left|\log\frac{t^{\mathrmend}}{t^{\init}}\right|\right)\right). \qedhere
\]
\end{proof}

\subsection{Bounding the Changes in Variables}\label{append:robust-step-variable-changes}

\subsubsection{Changes in $x$ and $s$}

\begin{lemma}[Basic step size bounds]\label{lem:basic-step-size-bounds}
In each iteration of Algorithm~\ref{alg:robust-step}, we have $\|\delta_c\|\leq (1+2\epsilon\alpha)\epsilon\alpha/(1-\alpha)\leq2\epsilon\alpha$, $\|h\|_{\mv ,*}\leq \alpha$, and $\|\delta_x\|_{\mv }=\|\delta_p\|\leq(1+2\epsilon\alpha)\alpha$. Also, $(1+\alpha)^{-2}\mv\preceq\nabla^2\phi(x)\preceq(1+\alpha)^2\mv$.
\end{lemma}
\begin{proof}
By Line~\ref{lin:x-s-mu-gamma-distances}, $\|x_i-\ov x_i\|_{\nabla^2\phi_i(\ov x_i)}\leq\sqrt{1+\epsilon\alpha/8}\,\alpha/2$. Lemma~\ref{lem:hessiansc} and $(1+\epsilon\alpha/8)^{-1/2}-\alpha/2\geq(1+\alpha)^{-1}$ therefore give the claimed metric comparison. Next,
\begin{align*}
\|\delta_c\|^{2}
&=t^{-2}(\ma ^\top s-c)^\top \ov \mh^{-1}\ma ^\top \mv \ma \ov \mh^{-1}(\ma ^\top s-c)\\
&\leq (1+2\epsilon\alpha)^2t^{-2}\|\ma ^\top s-c\|_{(\ma ^\top \mv \ma )^{-1}}^2\\
&\leq (1+2\epsilon\alpha)^2\epsilon^2\alpha^2/(1-\alpha)^2\leq4\epsilon^2\alpha^2,
\end{align*}
where in the first inequality we used the property that $\overline \mh\approx_{\epsilon\alpha} \ma ^\top \mv \ma $. The second inequality uses centeredness and $\nabla^2\phi(x)\preceq(1-\alpha)^{-2}\mv$ from the metric comparison above.
Moreover,
\begin{align*}
\|h\|_{\mv ,*}^2
&=\alpha^2\frac{\sum_{\substack{i\in[n]\\\ov\gamma_i\geq96\sqrt{\alpha}}}\exp(2\lambda\ov\gamma_i)}{\sum_{j\in[n]}\exp(2\lambda\ov\gamma_j)}\leq\alpha^2.
\end{align*}
Using that $\mP=\mv^{1/2}\ma\ov\mh^{-1}\ma^\top\mv^{1/2}\preceq (1-\epsilon\alpha)^{-1}\mI$ yields%
\begin{equation*}
\|\delta_x\|_{\mv }^2
=\|\delta_p\|^{2}
=h^\top \mv ^{-1/2} \mP^2\mv ^{-1/2} h
\leq (1+2\epsilon\alpha)^{2}h^\top \mv ^{-1}h
\leq (1+2\epsilon\alpha)^{2}\alpha^2\,. \qedhere
\end{equation*}
\end{proof}

\begin{lemma}\label{lem:s-change-new-version}
In each iteration of Algorithm~\ref{alg:robust-step}, we have %
\begin{enumerate}
\item $\max_{i
\in[n]}\|\delta_{s,i}\|_{\mv _i,*}\leq 3c_0t\alpha$,
\item $\max_{i
\in[n]}\|\delta_{s,i}\|_{\nabla^2\phi_i(x_i),*}\leq 4c_0t\alpha$,
\item $\sum_{i
\in[n]}\E\|\delta_{s,i}\|_{\mv_i,*}\leq 3c_1\alpha t\sqrt n$
\item $\sum_{i
\in[n]}u_i\E\|\delta_{s,i}\|_{\mv _i,*}^{2} \leq 5c_2t^2\alpha^2\|u\|$ for any vector $u\in\R^n$.
\end{enumerate}
\end{lemma}
\begin{proof}
By Definition~\ref{def:valid_stochastic_update}, we have $\max_i \|\delta_{s,i}\|_{\mv_i,*}\le c_0 t\bigl(\|h\|_{\mv,*}+\|\delta_r\|\bigr)$. Moreover, Lemma~\ref{lem:basic-step-size-bounds} gives $\|h\|_{\mv,*}\le \alpha$, and $\|\delta_r\|\le \|\delta_p\|+\|\delta_c\|\le 2\alpha$, so $\max_i \|\delta_{s,i}\|_{\mv_i,*}\le 3c_0 t\alpha$. Finally, since
$(1-\alpha)^2\mv_i\preceq\nabla^2\phi_i(x_i)\preceq(1-\alpha)^{-2}\mv_i$ by Lemma~\ref{lem:basic-step-size-bounds}, we obtain
\[
\max_i \|\delta_{s,i}\|_{\nabla^2\phi_i(x_i),*}\le \frac{3c_0t\alpha}{1-\alpha}\le 4c_0 t\alpha.
\]
Similarly, by Definition~\ref{def:valid_stochastic_update}, we have
\[
\sum_{i\in[n]}\E\|\delta_{s,i}\|_{\mv_i,*}\leq c_1t\sqrt{n}(\|h\|_{\mv ,*}+\|\delta_r\|)\leq3c_1\alpha t\sqrt{n}
\]
and
\begin{align*}
\sum_{i\in[n]} u_i\,\E\|\delta_{s,i}\|^2_{\mv_i,*}
&\le \sum_{i\in[n]} |u_i|\,\E\|\delta_{s,i}\|^2_{\mv_i,*}\\
&\le c_2 t^2 \|u\|\bigl(\|h\|_{\mv,*}^2+\|\delta_r\|^2\bigr)\\
&\le 5c_2 t^2 \alpha^2 \|u\|,\quad\forall u\in\R^n. \qedhere
\end{align*}
\end{proof}

\subsubsection{Changes in $\mu$}
The following lemma bounds the change in $\mu_i^t$.

\begin{lemma}\label{lem:mu-changes}
In each iteration of Algorithm~\ref{alg:robust-step}, for all $i\in[n]$ we have
\begin{align*}
\|\mu_i^t(x^{\new},\E [s^{\new}])-(\mu_i^t(x,s)+h_i)\|_{\nabla^2\phi_i(x_i),*}
\leq &~ 4\alpha\cdot\|\delta_{x,i}\|_{\mv _i}+2\|\delta_{c,i}\|_2, \\
\text{and } ~~ \|\mu^t(x^{\new},\E[s^{\new}])-\mu^t(x,s)\|_{\mv ,*}\leq &~ 2\alpha.
\end{align*}
\end{lemma}
\begin{proof}
For each $i\in[n]$, we have
\begin{align*}
\mu_i^t(x^{\new},\E[s^{\new}])
&=\mu_i^t(x,s)+\frac{1}{t}\E[\delta_{s,i}]+\nabla \phi_i(x_i^{\new})-\nabla \phi_i(x_i)\\
&=\mu_i^t(x,s)+\frac{1}{t}\E[\delta_{s,i}]+\int_{\tau=0}^1\nabla^2\phi_i(x_i+\tau\delta_{x,i})\delta_{x,i}\d\tau\\
&=\mu_i^t(x,s)+h
_i-\mv ^{1/2}_i\delta_{c,i}+\int_{\tau=0}^1\big(\nabla^2\phi_i(x_i+\tau\delta_{x,i})-\mv_i\big)\delta_{x,i}\d\tau,
\end{align*}
where for each $\tau\in[0,1]$ we have
\begin{align*}
\|x_i+\tau\delta_{x,i}-\ov x_i\|_{\mv _i}\leq \tau\|\delta_{x,i}\|_{\mv _i}+\|x_i-\ov x_i\|_{\mv _i}\leq \alpha/2+\tau(1+2\epsilon\alpha)\alpha
\end{align*}
by Lemma~\ref{lem:basic-step-size-bounds} and Line~\ref{lin:x-s-mu-gamma-distances} of Algorithm~\ref{alg:robust-step}. Since $\mv_i\approx_{\epsilon\alpha/8}\nabla^2\phi_i(\ov x_i)$ and $(1+\epsilon\alpha/8)^{-1/2}-\alpha/2\geq1-\alpha$, Lemma~\ref{lem:hessiansc} gives
\begin{align*}
&\left\|\int_{\tau=0}^1\big(\nabla^2\phi_i(x_i+\tau\delta_{x,i})-\mv _i\big)\delta_{x,i}\d\tau\right\|_{\mv _i,*}\\
&\qquad\leq\left(\int_{\tau=0}^1\left[\frac{1}{(1-\alpha-\tau(1+2\epsilon\alpha)\alpha)^2}-1\right]\d\tau\right)\|\delta_{x,i}\|_{\mv _i}\\
&\qquad=\left[\frac{1}{(1-\alpha)(1-2\alpha-2\epsilon\alpha^2)}-1\right]\|\delta_{x,i}\|_{\mv _i}\\
&\qquad\leq\frac{7\alpha}{2}\|\delta_{x,i}\|_{\mv _i},
\end{align*}
which gives
\begin{align*}
\|\mu_i^t(x^{\new},\E[s^{\new}])-(\mu_i^t(x,s)+h_i)\|_{\mv_i,*}
\leq \frac{7\alpha}{2}\cdot\|\delta_{x,i}\|_{\mv _i}+\|\delta_{c,i}\|_2
\end{align*}
and
\begin{align*}
\|\mu_i^t(x^{\new},\E[s^{\new}])-(\mu_i^t(x,s)+h_i)\|_{\nabla^2\phi_i(x_i),*}
\leq 4\alpha\cdot\|\delta_{x,i}\|_{\mv _i}+2\|\delta_{c,i}\|_2
\end{align*}
since $\phi_i$ is self-concordant for any $i\in[n]$. As for the second inequality in the lemma statement, similarly, we have 
\begin{equation*}
\|\mu^t(x^{\new},\E[s^{\new}])-\mu^t(x,s)\|_{\mv ,*}
\leq 4\alpha^2+\|h\|_{\mv ,*}+\|\delta_{c}\|
\leq 2\alpha. \qedhere
\end{equation*}
\end{proof}

\noindent The next lemma bounds the difference between $\mu_i^t(x,s)$ and $\ov \mu_i$.
\begin{lemma}\label{lem:mubar-dist-xi*-norm}
For all $i\in[n]$, we have $\|\mu_i^t(x,s)-\ov\mu_i\|_{\nabla^2\phi_i(x_i),*}\leq 2\alpha$.
\end{lemma}
\begin{proof}
By Lemma~\ref{lem:basic-step-size-bounds} and Line~\ref{lin:x-s-mu-gamma-distances}, we have
\begin{align*}
\|\mu_i^t(x,s)-\ov\mu_i\|_{\nabla^2\phi_i(x_i),*}
&\leq\frac{\|\mu_i^t(x,s)-\ov\mu_i\|_{\mv _i,*}}{1-\alpha}\leq 2\alpha. \qedhere
\end{align*}
\end{proof}
The following lemma bounds the difference between $\mu^{t^{\new}}(x,s)$ and $\mu^t(x,s)$.

\begin{lemma}
For any $x,s$ such that $\|\gamma^t(x,s)\|_{\infty}\leq 1$ and any $t,t^{\new}$ satisfying $\Big|\frac {t^{\new}}t-1\Big|\leq \frac{\kappa}{\sqrt{\nu}}$, we have $\big\|\mu^{t^{\new}}(x,s)-\mu^t(x,s)\big\|_{\nabla^2\phi(x),*}\leq 4\kappa$.
\end{lemma}
\begin{proof}
Note that
\begin{align*}
\big\|\mu^{t^{\new}}(x,s)-\mu^t(x,s)\big\|_{\nabla^2\phi(x),*}
=\left\|\frac{s}{t^{\new}}-\frac{s}{t}\right\|_{\nabla^2\phi(x),*}
\leq \frac{2\kappa}{\sqrt{\nu}}\left\|\frac{s}{t}\right\|_{\nabla^2\phi(x),*},
\end{align*}
where
\begin{align*}
\left\|\frac{s}{t}\right\|_{\nabla^2\phi(x),*}
&=\left\|\mu^t(x,s)-\nabla\phi(x)\right\|_{\nabla^2\phi(x),*}\\
&\leq \|\mu^t(x,s)\|_{\nabla^2\phi(x),*}+\|\nabla\phi(x)\|_{\nabla^2\phi(x),*}\\
&\leq \sqrt{n}+\sqrt{\nu}\leq 2\sqrt{\nu},
\end{align*}
which leads to $\big\|\mu^{t^{\new}}(x,s)-\mu^t(x,s)\big\|_{\nabla^2\phi(x),*}\leq 4\kappa$.
\end{proof}

\subsubsection{Changes in $\gamma$}
To bound the change of $\gamma_i^t(x,s)$ between iterations, similarly to~\cite{lsz19}, we define
\begin{align}
\gamma_i^t(x,z,s)\defeq \|\mu_i^t(x,s)\|_{\nabla^2\phi_i(z_i),*}.
\end{align}
Furthermore, we define \begin{align}\label{eq:thetai-def}
\theta_i\defeq\begin{cases}
\frac{\exp(\lambda\ov\gamma_i)}{\ov\gamma_i(\sum_{j=1}^{n}\exp(2\lambda\ov\gamma_j))^{1/2}},& \text{if }\ov\gamma_i\geq96\sqrt{\alpha},\\
0, & \text{otherwise}.\\
\end{cases}\,
\end{align}

\begin{lemma}\label{lem:gamma-0-bar-difference}
For all $i\in[n]$, we have $|\ov\gamma_i-\gamma_i^t(x,s)|\leq3\alpha$.
\end{lemma}
\begin{proof}
By Line~\ref{lin:x-s-mu-gamma-distances}, Lemma~\ref{lem:basic-step-size-bounds}, and centeredness (Definition~\ref{def:centered-point}), we have
\begin{align*}
|\ov\gamma_i-\gamma_i^t(x,s)|
&\leq\|\ov\mu_i-\mu_i^t(x,s)\|_{\mv_i,*}
+\big|\|\mu_i^t(x,s)\|_{\mv_i,*}-\|\mu_i^t(x,s)\|_{\nabla^2\phi_i(x_i),*}\big|\\
&\leq\alpha+2\alpha\|\mu_i^t(x,s)\|_{\nabla^2\phi_i(x_i),*}\leq3\alpha. \qedhere
\end{align*}
\end{proof}

\begin{lemma}\label{lem:gamma-change-two-variables}
For all $i\in[n]$, we have
\begin{align*}
\gamma_i^t(x^{\new},x,\E[s^{\new}])-(1-\alpha \theta_i)\gamma_i^t(x,s)\leq &~ 2\alpha^2\theta_i+4\alpha\cdot\|\delta_{x,i}\|_{\mv _i}+2\|\delta_{c,i}\|, \\
\text{and }~~ |\gamma_i^t(x^{\new},x,\E[s^{\new}])-\gamma_i^t(x,s)|\leq &~ 10\alpha.
\end{align*}
\end{lemma}
\begin{proof}
By the definition of $\gamma$, we have
\begin{align*}
\gamma_i^t(x^{\new},x,\E[s^{\new}])
&=\|\mu_i^t(x^{\new},\E[s^{\new}])\|_{\nabla^2\phi_i(x_i),*}\\
&\leq \|\mu_i^t(x,s)+h_i\|_{\nabla^2\phi_i(x_i),*}+\|\mu_i^t(x^{\new},\E[s^{\new}])-(\mu_i^t(x,s)+h_i)\|_{\nabla^2\phi_i(x_i),*}\\
&\leq \|\mu_i^t(x,s)+h_i\|_{\nabla^2\phi_i(x_i),*}+4\alpha\|\delta_{x,i}\|_{\mv _i}+2\|\delta_{c,i}\|,
\end{align*}
by Lemma~\ref{lem:mu-changes}, where
\begin{align*}
\|\mu_i^t(x,s)+h_i\|_{\nabla^2\phi_i(x_i),*}&=\|\mu_i^t(x,s)-\alpha \theta_i\ov\mu_i\|_{\nabla^2\phi_i(x_i),*}\\
&\leq \|\mu_i^t(x,s)-\alpha \theta_i\mu_i^t(x,s)\|_{\nabla^2\phi_i(x_i),*}+\alpha \theta_i\|\mu_i^t(x,s)-\ov\mu_i\|_{\nabla^2\phi_i(x_i),*}\\
&\leq (1-\alpha \theta_i)\gamma_i^t(x,s)+2\alpha^2\theta_i
\end{align*}
by Lemma~\ref{lem:mubar-dist-xi*-norm} and the fact that $\theta_i\leq\frac{1}{96\sqrt{\alpha}}\leq\frac{1}{\alpha}$ for all $i\in[n]$ from the definition of $\theta_i$ in~\eqref{eq:thetai-def}. Hence,
\begin{align*}
\gamma_i^t(x^{\new},x,\E[s^{\new}])-(1-\alpha \theta_i)\gamma_i^t(x,s)\leq 2\alpha^2\theta_i+4\alpha\|\delta_{x,i}\|_{\mv _i}+2\|\delta_{c,i}\|.
\end{align*}
As for the second inequality, we have
\begin{align*}
|\gamma_i^t(x^{\new},x,\E[s^{\new}])-\gamma_i^t(x,x,s)|
&\leq\|\mu_i^t(x^{\new},\E[s^{\new}])-\mu_i^t(x,s)\|_{\nabla^2\phi_i(x_i),*}\\
&\leq 2\alpha^2\theta_i+4\alpha\|\delta_{x,i}\|_{\mv _i}+2\|\delta_{c,i}\|+\alpha\theta_i\gamma_i^t(x,s)\leq 10\alpha. \qedhere
\end{align*}
\end{proof}

\begin{lemma}\label{lem:gamma-middle-parameter-change-bound}
For all $i\in[n]$, we have
\begin{align*}
|\gamma^t_i(x^{\new},x^{\new},\E[s^{\new}])-\gamma^t_i(x^{\new},x,\E[s^{\new}])|\leq3\|\delta_{x,i}\|_{\mv _i} \gamma^t_i(x^{\new},x,\E[s^{\new}]).
\end{align*}
\end{lemma}
\begin{proof}
By Lemmas~\ref{lem:basic-step-size-bounds} and~\ref{lem:hessiansc} we have
\begin{align*}
r_i\defeq\|x_i^{\new}-x_i\|_{\nabla^2\phi_i(x_i)}\leq2\|\delta_{x,i}\|_{\mv _i}
\end{align*}
and
\begin{align*}
(1-r_i)^2\nabla^2\phi_i(x_i)
\preceq \nabla^2\phi_i(x^{\new}_i)
\preceq \frac{1}{(1-r_i)^2}\nabla^2\phi_i(x_i),
\end{align*}
since $r_i\leq2\sqrt{2}\alpha<1/3$ by Lemma~\ref{lem:basic-step-size-bounds}. Using $r_i/(1-r_i)\leq3\|\delta_{x,i}\|_{\mv_i}$, we obtain
\begin{equation*}
|\gamma^t_i(x^{\new},\E[s^{\new}])-\gamma_i^t(x^{\new},x,\E[s^{\new}])|
\leq 3\|\delta_{x,i}\|_{\mv _i} \gamma^t_i(x^{\new},x,\E[s^{\new}]). \qedhere
\end{equation*}
\end{proof}

\subsection{Centrality Analysis}\label{append:robust-step-centrality-analysis}
\subsubsection{Changes in $\Psi$ due to the expected changes in $x$ and $s$}
The following lemma characterizes the difference between $\Psi^t(x^{\new},x,\E [s^{\new}])$ and $\Psi^t(x,s)$.

\begin{lemma}\label{lem:Phi-change-two-variables}
Assume that $\gamma_i^t(x,s)\leq 1$ for all $i$. Then, we have
\[
\Psi^t(x^{\new},x,\E[s^{\new}])
-\Psi^t(x,s)\le -\frac{\alpha\lambda}{5}\Big(\sum_{i\in[n]}\exp(2\lambda\ov\gamma_i)\Big)^{1/2}+\frac{2\lambda\sqrt{n}}{5}\exp(192\lambda\sqrt{\alpha}).
\]
\end{lemma}
\begin{proof}
For any $i\in[n]$ we define
\begin{align*}
\gamma_i^{(\xi)}\defeq \xi\gamma_i^t(x^{\new},x,\E[s^{\new}])+(1-\xi)\gamma_i^t(x,s),\quad\forall \xi\in[0,1].
\end{align*}
Then, there exists a $\zeta\in[0,1]$ such that
\begin{align*}
\Psi^t(x^{\new},x,\E[s^{\new}])
-\Psi^t(x,s)
=\sum_{i\in[n]}\big(e^{\lambda\gamma_i^{(1)}}-e^{\lambda\gamma_i^{(0)}}\big)
=\lambda \sum_{i\in[n]} e^{\lambda\gamma_i^{(\zeta)}}\big(\gamma_i^{(1)}-\gamma_i^{(0)}\big),
\end{align*}
where $\gamma_i^{(1)}-\gamma_i^{(0)}\leq -\alpha \theta_i\gamma_i^t(x,s)+2\alpha^2\theta_i+4\alpha\|\delta_{x,i}\|_{\mv _i}+2\|\delta_{c,i}\|$ by Lemma~\ref{lem:gamma-change-two-variables}, which leads to
\begin{align*}
\frac{\Psi^t(x^{\new},x,\E[s^{\new}])-\Psi^t(x,s)}{\lambda}
\leq -\alpha\sum_{i\in[n]}\theta_i\big(\gamma_i^{(0)}-2\alpha\big)e^{\lambda\gamma_i^{(\zeta)}}
+\sum_{i\in[n]}(4\alpha\|\delta_{x,i}\|_{\mv _i}+2\|\delta_{c,i}\|)e^{\lambda\gamma_i^{(\zeta)}}.
\end{align*}
Since $\theta_i$ is only nonzero when $\ov\gamma_i\geq 96\sqrt{\alpha}$ and $\gamma_i^{(0)}\geq 96\sqrt{\alpha}-|\gamma_i^{(0)}-\ov\gamma_i|\geq 93\sqrt{\alpha}$ by Lemma~\ref{lem:gamma-0-bar-difference}, the following inequality holds:
\begin{align}\label{eq:Phi-change-first-order-approx}
\frac{\Psi^t(x^{\new},x,\E[s^{\new}])
-\Psi^t(x,s)}{\lambda}
\leq -\frac{4\alpha}{5}\sum_{i\in[n]}\theta_i\gamma_i^{(0)}e^{\lambda\gamma_i^{(\zeta)}}+\sum_{i\in[n]}(4\alpha\|\delta_{x,i}\|_{\mv _i}+2\|\delta_{c,i}\|)e^{\lambda\gamma_i^{(\zeta)}}.
\end{align}
In the remainder of the proof, we derive upper bounds for both terms in \eqref{eq:Phi-change-first-order-approx}. Since
\begin{align*}
\gamma_i^{(\zeta)}
&=\ov\gamma_i+(\gamma_i^{(0)}-\ov\gamma_i)+(\gamma_i^{(\zeta)}-\gamma_i^{(0)})\\
&\geq \ov\gamma_i- \big|\gamma_i^{(0)}-\ov\gamma_i\big|-\big|\gamma_i^{(1)}-\gamma_i^{(0)}\big|\\
&\geq\ov\gamma_i- 3\alpha -12\alpha =\ov\gamma_i- 15\alpha,\qquad\forall i\in[n]
\end{align*}
by Lemma~\ref{lem:gamma-0-bar-difference} and Lemma~\ref{lem:gamma-change-two-variables}, we have
\begin{align*}
\sum_{i\in[n]}\theta_i\gamma_i^{(0)}e^{\lambda\gamma_i^{(\zeta)}}
&\geq \sum_{i\in[n]}\theta_i\gamma_i^{(0)}\exp (\lambda\ov\gamma_i-15\lambda\alpha)\\
&\geq \frac{3}{4}\sum_{i\in[n]}\theta_i\gamma_i^{(0)}\exp (\lambda\ov\gamma_i)\\
&\geq \frac34\sum_{i\in[n]}\theta_i\ov\gamma_i\exp (\lambda\ov\gamma_i)-\frac94\alpha \sum_{i\in[n]}\theta_i\exp (\lambda\ov\gamma_i)
\end{align*}
where the second step is due to the fact that $\exp(-15\lambda\alpha)\geq 3/4$, and the last step follows from Lemma~\ref{lem:gamma-0-bar-difference}. Since $\theta_i$ is only nonzero when $\ov\gamma_i\geq 96\sqrt{\alpha}$, we have
\begin{align*}
\frac34\theta_i\ov\gamma_i\exp (\lambda\ov\gamma_i)-\frac94\alpha \theta_i\exp (\lambda\ov\gamma_i)\geq \frac12\theta_i\ov\gamma_i\exp (\lambda\ov\gamma_i),\quad\forall i\in[n],
\end{align*}
and
\begin{align*}
\frac34\sum_{i\in[n]}\theta_i\ov\gamma_i\exp (\lambda\ov\gamma_i)-\frac94\alpha\sum_{i\in[n]}\theta_i\exp (\lambda\ov\gamma_i)\geq \frac12\sum_{i\in[n]}\theta_i\ov\gamma_i\exp (\lambda\ov\gamma_i).
\end{align*}
Plugging in the value of $\theta_i$ in~\eqref{eq:thetai-def}, we can further derive that
\begin{align*}
\sum_{i\in[n]}\theta_i\ov\gamma_i\exp (\lambda\ov\gamma_i)
&=\frac{\sum_{i\in[n]}\I\{\ov\gamma_i
\geq 96\sqrt{\alpha}\}\exp(2\lambda\ov\gamma_i)}{\big(\sum_{i\in[n]}\exp(2\lambda\ov\gamma_i)\big)^{1/2}}\\
&\geq \Big(\sum_{i\in[n]}\exp(2\lambda\ov\gamma_i)\Big)^{1/2}-\frac{\sum_{i\in[n]}\I\{\ov\gamma_i< 96\sqrt{\alpha}\}\exp(2\lambda\ov\gamma_i)}{\big(\sum_{i\in[n]}\exp(2\lambda\ov\gamma_i)\big)^{1/2}}\\
&\geq \Big(\sum_{i\in[n]}\exp(2\lambda\ov\gamma_i)\Big)^{1/2}-\sqrt{n}\exp(192\lambda\sqrt{\alpha}),
\end{align*}
which leads to
\begin{align*}
\sum_{i\in[n]}\theta_i\gamma_i^{(0)}e^{\lambda\gamma_i^{(\zeta)}}\geq \frac12\Big(\sum_{i\in[n]}\exp(2\lambda\ov\gamma_i)\Big)^{1/2}-\frac{\sqrt{n}}{2}\exp(192\lambda\sqrt{\alpha}).
\end{align*}
As for the second term in~\eqref{eq:Phi-change-first-order-approx}, we have
\begin{align*}
\sum_{i\in[n]}(4\alpha\|\delta_{x,i}\|_{\mv _i}+2\|\delta_{c,i}\|)e^{\lambda\gamma_i^{(\zeta)}}
&\leq \sum_{i\in[n]}(4\alpha\|\delta_{x,i}\|_{\mv _i}+2\|\delta_{c,i}\|)\exp\big(\lambda|\gamma_i^{(1)}-\gamma_i^{(0)}|+\lambda|\gamma_i^{(0)}-\ov\gamma_i|+\lambda\ov\gamma_i\big)\\
&\leq 2\sum_{i\in[n]}(4\alpha\|\delta_{x,i}\|_{\mv _i}+2\|\delta_{c,i}\|)\exp(\lambda\ov\gamma_i)
\end{align*}
by Lemma~\ref{lem:gamma-0-bar-difference} and lemma~\ref{lem:gamma-change-two-variables}. Furthermore, by Cauchy-Schwarz inequality we have
\begin{align*}
\sum_{i\in[n]}\|\delta_{x,i}\|_{\mv _i}\exp(\lambda\ov\gamma_i)\leq \Big(\sum_{i\in[n]}\|\delta_{x,i}\|_{\mv _i}^2\Big)^{1/2}\cdot\Big(\sum_{i\in[n]}\exp(2\lambda\ov\gamma_i)\Big)^{1/2}
\leq 2\alpha\Big(\sum_{i\in[n]}\exp(2\lambda\ov\gamma_i)\Big)^{1/2}
\end{align*}
and
\begin{align*}
    \sum_{i\in[n]}\|\delta_{c,i}\|\exp(\lambda\ov\gamma_i)\leq \Big(\sum_{i\in[n]}\|\delta_{c,i}\|^2\Big)^{1/2}\cdot\Big(\sum_{i\in[n]}\exp(2\lambda\ov\gamma_i)\Big)^{1/2}\leq 2\epsilon\alpha\Big(\sum_{i\in[n]}\exp(2\lambda\ov\gamma_i)\Big)^{1/2}
\end{align*}
by which we can conclude that 
\begin{align*}
&\frac{\Psi^t(x^{\new},x,\E[s^{\new}])
-\Psi^t(x,x,s)}{\lambda}\\
&\qquad\leq -\Big(\frac25\alpha-4\alpha(4\alpha+2\epsilon)\Big)\Big(\sum_{i\in[n]}\exp(2\lambda\ov\gamma_i)\Big)^{1/2}+\frac{2\sqrt{n}}{5}\exp(192\lambda\sqrt{\alpha})\\
&\qquad\leq -\frac{\alpha}{5}\Big(\sum_{i\in[n]}\exp(2\lambda\ov\gamma_i)\Big)^{1/2}+\frac{2\sqrt{n}}{5}\exp(192\lambda\sqrt{\alpha})
\end{align*}
and
\[
\Psi^t(x^{\new},x,\E[s^{\new}])
-\Psi^t(x,s)\le -\frac{\alpha\lambda}{5}\bigg(\sum_{i\in[n]}\exp(2\lambda\ov\gamma_i)\bigg)^{1/2}+\frac{2\lambda\sqrt{n}}{5}\exp(192\lambda\sqrt{\alpha}). \qedhere
\]
\end{proof}
The following lemma characterizes the difference between $\Psi^t(x^{\new},\E[s^{\new}])$ and $\Psi^t(x^{\new},x,\E[s^{\new}])$.

\begin{lemma}\label{lem:Phi-change-middle-variable}
If $\|\gamma^t(x,s)\|_{\infty}\leq 1$ for all $i\in[n]$, we have
\begin{align*}
\Psi^t(x^{\new},x^{\new},\E[s^{\new}])\leq \Psi^t(x^{\new},x,\E[s^{\new}])+8\lambda\alpha(\|\gamma^t(x,x,s)\|_{\infty}+12\alpha)\Big(\sum_{i\in[n]}\exp(2\lambda\gamma_i^t(x,x,s))\Big)^{1/2}.
\end{align*}
\end{lemma}
\begin{proof}
The proof is similar to \cite[Lemma~A.6]{lsz19}. By Lemma~\ref{lem:gamma-middle-parameter-change-bound} we have
\begin{align*}
\Psi^t(x^{\new},x^{\new},\E[s^{\new}])
&=\sum_{i\in[n]} \exp(\lambda\gamma_i^t(x^{\new},x^{\new},\E[s^{\new}]))\\
&\leq \sum_{i\in[n]} \exp(\lambda\gamma_i^t(x^{\new},x,\E[s^{\new}])(1+3\|\delta_{x,i}\|_{\mv _i})),
\end{align*}
where the inequality $\gamma_i^t(x^{\new},x,\E[s^{\new}])
\leq \gamma_i^t(x,x,s)+12\alpha \leq 1+12\alpha$ holds by Lemma~\ref{lem:gamma-change-two-variables}, which leads to
\begin{align*}
&\sum_{i\in[n]} \exp(\lambda\gamma_i^t(x^{\new},x,\E[s^{\new}])(1+3\|\delta_{x,i}\|_{\mv _i}))\nonumber\\
&\quad\qquad\leq \sum_{i\in[n]} \exp(\lambda\gamma_i^t(x^{\new},x,\E[s^{\new}])+3\lambda(\gamma_i^t(x,x,s)+12\alpha)\|\delta_{x,i}\|_{\mv _i})\nonumber\\
&\quad\qquad\leq \sum_{i\in[n]} \exp(\lambda\gamma_i^t(x^{\new},x,\E[s^{\new}]))+4\lambda(\|\gamma^t(x,x,s)\|_{\infty}+12\alpha)\sum_{i\in[n]}\|\delta_{x,i}\|_{\mv _i}\exp(\lambda\gamma_i^t(x^{\new},x,\E[s^{\new}]))%
\end{align*}
where
\[
\sum_{i\in[n]} \exp(\lambda\gamma_i^t(x^{\new},x,\E[s^{\new}]))=\Psi^t(x^{\new},x,\E[s^{\new}])
\]
and
\begin{align*}
\sum_{i\in[n]}\|\delta_{x,i}\|_{\mv _i}\exp(\lambda\gamma_i^t(x^{\new},x,\E[s^{\new}]))
&\leq\Big(\sum_{i\in[n]}\|\delta_{x,i}\|_{\mv _i}^2\Big)^{1/2}\Big(\sum_{i\in[n]}\exp(2\lambda\gamma_i^t(x,x,s)+24\lambda\alpha)\Big)^{1/2}\\
&\leq 2\alpha \Big(\sum_{i\in[n]}\exp(2\lambda\gamma_i^t(x,x,s))\Big)^{1/2}
\end{align*}
by Cauchy-Schwarz. Putting everything together, we obtain
\begin{align*}
\Psi^t(x^{\new},x^{\new},\E[s^{\new}])
&\leq \Psi^t(x^{\new},x,\E[s^{\new}])\\
&\qquad\quad+8\lambda\alpha(\|\gamma^t(x,x,s)\|_{\infty}+12\alpha)\Big(\sum_{i\in[n]}\exp(2\lambda\gamma_i^t(x,x,s))\Big)^{1/2}. \qedhere
\end{align*}
\end{proof}

\subsubsection{Changes in $\Psi$ due to the variance of $\delta_s$}

\begin{lemma}\label{lem:auxillary-expected-norm-change}
For any nonzero vector $v$ and a random vector $\hat\delta$ of the same dimension satisfying $\mathbb{E}[\hat\delta]=0$ and $\mathbb{E}\|\hat\delta\|^2<\infty$, we have
\begin{align}
\E\|v+\hat\delta\|-\|v\|\leq \frac{\mathbb{E}\|\hat\delta\|^2}{2\|v\|}
\end{align}
\end{lemma}
\begin{proof}
Note that
\[
\|v+\hat\delta\| = \sqrt{\|v\|^2+2\langle v,\hat\delta\rangle+\|\hat\delta\|^2}
\le \|v\|+\frac{\langle v,\hat\delta\rangle}{\|v\|}+\frac{\|\hat\delta\|^2}{2\|v\|}.
\]
Taking expectations and using $\mathbb{E}[\hat\delta]=0$, we have $\mathbb{E}\|v+\hat\delta\|-\|v\|
\le \frac{\mathbb{E}\|\hat\delta\|^2}{2\|v\|}$.
\end{proof}

\begin{lemma}\label{lem:psi-change-variance}
For any random variable $\hat\delta_s$ with $\E[\hat\delta_s]=0$ and $\|\hat\delta_{s,i}\|_{\nabla^2\phi_i(x_i),*}\leq96 t\sqrt\alpha$, we have
\begin{align*}
&\E [\Psi^t(x,s+\hat\delta_s)]-\Psi^t(x,s)\nonumber\\ &\qquad\leq15\lambda^2t^{-2}\sum_{i=1}^{n}\exp(\lambda\gamma_i^t(x,s))\E\|\hat\delta_{s,i}\|_{\nabla^2\phi_i(x_i),*}^2 +\lambda t^{-1}\exp(192\lambda\sqrt\alpha)\sum_{i=1}^{n}\E\|\hat\delta_{s,i}\|_{\nabla^2\phi_i(x_i),*}.
\end{align*}
\end{lemma}
\begin{proof}
Define the random variable $\hat\delta_{\gamma,i}
=\gamma_i^t(x,s+\hat\delta_s)-\gamma_i^t(x,s),\forall i\in[n]$.
For any coordinate $i$ with $96\sqrt\alpha\leq \gamma_i^t(x,s)$, we have
\begin{align*}
|\hat\delta_{\gamma,i}|\leq \|\hat\delta_{s,i}/t\|_{\nabla^2\phi_i(x_i),*}\leq 96\sqrt{\alpha}.
\end{align*}
Since $\lambda|\hat\delta_{\gamma,i}|\leq96\lambda\sqrt{\alpha}=3/32$, Taylor's inequality and $\E[\hat\delta_{\gamma,i}]\geq0$ give
\begin{align*}
\E[\Psi^t_i(x,s+\hat\delta_s)]-\Psi^t_i(x,s)
&=\E[\exp(\lambda\gamma_i^t(x,s+\hat\delta_s))]-\exp(\lambda\gamma_i^t(x,s))\\
&\leq 2\lambda \exp(\lambda\gamma_i^t(x,s))\E[\hat\delta_{\gamma,i}]+\lambda^2\exp(\lambda\gamma_i^t(x,s))\E|\hat\delta_{\gamma,i}|^2,
\end{align*}
where
\begin{align*}
\E[\hat\delta_{\gamma,i}]=\E\|\mu_i^t(x,s)+\hat\delta_{s,i}/t\|^*_{\nabla^2\phi_i(x_i)}-\|\mu_i^t(x,s)\|^*_{\nabla^2\phi_i(x_i)}
\leq\frac{\E\|\hat\delta_{s,i}\|_{\nabla^2\phi_i(x_i),*}^{2}}{2t^2\gamma_i^t(x,s)}
\end{align*}
by Lemma~\ref{lem:auxillary-expected-norm-change}, and $\E|\hat\delta_{\gamma,i}|^2\leq \frac{\E\|\hat\delta_{s,i}\|_{\nabla^2\phi_i(x_i),*}^{2}}{t^2}$ by the triangle inequality. Therefore,
\begin{align}
\E [\Psi^t_i(x,s+\hat\delta_s)]-\Psi^t_i(x,s)
&\leq \exp(\lambda\gamma_i^t(x,s))\left(\frac{\lambda}{96\sqrt\alpha}+\lambda^2\right)\frac{\E\|\hat\delta_{s,i}\|_{\nabla^2\phi_i(x_i),*}^{2}}{t^2}\nonumber\\
&\leq 15\lambda^2\exp(\lambda\gamma_i^t(x,s))\E\|\hat\delta_{s,i}\|_{\nabla^2\phi_i(x_i),*}^{2}/t^2.\label{eq:variance-effect-large-coordinates}
\end{align}
As for coordinates $i$ with $\gamma_i^t(x,s)\leq 96\sqrt\alpha$, we have
\begin{align*}
\Psi^t_i(x,s+\hat\delta_s)-\Psi^t_i(x,s)
&=\exp(\lambda\gamma_i^t(x,s+\hat\delta_s))-\exp(\lambda\gamma_i^t(x,s))\\
&\leq \exp(\lambda\gamma_i^t(x,x,s)+\lambda t^{-1}\|\hat\delta_{s,i}\|_{\nabla^2\phi_i(x_i),*})-\exp(\lambda\gamma_i^t(x,s))\\
&\leq \lambda t^{-1}\exp(\lambda\gamma_i^t(x,x,s)+\lambda t^{-1}\|\hat\delta_{s,i}\|_{\nabla^2\phi_i(x_i),*})\|\hat\delta_{s,i}\|_{\nabla^2\phi_i(x_i),*}\\
&\leq \lambda t^{-1}\exp(192\lambda\sqrt\alpha)\|\hat\delta_{s,i}\|_{\nabla^2\phi_i(x_i),*},
\end{align*}
which gives
\begin{align}\label{eq:variance-effect-small-coordinate}
\E [\Psi^t_i(x,x,s+\hat{\delta}_s)]-\Psi^t_i(x,x,s)\leq\lambda t^{-1}\exp(192\lambda\sqrt\alpha)\E\|\hat\delta_{s,i}\|_{\nabla^2\phi_i(x_i),*}.
\end{align}
Combining \eqref{eq:variance-effect-large-coordinates} and \eqref{eq:variance-effect-small-coordinate},
\begin{align*}
&\E [\Psi^t(x,s+\hat\delta_s)]-\Psi^t(x,s)\\ &\qquad\leq15\lambda^2t^{-2}\sum_{i=1}^{n}\exp(\lambda\gamma_i^t(x,s))\E\|\hat\delta_{s,i}\|_{\nabla^2\phi_i(x_i),*}^2 +\lambda t^{-1}\exp(192\lambda\sqrt\alpha)\sum_{i=1}^{n}\E\|\hat\delta_{s,i}\|_{\nabla^2\phi_i(x_i),*}. \qedhere
\end{align*}
\end{proof}

\subsubsection{The overall change in $\Psi$}
In this part, we prove the following result.
\begin{lemma}
If $\Psi^t(x,s)\leq \frac{2^{10}n}{\alpha}$ and $\big|1-\frac{t^{\new}}{t}\big|\leq\frac{\kappa}{\sqrt{\nu}}$, we have
\[
\E[\Psi^{t^{\new}}(x^{\new},s^{\new})]\leq \Big(1-\frac{\alpha\lambda}{20\sqrt{n}}\Big)\Psi^t(x,s)+\frac{\lambda\sqrt{n}}{2}\exp(192\lambda\sqrt{\alpha}).
\]
\label{lem:expected-potential-decrease}
\end{lemma}
\noindent To prove Lemma~\ref{lem:expected-potential-decrease}, we define
\begin{align*}
\zeta^t(x,s)\defeq \Big(\sum_{i\in[n]}\exp(2\lambda\gamma_i^t(x,s))\Big)^{1/2},
\end{align*}
which satisfies
\begin{align*}
\zeta^t(x,s)\geq \frac{1}{\sqrt{n}}\sum_{i\in[n]}\exp(\lambda\gamma_i^t(x,s))=\frac{1}{\sqrt{n}}\Psi^t(x,s).
\end{align*}

\begin{lemma}[Lemma A.7 of \cite{lsz19}]\label{lem:Phi-change-t}
For any $x,s$ such that $\|\gamma^t(x,s)\|_{\infty}\leq 1$ and $t,t^{\new}$ such that $\big|1-\frac{t^{\new}}{t}\big|\leq\frac{\kappa}{\sqrt{\nu}}$ where $\nu=\sum_{i\in[n]}\nu_i$, we have
\begin{align*}
\gamma_i^{t^{\new}}(x,s)\leq &~ \gamma_i^{t}(x,s)+5\kappa,\quad\forall i\in[n], \\
\text{and } ~~~ \Psi^{t^{\new}}(x,s)\leq &~ \Psi^{t}(x,s)+10\kappa\lambda\Big(\sum_{i\in[n]}\exp(2\lambda\gamma_i^t(x,s))\Big)^{1/2}.
\end{align*}
\end{lemma}

\begin{proof}[Proof of Lemma~\ref{lem:expected-potential-decrease}] 
By the definition of $\Psi$ in Definition~\ref{def:ERM-central-path-parameters}, we have
\[
\sum_{i=1}^{n}\exp(\lambda\gamma_{i}^{t}(x,s))=\Psi^t(x,s)\leq \frac{2^{10}n}{\alpha},
\]
which implies
\[
\|\gamma^{t}(x,s)\|_{\infty}\leq\frac{1}{\lambda}\log\Big(\frac{2^{10}n}{\alpha}\Big)\leq \frac{1}{480}
\]
since $\epsilon\leq 2^{-20}/\log\nu$ and $\lambda=\epsilon^{-1}$. Define $\ov\zeta\defeq \big(\sum_{i\in[n]}\exp(2\lambda\ov\gamma_i)\big)^{1/2}$. Applying Lemma~\ref{lem:Phi-change-two-variables}, Lemma~\ref{lem:Phi-change-middle-variable}, and Lemma~\ref{lem:Phi-change-t}, we obtain
\begin{align}
&\Psi^{t^{\new}}(x^{\new},\E[s^{\new}])\nonumber\\
&\qquad\leq \Psi^{t}(x^{\new},\E[s^{\new}])+10\kappa\lambda\zeta^t(x^{\new},\E[s^{\new}])\nonumber\\
&\qquad\leq \Psi^{t}(x^{\new},x,\E[s^{\new}])+8\lambda\alpha(\|\gamma^t(x,s)\|_{\infty}+12\alpha)\zeta^t(x,s)+10\kappa\lambda\zeta^t(x^{\new},\E[s^{\new}])\nonumber\\
&\qquad\leq \Psi^{t}(x,s)-\frac{\alpha\lambda}{5}\ov\zeta+\frac{2\lambda\sqrt{n}}{5}\exp(192\lambda\sqrt{\alpha})\nonumber\\
&\qquad \qquad+8\lambda\alpha(\|\gamma^t(x,s)\|_{\infty}+12\alpha)\zeta^t(x,s)+10\kappa\lambda\zeta^t(x^{\new},\E[s^{\new}]).\nonumber\\
&\qquad\leq \Psi^{t}(x,s)-\frac{\alpha\lambda}{5}\ov\zeta+\frac{2\lambda\sqrt{n}}{5}\exp(192\lambda\sqrt{\alpha})+\frac{\lambda\alpha}{40}\zeta^t(x,s)+10\kappa\lambda\zeta^t(x^{\new},\E[s^{\new}]).\label{eq:Phi-t-new-decomposition}
\end{align}
By Lemma~\ref{lem:gamma-0-bar-difference}, we have
\begin{align*}
\ov\zeta = \Big(\sum_{i\in[n]}\exp(2\lambda\ov\gamma_i)\Big)^{1/2}\geq \Big(\sum_{i\in[n]}\exp(2\lambda\gamma_i^t(x,s)-6\lambda\alpha)\Big)^{1/2}\geq \frac{3}{4}\zeta^t(x,s).
\end{align*}
Moreover,
\begin{align*}
\zeta^t(x^{\new},\E[s^{\new}]) &= \Big(\sum_{i\in[n]}\exp(2\lambda\gamma_i^t(x^{\new},\E [s^{\new}]))\Big)^{1/2}\\
&\leq \Big(\sum_{i\in[n]}\exp(2\lambda\gamma_i^t(x,s)+2\lambda|\gamma_i^t(x^{\new},\E[s^{\new}])-\gamma_i^t(x,s)|)\Big)^{1/2}\leq 2\zeta^t(x,s),
\end{align*}
given that
\begin{align*}
&|\gamma_i^t(x^{\new},\E[s^{\new}])-\gamma_i^t(x,s)|\\
&\qquad\leq |\gamma_i^t(x^{\new},\E[s^{\new}])-\gamma_i^t(x^{\new},x,\E[s^{\new}])|+|\gamma_i^t(x^{\new},x,\E[s^{\new}])-\gamma_i^t(x,s)|\\
&\qquad\leq 3\|\delta_{x,i}\|_{\mv _i}\gamma_i^t(x^{\new},x,\E[s^{\new}])+12\alpha\\
&\qquad\leq 4\alpha (\gamma_i^t(x,s)+12\alpha)+12\alpha\leq 15\alpha
\end{align*}
by Lemma~\ref{lem:gamma-change-two-variables} and Lemma~\ref{lem:gamma-middle-parameter-change-bound}. Hence, by~\eqref{eq:Phi-t-new-decomposition},
\begin{align}
\Psi^{t^{\new}}(x^{\new},\E[s^{\new}])
&\leq \Psi^{t}(x,s)+\Big(\frac{\lambda\alpha}{40}+20\kappa\lambda-\frac{3\alpha\lambda}{20}\Big)\zeta^t(x,s)+\frac{2\lambda\sqrt{n}}{5}\exp(192\lambda\sqrt{\alpha})\nonumber\\
&\leq \Psi^{t}(x,s)-\frac{\lambda\alpha}{15}\zeta^t(x,s)+\frac{2\lambda\sqrt{n}}{5}\exp(192\lambda\sqrt{\alpha}),\label{eq:potential-change-xst-new}
\end{align}
Finally, we consider the effect due to the variance of $\delta_s$. Denote $\hat\delta_s=\delta_s-\E[\delta_s]$, which satisfies
\begin{align*}
    \max_i\|\hat\delta_{s,i}\|_{\nabla^2\phi_i(x_i^{\new}),*}
    &\leq (1+2\alpha)\max_i\|\hat\delta_{s,i}\|_{\nabla^2\phi_i(x_i),*}\\
    &\leq (1+2\alpha)8c_0t\alpha\leq 10c_0t^{\new}\alpha \leq 10t^{\new}\sqrt{\alpha}
\end{align*}
by Lemma~\ref{lem:s-change-new-version} and that $\alpha\leq 1/c_0^2$. Hence, invoking Lemma~\ref{lem:psi-change-variance} gives
\begin{align}\label{eq:variance-change-decomposition}
\begin{aligned}
&\E [\Psi^{t^{\new}}(x^{\new},s^{\new})]-\Psi^{t^{\new}}(x^{\new},\E[s^{\new}])\\
&\qquad=\E [\Psi^{t^{\new}}(x^{\new},\E[s^{\new}]+\hat\delta_s)]-\Psi^{t^{\new}}(x^{\new},\E[s^{\new}])\\ &\qquad\leq15\lambda^2[t^{\new}]^{-2}\sum_{i=1}^{n}\exp(\lambda\gamma_i^{t^{\new}}(x^{\new},\E[s^{\new}]))\E\|\hat\delta_{s,i}\|_{\nabla^2\phi_i(x_i^{\new})}^{*2}\\
&\qquad\qquad+\frac{\lambda}{t^{\new}}\exp(192\lambda\sqrt\alpha)\sum_{i=1}^{n}\E\|\hat\delta_{s,i}\|_{\nabla^2\phi_i(x_i^{\new}),*},
\end{aligned}
\end{align}
where by Lemma~\ref{lem:s-change-new-version} we have
\begin{align}
\begin{aligned}\label{eq:variance-potential-term1}
\sum_{i=1}^{n}\E\|\hat\delta_{s,i}\|_{\nabla^2\phi_i(x_i^{\new}),*}
&\leq (1+4\alpha)\sum_{i=1}^{n}(\E\|\delta_{s,i}\|_{\mv_i,*}+\|\E[\delta_{s,i}]\|_{\mv_i,*})\\
&\leq 2(1+4\alpha)\sum_{i=1}^{n}\E\|\delta_{s,i}\|_{\mv_i,*}\leq 10c_1\alpha t^{\new}\sqrt{n}
\end{aligned}
\end{align}
and
\begin{align*}
&\sum_{i=1}^{n}\exp(\lambda\gamma_i^{t^{\new}}(x^{\new},\E[s^{\new}]))\E\|\hat\delta_{s,i}\|_{\nabla^2\phi_i(x_i^{\new})}^{*2}\\
&\qquad\leq2\sum_{i=1}^{n}\exp(\lambda\gamma_i^{t^{\new}}(x^{\new},\E[s^{\new}]))\E\|\delta_{s,i}\|_{\mv_i,*}^2 \leq 10 c_2t^2\alpha^2\zeta^{t^{\new}}(x^{\new},\E[s^{\new}])
\end{align*}
by Lemma~\ref{lem:s-change-new-version}. Moreover,
\begin{align*}
\zeta^{t^{\new}}(x^{\new},\E[s^{\new}])
&=\Big(\sum_{i\in[n]}\exp(2\lambda\gamma_i^{t^{\new}}(x^{\new},\E[s^{\new}]))\Big)^{1/2}\\
&\leq\Big(\sum_{i\in[n]}\exp(2\lambda\gamma_i^{t}(x^{\new},\E[s^{\new}])+10\lambda\kappa)\Big)^{1/2}\\
&\leq 2\zeta^{t}(x^{\new},\E[s^{\new}])\leq 4\zeta^t(x,s),
\end{align*}
by Lemma~\ref{lem:Phi-change-t}, which leads to
\begin{align}\label{eq:variance-potential-term2}
\sum_{i=1}^{n}\exp(\lambda\gamma_i^{t^{\new}}(x^{\new},\E[s^{\new}]))\E\|\hat\delta_{s,i}\|_{\nabla^2\phi_i(x_i^{\new})}^{*2}
\leq 40c_2t^2\alpha^2\zeta^{t}(x,s).
\end{align}
Combining \eqref{eq:variance-change-decomposition}, \eqref{eq:variance-potential-term1}, and \eqref{eq:variance-potential-term2}, we obtain
\begin{align*}
\E [\Psi^{t^{\new}}(x^{\new},s^{\new})]-\Psi^{t^{\new}}(x^{\new},\E[s^{\new}])\leq \frac{\lambda\alpha}{60}\zeta^t(x,s)+\frac{\lambda\sqrt{n}}{10}\exp(192\lambda\sqrt\alpha),
\end{align*}
since $c_1\alpha\leq2^{-20}$, $c_2\lambda\alpha\leq2^{-20}$, and $(t/t^{\new})^2\leq2$. Thus, using \eqref{eq:potential-change-xst-new} we can conclude that
\begin{align*}
    \E[\Psi^{t^{\new}}(x^{\new},s^{\new})]&\leq \Psi^{t}(x,s)-\frac{\lambda\alpha}{20}\zeta^t(x,s)+\frac{\lambda\sqrt{n}}{2}\exp(192\lambda\sqrt{\alpha})\\
    &\leq \Big(1-\frac{\alpha\lambda}{20\sqrt{n}}\Big)\Psi^t(x,s)+\frac{\lambda\sqrt{n}}{2}\exp(192\lambda\sqrt{\alpha}). \qedhere
\end{align*}
\end{proof}

\subsection{Feasibility Analysis}\label{append:robust-step-feasibility-analysis}

\begin{lemma}\label{lem:feasibility-middleterm-bound}
    In each iteration of Algorithm~\ref{alg:robust-step}, if $(x,s,t)$ is $(\epsilon,\epsilon\alpha)$-centered, we have
    \[
    \|\ma ^\top h+t^{-1}(\ma ^\top s-c)\|_{\overline \mh,*}\leq4\alpha.
    \]
\end{lemma}
\begin{proof}
    \begin{align*}
        \|\ma ^\top h+t^{-1}(\ma ^\top s-c)\|_{\overline \mh,*}
        \leq\|\ma^\top h\|_{\overline \mh,*}+t^{-1}\|\ma ^\top s-c\|_{\overline\mh,*},
    \end{align*}
    where
\begin{align*}
    \|\ma ^\top h\|_{\ov \mh,*}
    &\leq (1+\epsilon\alpha)\|\ma ^\top h\|_{(\ma ^\top \mv \ma )^{-1}}=(1+\epsilon\alpha)\|\mv ^{-1/2}h\|_{\mv ^{1/2}\ma (\ma ^\top \mv \ma )^{-1}\ma ^\top \mv ^{1/2}}\\
    &\leq (1+\epsilon\alpha)\|\mv ^{-1/2}h\|\leq 2\alpha.
\end{align*}
using Lemma~\ref{lem:basic-step-size-bounds} and the fact that $\mv ^{1/2}\ma (\ma ^\top \mv \ma )^{-1}\ma ^\top \mv ^{1/2}$ is a projection matrix. Moreover, we have
\begin{align*}
    \|\ma ^\top s-c\|_{\ov \mh,*}\leq (1+\epsilon)(1+\alpha) \|\ma ^\top s-c\|_{\ma ^\top \nabla^2\phi(x)\ma ,*}\leq 2\epsilon\alpha t.
\end{align*}
Thus, we can conclude that
\[
\|\ma ^\top h+t^{-1}(\ma ^\top s-c)\|_{\overline \mh,*}\leq2\alpha+2\epsilon\alpha\leq 4\alpha. \qedhere
\]
\end{proof}

Throughout this subsection, we denote $\delta_x^*=\ma(\ma^\top\mv\ma)^{-1}\ma^\top h$ and $\delta_s^*=t(h-\mv ^{1/2}\delta_r^*)$ with
\[
\delta_r^*=\mv ^{1/2}\ma (\ma ^\top \mv \ma )^{-1}(\ma ^\top h+t^{-1}(\ma ^\top s-c))
\]
to be the value of $\delta_x$ and $\E[\delta_s]$ in the ideal case where $\overline \mh=\ma ^\top \mv \ma $. By direct calculation, $\delta_s^*$ satisfies
\begin{align}\label{eq:delta_s^*-feasibility}
\ma ^\top (s+\delta_s^*)=\ma ^\top s+t\ma ^\top h-t\ma ^\top \mv ^{1/2}\delta_r^*=c,
\end{align}
indicating that $s+\delta_s^*$ is feasible.

\begin{lemma}\leavevmode\phantomsection\label{lem:robust-step-feasibility}%
In each iteration of Algorithm~\ref{alg:robust-step}, if $(x,s,t)$ is $(\epsilon,\epsilon\alpha)$-centered, we have
\[
\|\ma ^\top s^{\new}-c\|_{\ma ^\top\nabla^2\phi(x^{\new})\ma,*}\leq \epsilon\alpha t^{\new}/2
\]
with probability at least $1-\rho$. Moreover, if $\ov\mh=\ma^\top\mv\ma$ in Line~\ref{lin:spectral-approx-robust-step} and $\delta_s$ is set deterministically to be the expected update in Line~\ref{lin:dx-ds-def}, we additionally have $\ma ^\top s^{\new}-c=0$.
\end{lemma}
\begin{proof}
Since $s+\delta_s^*$ is feasible, we have
\begin{align}
    &\|\ma ^\top s^{\new}-c\|_{\ma ^\top \mv \ma ,*}=\|\ma ^\top (\delta_s-\delta_s^*)\|_{\ma ^\top \mv \ma ,*}\nonumber\\
    &\qquad\qquad\qquad\qquad\leq\|\ma^\top (\delta_s-t(h-\mv^{1/2}\delta_r))\|_{\ma ^\top \mv \ma ,*}
    +\|\ma^\top (\delta_s^*-t(h-\mv^{1/2}\delta_r))\|_{\ma ^\top \mv \ma ,*}.\label{eq:feasibility-bound-decomposition}
\end{align}
To bound the first term in \eqref{eq:feasibility-bound-decomposition}, observe that
\begin{align*}
\delta_r=\mv ^{1/2}\ma \overline \mh^{-1}\ma ^\top h+t^{-1}\mv ^{1/2}\ma \overline \mh^{-1}(\ma ^\top s-c)
=\mv ^{1/2}\ma \overline \mh^{-1}(\ma ^\top h+t^{-1}(\ma ^\top s-c)).
\end{align*}
Then, by the (Deviation) property of a valid stochastic update in Definition~\ref{def:valid_stochastic_update}, with probability at least $1-\rho$ we have
\begin{align*}
    \|\ma^\top (\delta_s-t(h-\mv^{1/2}\delta_r))\|_{\ma ^\top \mv \ma ,*}
    &\leq c_3\epsilon\alpha t \|\overline \mh^{-1}(\ma ^\top h+t^{-1}(\ma ^\top s-c))\|_{\ma^\top \mv\ma}\\
    &\leq c_3(1+\epsilon\alpha)\epsilon\alpha t\|\ma ^\top h+t^{-1}(\ma ^\top s-c)\|_{\overline \mh,*}\leq \epsilon\alpha t/8
\end{align*}
by Lemma~\ref{lem:feasibility-middleterm-bound} and $c_3\leq2$. As for the second term in \eqref{eq:feasibility-bound-decomposition},
\begin{align*}
    \|\ma^\top (\delta_s^*-t(h-\mv^{1/2}\delta_r))\|_{\ma ^\top \mv \ma ,*}
    &=t\|\ma^\top \mv\ma(\overline\mh^{-1}-(\ma^\top \mv\ma)^{-1})(\ma ^\top h+t^{-1}(\ma ^\top s-c))\|_{\ma ^\top \mv \ma ,*}\\
    &\leq \epsilon\alpha t(1+\epsilon\alpha)\|\ma ^\top h+t^{-1}(\ma ^\top s-c)\|_{\ma ^\top \mv \ma ,*}\leq \epsilon\alpha t/8
\end{align*}
by Lemma~\ref{lem:feasibility-middleterm-bound}. Then, we can conclude that
\[
\|\ma ^\top s^{\new}-c\|_{(\ma ^\top\nabla^2\phi(x^{\new})\ma )^{-1}}\leq\frac{\|\ma ^\top s^{\new}-c\|_{(\ma ^\top\mv\ma )^{-1}}}{1-3\alpha}\leq\frac{\epsilon\alpha t^{\new}}{2}.
\]
The first inequality follows from Lemma~\ref{lem:hessiansc} and $\mv_i\approx_{\epsilon\alpha/8}\nabla^2\phi_i(\ov x_i)$: Lemma~\ref{lem:basic-step-size-bounds} and Line~\ref{lin:x-s-mu-gamma-distances} give $\|x_i^{\new}-\ov x_i\|_{\mv_i}\leq2\alpha$, and $(1+\epsilon\alpha/8)^{-1/2}-2\alpha\geq1-3\alpha$. The last inequality uses the preceding bound $\|\ma^\top s^{\new}-c\|_{\ma^\top\mv\ma,*}\leq\epsilon\alpha t/4$ and $t^{\new}\geq(1-\kappa)t$.

If we additionally have $\ov\mh=\ma^\top\mv\ma$ in Line~\ref{lin:spectral-approx-robust-step} and $\delta_s=t(h-\mv^{1/2}\delta_r)$ in Line~\ref{lin:dx-ds-def}, then $\delta_s=\delta_s^*$, and hence $\ma ^\top s^{\new}-c=0$ by \eqref{eq:delta_s^*-feasibility}.
\end{proof}

\begin{lemma}\label{lem:step_to_exact_feasible}
    Given any $(x,s,t)$ that is $(\epsilon,\epsilon\alpha)$-centered, we have that $(x+\delta_x^*,s+\delta_s^*,t)$ is $(\epsilon,0)$-centered, and $\|\delta^*_x\|_{\nabla^2 \phi(x)} \leq 2\alpha$.
\end{lemma}
\begin{proof}
    The (Approximate Centrality) condition follows from Lemma~\ref{lem:expected-potential-decrease}, the (Primal Feasibility) condition follows from direct calculation, and the (Approximate Dual Feasibility) condition follows from \eqref{eq:delta_s^*-feasibility}. The exact projection, Lemma~\ref{lem:hessiansc}, and Lemma~\ref{lem:basic-step-size-bounds} give
\[
\|\delta_x^*\|_{\nabla^2\phi(x)}\leq\frac{\|\delta_x^*\|_{\mv}}{1-\alpha}\leq\frac{\|h\|_{\mv,*}}{1-\alpha}\leq\frac{\alpha}{1-\alpha}\leq2\alpha. \qedhere
\]
\end{proof}

\subsection{Proof of Proposition~\ref{prop:robust-step-guarantee}}\label{append:robust-step-guarantee-proof}

\begin{proof}
We first prove that Algorithm~\ref{alg:robust-step} is an $(\epsilon,\rho,\kappa)$-robust step. By Lemma~\ref{lem:expected-potential-decrease} and Lemma~\ref{lem:robust-step-feasibility}, we know that if $(x,s,t)$ is $(\epsilon,\epsilon\alpha)$-centered, $(x^{\new},s^{\new})$ satisfies that
\begin{align}\label{eq:robust-step-proof-func-value-decrease}
\E[\Psi^{t^{\new}}(x^{\new},s^{\new})]\leq \Big(1-\frac{\alpha\lambda}{20\sqrt{n}}\Big)\Psi^t(x,s)+\frac{\lambda\sqrt{n}}{2}\exp(192\lambda\sqrt{\alpha})
\end{align}
and that
\[
\Pr\left[\|\ma ^\top s^{\new}-c\|_{(\ma ^\top \nabla^2\phi(x^{\new})\ma )^{-1}}\leq \epsilon\alpha t^{\new}/2\right]\geq 1-\rho.
\]
Moreover, since there exists $y\in\R^d$ such that $x=\ma y$, we have
\begin{align*}
x^{\new}=x+\delta_x=\ma (y+\ov \mh^{-1}\ma ^\top h).
\end{align*}
Hence, there exists $y^{\new}\in\R^d$ such that $x^{\new}=\ma y^{\new}$.

Next, we show that Algorithm~\ref{alg:robust-step} is additionally an $(\epsilon,\kappa)$-deterministic robust step if $\ov\mh=\ma^\top\mv\ma$ in Line~\ref{lin:spectral-approx-robust-step} and we set $\delta_s$ to be the expected update deterministically in Line~\ref{lin:dx-ds-def}. Since the updates on $x,s$, and $t$ are all deterministic and $\delta_s=t(h-\mv^{1/2}\delta_r)$ is a $(1,1,2,0,0,0)$-valid stochastic update, \eqref{eq:robust-step-proof-func-value-decrease} becomes
\begin{align*}
\Psi^{t^{\new}}(x^{\new},s^{\new})\leq \Big(1-\frac{\alpha\lambda}{20\sqrt{n}}\Big)\Psi^t(x,s)+\frac{\lambda\sqrt{n}}{2}\exp(192\lambda\sqrt{\alpha})
\end{align*}
Moreover, we have $\ma^\top s^{\new}=c$ by Lemma~\ref{lem:robust-step-feasibility}.
\end{proof}

\section{Initialization and Termination Condition}\label{append:initialization-and-termination}
In this section, we describe how to construct an initial point for \eqref{eq:general_ERM_formulation2} that is on an approximate central path. Moreover, we show that the output of the robust IPM gives an approximate solution to \eqref{eq:general_ERM_formulation2}.

\subsection{Initialization}

Assume we are given $y^{\init}$ such that $x^{\init}=\ma y^{\init}\in \mathrm{int}(K)$ as input. Set $s^{\init}=-\nabla\phi(x^{\init})$ and $\hat c=A^\top s^{\init}$. Here we show how to construct a new linear objective $\hat c$ for the auxiliary convex program $\min_{\ma y\in K}\hat c^\top y$ such that $(x^{\init},y^{\init},s^{\init})$ is exactly on its central path. Moreover, by running the IPM from Section~\ref{sec:IPM} in reverse, we obtain a triple $(\hat x,\hat s,\hat t)$ that lies on an approximate central path of the convex program~\eqref{eq:path-following-setup} for \eqref{eq:general_ERM_formulation2}.

\begin{lemma}\label{lem:initialization}
Suppose we are given $(x^{\init},y^{\init})$ satisfying $x^{\init}=\ma y^{\init}\in \mathrm{int}(K)$. Then,\linebreak $(x^{\init},s^{\init},1)$ is $(0,0)$-centered for the following new problem
\begin{align}
\min_{y\in\R^d}\; \hat c^\top y + t\sum_{i\in[n]} \phi_i(\ma_i y) \quad \text{s.t. } \ma_i y \in K_i,\ \forall i\in[n], \label{eq:initialization-convex-program}
\end{align}
with $s^{\init}=-\nabla\phi(x^{\init})$ and $\hat c=\ma^\top s^{\init}=-\ma^\top \nabla\phi(x^{\init})$.

Moreover, let $0<\hat\epsilon\leq\epsilon\leq1$ and $\alpha=2^{-20}\epsilon^2$. For any $(\hat x,\hat s,\hat t)$ that is $(\hat\epsilon,\hat\epsilon\alpha)$-centered for \eqref{eq:initialization-convex-program} and satisfies
\[
\hat\epsilon\log\left(\frac{2^{30}n}{\hat\epsilon^2}\right)+\frac{\operatorname{rad}(K)}{\hat t}\left(\big\|\ma(\ma^\top \ma)^{-1}c\big\|+\left\|\nabla\phi(x^{\init})\right\|\right)\leq\epsilon,
\]
we have that $\left(\hat x,\,\hat s+\ma(\ma^\top \ma)^{-1}(c-\hat c),\,\hat t\right)$ is $(\epsilon,\epsilon\alpha)$-centered for \eqref{eq:path-following-setup}.
\end{lemma}

\begin{proof}
    The centrality property of $(x^{\init},s^{\init},1)$ follows directly from Definition~\ref{def:centered-point}. As for the centrality property of $(\hat x,\hat s+\ma(\ma^\top \ma)^{-1}(c-\hat c),\hat t)$, since $(\hat x,\hat s,\hat t)$ is $(\hat\epsilon,\hat\epsilon\alpha)$-centered for \eqref{eq:initialization-convex-program}, there exists $\hat y$ such that $\hat x=\ma\hat y$. Moreover,
    \begin{align*}
        \ma^\top\left(\hat s+\ma(\ma^\top \ma)^{-1}(c-\hat c)\right)-c
        &=\ma^\top\hat s-\hat c.
    \end{align*}
    Therefore,
    \begin{align*}
        \left\|\ma^\top\left(\hat s+\ma(\ma^\top \ma)^{-1}(c-\hat c)\right)-c\right\|_{\ma^\top\nabla^2\phi(\hat x)\ma,*}
        \leq \hat\epsilon\alpha\hat t
        \leq \epsilon\alpha\hat t.
    \end{align*}
    Hence, for any $i\in[n]$ we have
    \begin{align*}
        \gamma_i^{\hat t}\left(\hat x,\hat s+\ma(\ma^\top \ma)^{-1}(c-\hat c)\right) = &~ \left\|\frac{\hat s_i+[\ma(\ma^\top \ma)^{-1}(c-\hat c)]_i}{\hat t}+\nabla\phi_i(\hat{x}_i)\right\|_{\nabla^2\phi_i(\hat{x}_i),*}\\ 
        \leq &~ \left\|\frac{\hat s_i}{\hat t}+\nabla\phi_i(\hat{x}_i)\right\|_{\nabla^2\phi_i(\hat{x}_i),*}+\left\|\frac{[\ma(\ma^\top \ma)^{-1}(c-\hat c)]_i}{\hat t}\right\|_{\nabla^2\phi_i(\hat{x}_i),*}\\ 
        \leq &~ \gamma_i^{\hat t}(\hat x,\hat s)+\hat t^{-1}\left(\left\|\ma(\ma^\top \ma)^{-1}c\right\|_{\nabla^2\phi(\hat{x}),*}+\left\|\ma(\ma^\top \ma)^{-1}\hat c\right\|_{\nabla^2\phi(\hat{x}),*}\right),
    \end{align*}
    where $\gamma_i^{\hat t}(\hat x,\hat s)\leq\hat\epsilon\log\left(\frac{2^{30}n}{\hat\epsilon^2}\right)$ by Definition~\ref{def:centered-point}. By Lemma~\ref{lem:self-concordant-Hessian-lower}, we have $[\nabla^2\phi(\hat{x})]^{-1}\preceq \operatorname{rad}(K)^2 \mI$, which gives
    \begin{align*}
        &\left\|\ma(\ma^\top \ma)^{-1}c\right\|_{\nabla^2\phi(\hat{x}),*}+\left\|\ma(\ma^\top \ma)^{-1}\hat c\right\|_{\nabla^2\phi(\hat{x}),*}\\ &\qquad\leq \operatorname{rad}(K)\left(\left\|\ma(\ma^\top \ma)^{-1}c\right\|+\left\|\ma(\ma^\top \ma)^{-1}\hat c\right\|\right)\\ &\qquad= \operatorname{rad}(K)\left(\left\|\ma(\ma^\top \ma)^{-1}c\right\|+\left\|\ma(\ma^\top \ma)^{-1}\ma^\top\nabla\phi(x^{\init})\right\|\right)\\ &\qquad\leq \operatorname{rad}(K)\left(\left\|\ma(\ma^\top \ma)^{-1}c\right\|+\left\|\nabla\phi(x^{\init})\right\|\right),
    \end{align*}
    since $\ma(\ma^\top \ma)^{-1}\ma^\top$ is a projection matrix.
    Therefore, for any $i\in[n]$ we have
    \begin{align*}
        &\gamma_i^{\hat t}\left(\hat x,\hat s+\ma(\ma^\top \ma)^{-1}(c-\hat c)\right)\\ &\quad\qquad\leq \hat\epsilon\log\left(\frac{2^{30}n}{\hat\epsilon^2}\right)+\frac{\operatorname{rad}(K)}{\hat t}\left(\big\|\ma(\ma^\top \ma)^{-1}c\big\|+\left\|\nabla\phi(x^{\init})\right\|\right)\leq\epsilon.
    \end{align*}
    Consequently,
    \[
    \Psi^{\hat t}\left(\hat x,\hat s+\ma(\ma^\top \ma)^{-1}(c-\hat c)\right)\leq en\leq\frac{128n}{\alpha},
    \]
    and $\big(\hat x,\,\hat s+\ma(\ma^\top \ma)^{-1}(c-\hat c),\,\hat t\big)$ is $(\epsilon,\epsilon\alpha)$-centered for \eqref{eq:path-following-setup}.
\end{proof}

\begin{lemma}\label{lem:c-norm-upper-epigraph}
    If $\ma\in\R^{(n+N)\times(n+d)}$ and $c\in \R^{n+d}$ have the following form
    \begin{align}
        \ma=\begin{bmatrix}
            \mI_n,&\mzero_{n,d}\\
            \mzero_{N,n}, &\mr_{N,d}
        \end{bmatrix},\quad c=\begin{bmatrix}
            \allone_n\\
            \allzero_d
        \end{bmatrix},
    \end{align}
    we have that $\|\ma(\ma^\top \ma)^{-1}c\|=\|c\|=\sqrt n$.
\end{lemma}

\subsection{Approximate Minimizer}

\begin{lemma}\label{lem:termination}
    Given $(x,s,t)$ that is $(\epsilon,\epsilon\alpha)$-centered for \eqref{eq:path-following-setup}, where $\alpha=2^{-20}\epsilon^2$ and $\epsilon\leq 2^{-10}/\log\nu$, there exists a unique $y\in\R^d$ satisfying $\ma y=x$ and
    \begin{align}\label{eq:y-output-guarantee}
        c^\top y\leq c^\top y^* +2(\nu+n)t,
    \end{align}
    where $y^*=\arg\min_{\ma y\in K}c^\top y$.
\end{lemma}

\begin{proof}
Since $(x,s,t)$ is $(\epsilon,\epsilon\alpha)$-centered, Definition~\ref{def:centered-point} gives a vector $y\in\R^d$ satisfying $\ma y=x$; uniqueness follows from the full column rank of $\ma$. In the rest of the proof, we show that it satisfies \eqref{eq:y-output-guarantee}.

Let $y_\beta=(1-\beta)y+\beta y^*$ for some $\beta$ that is specified later. Denote $x^*=\ma y^*$ and $x_\beta=\ma y_\beta$. By approximate dual feasibility,
\begin{align*}
\left|\left\langle \ma^\top s-c,y^*-y\right\rangle\right|
&\leq \left\|\ma^\top s-c\right\|_{\ma^\top\nabla^2\phi(x)\ma,*}
\left\|y^*-y\right\|_{\ma^\top\nabla^2\phi(x)\ma}\\
&\leq \epsilon\alpha t\sum_{i\in[n]}\|x_i^*-x_i\|_{\nabla^2\phi_i(x_i)}.
\end{align*}
Then by Lemma~\ref{lem:self-concordant-gradient-bounds}, we have
\begin{align*}
\frac{\nu\beta}{1-\beta}
&\geq \frac{\beta}{1-\beta}\langle\nabla\phi(x_\beta),x^*-x_\beta\rangle\\
&\geq \langle\nabla\phi(x_\beta),x_\beta-x\rangle\\
&=\langle\nabla\phi(x_\beta)-\nabla \phi(x),x_\beta-x\rangle
+\left\langle\mu^t(x,s)-\frac st,x_\beta-x\right\rangle\\
&\geq \sum_{i\in[n]}
\frac{\|x_{\beta,i}-x_i\|_{\nabla^2\phi_i(x_i)}^2}
{1+\|x_{\beta,i}-x_i\|_{\nabla^2\phi_i(x_i)}}
+\langle\mu^t(x,s),x_\beta-x\rangle
-\frac{1}{t}\langle s,x_\beta-x\rangle.
\end{align*}
Since $x_\beta-x=\beta(x^*-x)$, the definition of
$\gamma_i^t(x,s)$ and Cauchy--Schwarz give
\begin{align*}
\langle\mu^t(x,s),x_\beta-x\rangle
&=\beta\sum_{i\in[n]}
\langle\mu_i^t(x,s),x_i^*-x_i\rangle\\
&\geq-\beta\sum_{i\in[n]}
\|\mu_i^t(x,s)\|_{\nabla^2\phi_i(x_i),*}
\|x_i^*-x_i\|_{\nabla^2\phi_i(x_i)}\\
&=-\beta\sum_{i\in[n]}
\gamma_i^t(x,s)\|x_i^*-x_i\|_{\nabla^2\phi_i(x_i)}.
\end{align*}
Moreover, since $x_\beta-x=\beta\ma(y^*-y)$,
\begin{align*}
-\frac{1}{t}\langle s,x_\beta-x\rangle
&=-\frac{\beta}{t}\langle\ma^\top s,y^*-y\rangle\\
&=-\frac{\beta}{t}\langle c,y^*-y\rangle
-\frac{\beta}{t}\langle\ma^\top s-c,y^*-y\rangle\\
&\geq-\frac{\beta}{t}\langle c,y^*-y\rangle
-\frac{\beta}{t}
\|\ma^\top s-c\|_{\ma^\top\nabla^2\phi(x)\ma,*}
\|y^*-y\|_{\ma^\top\nabla^2\phi(x)\ma}\\
&\geq-\frac{\beta}{t}\langle c,y^*-y\rangle
-\beta\epsilon\alpha
\|y^*-y\|_{\ma^\top\nabla^2\phi(x)\ma}.
\end{align*}
The remaining norm satisfies
\begin{align*}
\|y^*-y\|_{\ma^\top\nabla^2\phi(x)\ma}
=\|\ma(y^*-y)\|_{\nabla^2\phi(x)}
=\|x^*-x\|_{\nabla^2\phi(x)}
\leq\sum_{i\in[n]}
\|x_i^*-x_i\|_{\nabla^2\phi_i(x_i)}.
\end{align*}
Combining the preceding inequalities and using
$x_{\beta,i}-x_i=\beta(x_i^*-x_i)$ gives
\begin{align*}
\frac{\nu\beta}{1-\beta}
\geq{}&
\sum_{i\in[n]}
\frac{\beta^2\|x_i^*-x_i\|_{\nabla^2\phi_i(x_i)}^2}
{1+\beta\|x_i^*-x_i\|_{\nabla^2\phi_i(x_i)}}\\
&-\beta\sum_{i\in[n]}
\left(\gamma_i^t(x,s)+\epsilon\alpha\right)
\|x_i^*-x_i\|_{\nabla^2\phi_i(x_i)}
-\frac{\beta}{t}\langle c,y^*-y\rangle.
\end{align*}
which gives
\begin{align*}
\frac{c^\top y-c^\top y^*}t
&\leq \frac{\nu}{1-\beta}-\sum_{i\in[n]} \frac{\beta\|x_i^*-x_i\|_{\nabla^2\phi_i(x_i)}^2}{1+\beta\|x_i^*-x_i\|_{\nabla^2\phi_i(x_i)}}
+\sum_{i\in[n]} \left(\gamma_i^t(x,s)+\epsilon\alpha\right) \|x_i^*-x_i\|_{\nabla^2\phi_i(x_i)}\\
&\leq \frac{\nu}{1-\beta}
+\sum_{i\in[n]} \frac{\|x_i^*-x_i\|_{\nabla^2\phi_i(x_i)}}{1+\beta\|x_i^*-x_i\|_{\nabla^2\phi_i(x_i)}}
\leq\frac{\nu}{1-\beta}+\frac{n}{\beta},
\end{align*}
where the second inequality uses
\[
\gamma_i^{t}(x,s)+\epsilon\alpha
\leq \epsilon\log\left(\frac{2^{30}n}{\epsilon^2}\right)+\epsilon\alpha
\leq 1
\]
for all $i$, and the last inequality uses $\frac{z}{1+\beta z}\le \frac{1}{\beta}$ for all $z\ge 0$ and $\beta>0$. Setting $\beta=1/2$, we can conclude that
\begin{equation*}
    c^\top y\leq c^\top y^* +2(\nu+n)t. \qedhere
\end{equation*}
\end{proof}
\section{Hessian Growth Bound}
In this section we prove that in Algorithm~\ref{alg:IPM-meta} the eigenvalues of the Hessian $\nabla^2 \phi(x)$ are always upper bounded, as shown in the following lemma. 
\begin{lemma}[Hessian Growth Bound]\label{lem:hessian_upper_bound}
Consider the convex problem in \eqref{eq:path-following-setup}, where $K$ is bounded. Suppose that $(x,s,t)$ and $(x^{\init},s^{\init},t^{\init})$ are $(\epsilon_c,\epsilon_f)$-centered (see Definition~\ref{def:centered-point}). Then
\[
\nabla^2\phi(x)\preceq O\left(\nu^8n^4\max\left\{\frac{t}{t^{\init}},\frac{t^{\init}}t\right\}^{2}\right)\cdot\nabla^2\phi(x^{\init}).
\]
\end{lemma}
To prove Lemma~\ref{lem:hessian_upper_bound}, we use the following result from \cite{lee2019solving}. (This lemma is a direct consequence of Lemma~67 of \cite{lee2019solving} and adapted to our setting.)
\begin{lemma}[Path Stability from \cite{lee2019solving}]\label{lem:slacks_bound}
For all $i\in[n]$, let $\phi_{i}$ be a
$\nu_{i}$-self-concordant barrier on $\dom(\phi_i)$, an open convex
subset of $\R^{k_i}$. Let %
$\Omega\defeq \mathrm{im}(\ma) \cap(\prod_{i\in[n]}\dom(\phi_i))$
for arbitrary $\ma\in\R^{N\times d}$ where $N \defeq \sum_{i=1}^n k_i$. Define $\phi(x) \defeq \sum_{i\in[n]}\phi_{i}(x_{i})$ for all $x \in \Omega$, and let $\nu = \sum_{i \in [n]} \nu_i$. Furthermore,
let $b\in\R^{N}$, and for all $t\in\R_{>0}$ let 
\[
x_{t}\defeq\arg\min_{x\in\Omega}b^{\top}x + t \phi(x).
\]
Then for any $0< t^{(1)} \leq t^{(0)}$, $p(s)\defeq x_{t^{(0)}}+s(x_{t^{(1)}}-x_{t^{(0)}})\in\Omega$
for all $s\in(-\theta,1+\theta)$ where
\begin{equation*}
\theta\defeq \frac{t^{(1)}}{(t^{(0)} - t^{(1)})\nu }.
\end{equation*}
\end{lemma}
We also use the following standard properties of self-concordant barriers that the Hessian at a point $x$ can be upper bounded using the distance from $x$ to the boundary.
\begin{lemma}[Proposition~2.3.2 (2.3.6) of \cite{nn94}]\label{lem:nn94_prop}
Let $K$ be a closed convex set and let $\phi$ be a $\nu$-self-concordant barrier for $K$. Then for any $x,y \in \mathrm{int}(K)$, 
\[
\nabla^2 \phi(x) \preceq \left( \frac{1 + 3 \nu}{1 - \pi_y(x)}\right)^2 \nabla^2 \phi(y)
\text{ where }
\pi_y(x) \defeq \inf\{t \geq 0 \mid y + t^{-1} (x - y) \in K\}
.
\]
\end{lemma}

Combining Lemma~\ref{lem:slacks_bound} and Lemma~\ref{lem:nn94_prop} directly yields the following corollary that relates the Hessian at two points on the central path.
\begin{corollary}\label{cor:hessian_on_central_path} In the setting of Lemma~\ref{lem:slacks_bound}, for any $0 < t^{(1)} \leq t^{(0)}$,
\[
\kappa^{-2} \cdot \nabla^2 \phi(x_{t^{(1)}}) \preceq \nabla^2 \phi(x_{t^{(0)}}) \preceq \kappa^2 \cdot \nabla^2 \phi(x_{t^{(1)}})
\text{ for }
\kappa = O\left( \max\Big\{\frac{\nu^2 (t^{(0)} - t^{(1)})}{t^{(1)}}, \nu \Big\}\right)\,.
\]
\end{corollary}
\begin{proof}
Lemma~\ref{lem:slacks_bound} implies $\pi_{x_{t^{(0)}}}(x_{t^{(1)}}) \leq (1 + \frac{t^{(1)}}{(t^{(0)} - t^{(1)})\nu })^{-1}$. Consequently, Lemma~\ref{lem:nn94_prop} implies
\begin{align*}
\nabla^2 \phi(x_{t^{(1)}}) \preceq \left( \frac{1 + 3 \nu}{1 - \pi_{x_{t^{(0)}}}(x_{t^{(1)}})}\right)^2 \nabla^2 \phi(x_{t^{(0)}}) \preceq O\left( \max\Big\{\frac{\nu^2 (t^{(0)} - t^{(1)})}{t^{(1)}}, \nu \Big\}^2 \right) \nabla^2 \phi(x_{t^{(0)}}).
\end{align*}
The other direction follows from $\pi_{x_{t^{(1)}}}(x_{t^{(0)}}) \leq (1 + \frac{t^{(1)}}{(t^{(0)} - t^{(1)})\nu })^{-1}$.
\end{proof}

Next we prove the following Lemma~\ref{lem:x_minus_xt_norm} that bounds the distance between an approximately centered point and the exactly centered point in the local Hessian norm.
\begin{lemma}\label{lem:x_minus_xt_norm}
If $(x,s,t)$ is feasible for \eqref{eq:path-following-setup}, $\|\mu_i^t(x,s)\|_{\nabla^2 \phi_i(x_i),*} \leq \gamma < 1$ for all $i\in [n]$, and  $(x_t,s_t,t)$ be $(0,0)$-centered, then $\sum_{i \in [n]} \|x_i - x_{t,i}\|_{\nabla^2 \phi_i(x_i)} \leq \frac{\gamma n}{1 - \gamma}$. 
\end{lemma}
\begin{proof}
By Lemma~\ref{lem:self-concordant-gradient-bounds}, for all $i \in [n]$,
\begin{align*}
\langle \nabla\phi_i(x_{t,i}) - \nabla \phi_i(x_i), x_{t,i} - x_i \rangle \geq  \frac{\|x_{t,i} - x_i\|_{\nabla^2  \phi_i(x_i)}^2}{1 + \|x_{t,i} - x_i\|_{\nabla^2 \phi_i(x_i)}}\,.
\end{align*}
Consequently,
\[
\sum_{i \in [n]} \frac{\|x_{t,i} - x_i\|_{\nabla^2  \phi_i(x_i)}^2}{1 + \|x_{t,i} - x_i\|_{\nabla^2 \phi_i(x_i)}} \leq \sum_{i \in [n]} \langle \nabla\phi_i(x_{t,i}) - \nabla \phi_i(x_i), x_{t,i} - x_i \rangle
= \langle \nabla\phi(x_{t}) - \nabla \phi(x), x_{t} - x \rangle\,.
\]
By optimality $c + t \ma^\top \nabla \phi(x_t) = \vzero$ and by definition $c + t \ma^\top (\nabla \phi(x) - \mu) = \vzero$ where we denote $\mu \defeq \mu^t(x,s)$. Consequently, $\ma^\top (\nabla \phi(x) - \mu) = \ma^\top \nabla \phi(x_t)$ and $-\mu - \nabla \phi(x_t) + \nabla \phi(x) \in \ker(\ma^\top)$. Furthermore, since $x_t - x \in \mathrm{im}(\ma)$ (which is perpendicular to $\ker(\ma^\top)$) we see that
\begin{align*}
\langle \nabla\phi(x_{t}) - \nabla \phi(x), x_{t} - x \rangle
&= \langle -\mu, x_t - x \rangle
= \sum_{i \in [m]} \langle -\mu_i, x_{t,i} - x_i \rangle\\
&\leq \sum_{i \in [n]} \norm{\mu_i}_{\nabla^2  \phi_i(x_i), *} \cdot \|x_{t,i} - x_i\|_{\nabla^2  \phi_i(x_i)} 
\leq \gamma \sum_{i \in [n]} \|x_{t,i} - x_i\|_{\nabla^2  \phi_i(x_i)}\,.
\end{align*}
Combining these bounds and using the Cauchy-Schwarz inequality again yields that
\begin{align*}
\left(\sum_{i \in [n]} \|x_{t,i} - x_i\|_{\nabla^2  \phi_i(x_i)}\right)^2
&\leq \sum_{i \in [n]} \frac{\|x_{t,i} - x_i\|_{\nabla^2  \phi_i(x_i)}^2}{1 + \|x_{t,i} - x_i\|_{\nabla^2  \phi_i(x_i)}} \cdot \sum_{i \in [n]} \left(1 + \|x_{t,i} - x_i\|_{\nabla^2  \phi_i(x_i)} \right)\\
&\leq \gamma \sum_{i \in [n]} \|x_{t,i} - x_i\|_{\nabla^2  \phi_i(x_i)} \cdot \left(n +  \sum_{i \in [n]} \|x_{t,i} - x_i\|_{\nabla^2  \phi_i(x_i)}\right)\,.
\end{align*}
Dividing and rearranging yields that $(1-\gamma) \sum_{i \in [n]} \|x_{t,i} - x_i\|_{\nabla^2  \phi_i(x_i)} \leq \gamma n$ as desired.
\end{proof}

Now we are ready to prove Lemma~\ref{lem:hessian_upper_bound}. The proof follows the same proof strategy as Lemma 67 of \cite{lee2019solving}, with the main difference being that we use the norm bound from Lemma~\ref{lem:x_minus_xt_norm} to control the additional error arising from approximate centrality at both points.

\begin{proof}[Proof of Lemma~\ref{lem:hessian_upper_bound}]
By approximate dual feasibility, replacing $s$ with
\[
s-\nabla^2\phi(x)\ma(\ma^\top\nabla^2\phi(x)\ma)^{-1}(\ma^\top s-c)
\]
makes it exactly dual feasible and changes each block of $\mu^t(x,s)$ by dual norm at most $\epsilon_f$. Make the analogous replacement for $s^{\init}$. These replacements leave $x$ and $x^{\init}$ unchanged. Thus, we may assume that $\ma^\top s=\ma^\top s^{\init}=c$ and, for every $i\in[n]$,
\[
\|\mu_i^t(x,s)\|_{\nabla^2\phi_i(x_i),*},\quad
\|\mu_i^{t^{\init}}(x^{\init},s^{\init})\|_{\nabla^2\phi_i(x_i^{\init}),*}\leq0.01.
\]

Let $x_t = \arg\min_{x = \ma y \in \mathrm{int}(K)} c^{\top} y + t \sum_{i\in[n]}\phi_i(x_i)$ for $t>0$. By Corollary~\ref{cor:hessian_on_central_path},
\begin{equation}\label{eq:Hessian_xt}
\nabla^2\phi(x_t)\preceq O\left(\nu^4\max\left\{\frac{t}{t^{\init}},\frac{t^{\init}}t\right\}^{2}\right)\nabla^2\phi(x_{t^{\init}})\,.
\end{equation}
Moreover, by optimality and Lemma~\ref{lem:x_minus_xt_norm},
\begin{align*}
&\langle\nabla\phi(x_{t^{\init}})-\nabla\phi(x^{\init}),x_{t^{\init}}-x^{\init}\rangle\\
&\quad=-\langle\mu^{t^{\init}}(x^{\init},s^{\init}),x_{t^{\init}}-x^{\init}\rangle\\
&\quad\leq0.01\sum_{i\in[n]}\|x_{t^{\init},i}-x_i^{\init}\|_{\nabla^2\phi_i(x_i^{\init})}\leq O(n).
\end{align*}
The same boundary calculation below, applied to this segment, and Lemma~\ref{lem:nn94_prop} give
\[
\nabla^2\phi(x_{t^{\init}})\preceq O(\nu^2n^2)\nabla^2\phi(x^{\init}).
\]
This comparison is immediate if $x^{\init}=x_{t^{\init}}$.
If $x=x_t$, the lemma follows from the above bounds. Otherwise, define $p_i(\beta) = x_{t,i} + \beta (x_i - x_{t,i})$, and define $p(\beta) = x_{t} + \beta (x - x_{t})$. Let $\theta$ be the smallest value such that $p(1+\theta) \notin \mathrm{int}(K)$. Lemma~\ref{lem:nn94_prop} implies that
\begin{equation}\label{eq:theta_implies_Hessian_bound}
\nabla^2 \phi(x) \preceq \left( \frac{(1 + 3 \nu) (1+\theta)}{\theta}\right)^2 \nabla^2 \phi(x_{t})\,.
\end{equation}
If $\theta \geq 1$, then $\nabla^2 \phi_i(x_i) \preceq O(\nu_i^2) \nabla^2 \phi_i(x_{t,i})$, and the lemma holds. So from now on we assume that $\theta < 1$. Let $\psi_i(\beta) = \phi_i(p_i(\beta))$. Its derivatives are %
\begin{align*}
\psi_i'(\beta) = \nabla \phi_i(p_i(\beta))^{\top} (x_i - x_{t,i})\enspace\text{ and }\enspace
\psi_i''(\beta) = (x_i - x_{t,i})^{\top} \nabla^2 \phi_i(p_i(\beta))^{\top} (x_i - x_{t,i})\,.
\end{align*}
$\psi_i$ is $\nu_i$-self-concordant and therefore by Lemma~\ref{lem:self-concordant-Hessian-lower} for any $\beta \in \mathrm{dom}(\psi_i)$ and any $u \geq \beta$, if $\sqrt{\psi_i''(\beta)} (u-\beta) < 1$, then $u \in \mathrm{dom}(\psi_i)$. %
By the definition of $\theta$, there exists $i^* \in [n]$ such that $p_{i^*}(1+\theta) \in \partial \mathrm{dom}(\phi_{i^*})$, %
so $1+\theta \notin \mathrm{dom}(\psi_{i^*})$, and we must have that for any $\beta \in [0, 1+\theta)$, $\sqrt{\psi_{i^*}''(\beta)} (1+\theta-\beta) \geq 1$ and therefore, 
\[
\psi_{i^*}''(\beta) \geq \frac{1}{(1+\theta-\beta)^2}.
\]
Integrating yields that,
\begin{align*}
\psi_{i^*}'(1) = &~ \psi_{i^*}'(0) + \int_0^1 \psi_{i^*}''(\beta) \mathrm{d}\beta \\
\geq &~ \psi_{i^*}'(0) + \int_0^1 \frac{1}{(1+\theta-\beta)^2} \mathrm{d}\beta \\
= &~ \psi_{i^*}'(0) + \frac{1}{1+\theta-\beta} \Big|_{0}^1 
= \psi_{i^*}'(0) + \frac{1}{\theta} - \frac{1}{1+\theta} 
= \psi_{i^*}'(0) + \frac{1}{\theta(1+\theta)}\,.
\end{align*}
Further, since $\psi_i$ is convex for all $i$, we have $\psi_i'(1) \geq \psi_i'(0)$ for all $i$, combining yields that
\begin{align}\label{eq:psi_1_vs_psi_0}
\sum_{i \in [n]} \psi_i'(1) \geq \sum_{i \in [n]} \psi_i'(0) + \frac{1}{\theta(1+\theta)}.
\end{align}

Next, since $\ma^\top s=c$, we have $c + t \ma^{\top} (\nabla \phi(x) - \mu) = 0$,
where $\mu \defeq \mu^t(x,s) = \nabla \phi(x) + \frac{s}{t}$ satisfies that $\|\mu_i\|_{\nabla^2 \phi_i(x_i),*} \leq 0.01$. Since $x_{t}$ is the central path point with parameter $t$, it satisfies that $c + t\ma^{\top} \nabla \phi(x_{t}) = 0$. So %
\begin{align*}
t \sum_{i \in [n]} \psi'_i(1)
&= t \nabla \phi(x)^{\top} (x - x_t)  
= t \nabla \phi(x)^{\top} \ma (y - y_t) \\
&=  (t \ma^{\top} \mu - c)^{\top} (y - y_t) 
= (t \ma^{\top} \mu + t \ma^{\top} \nabla \phi(x_t))^{\top} (y - y_t) \\
&= t \mu^{\top} (x - x_t) + t \sum_{i \in [n]} \psi'_i(0)\,.
\end{align*}
This equality together with  \eqref{eq:psi_1_vs_psi_0} and the bound $\|\mu_i\|_{\nabla^2 \phi_i(x_i),*} \leq 0.01$ yields that
\begin{align}\label{eq:theta_inequality}
\frac{1}{\theta (1+\theta)} &\leq \sum_{i \in [n]} \psi'_i(1) - \sum_{i \in [n]} \psi'_i(0) \notag
=  \mu^{\top} (x - x_t) \notag \\
&\leq \sum_{i \in [n]} \|\mu_i\|_{\nabla^2 \phi_i(x_i),*} \cdot \|x_i - x_{t,i}\|_{\nabla^2 \phi_i(x_i)} \notag \\
&\leq  0.01 \sum_{i \in [n]} \|x_i - x_{t,i}\|_{\nabla^2 \phi_i(x_i)}\,.
\end{align}
Using Lemma~\ref{lem:x_minus_xt_norm} that $\sum_{i \in [n]} \|x_i - x_{t,i}\|_{\nabla^2 \phi_i(x_i)} \leq O(n)$, \eqref{eq:theta_inequality} yields that $\frac{1}{\theta} \leq O(n)$.
Using \eqref{eq:theta_implies_Hessian_bound} and \eqref{eq:Hessian_xt}, we can then bound the Hessian by
\begin{align*}
\nabla^2 \phi(x) &\preceq \left( \frac{(1 + 3 \nu) (1+\theta)}{\theta}\right)^2 \nabla^2 \phi(x_t)
\preceq O(\nu^2 n^2) \cdot \nabla^2 \phi(x_t) \\
&\preceq O\left(\nu^8n^4\max\left\{\frac{t}{t^{\init}},\frac{t^{\init}}t\right\}^{2}\right)\cdot\nabla^2\phi(x^{\init})\,. \qedhere
\end{align*}
\end{proof}

\section{Spectral Deviation Detection}

\begin{lemma}\label{lem:AF=A_implies_AFw=Aw_u=m}
    Let $\ma \in \R^{n \times d}$, $\mm = \ma^\top\ma$ and let $\tau \in \R^{n}_{\geq 0}$ be an overestimate of the leverage scores of $\ma$, i.e., $\tau_i \geq a_i^\top (\ma^{\top}\ma)^{-1}a_i$. Let $\mx$ be the random matrix such that $\mx = p_i^{-1}a_ia_i^\top$ with probability $p_i = \tau_i/\|\tau\|_1$. Let $\wt{\mm} = \frac{1}{q}\sum_{i=1}^{q}{\mx_i}$ be the average of $q = O(\|\tau\|_1\log{(d)}\epsilon_1^{-2})$ independent copies of $\mx$ so that $\wt{\mm}$ is a $\epsilon_1$-spectral sparsifier of $\mm$, and let $w \in \R^{n}$ be such that $\wt{\mm} = \sum_{i \in \supp{(w)}}w_ia_ia_i^\top$. Furthermore, for any $F \subseteq [n]$, let $\mm_F = \sum_{i \in F}a_ia_i^\top$ and $\mm_{F,w} = \sum_{i \in F \cap \supp(w)}w_ia_ia_i^\top$. For ease of reading, also let $ \mm_{w} = \wt{\mm}$. Then we have that:
    
    \begin{itemize}
        \item If $\mm_F \approx_{\epsilon_2} \mm$, we have that: $\mm_{F,w} \approx_{(1 + \epsilon_1)(2\epsilon_1 + \epsilon_2)} \mm_w$.
        \item If $\mm_{F,w} \approx_{\epsilon_2} \mm_w$, we have that: $\mm_{F} \approx_{ 2\epsilon_1 +\epsilon_2} \mm$.
    \end{itemize}

\end{lemma}
\begin{proof}
    By Lemma~\ref{lem:AS-ASw}, we have that with high probability, we have that:
    \begin{equation}\label{eq:ss1}
        -\epsilon_1 \mm \preceq \mm_F - \mm_{F,w} \preceq \epsilon_1 \mm 
    \end{equation}
    Since $\mm_{w}$ is a spectral sparsifier of $\mm$, we have that:
    \begin{equation}\label{eq:ss2}
        -\epsilon_1 \mm \preceq \mm - \mm_{w} \preceq \epsilon_1 \mm
    \end{equation}
    For the first part, by the assumptions in the lemma, if we also have that $\mm_F$ is an $\epsilon_2$-spectral sparsifier of $\mm$, we have that:
    \begin{align*}
        -\epsilon_2 \mm \preceq \mm_F - \mm \preceq \epsilon_2 \mm 
    \end{align*}
    Summing, we have that:
    \begin{align*}
        -(\epsilon_2 + 2\epsilon_1) \mm \preceq \mm_{w} - \mm_{F,w} \preceq (\epsilon_2 + 2\epsilon_1) \mm 
    \end{align*}
    Next, since $\mm_{w}$ is a $ \epsilon_1$-spectral sparsifier of $\mm$, we have that $\frac{1}{1 + \epsilon_1} \mm \preceq \mm_w \preceq (1 + \epsilon_1)\mm$, and as such:
    \begin{align*}
        -(\epsilon_2 + 2\epsilon_1)(1 + \epsilon_1) \mm_w \preceq \mm_{w} - \mm_{F,w} \preceq (\epsilon_2 + 2\epsilon_1)(1 + \epsilon_1) \mm_w 
    \end{align*}
    giving us the result as desired. 

    In the other direction, the assumption that $\mm_{F,w} \approx_{\epsilon_2} \mm_w$ gives us that:
    \begin{align*}
        -\epsilon_2\mm\preceq -\epsilon_2 \mm_w\preceq \mm_{F,w} - \mm_w \preceq \epsilon_2\mm_w \preceq \epsilon_2\mm
    \end{align*}
    Summing with \cref{eq:ss1} and \cref{eq:ss2}, we have:
    \begin{equation*}
        - (2\epsilon_1 + \epsilon_2) \mm \preceq \mm_{F} - \mm \preceq (2\epsilon_1 + \epsilon_2) \mm. \qedhere
    \end{equation*}
\end{proof}

We also show another version that only requires that $\mU \succeq \mm$.

\begin{lemma}\label{lem:AF=A_implies_AFw=Aw}
    Let $\ma \in \R^{n \times d}$, $\mm = \ma^\top\ma$, and let $\mU \in \R^{d \times d}$  be a positive semi-definite matrix such that $\mU \succeq \mm$. Let $\tau \in \R^{n}_{\geq 0}$ be an overestimate of the leverage scores of $\ma$ with respect to $\mU$, i.e., $\tau_i \geq a_i^\top \mU^{-1}a_i$. Let $\mx$ be the random matrix such that $\mx = p_i^{-1}a_ia_i^\top$ with probability $p_i = \tau_i/\|\tau\|_1$. Let $\wt{\mm} = \frac{1}{q}\sum_{i=1}^{q}{\mx_i}$ be the average of $q = O(\|\tau\|_1\log{(d)}\epsilon_1^{-2})$ independent copies of $\mx$, and let $w \in \R^{n}$ be such that $\wt{\mm} = \sum_{i \in \supp{(w)}}w_ia_ia_i^\top$. Furthermore, for any $F \subseteq [n]$, let $\mm_F = \sum_{i \in F}a_ia_i^\top$ and $\mm_{F,w} = \sum_{i \in F \cap \supp(w)}w_ia_ia_i^\top$. For ease of reading, also let $ \mm_{w} = \wt{\mm}$. Let $c > 1$ be another approximation parameter such that $\epsilon_1 < \frac{1}{c})$. Then we have that:
    
    \begin{itemize}
        \item If $\mm_F \sim_{c} \mU$, we have that: $\mm_{F,w} \sim_{(\frac{1}{c} - \epsilon_1)^{-1}} \mU$.
        \item If $\mm_{F,w} \sim_{c} \mU$, we have that: $\mm_{F} \sim_{(\frac{1}{c} - \epsilon_1)^{-1}} \mU$.
    \end{itemize}
\end{lemma}
\begin{proof}
    Suppose that $\mm \preceq \mU$. By Lemma~\ref{lem:AS-ASw}, we have that with high probability, we have that:
    \begin{equation}\label{eq:ss3}
        -\epsilon_1 \mU \preceq \mm_F - \mm_{F,w} \preceq \epsilon_1 \mU 
    \end{equation}
    For the first part, by the assumptions in the lemma, if we have that $\mm_F$ is a $c$-spectral approximation of $\mU$, then:
    \begin{align*}
        \frac{1}{c}\mU \preceq \mm_F \preceq c \mU.
    \end{align*}
    Summing with \cref{eq:ss3}, we have that:
    \begin{align*}
        (\frac{1}{c}-\epsilon_1) \mU \preceq \mm_{F,w} \preceq (c + \epsilon_1) \mU 
    \end{align*}
    giving us the result as desired. 

    In the other direction, the assumption that $\mm_{F,w} \approx_{c} \mU$ gives us that:
    \begin{align*}
        \frac{1}{c}\mU \preceq \mm_{F,w}\preceq c\mU
    \end{align*}
    Summing with \cref{eq:ss3}, we have $(\frac{1}{c} - \epsilon_1) \mU \preceq \mm_{F}\preceq (c + \epsilon_1) \mU$ as desired. 
\end{proof}

\end{document}